\documentclass[11pt]{article}
\pdfoutput=1
\usepackage{graphicx}
\graphicspath{{./figures/}}
\usepackage{appendix}
\usepackage{latexsym,amsmath,amsfonts,amssymb,booktabs,array,float}
\usepackage[font=small]{caption}
\usepackage{slashed,upgreek,amscd,cancel,tensor}
\usepackage[pdftex,dvipsnames]{xcolor} 
\usepackage{adjustbox}
\usepackage{soul}
\usepackage{braket}
\usepackage{comment}
\usepackage[normalem]{ulem}
\usepackage[numbers,compress,square]{natbib}
\usepackage{epsfig,latexsym}
\usepackage{amsmath}
\usepackage[pdfencoding=auto]{hyperref} 
\usepackage{url}
\numberwithin{equation}{section}
\usepackage{doi}
\usepackage{subcaption}
\newcolumntype{P}[1]{>{\raggedright\arraybackslash}p{#1}}
\definecolor{MyBlue}{rgb}{0.15,0.15,0.70}

\definecolor{linktest}{RGB}{25, 145, 73}
\definecolor{linklightblue}{RGB}{48, 122, 219}
\hypersetup{
colorlinks=true,
citecolor=linktest,
linkcolor=linklightblue,
urlcolor=linklightblue
}

\input epsf
\newcommand{\xv}{\vec{x}}

\def\xfl{{\vec x_{\rm fl}}}

\newcommand{\tin}{t_{\rm in}}

\usepackage{amssymb}
\usepackage{amsmath}
\usepackage{amsfonts}
\usepackage{upgreek}
\usepackage{latexsym}
\usepackage{stfloats}
\usepackage{afterpage}

\usepackage{booktabs}
\usepackage{makecell}
\usepackage{rotating}
\usepackage{threeparttable}

\numberwithin{equation}{section}

\newcommand{\hinvMpc}{\,h\, {\rm Mpc}^{-1}\,}

\newcommand{\bea}{\begin{eqnarray}}
\newcommand{\eea}{\end{eqnarray}}
\newcommand{\be}{\begin{equation}}
\newcommand{\ee}{\end{equation}}

\newcommand{\kv}{\vec{k}}
\newcommand{\qv}{\vec{q}}

\newcommand{\knl}{k_{\rm NL}}
\newcommand{\km}{k_{\rm M}}
\newcommand{\kr}{k_{\rm R}}
\newcommand{\kvec}{\vec{k}}
\newcommand{\qvec}{\vec{q}}
\newcommand{\xvec}{\vec{x}}
\newcommand{\yvec}{\vec{y}}
\newcommand{\half}{\frac{1}{2}}

\newcommand{\eqn}[1]{eq.~(\ref{#1})}
\newcommand{\eqns}[2]{Eqs.~(\ref{#1})~-~(\ref{#2})}

\newcommand{\om}{\Omega_{\rm m}}

\newcommand{\deltaone}{\tilde \delta^{(1)}}

\newcommand{\fnl}{f_{\rm NL}}

\newcommand{\andd}{\ , \quad \text{and}  \quad}

\newcommand{\secref}[1]{sec.~\ref{#1}}

\newcommand{\appref}[1]{app.~\ref{#1}}

\newcommand{\re}{\text{Re }}
\newcommand{\im}{\text{Im }}

\newcommand{\lp}{\left(}
\newcommand{\rp}{\right)}
\newcommand{\lb}{\left[}
\newcommand{\rb}{\right]}
\newcommand{\hz}{\hat{z}}
\newcommand{\vvec}{\vec{v}}
\newcommand{\de}{\partial}

 \definecolor{MattOrange}{rgb}{1.0,0.4,0.2}

\newcommand{\Comment}[1]{{}}

\usepackage{fontawesome5}
\newcommand{\PyBird}{\textsc{PyBird}}
\newcommand{\ie}{\textit{i.e.},}
\newcommand{\eg}{\textit{e.g.},}

\begin{document}
\def\thefootnote{\fnsymbol{footnote}}
\setcounter{page}{1} \baselineskip=15.5pt \thispagestyle{empty}

\vspace*{-25mm}

\begin{flushright}
{\small CERN-TH-2026-369}
\end{flushright}


\begin{center}

{\Large \bf Precision cosmological inference with \\[0.1cm] 
the one-loop galaxy bispectrum in redshift space}  \\[0.7cm]
{\large   Guido D'Amico${}^{1,2}$,  Matthew Lewandowski${}^{3}$, Zhiyu Lu${}^{4,5,6}$, and Pierre Zhang${}^{7}$ \\[0.7cm]}

\end{center}

\begin{center}
\begin{small}
\vspace{.0cm}

{ \textit{  $^{1}$ Department of Mathematical, Physical and Computer Sciences,\\ University of Parma, 43124 Parma, Italy}}
\vspace{.05in}

{ \textit{  $^{2}$ INFN Gruppo Collegato di Parma, 43124 Parma, Italy}}
\vspace{.05in}

{ \textit{  $^{3}$ Theoretical Physics Department, CERN, 1211 Geneva, Switzerland}}
\vspace{.05in}

{\textit{ $^{4}$ Institute Lorentz, Leiden University, PO Box 9506, Leiden 2300 RA, The Netherlands}}
\vspace{.05in}

{ \textit{  $^{5}$ Department of Astronomy, School of Physical Sciences, University of Science and Technology of China\\Hefei, Anhui 230026, China}}
\vspace{.05in}

{ \textit{  $^{6}$ CAS Key Laboratory for Research in Galaxies
and Cosmology, School of Astronomy and Space Science, University of Science and Technology of China, Hefei, Anhui 230026, China}}
\vspace{.05in}

{ \textit{  $^{7}$ Dipartimento di Fisica “Aldo Pontremoli”, Universit\`a degli Studi di Milano, 20133 Milan, Italy}}
\vspace{.05in}

\end{small}
\end{center}

\vspace{0.5cm}

\begin{abstract}
We present the implementation and validation of the one-loop redshift-space galaxy bispectrum in \textsc{PyBird}. 
The model includes nonlinear galaxy bias, counterterms, stochastic contributions, and IR resummation, together with observational effects such as Alcock-Paczy\'nski distortions, survey window convolution, and triangle binning. 
Output bispectra are available in several angular bases, including Legendre multipoles, spherical harmonics and tripolar spherical harmonics.
Dedicated algorithms tailored to Stage-IV accuracy are developed to ensure computational efficiency throughout the pipeline. 
On 805 triangles and four Legendre multipoles (the monopole and three quadrupoles), one evaluation takes $\sim 0.05 \, (0.03)$ seconds on one CPU (GPU), accelerated via JAX. 
With fast built-in surrogates, analytic marginalisation over linear parameters, and vectorised gradient-based sampling, a typical Stage-IV cosmological inference with hundreds of nuisance parameters across multiple redshift bins completes end-to-end in about 1.5 hours on a modern laptop.
The pipeline is validated on the PT challenge simulations of volume $V=566 \, h^{-3} \, {\rm Gpc}^3$ at redshift $z = 0.61$, on which $\Omega_m$, $h$, and $\sigma_8$ are recovered within $\lesssim 1.5\sigma$ up to $k_{\rm max}=0.20 \, h \, {\rm Mpc}^{-1}$. 
On Stage-IV mocks, including the bispectrum improves the determination of these $\Lambda$CDM parameters by respectively $\sim 1.7, 1.1$, and $1.5$ over the power spectrum alone. 
When combined with cosmic microwave background data from \textit{Planck} and forthcoming Simons Observatory, the addition of the bispectrum is forecast to improve the sensitivity to the neutrino mass and the dark-energy equation-of-state parameters $(w_0, w_a)$ by $\sim 1.3$ and $2.2$, respectively. 
Now publicly available and interfaced with modern inference frameworks, the bispectrum in \textsc{PyBird} is ready-to-fly with Stage-IV galaxy surveys. 
\end{abstract}

\newpage

\tableofcontents

\vspace{.5cm}

\def\thefootnote{\arabic{footnote}}
\setcounter{footnote}{0}

%
%
%
%

%
%
%


\section{Introduction} \label{sec:intro}

The large-scale distribution of galaxies in the Universe is the result of billions of years of gravitational evolution. 
Starting from nearly Gaussian initial conditions, gravitational interactions progressively generate nonlinearities and non-Gaussianities in the late-time distribution of matter and its tracers, even at cosmological distances, as gravity universally couples fluctuations across scales. 
As a result, information initially encoded in the two-point correlation function, or power spectrum in Fourier space, is redistributed among higher-order correlation functions, in particular the three-point function, or bispectrum in Fourier space. 
Yet, the very universality of gravitational interactions that generates these higher-order correlations is also what permits a controlled, first-principles description of galaxy clustering at sufficiently long distances~\cite{Baumann:2010tm,Carrasco:2012cv}, making galaxy correlation functions robust probes of cosmology. 

In the context of major ongoing Stage-IV galaxy surveys such as DESI~\cite{DESI:2024hhd} and \textit{Euclid}~\cite{Euclid:2024yrr}, extending cosmological analyses to the bispectrum appears as a natural step towards exploiting their full information content and tightening cosmological constraints. 
Indeed, with some exceptions~\cite{Scoccimarro:2000sp,Verde:2001sf,Sefusatti:2006pa,WiggleZ:2013kor,Gil-Marin:2014sta,Gil-Marin:2016wya,DAmico:2019fhj,Philcox:2021kcw,DAmico:2022osl,Spaar:2023his,Sugiyama:2023tes,Ivanov:2023qzb,Lu:2025gki,NovellMasot:2025fju,Novell-Masot:2026sgg,Guandalin:2026yom,Chudaykin:2025aux,Chudaykin:2025lww,Ivanov:2026dvl,Euclid:2026glh}, in particular in the context of primordial non-Gaussianities~\cite{DAmico:2022gki,Cabass:2022wjy,Cabass:2022ymb,Cabass:2024wob,Cagliari:2025rqe,Chudaykin:2025vdh,Euclid:2026tee}, most attention so far has been devoted to the galaxy power spectrum~\cite{DAmico:2019fhj,Ivanov:2019pdj,Colas:2019ret,Chen:2021wdi,Simon:2022csv,DESI:2024jxi,DESI:2024hhd}, for several reasons. 
First of all, a robust bispectrum analysis requires careful control of observational effects, such as those arising from incomplete survey footprints on the sky (see, \textit{e.g.}, refs.~\cite{Sugiyama:2018yzo,Pardede:2022udo,Philcox:2021ukg,win:toappear} for various approaches), as well as an accurate estimation of the covariance (see, \textit{e.g.}, refs.~\cite{Sugiyama:2019ike,Philcox:2020zyp,Giri:2026ydu,cov:toappear} for recent developments). 

\begin{figure}[ht!]
\centering
\includegraphics[width=\textwidth]{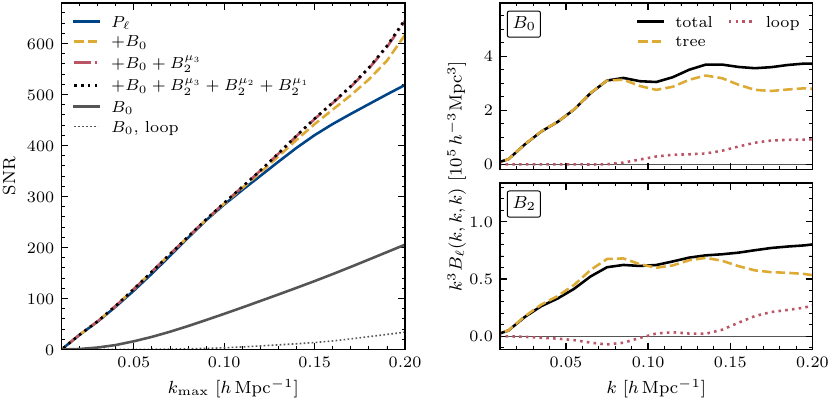}
\caption{\small \textbf{Galaxy bispectrum at one loop} -- \emph{Left}: Signal-to-noise (SNR) of the power spectrum multipoles $P_\ell$ and bispectrum multipoles $B_\ell$ as functions of the highest analysed scale $k_{\rm max}$ for a representative Stage-IV survey of volume $V=50 \, {\rm Gpc}^3$, fiducial linear bias $b_1 \simeq 2$ and number density $\bar n \simeq 4 \cdot 10^{-4} \, h^{3}{\rm Mpc}^{-3}$. \emph{Right}: $B_\ell(k, k, k)$ as functions of scale $k$. 
The $k$-reach of the bispectrum increases from $k_{\rm max} \sim 0.07 \hinvMpc$ at tree-level (when the loop SNR reaches $\sim 1$) to $k_{\rm max} \sim 0.20 \hinvMpc$ at one-loop, yielding up to a $\sim 30\%$ increase in the available SNR compared to the one-loop power-spectrum alone, with $\sim 1/5$ of the gain brought by the bispectrum quadrupoles. 
The covariance includes the beyond-Gaussian contributions introduced in ref.~\cite{cov:toappear}, which notably account for correlations between $P_\ell$ and $B_\ell$ beyond those captured by the Gaussian approximation.
This paper describes the implementation of the one-loop bispectrum in \PyBird, with all main theoretical ingredients necessary to match the accuracy and survey realism of Stage-IV,  computed at speed. 
}
\label{fig:snr}
\end{figure}

Beyond these observational challenges, the exploitation of the galaxy bispectrum faces another major bottleneck: computational complexity. 
When restricted to the scales accessible to tree-level modelling, the information gain from the bispectrum remains modest~\cite{DAmico:2019fhj,Philcox:2021kcw,DAmico:2022osl,Chudaykin:2025aux,Euclid:2026glh}, owing to its relatively low signal-to-noise ratio (SNR) compared to that of the power spectrum in this regime (see fig.~\ref{fig:snr}).
Extending the bispectrum analysis to smaller scales, enabled by the recent derivation of renormalised one-loop corrections~\cite{DAmico:2022ukl,Eggemeier:2018qae,Philcox:2022frc} and the development of practical algorithms for their evaluation~\cite{Anastasiou:2025jsy,Bakx:2025pop}, increases the available SNR to a level comparable to that of the power spectrum, yielding significantly tighter cosmological constraints~\cite{DAmico:2022osl,Spaar:2023his,Lu:2025gki,Ivanov:2026dvl,DAmico:2022gki,Chudaykin:2025vdh,Braganca:2023pcp,Racco:2024lbu}.

This extension, however, comes at a substantial computational cost, due to a dramatic increase in both the number of terms contributing to the bispectrum and the number of triangle configurations to evaluate. 
Moreover, each individual numerical operation is considerably more expensive than its power-spectrum counterpart: interpolation and binning extend from one-dimensional grids in $k$ to the three-dimensional domain of valid triangle configurations, while angular integrations extend from one to two dimensions, involving both polar and azimuthal angles.
In fact, although a few cosmological analyses incorporating the one-loop bispectrum have already been conducted~\cite{DAmico:2022osl,Ivanov:2026dvl,DAmico:2022gki,Chudaykin:2025vdh}, a publicly available, computationally efficient implementation suitable for cosmological inference remains lacking. 

This paper addresses these challenges with the release of an extension of~\PyBird~\cite{DAmico:2020kxu,Reeves:2025bxn}, the Python code for Biased tracers in redshift space, to the galaxy bispectrum at one-loop order. 
The model extends the tree-level bispectrum to include one-loop nonlinear galaxy bias corrections, together with the associated EFT counterterms and stochastic contributions, further incorporating redshift-space distortions and infrared (IR) resummation of long-wavelength displacements around the baryon acoustic oscillation (BAO) scale. 
One of the main advantages of our fully analytic approach is that it is fairly easy to incorporate and search for new physical effects in the data, and so in this sense, \PyBird~can serve as a starting point for a wide range of `beyond the standard cosmological model' searches~\cite{DAmico:2022gki,Bottaro:2023wkd,Clini:2026kdj,Verdiani:2025jcf,Taule:2024bot,Lu:2025gki}.
To make direct contact with observations, the modelling also includes Alcock-Paczy\'nski (AP) distortions, survey window convolution, and triangle binning. 
The bispectrum is provided in several angular decompositions for the redshift-space distortions, including Legendre multipoles~\cite{Gil-Marin:2016wya}, spherical harmonics~\cite{Scoccimarro:1999ed}, and tripolar spherical harmonics (tripoSH)~\cite{Sugiyama:2018yzo}.  
These modelling aspects, together with additional probes on primordial non-Gaussianities and modified gravity, are summarised in sec.~\ref{sec:theory} and sec.~\ref{sec:implementation}, with details relegated to the appendices. 
In particular, dedicated numerical schemes are developed in sec.~\ref{sec:implementation} for these operations to meet Stage-IV precision requirements while preserving computational efficiency, flexibility, and portability.

\PyBird~is written in \texttt{Python}, providing smooth integrations into standard cosmological inference frameworks. 
It supports a \texttt{JAX} backend, enabling just-in-time compilation for enhanced performance, notably on GPUs, and automatic differentiation for gradient-based sampling. 
To further accelerate inference, \PyBird~provides built-in cheap surrogates that approximate the cosmological dependence of its predictions.
These features, together with \PyBird~performance, are described in sec.~\ref{sec:performance}, with additional materials available in the code documentation~\href{https://pierrexyz.github.io/pybird/}{\faGithub}.

Finally, in sec.~\ref{sec:applications}, we validate the full pipeline on the PT Challenge simulations~\cite{Nishimichi:2020tvu} at $z = 0.61$, with a total volume of $566\,h^{-3}{\rm Gpc}^3$, recovering unbiased cosmological constraints up to $k_{\rm max} \simeq 0.20 \hinvMpc$.
We then use Stage-IV mocks to forecast the gains from including the bispectrum in constraining the $\Lambda$CDM parameters, the sum of neutrino masses and the dark-energy equation of state. 
We conclude in sec.~\ref{sec:conclusions}, and the appendices contain many extra details about our theoretical modelling.
\PyBird~is publicly available at the following repository~\href{https://github.com/pierrexyz/pybird}{\faGithub}.

%
%
%
\section{Theory model and output conventions} \label{sec:theory}

In this section we present the theoretical predictions implemented in \PyBird. 
The complete derivation of the one-loop galaxy bispectrum in redshift space is given in refs.~\cite{DAmico:2022ukl,DAmico:2022gki}. 
The full expressions and conventions needed to reproduce the implementation are collected in app.~\ref{app:eft_details}.  Here we specify the observables returned by \PyBird, summarise the perturbative content of the model, and state the renormalisation and parameter conventions used throughout the numerical implementation. 

\subsection{Observables and angular multipoles}\label{sec:multipoles}

\PyBird~computes the two- and three- point correlation functions of the galaxy overdensity field $\delta_{g}$ in redshift space, namely in Fourier space the power spectrum and bispectrum,\footnote{In the main text, unless otherwise stated, the symbols $P$ and $B$ (without the standard labels $r,g$) refer to the galaxy power spectrum and bispectrum in redshift space.  We retain the correct labels for the detailed discussion in \appref{app:eft_details}.}
\begin{align}
\left\langle \delta_g(\kvec_1,\hat n,z)\delta_g(\kvec_2,\hat n,z)\right\rangle
&=(2\pi)^3\delta_D(\kvec_1+\kvec_2)P (k_1 , \hat k_1 \cdot \hat n , z ) \ ,\\
\left\langle \prod_{i=1}^{3}\delta_g(\kvec_i,\hat n,z)\right\rangle
&=(2\pi)^3\delta_D(\kvec_1+\kvec_2+\kvec_3)
B ( \kvec_1 , \kvec_2 , \kvec_3 ; \hat n , z )  \ .
\label{eq:compact_bispectrum_definition}
\end{align}
Here $\hat n$ points in the direction of the line of sight (LOS), which is taken fixed in the theoretical predictions of the cosmological signals. 
To match the varying local LOS definition of the estimators, those are then convolved with the window functions (sec.~\ref{sec:window}).  
We focus on equal-time correlations, and the time dependence carried by the redshift $z$ above is from here on made implicit except if specified otherwise.  The bispectrum can also be written in terms of three magnitudes and two angles with respect to $\hat n$ as
\be
B ( k_1 , k_2 , k_3 ; \hat k_1 \cdot \hat n , \hat k_2 \cdot \hat n) \equiv B ( \kvec_1 , \kvec_2 , - \kvec_1 - \kvec_2 ; \hat n )  |_{\hat k_1 \cdot \hat k_2 \rightarrow (k_3^2 - k_1^2 - k_2^2) / ( 2 k_1 k_2) }  \ . 
\ee
\PyBird~returns the power-spectrum multipoles, 
\begin{equation}
P_\ell(k)=\frac{2\ell+1}{2}\int_{-1}^{1}{\rm d}\mu\, \mathcal P_\ell(\mu) P (k,\mu) \ ,
\end{equation}
as well as the Legendre bispectrum multipoles, 
\begin{equation} 
B_{\ell}^{\mu_i}(k_1,k_2,k_3)
=\frac{2\ell+1}{4\pi}\int {\rm d}^{2}\hat n\,
\mathcal P_\ell(\mu_i)\,
B (k_1, k_2, k_3, \mu_1, \mu_2) \ ,
\qquad i=1,2,3.
\label{eq:bk_leg}
\end{equation}
For $\ell=0$, the index $i$ labelling the cosines $\mu_i$ in the Legendre are redundant, and we write $B_{0}^{\mu_i}\equiv B_0$.
At $\ell=2$, the three quadrupoles $B_{2}^{\mu_i}$ constitute a complete basis: their relation to the standard spherical harmonics is given in app.~\ref{app:sh_basis}.  
The present release evaluates both the monopole and the three Legendre quadrupoles at full one-loop order. 
Note that the quadrupole components are not independent on degenerate triangle bins: by eq.~\eqref{eq:legendre_permutation_main}, $B_{2}^{\mu_1}=B_{2}^{\mu_2}$ on bins with $k_1=k_2$, $B_{2}^{\mu_2}=B_{2}^{\mu_3}$ on bins with $k_2=k_3$, and all three coincide on equilateral bins. 
To avoid a singular data covariance, duplicates are masked when more than one quadrupole is analysed jointly. 

\begin{table}[t!]
\centering
\small
\begin{tabular}{lll}
\hline
Angular basis & Multipole specification  & Multipole outputs \\
\hline
Legendre & $\{\ell,i\} = (0,1), (2,1), (2,2), (2,3)$ & $B_{\ell}^{\mu_i}(k_1, k_2, k_3)$, eq.~\eqref{eq:bk_leg} \\
Spherical harmonics & $(\ell,m)=(0,0),(2,0),(2,1),(2,2)$  & $B_{(\ell,m)}(k_1, k_2, k_3)$, eq.~\eqref{eq:bk_sh} \\
TripoSH & $\{\ell_1,\ell_2,L\}$, $L=0,2$, $\ell_1 + \ell_2 + L$ even  & $B_{\ell_1\ell_2L}(k_1, k_2)$, eq.~\eqref{eq:bk_triposh} \\
\hline
\end{tabular}
\caption{Bispectrum angular multipole output bases supported by \PyBird. 
}
\label{tab:bk_basis}
\end{table}

\paragraph{Bispectrum multipole bases}
Different estimators decompose the orientation dependence of the full 3D bispectrum in eq.~\eqref{eq:compact_bispectrum_definition} in different ways. 
\PyBird\ supports three angular output bases, listed in table~\ref{tab:bk_basis}.
Besides the Legendre multipoles~\eqref{eq:bk_leg}, one other representation are the spherical harmonics~\cite{Scoccimarro:1999ed}
\begin{equation}\label{eq:bk_sh}
    B_{(\ell,m)}(k_1, k_2, k_3) = \sqrt{\frac{2\ell+1}{4\pi}}\int_{0}^{2\pi}d\phi \int_{-1}^{1}d\cos \theta \, B (k_1, k_2, k_3, \mu_1(\theta), \mu_2(\theta, \phi)) Y_{\ell}^m(\theta, \pi/2-\phi)^*\ ,
\end{equation}
where the polar and azimuthal angles are related to the cosines as 
\begin{equation}\label{eq:mus}
\mu_1 = \cos \theta  \ , \quad \mu_2 = \eta \cos \theta + \sqrt{1-\eta^2} \sin \theta \sin \phi \ , \quad \eta \equiv \hat k_1 \cdot \hat k_2 = \frac{k_3^2 - k_1^2 -k_2^2}{2k_1k_2} \ .
\end{equation}
As shown in app.~\ref{app:multipole_bases}, spatial symmetries imply $B^{*}_{(\ell,m)} = B_{(\ell,m)}$, which means that all $B_{(\ell,m)}$ are real, and we have $B_{(\ell,-m)} = (-1)^m B_{(\ell,m)}$. In particular, at $\ell = 2$ only three quadrupoles are independent. 
The other representation are tripolar spherical harmonics (tripoSH)~\cite{Sugiyama:2018yzo}
\begin{align}
\begin{split} \label{eq:bk_triposh}
B_{\ell_1 \ell_2 L}(k_1, k_2) & = \begin{pmatrix}
\ell_1&\ell_2&L\\
0&0&0
\end{pmatrix} \sqrt{\frac{(2\ell_1+1)(2\ell_2+1)(2L+1)}{(4 \pi)^3}} \sum_{m_1 , m_2 , M} \begin{pmatrix} \ell_1 & \ell_2 & L \\ m_1 & m_2 & M  \end{pmatrix}  \\
& \hspace{.2in} \times \int d^2 \hat k_1\, d^2 \hat k_2 \, d^2 \hat n \, Y_{\ell_1}^{m_1} ( \hat k_1 )^* \, Y_{\ell_2}^{m_2} ( \hat k_2 )^* \, Y_{L}^{M} ( \hat n )^* \, B ( \kvec_1 , \kvec_2 , -\kvec_1 - \kvec_2 ; \hat n) \ , 
\end{split}
\end{align}
which further expand in the triangle-closure angle between $\hat k_1$ and $\hat k_2$.  For more details on these expressions, see \appref{app:sh_basis} and \appref{triposhapp}.  

The perturbative model for the 3D bispectrum is naturally written as a sum over polynomials in powers of $\mu_1, \mu_2$, such that the angular projections above are analytic. 
However, the associated number of angular-independent functions of $(k_1, k_2, k_3)$ to evaluate is large at one loop  (\ie~one loop contains many different combinations of powers of $\mu_1$ and $\mu_2$). 
As most of the SNR in the bispectrum is well captured by low-order multipoles,  we focus on predicting the multipoles up to $\ell_{\rm max} = 2$, for which the associated number of triangle-dependent functions at one loop spanned by $\{B_0, B_2^{\mu_n} \}$, $n=1,2,3$, is smaller by a factor of a few  than if we included all nonzero multipoles, substantially reducing the computational cost. 
We will find in sec.~\ref{sec:implementation} that errors associated to the multipole truncation $\ell \leq 2$ of the loop remains tolerable at Stage-IV precision, while the triangle-orientation dependence with respect to the line of sight at tree-level needs to be treated exactly. 

The Legendre multipoles~\eqref{eq:bk_leg} are thus the native \PyBird~representation, from which the two other bases are obtained by linear rotations. 
The spherical harmonics $B_{(\ell,m)}$ follow from a rotation in triangle space: at fixed $(k_1,k_2,k_3)$, the three Legendre quadrupoles, eq.~\eqref{eq:bk_leg}, and the three independent $\ell=2$ spherical harmonics, eq.~\eqref{eq:bk_sh} are related by a $3\times3$ matrix, as given in eq.~\eqref{eq:app_legendre_sph_matrix}. 
The TripoSH multipoles $B_{\ell_1\ell_2L}$ instead  involve an integrated spherical-harmonic-weighted sum of the $B_{(L,M)}$, as given in eq.~\eqref{eq:app_sph_to_triposh}. 
Evaluating the integrals with Gauss-Legendre weights, they too can be obtained by a single matrix operator that maps the Legendre multipoles directly onto the TripoSH basis, without constructing an intermediate spherical-harmonic representation. 
App.~\ref{app:multipole_bases} provides further details on the properties and mutual transformations of the three bases. 
Importantly, these generalised rotations are exact for the {monopole and quadrupoles}, in that all three representations encode the same (truncated) line-of-sight angular dependence of the full bispectrum. 

\subsection{Perturbative modelling and renormalisation convention}\label{sec:pt_renorm}

The one-loop predictions consist in the following contributions, 
\begin{align}
P
={}&P_{11}
+\left(P_{22}+P_{13}
+P_{\rm ct}+P_{\epsilon}\right),
\label{eq:compact_one_loop_power}\\
B
={}&B_{211}
+\left(B_{222}+B_{321}^{(I)}
+B_{321}^{(II)}
+B_{411}
+B_{\rm ct}+B_{\epsilon}\right).
\label{eq:compact_one_loop_bispectrum}
\end{align} 
The tree-level contributions $P_{11}$ and $B_{211}$ are augmented by perturbation-theory loop contributions: $P_{22}$ and $P_{13}$ for the power spectrum; $B_{222}$, $B_{321}^{(I)}$, $B_{321}^{(II)}$ and $B_{411}$ for the bispectrum. 
The UV sensitivity of these loop integrals is consistently absorbed by  renormalisation via counterterm and stochastic contributions, $P_{\rm ct}$, $B_{\rm ct}$ and $P_{\epsilon}$, $B_{\epsilon}$. 
The stochastic contributions also take into account the point process nature of the observed biased tracers.  
The generic form for any of these terms is schematically
\begin{align}
    P(k, \mu, z) & = \sum_\alpha \mathcal{B}^P_\alpha(\lbrace b_i(z)\rbrace) \, \mathcal{T}^P_\alpha(D(z), f(z), z)  \, \mathcal{A}_\alpha^P(\mu) \, P_\alpha(k; P_{\rm lin}) \,  \ , \label{eq:Pg_sum} \\
    B(k_1, k_2, k_3, \mu_1, \mu_2, z) & = \sum_\alpha \mathcal{B}^B_\alpha(\lbrace b_i(z)\rbrace) \, \mathcal{T}^B_\alpha(D(z), f(z), z) \,  \mathcal{A}^B_\alpha(\mu_1, \mu_2) \, B_\alpha(k_1, k_2, k_3; P_{\rm lin}) \ . \label{eq:Bg_sum}
\end{align}
While the explicit kernels, time and EFT parameter dependences are given in app.~\ref{app:eft_details} and ref.~\cite{DAmico:2022ukl}, here we provide a summary of the terms appearing above: 
\begin{itemize}
    \item All dependences $\mathcal{B}_\alpha$ on the EFT parameters $b_i$ factorise. 
    At one loop, $\mathcal{B}_\alpha$ is at most a quadratic in powers of $b_i$ for $P$ and at most cubic for $B$. 
    A summary of the EFT parameters entering the predictions is given in sec.~\ref{sec:eft_parameters}. 
    Their values, tied to galaxy formation physics and the observation selection functions, evolve with redshift $z$ with unknown dependence. 
    They are thus left free to vary in the fit, and we generally consider one set of EFT parameters per redshift bin in the analysis, where each parameter is taken approximately constant over a given redshift bin.\footnote{ Ignorance of the redshift dependence can be partially alleviated in an analysis by assuming correlations of parameters among redshift bins, as in~refs.~\cite{DAmico:2022osl, DAmico:2025zui}.}
    \item The time dependence beyond the one carried by $b_i(z)$ is encoded in the generalised growth functions $\mathcal{T}_\alpha$. 
    To good accuracy, the time dependence of the correlators can be approximated by the functional form they take in an Einstein-de Sitter (EdS) Universe ($\Omega_m \equiv 1$), such that $\mathcal{T}$ can be written as integer powers of the growth factor $D(z)$ and of the growth rate $f(z)$ times a rational coefficient.
This has been checked to lead to negligible parameter shifts within $\Lambda$CDM on the large-volume simulations and Stage-IV survey mocks presented in sec.~\ref{sec:applications} ${}$ \href{https://github.com/pierrexyz/pybird/blob/master/inference/stage4_exact_time.ipynb}{\faGithub}.
    \PyBird~also supports the leading beyond-EdS time dependence that involves extra functions of $z$ described in app.~\ref{sec:exact_time}. 
    
    In the presence of free-streaming species such as massive neutrinos, the growth function becomes scale dependent. 
    By computing the predictions from $P_{\rm lin}(k, z)$ and $f(k, z)$ at each output redshift $z$, the scale-dependence growth is treated reasonably well at tree-level, but yields an approximation at one-loop. 
    In the case of massive neutrinos at masses $\sim 0.1 \, \mathrm{eV}$, the error from this approximation is however negligibly small~\cite{Racco:2024lbu,Garny:2020ilv}. 
    However, the presence of beyond-the-Standard-Model particles such as light relics~\cite{Verdiani:2025jcf} or stronger scale dependence present, for instance, in some modified gravity scenarios might require extensions of the current implementation in \PyBird.\footnote{Recently, ref.~\cite{Fidler:2026wqg} has proposed a method of writing these effects in a way that separates the time and space dependence, using the Newtonian-motion gauge, such that higher-order corrections are exactly of the form included in \PyBird. 
    It would be interesting to see how they could be applied to biased tracers and higher $N$-point functions.}
    \item The LOS dependences $\mathcal{A}_\alpha$ are projected onto the multipole bases introduced earlier in sec.~\ref{sec:multipoles}. 
    Since $\mathcal{A}_\alpha$ consists in powers of the LOS cosines $\mu$, the projections are analytic. 
    In practice, however, geometrical Alcock-Paczy\'nski rescaling from the difference in the cosmology between the nominal truth to the fiducial one assumed to convert angular and redshift coordinates to comoving distances in the measurements require explicit integrations over $d^2\hat n$ that mix orientation angles and scales, as described in sec.~\ref{sec:bk_ap}. 
    \item Finally, the scale dependence can be isolated in individual kernels $P_\alpha$ and $B_\alpha$.  
    The tree-level contributions, as well as the counterterms and stochastic terms at one loop, are analytic in the Fourier momenta $k$ and in the linear matter power spectrum $P_{\rm lin}$, and their evaluation therefore present no particular difficulty. 
    The loop integrals, whose integrands depend on powers of $P_{\rm lin}$, are however too slow to be evaluated with brute-force numerical quadrature. 
    In sec.~\ref{sec:loopeval}, we present dedicated numerical schemes for rapid loop evaluations implemented in \PyBird,~adapted from refs.~\cite{Simonovic:2017mhp,Anastasiou:2022udy}. 
    Besides the growth functions $D, f$, and the geometrical distortions parameters $\alpha$ (see sec.~\ref{sec:bk_ap}), the cosmology-dependence of the observables enters mainly through $P_\alpha$ and $B_\alpha$ via their dependence on $P_{\rm lin}$. 
    Those scale-dependent functions thus need to be repeatedly evaluated in cosmological inference, including all transformations needed to match the observations, that we describe in sec.~\ref{sec:implementation}. 
\end{itemize}

\paragraph{Redshift-space distortions}
We now show, at least schematically, the origin of the free EFT parameters in our theory. In the EFT of LSS, products of fields at the same point need to be renormalised. 
This is particularly relevant for the redshift-space distortions, which are described by a non-linear, field-dependent, coordinate transformation map involving the velocity field applied to the renormalised galaxy density in real space, $[ \delta_g  ]_R$ (which contains the full bias expansion, including higher-derivative bias, stochastic and semi-stochastic terms, and tadpole terms that ensure that $\langle [ \delta_g (\xvec)]_R \rangle = 0$).
Products of fields involving the velocity need to be renormalised in a way that preserves Galilean invariance  \cite{Lewandowski:2015ziq, DAmico:2022ukl}.   A particularly convenient way to re-write the map of \cite{DAmico:2022ukl} is, for $\kvec \neq 0$, 
\begin{align}
\begin{split} \label{rssexpform}
& [ \delta_{r,g} ]_R ( \kvec , \hat z , a ) = \int d^3 x \, e^{ - i \kvec \cdot \xvec } \exp \left( - \frac{ i \, ( \kvec \cdot \hat z ) \, \hat z^i v^i_{\rm EFT} ( \xvec , a ) }{ a H } \right) \\
& \hspace{.5in} \times \left[ 1 + [ \delta_g ]_R ( \xvec , a ) + \sum_{m \geq 1} \frac{1}{m!} \left( \frac{ - i \, \kvec \cdot \hat z }{ a H } \right)^m \frac{ \hat z^{i_1} \cdots \hat z^{i_m} \mathcal{O}^{i_1 \cdots i_m}_{\pi_g v^{m-1} , \text{loc.}} ( \xvec , a ) }{ \bar \rho_g } \right] \ ,
\end{split}
\end{align}
where $v^i_{\rm EFT} $ is the dark-matter velocity solution including the stress tensor $\tau^{ij}$, and the fields $\mathcal{O}^{i_1 \cdots i_m}_{\pi_g v^{m-1} , \text{loc.}} ( \xvec , a ) $ are the redshift-space counterterms, which are non-local-in-time expansions of local-in-space contractions of $\partial_i \partial_j \Phi$, $\partial_i v^j$, and stochastic fields.  In this way, the leading so-called non-locally-contributing counterterms \cite{DAmico:2022ukl} come explicitly from the $v^i_{\rm EFT}$ in the exponent, and are obviously fixed in the redshift-space map by how they enter the dark-matter velocity solution. 
Thus, the counterterms enter our predictions from expanding $v^i_{\rm EFT}$, $[\delta_g]_R$, and the $\mathcal{O}^{i_1 \cdots i_m}_{\pi_g v^{m-1} , \text{loc.}} ( \xvec , a ) $ above.  Specifically, in terms of the EFT parameters given below in \eqn{eftparamnames}, the zeroth-order bias parameters in $\mathcal{B}_P$ and $\mathcal{B}_B$, the real-space $k^2$ counterterms in $\mathcal{C}_R$, and the stochastic coefficients in $\mathcal{S}_R$  come from $[\delta_g]_R$;  $e_2^P$ and the rest of the counterterms in $\mathcal{C}_S$ and $\mathcal{S}_S$ come from the $\mathcal{O}^{i_1 \cdots i_m}_{\pi_g v^{m-1} , \text{loc.}}$; and $c_9$ comes from $v^i_{\rm EFT}$.  More details on the redshift-space map is given in \appref{app:eft_details}.  

\paragraph{Bias renormalisation}
The renormalised galaxy overdensity is defined so that (in real space) $\langle [ \delta_g (\xvec)]_R \rangle = 0$.
Correspondingly, the UV $k^0$ pieces of $P_{13}$, $B_{321}^{(II)}$ and $B_{411}$ can be absorbed into the lower-order bias parameters and are removed from eqs.~\eqref{eq:compact_one_loop_power} and \eqref{eq:compact_one_loop_bispectrum}. 
This eliminates the redundant bare parameters $b_{12}, \dots , b_{15}$, as shown explicitly in app.~\ref{app:eft_details}, leaving 11 independent renormalised bias parameters at the one-loop order as detailed in sec.~\ref{sec:eft_parameters}.
The same convention also fixes the local $k^0$ asymptotes of the remaining bispectrum loops. 
In practice, \PyBird~applies an analytic matching correction to $P_{22}$, $B_{222}$, and $B_{321}^{(I)}$ such that they vanish in the UV limit $k\to 0$. 
In summary, this procedure fixes the renormalisation condition for the UV $k^0$ pieces, that are effectively fully subtracted from the loop. 
As a result, the bias parameters take their typical values as measured in a Separate-Universe approach. 

\paragraph{Higher-derivative UV matching}
After removing the $k^0$ zero-lag pieces, finite analytic contributions proportional to higher-derivative operators remain, and are scheme dependent. 
Our default convention evaluates the calculable $k^2$ pieces of the loops with the UV cutoff $\Lambda$ sent to infinity, as those are convergent for typical input cosmologies $P_{\rm lin}$.  All EFT coefficients are consistently defined within this fixed {regularisation} scheme. 
Given the integration scheme we use in \PyBird~(see sec.~\ref{sec:loopeval}), the distributed loop matrices are supplied in this natural $\Lambda\rightarrow\infty$ convention, with the $k^0$ zero-lag matching described above performed separately. {In \appref{app:renormalisation}, we define the regularisation scales $M_{0D}$ and $M_{2D}$, which define explicitly how we evaluate the loop integrals for the zero-derivative and two-derivative UV limits of the loops. 
$M = 0$ corresponds to removing the full UV limit from the loop, and $M = \infty$ corresponds to not removing any UV limit from the loop.  The default in \PyBird~is $M_{0D} = 0$ and $M_{2D} = \infty$.  The {regularisation} scheme remains however a user choice: an option allows to select the local $\mathcal{O}(k^2)$-matching convention through the choice of $M_{2D}$ for both the power spectrum and bispectrum. }
In practice, \PyBird~subtracts from the predictions the required local $k^2$ contributions that are evaluated as cheap 1D integrals from {$M_{2D}$} to $\infty$ of the $k^2$ UV limits of the loop integrands. 
For typical cosmological analyses such as the ones presented in this work, we checked that results remain largely insensitive to the default {$M_{2D} \to \infty$} convention compared to  {$M_{2D} \sim k_{\rm NL}$} when considering natural prior ranges on the EFT parameters, as discussed in app.~\ref{app:renormalisation}. 
For practical purposes, full UV subtraction {$M_{2D} \to 0$} at $\mathcal{O}(k^2)$ should be however avoided at the risk of removing large, physical IR-pieces, as also argued there.

\subsection{EFT parameters}
\label{sec:eft_parameters}

\PyBird's~default basis for the EFT parameters entering the predictions above follows ref.~\cite{DAmico:2022ukl} (based on refs.~\cite{Senatore:2014eva,Angulo:2015eqa,Perko:2016puo}; see also refs.~\cite{Edison:2025bmj,Schmidt:2020ovm,Eggemeier:2018qae}), that we dub the \texttt{eth} basis. 
Which EFT parameters must be supplied to \PyBird~is fixed by the
requested output(s), as specified in tab.~\ref{tab:eft_parameters}. 
We use the following shorthands for the EFT parameters listed in app.~D.4 of ref.~\cite{DAmico:2022ukl}: 
$b_i=\texttt{Bb}i$, $c_i=\texttt{Bc}i$, $d_i=\texttt{Bd}i$,
$e_i=\texttt{Be}i$, and $e_{2}^P =\texttt{ce2}$, and collect them into the sets
\begin{equation}
\begin{split} \label{eftparamnames}
& {\cal B}_P=\{b_1,b_2,b_3,b_5,b_8\}\,,\qquad
  {\cal B}_B=\{b_1,\dots,b_{11}\}\,,\\
& {\cal C}_P=\{c_1,\dots,c_4\}\,,\qquad
  {\cal C}_R=\{c_1,c_5,c_6,c_7,c_8\}\,,\qquad
  {\cal C}_S=\{c_1,\dots,c_{14}\}\,,\\
& {\cal S}_P=\{e_1,e_2\}\,,\qquad
  {\cal S}_R=\{d_1,d_2,e_1,e_2,e_5,e_6,e_7,e_8\}\,,\qquad
  {\cal S}_S=\{d_1,d_2,d_3,e_1,\dots,e_{12}\}\,.
\end{split}
\end{equation}
For matter spectra the bias coefficients are fixed internally and the stochastic contributions at this order vanish, so neither has to be supplied.
Above, ${\cal B}_P$ are the biases in the power spectrum, ${\cal B}_B$ are the biases in the bispectrum, ${\cal C}_P$ are the $k^2$ counterterms in the power spectrum, ${\cal C}_R$ are the counterterms in the real-space bispectrum, ${\cal C}_S$ are the counterterms in the redshift-space bispectrum, ${\cal S}_P$ are the stochastic coefficients in the power spectrum, ${\cal S}_R$ are the stochastic coefficients in the real-space bispectrum, $ {\cal S}_S$ are the stochastic coefficients in the redshift-space bispectrum, and $e_2^P$ is an additional stochastic term that enters in the power spectrum in redshift space.

\begin{table}[t!]
\centering
\small
\begin{tabular}{lll}
\hline
Output & Real space & Redshift space \\
\hline
$P_m$     & $\{c_1\}$ \hfill (1)
                 & ${\cal C}_P$ \hfill (4) \\
$P_g$     & ${\cal B}_P+\{c_1\}+{\cal S}_P$ \hfill (8)
                 & ${\cal B}_P+{\cal C}_P+{\cal S}_P+\{e_2^P\}$ \hfill (12) \\
$B_m$     & ${\cal C}_R$ \hfill (5)
                 & ${\cal C}_S$ \hfill (14) \\
$B_g$     & ${\cal B}_B+{\cal C}_R+{\cal S}_R$ \hfill (24)
                 & ${\cal B}_B+{\cal C}_S+{\cal S}_S$ \hfill (40) \\
$P_m,B_m$ & ${\cal C}_R$ \hfill (5)
                 & ${\cal C}_S$ \hfill (14) \\
$P_g,B_g$ & ${\cal B}_B+{\cal C}_R+{\cal S}_R$ \hfill (24)
                 & ${\cal B}_B+{\cal C}_S+{\cal S}_S+\{e_2^P\}$ \hfill (41) \\
\hline
\end{tabular}
\caption{EFT parameters required by each output, with their total number in parentheses. }
\label{tab:eft_parameters}
\end{table}

\paragraph{Galaxy bias} 
For galaxy observables, the \texttt{eth} basis starts with the linear bias coefficient $b_1$ that is the only free EFT parameter in the tree-level power spectrum, followed by two quadratic biases $b_2$ and $b_5$, that together with $b_1$ enter in the tree-level bispectrum. 
There are then four cubic biases $\{ b_3, b_6, b_{10}, b_8\}$, amongst which only the combination $b_3 + 15 \, b_8$ enter in one-loop power-spectrum via the $P_{13}$-diagram. 
The one-loop power spectrum also contains $b_2, b_5$ via $P_{22}$, and $b_1$ in both diagrams. 
The rest of the bias coefficients, $\{b_4, b_9, b_7, b_{11}\}$ enter at fourth order in fields and in the bispectrum one-loop correction via $B_{411}$. 
All biases in $\mathcal{B}_B$ enter in the bispectrum at one loop. 
The legacy power-spectrum bases
\texttt{eftoflss}, \texttt{westcoast} and \texttt{eastcoast} are related to $\mathcal{B}_P$ via linear transformations~\href{https://github.com/pierrexyz/pybird/blob/master/demo/eft_basis_conversion.ipynb}{\faGithub}, but are not available with this release in combination with the one-loop bispectrum: the \texttt{eth} basis remains the extension to fourth order on which \PyBird~implementation is built. 
For co-evolving tracers, all biases are fixed by $b_1$ except $b_5$ and $b_{10}$. Their values are given in app.~\ref{app:coevolution}. 

\paragraph{Counterterms} The UV sensitivity of the loop integrals is absorbed by counterterms and stochastic terms whose free coefficients are listed in the $\mathcal C$ and $\mathcal S$ lists. 
Redshift space requires more counterterms and stochastic terms to renormalise correlators involving the line-of-sight velocity field. 
$\mathcal C_P$ renormalises $P_{13}$; $\mathcal C_S$ renormalises $B_{321}^{(II)}$ and $B_{411}$; $\{ e_1, e_2, e_2^P \}$ renormalises $P_{22}$; $\{d_1, d_2, d_3\}$ renormalises $B_{222}$; and $\{e_1, \dots e_{12} \}$ renormalises $B_{321}^{(I)}$. 
Let us discuss the physics behind a few representative parameters: $c_1$ is associated to the usual linear combination of the dark-matter `speed-of-sound' counterterm and higher-derivative term in the one-loop power spectrum, but also enters in the renormalisation of the one-loop bispectrum; $e_1$ is the coefficient of the constant stochastic term in $P$, $d_1$ multiplies the constant noise term in $B$ (for Poisson noise, $e_1 = d_1 = 1$), $e_2^P$ multiplies a scale-dependent stochastic term that enters only in the redshift-space power spectrum whose degeneracy in the monopole ${e_2 + \frac{k_{\rm M}^2}{2 k_{\rm R}^2} e_2^P}$ is broken by higher multipoles, and $d_3$ multiplies a scale-dependent stochastic term that enters only in the redshift-space bispectrum starting at $\ell = 2$. 

In \PyBird, we adopt the convention that all EFT parameters are dimensionless. 
The functions multiplying the counterterm and stochastic coefficients ($P_\alpha$ and $B_\alpha$ in \eqn{eq:Pg_sum} and \eqn{eq:Bg_sum}) are thus properly normalised by the EFT scales controlling their respective expansions.
Noise-field correlations in stochastic and semi-stochastic terms are normalised by the inverse galaxy number density, $1/\bar{n}$, except for dark matter where they are $1/k_{\rm NL}^3$.
Powers of $k$ are normalised by the following scales:
\begin{itemize}
\item $k_{\rm M}$ for the real-space galaxy counterterms and stochastic terms, associated to $c_1$, $c_{5-8}$, $d_{2}$, $e_{1,2}$, $e_{5-8}$, that is $\mathcal C_R$ and $S_R$;
\item $k_{\rm R}$ for the counterterms and stochastic terms renormalising local products involving the velocity fields, namely $e_2^P, c_{2-4}, c_{9-14}, d_3, e_{3,4}, e_{9-12}$.
\end{itemize}
Note that amongst the list above, only $c_9$ (equal to $c_5^\pi$ from \cite{DAmico:2022ukl}) is a coefficient shared between dark matter and galaxies at this order.
It controls the size of the leading non-locally contributing counterterms in the renormalisation of the dark-matter velocity $v_{\rm EFT}^i$ as described above.
All other dark-matter counterterms are degenerate with higher-derivative terms in the galaxy bias expansion~\cite{DAmico:2022ukl}. 
 \\

\noindent Although the full set of EFT parameters to describe the one-loop redshift-space galaxy power spectrum and bispectrum totals to $41$ parameters, all of them except $b_1, b_2, b_5$ enter linearly in the model and can therefore be analytically marginalised in a fit using a Gaussian likelihood for the data~\cite{DAmico:2019fhj,DAmico:2022osl}. 
We will use this property in sec.~\ref{sec:applications} to achieve efficient cosmological inference on simulations and realistic Stage-IV survey mocks. 

\subsection{Extended models}\label{sec:extended_models}

We end this section by a summary of additional optional contributions that can be output from \PyBird.

\paragraph{Primordial non-Gaussianities}
\PyBird~includes the leading contributions from primordial non-Gaussianities (PNG) of the local, equilateral and orthogonal shapes, following ref.~\cite{DAmico:2022gki} (see also refs.~\cite{Cabass:2022wjy,Cabass:2022ymb,Cabass:2024wob})~\href{https://github.com/pierrexyz/pybird/blob/master/inference/stage4_fnl.ipynb}{\faGithub}.
A primordial bispectrum of amplitude $\fnl$ affects galaxy clustering in two ways~\cite{Dalal:2007cu,Slosar:2008hx,Schmidt:2010gw,Baldauf:2010vn,Assassi:2015jqa,Assassi:2015fma}, directly through the initial three-point function of the linear density field, and indirectly through the response of galaxy formation to long-wavelength primordial fluctuations, which introduces the operators $\fnl\, b_\psi\, \psi$ and $\fnl\, b_{\psi\delta}\, \psi\,\delta$ in the bias expansion.
Here, $\psi(\pmb k) = (k/k_{\rm M})^\beta \phi(\pmb k)$, where $\phi$ is the primordial potential and $\beta = 0$ for the local shape and $\beta = 2$ for the equilateral and orthogonal shapes.
Since the linear density field is related to the primordial potential through $\delta_{1}(\pmb k) = \mathcal{M}(k)\phi(\pmb k)$, with $\mathcal{M}(k) \propto k^2 T(k)$ and $T(k)$ the matter transfer function, the power spectrum receives a scale-dependent bias contribution $\propto \fnl\, b_\psi\, (b_1 + f\mu^2)\,(k/k_{\rm M})^\beta P_{\rm lin}(k)/\mathcal{M}(k)$.

The tree-level bispectrum receives both the primordial contribution and those proportional to $b_\psi$ and $b_{\psi\delta}$. 
We write the bispectrum of the primordial potential as $B_\phi=\sum_s \fnl^s B_\phi^s$, where $s$ runs over the shapes defined in ref.~\cite{DAmico:2022gki} and each $B_\phi^s$ is normalised to unit $\fnl^s$.
The three-point function of the linear galaxy density in redshift space then gives
\begin{equation*}
B_{111}^{r,g} = B_\phi(k_1,k_2,k_3) \prod_{i=1}^3 \left[(b_1+f\mu_i^2)\,\mathcal{M}(k_i)\right] \, .
\end{equation*}
This contribution is present even for $b_\psi=b_{\psi\delta}=0$. 
At the order considered, all PNG contributions are linear in $\fnl$, allowing for several shapes to be included simultaneously.
By default, $b_\psi$ and $b_{\psi\delta}$ are expressed in terms of the local bias parameters assuming spherical collapse and a universal mass function, with $\delta_c = 1.686$~\cite{Dalal:2007cu,Slosar:2008hx,Baldauf:2010vn}.
Alternatively, multiplicative deviations from these relations can be varied freely.

\paragraph{Modified gravity}
On $w_0w_a$CDM backgrounds, \PyBird~supports scale-independent modifications of gravity in the quasi-static limit, described by a generalised Poisson equation~\cite{Cusin:2017mzw,Cusin:2017wjg}
\be\label{eq:poisson_mg}
\frac{\partial^2\Phi}{\mathcal{H}^2}
= \frac32\Omega_m\,\mu\,\delta
+ \left(\frac32\Omega_m\right)^2\mu_2\,\gamma_2[\delta,\delta]
+ \left(\frac32\Omega_m\right)^3\mu_{22}\,\gamma_{22}[\delta,\delta,\delta]
+ \dots \ ,
\ee
where $\gamma_2$ and $\gamma_{22}$ are second- and third-order Galileon-like operators, respectively, and the time-dependent couplings $(\mu,\mu_2,\mu_{22})$ reduce to $(1,0,0)$ in GR.
In this release, we include modifications of gravity up to one-loop order in the power spectrum and tree level in the bispectrum, such that an additional cubic coupling $\mu_3$ that could be present in \eqn{eq:poisson_mg}, which drops out of the one-loop power spectrum, can be omitted.
Current \PyBird~version implements two models, the effective field theory of dark energy (EFTofDE), with $\alpha_M = 0$ and $\alpha_B$, $\alpha_T$, $\alpha_{V1}$ and $\alpha_{V2}$ proportional to the dark-energy fraction $\Omega_{\rm DE}(a)$~\cite{Cusin:2017mzw,Cusin:2017wjg,Lu:2025gki}, and the normal branch of DGP gravity (nDGP), parametrised by $\Omega_{rc}$~\cite{Piga:2022mge}. 
In both cases, the modified gravitational couplings enter the system of ODEs governing the exact time dependence~\cite{Lewandowski:2016yce,Cusin:2017wjg,Crisostomi:2019vhj,Lewandowski:2019txi} described in app.~\ref{sec:exact_time} (see also ref.~\cite{Verhoeve:2026gtt}).
Modifications to the perturbative kernels are thus fully captured by the same generalised growth functions, preserving the computational efficiency and differentiability of the predictions.
The linear power spectrum and growth rate can be obtained from their GR counterparts by rescaling the former by $(D_{\rm MG}/D_{\rm GR})^2$ and shifting the latter by $f_{\rm MG} - f_{\rm GR}$, with both corrections computed from the same system of ODEs.
Alternatively, they can be computed directly with \texttt{hi\_class}~\cite{Zumalacarregui:2016pph,Bellini:2019syt}.
The two approaches agree to within $\lesssim 10^{-4}$ in the ratio $P_{\rm MG}/P_{\rm GR}$.
At each evaluation, we reject models violating the stability condition for scalar perturbations, which for $w = -1$ restricts the EFTofDE parameter space to $-1-\tfrac32\Omega_m(a) < \alpha_B < 0$.

\PyBird~also supports clustering quintessence, corresponding to the limit of vanishing sound speed in the effective field theory of quintessence~\cite{Creminelli:2008wc,Creminelli:2009mu}.
In this limit, dark energy comoves with dark matter and clusters on all scales of interest.
The evolution of the total density contrast $\delta = \delta_m + (\Omega_{\rm DE}/\Omega_m)\,\delta_{\rm DE}$ is then governed by a modified continuity equation, in which the linear velocity divergence is multiplied by $C(a) = 1 + (1+w)\,\Omega_{\rm DE}(a)/\Omega_m(a)$~\cite{Sefusatti:2011cm,Lewandowski:2016yce}.
In addition to modifying the linear growth, this alters the time dependence of the nonlinear kernels.
In particular, the second-order density kernel acquires an additional time-dependent coefficient, equal to unity for smooth dark energy, which enters the one-loop power spectrum alongside those described in app.~\ref{sec:exact_time}~\cite{Lewandowski:2016yce,DAmico:2020tty}.
The linear power spectrum is obtained by rescaling that of smooth dark energy by the squared ratio of the corresponding growth factors, computed from the same system of ODEs with adiabatic initial conditions for the quintessence perturbations set during matter domination~\cite{Lewandowski:2016yce}, while $f$ is replaced by the clustering growth rate.
For EFTofLSS analyses of galaxy-clustering data within the models discussed above, see refs.~\cite{DAmico:2020tty,Piga:2022mge,Taule:2024bot,Lu:2025gki}.  Further extensions using for example the LSS bootstrap \cite{DAmico:2021rdb} are planned to be included soon.

\paragraph{Line-of-sight NNLO counterterms}
The variance of the velocity field can reach order one at length scales larger than the ones of the density field, such that the radius of convergence of the redshift-space expansion is less than that in real space, \ie~$k_{\rm R} \lesssim k_{\rm M}$~\cite{DAmico:2021ymi, Lewandowski:2015ziq}. 
Observationally referred to as `Finger-of-God' effects, this reflects the large velocity dispersion of the observed objects producing apparent elongated structures along the line of sight.  
For galaxies or quasars observed in previous and ongoing redshift surveys, the ratio $k_{\rm M}/k_{\rm R}$ can be typically about $3$~\cite{DAmico:2021ymi,Simon:2022csv}. 
\PyBird~default values are $k_{\rm M}, k_{\rm NL} = 0.7 \, \hinvMpc$ and $\kr = 0.25 \, \hinvMpc$, which makes counterterm coefficients roughly order one at redshift $z \sim 0.5-1.5$. 
This leads us to consider adding corrections formally at next-to-next-leading order (NNLO) that are however enhanced by this hierarchy. 
In the power spectrum we consider (see refs.~\cite{Lewandowski:2015ziq,DAmico:2021ymi} and \appref{app:hd}) 
\begin{align}
    P^{\rm NNLO}_{\rm ct}(k,\mu) & = \frac{k^4}{\kr^4} \frac{\mu^4}{4} \left( b_1^2 c_{r,4} + b_1 c_{r,6} \mu^2 \right) P_{\rm lin}(k) \, , \label{eq:pk_nnlo} \\
        P_{\rm stoch}^{\rm NNLO}(k,\mu) & = \frac{k^4}{k_{\rm R}^4}  \left( s_{42}\mu^{2} \frac{\kr^2}{\km^2} + s_{44}\mu^4 \right) \frac{1}{\bar n} \, . \label{eq:pk_nnlo_stoch}       
 \end{align}
For order-one coefficients $c_{r,n}, s_{4m}$, around the maximal scales reached at one loop $k \sim k_{\rm max} \sim 0.2 \, \hinvMpc$, the size of these two-loop LOS-dependent counterterms and stochastic terms is not small compared to the one-loop corrections: They are similar in size to the NLO redshift-space terms $\propto \mu^2 (k^2/k_{\rm R}^2) X$, and potentially a factor of a few larger than the NLO real-space terms $\propto \mu^0 (k^2/k_{\rm M}^2) X$, where $X \sim P_{\rm lin}, \bar n^{-1}$. 
We therefore consider the above four extra NNLO coefficients when fitting the galaxy power spectrum in redshift space. 
Analogous $k_{\rm R}$-enhanced NNLO counterterms for the galaxy bispectrum are given in app.~\ref{app:nnlo}. 
As discussed in app.~\ref{app:nnlo_stoch}, $P^{\rm NNLO}$ is detected at high significance in the simulations of sec.~\ref{sec:simulations}, but $B^{\rm NNLO}$ is instead found to contribute negligibly (yielding shifts at the $\lesssim 0.1\sigma$ level). 
We thus leave the latter out of the present release. 

\paragraph{Stochastic loop contributions}
For tracers with low number density, despite being formally of higher perturbative order, mixed stochastic contributions to the bispectrum of order $P_{\rm 1-loop}/\bar n_g$ may become important ~\cite{Bakx:2025pop}.
In app.~\ref{app:loop_noise}, we derive these contributions to all orders in perturbation theory at leading order in derivatives and investigate their impact on cosmological inference at one loop.
We find that they are largely degenerate with the stochastic terms already included in our model, shifting the cosmological parameters inferred from the PT challenge simulations presented in sec.~\ref{sec:simulations} by $\lesssim 0.05\sigma$.
While optionally implemented in \PyBird, we therefore omit them from our baseline analysis.

%
%

\section{Numerical implementation and approximation schemes} \label{sec:implementation} 

This section describes the operations implemented in \PyBird~for the evaluation of the bispectrum: loop integrals, IR-resummation, triangle spline, Alcock-Paczy\'nski (AP) distortions, survey mask convolution, and binning. 
Importantly, each operation proceeds on each bias-independent template in eq.~\eqref{eq:Bg_sum} separately, and across the whole triangle domain accessible at one loop, therefore requiring specific algorithms to achieve balance in precision and speed required for robust, efficient parameter inference. 

\begin{figure}[ht!]
\centering
\includegraphics[width=\textwidth]{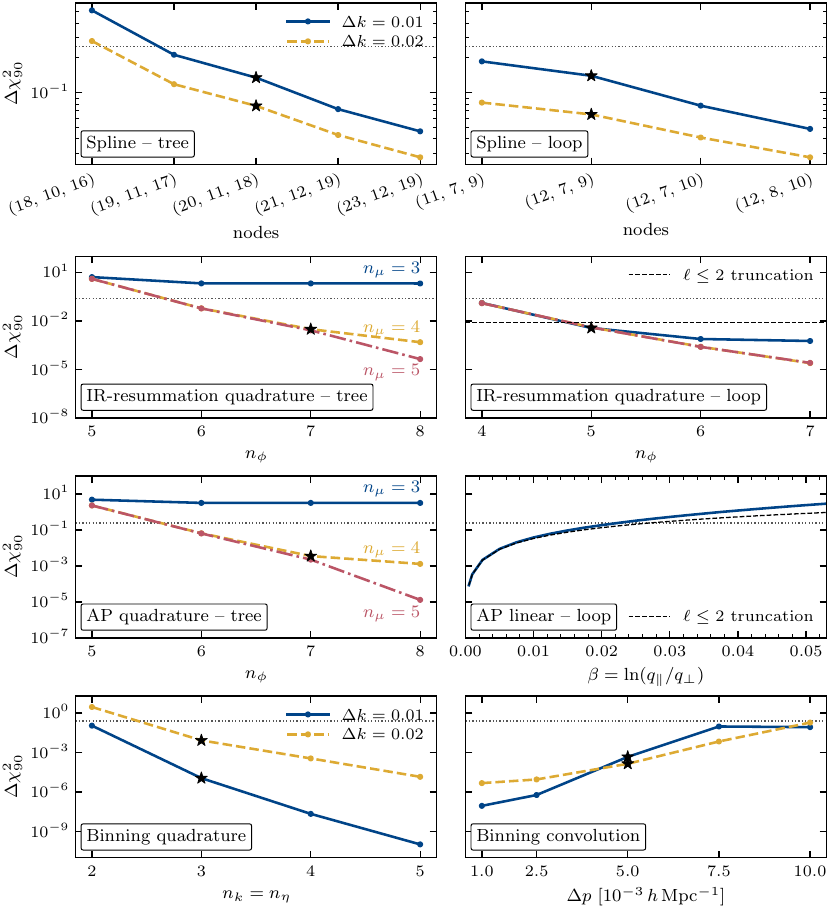}
\caption{\small \textbf{\PyBird~operation's accuracy} as the $90\%$-quantile of the $\Delta \chi^2$-error distribution obtained over the 10000 realisations of the design bank at various settings. 
The median (not shown) is about a factor $4$ smaller. 
The AP quadrature scheme, exact in isotropic dilation, is shown for an anisotropic dilation $\beta = 0.02$, but results are sensibly similar for other values. 
Retained default accuracy settings (stars) do not exceed $\Delta \chi_{90}^2 < 0.25$ (dotted lines).  
The errors in the operations on the loop involving angular integration are dominated by their multipole truncation $\ell \leq 2$, thus setting the default accuracy settings. 
}
\label{fig:accuracy_master}
\end{figure}

\begin{figure}[t!]
\centering
\includegraphics[width=\textwidth]{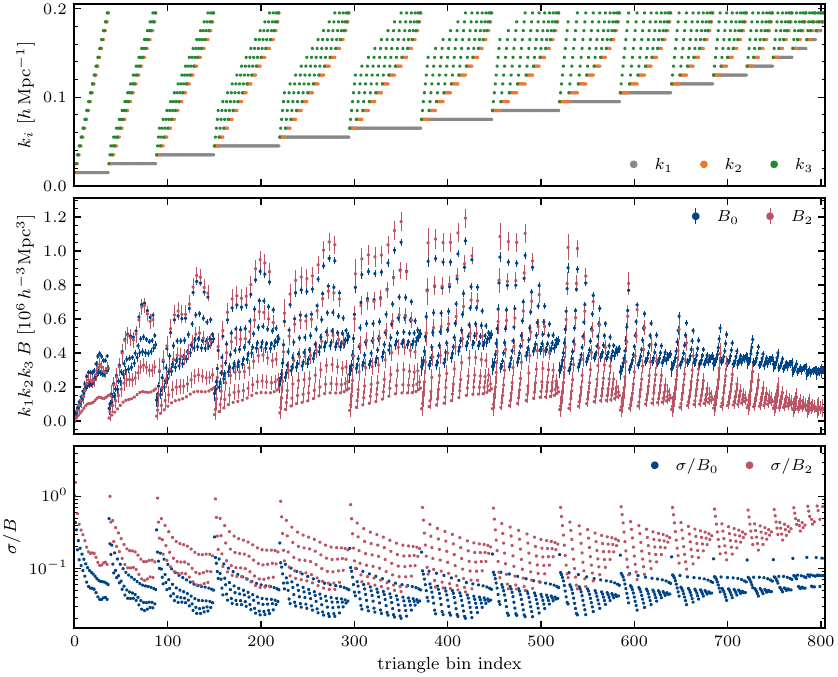}
\caption{\small \textbf{Representative benchmark bispectrum} at $z = 0.6$ and Gaussian covariance of volume $V= 50 \, {\rm Gpc}^3$ and number density $\bar n = 3 \cdot 10^{-4} \,  h^{3}{\rm Mpc}^{-3}$, with fiducials $b_1 = 2, b_2 = 0.35, b_5 = 1.5$. 
The accuracy of the operations in \PyBird~is assessed using a $\Delta \chi^2$-metric on each such realisation amongst the design bank where the values of the bias parameters and the growth rate $f$ are scanned. 
Along with the monopole $B_0$, for clarity only $B_2 \equiv B_2^{\mu_3}$ is shown among the three quadrupoles, while in the $\Delta \chi^2$ all three quadrupoles are included.  }
\label{fig:benchmark_triangles}
\end{figure}

\begin{figure}[ht!]
\centering
\includegraphics[width=\textwidth]{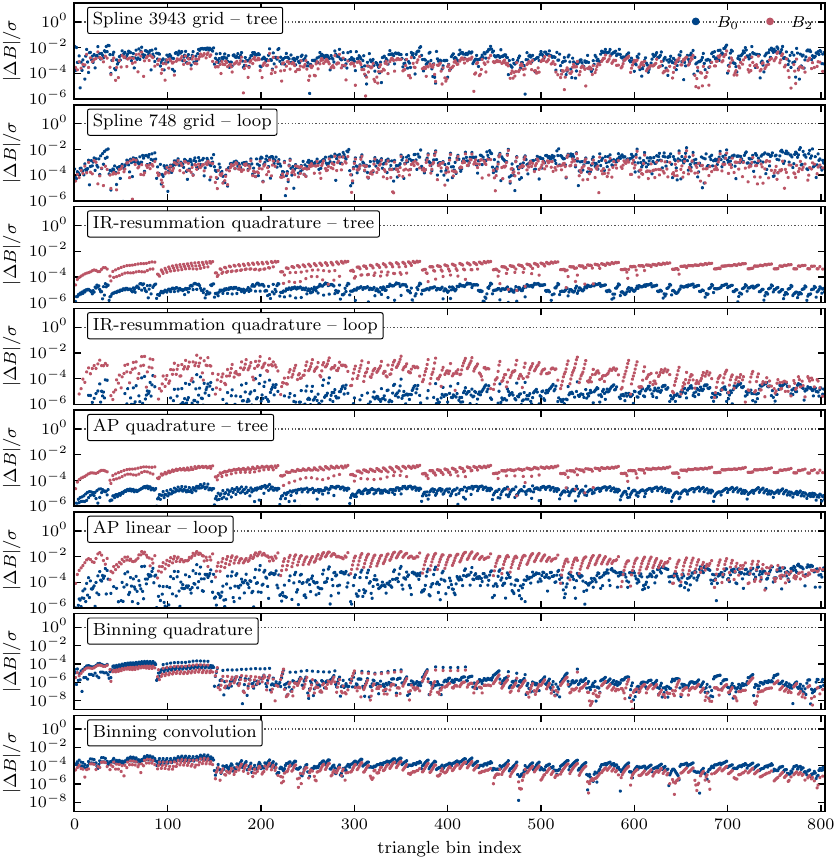}
\caption{\small \textbf{\PyBird~operation's accuracy across triangle bins} at retained settings for the representative bispectrum of fig.~\ref{fig:benchmark_triangles}. 
AP schemes, exact in isotropic dilation, are shown for an anisotropic dilation of $\eta = 0.02$. 
Numerical errors stay below $\lesssim 2\%$ in units of $\sigma$ across all triangle bins. 
The errors in the operations on the loop (but the spline) are dominated by their multipole truncation $\ell \leq 2$. 
}
\label{fig:accuracy_triangles}
\end{figure}

\begin{figure}[ht!]
\centering
\includegraphics[width=0.6\textwidth]{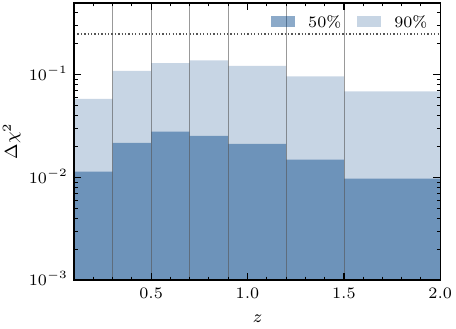}
\caption{\small \textbf{\PyBird~bispectrum accuracy validation} on a bank of 2000 bispectra evaluated for a Stage-IV survey of $14\,000\ {\rm deg}^2$ divided in $7$ redshift bins over $0.1 < z < 2$ with $\bar n(z) = 3 \cdot 10^{-4}\, (0.6/z)\, h^{3}{\rm Mpc}^{-3}$, of total volume $V = 214\ {\rm Gpc}^3$. 
The bank spans a wide range of cosmologies and EFT parameters as described in the main text. 
The retained accuracy yields no more than $\Delta \chi^2 < 0.03 \, (0.14)$ for the median ($90\%$ quantile) across the bank and redshift bins.  
}
\label{fig:accuracy_final}
\end{figure}

We summarise the accuracy of each operation in fig.~\ref{fig:accuracy_master}. 
For each operation, we compare the nominal \PyBird~predictions {(which include some approximations for computational efficiency)} against high-fidelity benchmarks {(\ie~computed with maximum precision) } over a large set of plausible bispectra, which we refer to as the \emph{design bank}. 
In order to tune all of the baseline computational approximations used in \PyBird,  we want many examples in the design bank, and since we need to compute them to maximum precision, we choose bispectrum configurations which are relatively cheap to evaluate. 
A representative bispectrum of this bank is shown in fig.~\ref{fig:benchmark_triangles}. 
By comparing the resulting differences relative to the expected statistical precision of forthcoming Stage-IV surveys, the retained designs and accuracy settings can be tailored such as to meet the desired accuracy while maintaining computational efficiency. 
For each operation, fig.~\ref{fig:accuracy_triangles} shows a typical distribution of the approximation errors across triangle bins for the representative bispectrum of fig.~\ref{fig:benchmark_triangles}. 
To quantify the cumulative error over all bins, we compute the $\Delta \chi^2$ for each bispectrum in the \emph{design bank}, weighted by their associated Stage-IV covariance.
Fig.~\ref{fig:accuracy_master} reports the $90$th percentile of the resulting $\Delta\chi^2$ distribution for each operation. 
Finally, the combined accuracy of the full stack of operations in \PyBird~is assessed against an independent \emph{validation bank} of high-fidelity bispectra spanning a wide range of realistic cosmologies, EFT parameters, and redshifts, with results shown in fig.~\ref{fig:accuracy_final}. 
This is to confirm that all of the choices that we made using the design bank, now combined together, are within our precision requirements for more realistic observables.
Before presenting the implementation of each operation, we detail the construction of the \emph{design bank} and the \emph{validation bank}, introduce our accuracy metric, and discuss the validation results.

\paragraph{Design bank} 
Each operation's accuracy is first assessed against a high-precision benchmark at redshift $z = 0.6$ of volume $V= 50 \, {\rm Gpc}^3$ with number density $\bar n = 3 \cdot 10^{-4}\, h^{3}{\rm Mpc}^{-3}$. 
The benchmark consists in a bank of $10000$ bispectrum multipoles $\lbrace B_0, B_2^{\mu_3}, B_2^{\mu_2}, B_2^{\mu_1} \rbrace$ on the $805$ ordered triangle bins $k_1 \leq k_2 \leq k_3$ whose centres form a closed triangle ($k_3 \leq k_1 + k_2$) of width $\Delta k = 0.01\, \hinvMpc$ in the range $0.01 < k / (\hinvMpc) < 0.20$. 
When relevant, accuracy is also tested against a similar bank but with bins of size $\Delta k = 0.02 \hinvMpc$. 
The cosmology is fixed to \textit{Planck} best fit, and the bispectrum multipoles are constructed from the analytic redshift-space tree-level bispectrum, with the galaxy biases drawn as follows: linear bias $b_1 \sim \mathcal U[1, 3.5]$ and quadratic biases $b_2 \sim \mathcal N(1, b_1)$, $b_5 \sim \mathcal N(b_1 - 1, b_1)$ centred on their co-evolution values (eq.~\eqref{eq:coevol_values} with $b^{\rm L}_2 = 0$).
To mimic some redshift dependence, we also draw the growth rate $f \sim \mathcal U[0.5, 1]$. 
For each realisation we compute the corresponding Gaussian covariance $C$ given $(b_1, f)$.  
A representative candidate is depicted in fig.~\ref{fig:benchmark_triangles}. 

\paragraph{Accuracy metric}
For each operation in~\PyBird, we compute per candidate the error metric $\Delta \chi^2 = \Delta B^T \cdot C^{-1} \cdot \Delta B$ across all multipoles and triangle bins. 
Here $\Delta B$ is the difference with respect to a high-precision reference computed using the same operation at higher resolution with monitored convergence. 
For the schemes operating at the loop level, we proxy the error by rescaling $\Delta B$ computed from tree-level realisations by the ratio $|B_{\rm loop}|/|B_{\rm tree} + B_{\rm loop}|$ measured on the best fit to the simulations of sec.~\ref{sec:applications}. 
Loop corrections are represented by a set of multipoles (sec.~\ref{sec:multipoles}), and we therefore perform the same multipole truncation $\ell \leq 2$ on the candidate while keeping full angular dependence in the high-resolution reference. 
The numerical settings of each operation in~\PyBird~are then tuned to achieve at least $\Delta \chi^2 < 0.25$ for $90\%$ of the bank, as illustrated in fig.~\ref{fig:accuracy_master}, balancing computational efficiency with sufficient precision. 
The threshold $\Delta\chi^2 < 0.25$ ensures that the induced parameter shifts remain below $0.5\sigma$, even in the (unlikely) worst-case scenario where all numerical errors fully project along a single direction in parameter space. {Thus, we use this value as our precision target in this section.}
At retained accuracy (fig.~\ref{fig:accuracy_master}), the median $\Delta\chi^2$ is about a factor $\sim 4$ smaller than the $90\%$ percentile, and no single bin of $B$ is off by more than $0.1\sigma$. 
The error distribution across triangle configurations of each operation is depicted in fig.~\ref{fig:accuracy_triangles} for the representative candidate of fig.~\ref{fig:benchmark_triangles}.

\paragraph{Validation bank}

Having validated each operation's accuracy separately on the design bank, the whole stack of operations is then validated end-to-end in plausible realistic settings consisting in a bank of 2000 bispectra spanning wide ranges of cosmologies and EFT parameters evaluated for a Stage-IV mock survey of $14\,000\ {\rm deg}^2$ divided in $7$ redshift bins over $0.1 < z < 2$ with $\bar n(z) = 3 \cdot 10^{-4}\, (0.6/z)\, h^{3}{\rm Mpc}^{-3}$, of total volume $V = 214\ {\rm Gpc}^3$. 
Each of the 2000 realisation consists in the multipoles $\lbrace B_0, B_2^{\mu_3}, B_2^{\mu_2}, B_2^{\mu_1} \rbrace$ on the same $805$ triangle bins as in the design bank, of width $\Delta k = 0.01\, h\,{\rm Mpc}^{-1}$ in the range $0.01 < k / (h\,{\rm Mpc}^{-1}) < 0.20$. 
Each realisation assumes a flat $\Lambda$CDM cosmology drawn from a Gaussian around \textit{Planck} best fit, with the covariance of $\lbrace \omega_{\rm cdm}, h, \ln (10^{10} A_s) \rbrace$ estimated from BOSS DR12 CMASS NGC power-spectrum Fisher matrix, $\sigma(\omega_{\rm b}) = 0.00037$ from BBN, and $\sigma (n_s) = 0.042$ as ten times the \textit{Planck} error. 
$\Omega_{m}^{\rm fid} = 0.310$ is used as reference cosmology for the AP distortions. 
The galaxy biases entering the tree-level bispectrum are drawn the same way as in the design bank, but the growth rate $f$ follows from the drawn cosmology. 
The other EFT parameters entering at one loop are drawn from a Gaussian of width $5$ around the best-fit values obtained on the simulations of sec.~\ref{sec:applications}, with a perturbative veto on the realisations for which the size of the one loop exceeds the one of the tree-level contribution. 
Each realisation in redshift bin $i$ is evaluated using a covariance corresponding to the volume $V_i$ of that bin. 

\paragraph{Validation results} 

As shown in fig.~\ref{fig:accuracy_final}, \PyBird~overall accuracy yields $\Delta \chi^2 < 0.14$ for $90\%$ of the Stage-IV validation bank across all redshifts, with the error peaking at $z \sim 0.8$ where the volume becomes relatively large while the shot noise contribution to the covariance remains relatively low. 
The median $\Delta \chi^2$ peaks at $0.028$ around $z \sim 0.6$. 
Summing over the seven bins, the median error is $0.26$ and the $90\%$ quantile is $0.57$ on the whole survey. 
Given \textit{(i)} the span of the bank in cosmologies and EFT parameters, plus the sheer size of the target survey, making for a demanding test; and \textit{(ii)} the diversity of the sources of numerical errors, arising from many different operations at many different levels across triangle bins (fig.~\ref{fig:accuracy_triangles}), thus unlikely to form coherent patterns that could mimic a cosmological effect; we declare that the retained accuracies of each operation considered in this section are sufficient for cosmological applications with Stage-IV surveys. 
These results will be completed by a test on simulations in sec.~\ref{sec:applications}, validating the accuracy of~\PyBird~implementation of the one-loop redshift-space galaxy bispectrum. 
In the rest of this section, we now present the design, implementation, and calibration of the algorithms behind these computations.  

\subsection{Loop integral evaluation} \label{sec:loopeval} 

\paragraph{Loop integrals as tensor contraction}
\PyBird~employs dedicated algorithms for the efficient evaluation of loop integrals. 
Because they are high-dimensional, brute-force numerical integrations are generally too slow for repeated calls during parameter inference. 
One difficulty in LSS is that the linear propagator entering the loop integrand, $P_{\rm lin}(q)$, is a numerical (interpolated) function, that one obtains from an Einstein-Boltzmann code such as \textsc{CLASS}. 
The idea is then to decompose $P_{\rm lin}(q)$ onto a basis of pre-defined functions $f_\alpha$, 
\begin{equation}
P_{\rm lin}(q) \approx \sum_{\alpha=1}^N c_\alpha \, f_\alpha(q) \ , 
\end{equation}
where $c_\alpha$ are fitted linear coefficients.  
The loop integrals can be precomputed for these basis functions $f_\alpha$, 
such that the remaining on-the-fly operations boil down to simple, fast tensor contractions. 
For instance, 
\begin{align}
P_{22}(k)
&\approx \sum_{\alpha,\beta}c_\alpha c_\beta M_{22}^{\alpha\beta}(k) \ , \\
M_{22}^{\alpha\beta}(k)
&=\int d^3q\,\mathcal K_{22}(\pmb k,\pmb q)f_\alpha(q)f_\beta(|\pmb k-\pmb q|) \ , \nonumber\\
B_{222}(k_1,k_2,k_3) & \approx \sum_{\alpha,\beta,\gamma} c_\alpha c_\beta c_\gamma M_{222}^{\alpha\beta\gamma}(k_1,k_2,k_3) \ , \label{eq:M222}\\
M_{222}^{\alpha\beta\gamma} (k_1 , k_2 , k_3) & =\int d^3q\,\mathcal K_{222}(\pmb k_1,\pmb k_2,\pmb q)f_\alpha(q) f_\beta(|\pmb k_2-\pmb q|)f_\gamma(|\pmb k_1+\pmb q|) \ . \nonumber
\end{align}
where $M$'s are loop matrices that can be precomputed given the loop kernels $\mathcal{K}$ (see \appref{gaussianedssec} for details). 
While in principle any basis of functions $f_\alpha$ onto which $P_{\rm lin}$ decomposes well is suitable, there is one practical consideration for the bispectrum: the number of basis functions should be kept small in order to keep the precomputed loop matrices stored within reasonable memory. 
The tensor contraction especially in $B_{222}$ (see \eqn{bispexpressionsrssbias}) requires storing a $\mathcal{O}(N^3)$ array for every triple $(k_1, k_2, k_3)$ and every $222$-type terms in eq.~\eqref{eq:Bg_sum}. 
For 4 multipoles, $1000$ triangles and about $50$ diagrams, the memory size that $M_{222}$ takes is $3.2$ TB for $N \simeq 100$ but $3.2$ GB for $N \simeq 10$, assuming that each entry in $M$ is a complex number stored as two 64-bit floats. 
\PyBird~employs two choices of function bases. 

\paragraph{Power-spectrum loop with massless propagators}
For the power spectrum, \PyBird~uses a complex-power-law basis, $f_\alpha(q) = q^{\nu_\alpha}$, for which the decomposition can be performed efficiently using FFT in log-space~\cite{Hamilton:1999uv}. 
The resulting loop matrices $M$ can then be evaluated in dimensional regularisation by analytic continuation of the integrals to the complex plane, and take the form of known one-loop diagrams with massless propagators, as in QFT~\cite{Simonovic:2017mhp}. 
The real part of the exponent $\nu_\alpha$ is chosen so as $q^{\nu_\alpha}$ has the desired UV asymptotic behaviour. 
For $-3 < \Re[\nu_\alpha] < -1.5$, no unphysical pole is included in the integral contour, reproducing the correct UV behaviour as checked against numerical integration with $\Lambda \to \infty$. {In particular, the $k^0$ tadpole in $P_{13}$, scaling as $q^{3+\nu_\alpha}$, is UV divergent and, being scaleless, is set to zero by dimensional regularisation, as desired.
In contrast, the $k^0$ contribution to $P_{22}$, scaling as $q^{3+\nu_\alpha+\nu_\beta}$ per logarithmic interval in $q$, is UV convergent.
\PyBird~therefore removes it by explicitly subtracting $P_{22}(k\to 0)$ from $P_{22}$.
At $\mathcal{O}(k^2)$, all loop integrals are UV convergent, such that their analytic continuation effectively corresponds to $\Lambda\to\infty$, matching our renormalisation prescription laid out in sec.~\ref{sec:pt_renorm}.
For $-3 < \Re[\nu_\alpha] < -1.5$, however, the individual massless loop integrals are IR divergent.
The leading IR contributions, which are scaleless and thus set to zero by dimensional regularisation, are precisely those that cancel when summing the loop diagrams, as required by the equivalence principle~\cite{Simonovic:2017mhp}.}
In \PyBird, we therefore choose $\Re[\nu_\alpha] = -1.6$ and decompose the linear power spectrum by default onto $N=256$ complex power laws, achieving negligible interpolation error.

\paragraph{Bispectrum loop with massive propagators}
For the bispectrum, we use instead the basis functions developed in ref.~\cite{Anastasiou:2022udy}, which take the form of massive propagators with complex masses and are convergent in both the IR and the UV for one-loop integrals.  
Their compact and localised nature in $k$-space makes them well suited to capturing the features of the linear power spectrum, which can be accurately decomposed using only $N=16$ basis functions. 
This is sufficient to achieve the desired accuracy in the one-loop bispectrum, as verified against direct numerical integration. 
In particular, the residual decomposition errors on the linear power spectrum, $\lesssim 5\%$, arise primarily from an imperfect fit of the BAO wiggles. 
However, BAO wiggles inside the loop integrals contribute negligibly, since the BAO oscillations are smeared out by convolution with the loop kernels. 
The power-spectrum factors multiplying the loop integrals such as in $B_{411}$ or $B_{321}$ are instead evaluated using the unfitted $P_{\rm lin}$, therefore correctly describing the BAO wiggles after the IR-resummation damping (sec.~\ref{sec:resum}). 

The product $c_\alpha c_\beta c_\gamma$ in eq.~\eqref{eq:M222} is invariant under permutations of $(\alpha, \beta, \gamma)$. 
We can therefore restrict the sum to ordered triples $\alpha \leq \beta \leq \gamma$ by defining a reduced matrix $M^{\rm sym}_{222}$ that combines the contributions from all distinct permutations of each triple. 
This reduces the number of contractions from $N^3 = 16^3 = 4096$ to $816$, yielding a reduction of $5$ in computational cost and memory usage.  
A similar symmetry reduction is used on $B_{321}^{(I)}$, from $N^2 = 256$ to $136$. 
Another major improvement comes from carefully selecting the triangle configurations $(k_1, k_2, k_3)$ at which the matrices are evaluated, enabling accurate interpolation, as detailed in sec.~\ref{sec:spline}.

\subsection{IR-resummation} \label{sec:resum}
Large-scale bulk flows displace galaxies by $\sim 10\,h^{-1}{\rm Mpc}$, which is not small compared to the width of the BAO peak. 
Their effect on the oscillating part of the spectra is therefore not perturbatively small and must be resummed~\cite{Senatore:2014via,Baldauf:2015xfa,Blas:2016sfa,Ivanov:2018gjr}. 
For the power spectrum, \PyBird~performs the exact IR resummation in configuration space of refs.~\cite{Senatore:2014via,Lewandowski:2015ziq,Lewandowski:2018ywf}, as implemented in ref.~\cite{DAmico:2020kxu}. 
For the bispectrum, we instead use the wiggle/no-wiggle approach~\cite{Baldauf:2015xfa,Blas:2016sfa,Ivanov:2018gjr}, following ref.~\cite{DAmico:2022osl}. 
The linear matter power spectrum is decomposed into a smooth and an oscillating part,
\begin{equation}
P_{\rm lin}(k) = P_{\rm nw}(k) + P_{\rm w}(k) \ .
\end{equation}
By default, $P_{\rm nw}$ is obtained by the Gaussian filtering in $\log k$ put forward in refs.\cite{Vlah:2015zda,Bakx:2024zgu,Ghaemi:2025lgu}. 
Alternatively, a discrete-sine-transform filter~\cite{Hamann:2010pw} is available, or the smooth and oscillating components can be supplied directly.

\paragraph{Damping}
At leading order, large-scale displacements damp the BAO oscillations by an anisotropic Gaussian factor, whose dependence on the line-of-sight cosine $\mu=\hat k \cdot\hat z$ is given by~\cite{Ivanov:2018gjr}
\begin{equation}
\Sigma^2_{\rm tot}(\mu) = \left[1 + f\mu^2(2+f)\right]\Sigma^2 + f^2\mu^2(\mu^2-1)\,\delta\Sigma^2 \, ,
\label{eq:sigma_tot}
\end{equation}
where
\begin{align}
\Sigma^2 & = \frac{1}{6\pi^2}\int_0^{\infty} {\rm d}p \, P_{\rm lin}(p) \, e^{-p^2/\Lambda^2} \left[1 - j_0(p\ell_{\rm BAO}) + 2 j_2(p\ell_{\rm BAO})\right] , \\
\delta\Sigma^2 & = \frac{1}{2\pi^2}\int_0^{\infty} {\rm d}p \, P_{\rm lin}(p) \, e^{-p^2/\Lambda^2} \, j_2(p\ell_{\rm BAO}) \, . \label{eq:sigma}
\end{align}
We take $\ell_{\rm BAO} \simeq 108\,h^{-1}{\rm Mpc}$ and $\Lambda = 1\,h\,{\rm Mpc}^{-1}$, evaluating the integrals with the FFTLog~\cite{DAmico:2020kxu}. 
We also define the angular-averaged damping scale,
\begin{equation}
\bar\Sigma^2
\equiv\frac12\int_{-1}^1{\rm d}\mu\,\Sigma^2_{\rm tot}(\mu)
=\left[1+\frac13f(2+f)\right]\Sigma^2
-\frac{2}{15}f^2\delta\Sigma^2 \ .
\end{equation}
In real space, $f=0$ and $\Sigma^2_{\rm tot}=\bar\Sigma^2=\Sigma^2$.

\paragraph{Tree level}
When doing a one-loop calculation, for the tree-level terms, each linear power spectrum entering the bispectrum is replaced by its IR-resummed counterpart, with damping evaluated at the line-of-sight cosine $\mu_i$ of the corresponding leg $k_i$,
\begin{equation} \label{eq:ptree_resummed}
P^{\rm IR}_{\rm lin}(k_i, \mu_i) =  P_{\rm nw}(k_i) + \left[1+ k_i^2\Sigma^2_{\rm tot}(\mu_i) \right]  e^{-k_i^2\Sigma_{\rm tot}^2(\mu_i)}  P_{\rm w}(k_i) \, .
\end{equation}
The term proportional to $k_i^2\Sigma^2_{\rm tot}$  in the bracket compensates for the damping already accounted for by the one-loop diagrams, which is omitted when the required output is restricted to the tree-level bispectrum alone. 
The anisotropic damping is evaluated on the same angular quadrature used for the Alcock--Paczy\'nski projection to multipoles in eq.~\eqref{eq:bk_ap_multipoles}, with required precision achieved for the same number of nodes (fig.~\ref{fig:accuracy_master}).

\paragraph{One loop}
As explained in sec.~\ref{sec:multipoles}, the loop corrections, including counterterms and stochastic contributions, are computed directly in the Legendre basis, truncated at $\ell\leq2$.
For simplicity, let us first consider isotropic damping with $\bar\Sigma^2$. 
Each contribution contains at most two distinct external power-spectrum factors, as in $B_{321}^{(I)}$, $B_{321}^{(II)}$ and $B_{411}$, including their UV subtractions, counterterms, and stochastic terms.
These factors, in which the BAO wiggles are well resolved, are evaluated with the replacement
$P_{\rm lin}(k)\to P_{\rm nw}(k)+e^{-k^2\bar\Sigma^2}P_{\rm w}(k)$. 
The loop integrals themselves are evaluated with the undamped $P_{\rm lin}$ in the integrands, since the BAO wiggles are smeared by convolution with the loop kernels and are actually not well resolved in the massive-propagator basis (sec.~\ref{sec:loopeval}). 
In particular, $B_{222}$, which has no external power spectrum, remains practically undamped. 

For anisotropic damping, we apply the same replacement to each external power-spectrum factor, using instead $\Sigma^2_{\rm tot}(\mu_i)$ for the corresponding leg $k_i$.
However, the loop corrections are known only through their four multipoles $\{B_0,B_2^{\mu_3},B_2^{\mu_2},B_2^{\mu_1}\}$, rather than as functions of full triangle orientation.
We therefore first separate each contribution into terms containing zero, one or two oscillating external power spectra, reconstruct the angular dependence for each term implied by the four multipoles, and apply the corresponding damping factors before projecting back onto the multipoles by angular quadrature, on $(n_\nu, n_\phi) = (3, 5)$ Gauss--Legendre nodes. 
This procedure neglects the angular dependence beyond $\ell=2$ in the input loop corrections, which dominates the numerical error of the operation (fig.~\ref{fig:accuracy_master}). 
Yet, since the loop size remains subdominant, the overall accuracy meets our target, while the additional cost from our anisotropic resummation scheme, a simple $4\times 4$ matrix operation for each case (nonzero number of external power spectra), stays small.
As a consistency check, replacing $\Sigma^2_{\rm tot}(\mu_i)$ by $\bar\Sigma^2$ in the anisotropic scheme reproduces the isotropic result exactly, and both prescriptions coincide in real space. 

While the anisotropic scheme is the default settings for the IR-resummation in \PyBird, the isotropic scheme degrades the fit to the PT challenge simulations presented in sec.~\ref{sec:simulations} of $V = 566 \, h^{-3} {\rm Gpc}^3$: at $k_{\rm max} = 0.20\,\hinvMpc$, it raises the minimum $\chi^2$ by $\simeq 11$ for both $P_\ell+B_0$ and $P_\ell+B_0+B_2$, and shifts the posterior means of the cosmological parameters by up to $0.4\sigma$ (in $\sigma_8$; $\lesssim 0.3\sigma$ in $\Omega_m$ and $h$), while changing their uncertainties by at most $2.3\%$. 
The latter remains an option, and buys about $\sim 1/4$ reduction in execution time (see fig.~\ref{fig:timing_pie}).

\paragraph{IR safety}
Uniform displacements translate all fields coherently and therefore cannot affect equal-time correlators.
In the one-loop bispectrum, the IR-enhanced contributions proportional to $\sigma_v^2=(6\pi^2)^{-1}\int{\rm d}q\,P_{\rm lin}(q)$ cancel among $B_{222}$, $B_{321}^{(I)}$, $B_{321}^{(II)}$ and $B_{411}$.
In \PyBird, IR safety is verified by explicitly evaluating the analytic IR limits of the four diagrams, finding that they cancel after contraction with the bias coefficients. 
However, a residual IR sensitivity arises for the BAO wiggles because the massive-propagator basis used in the loop integrals does not resolve their oscillations. 
Consequently, the internal lines effectively contain only the smooth spectrum, while the external power spectra retain the wiggles, leading to an incomplete cancellation of their IR contributions: 
The wiggle contributions of $B_{321}^{(II)}$ and $B_{411}$, with two external legs, have consistent IR limits, whereas $B_{321}^{(I)}$ only part of it, and $B_{222}$ none. 
As such, the response of the wiggle part of the one-loop bispectrum to long-wavelength modes scales as $-k^2\sigma_v^2 B_{\rm tree,w}$, rather than $-k^2\Sigma^2 B_{\rm tree,w}$. 
The excess damping is thus controlled by
\begin{equation}
\sigma_v^2-\Sigma^2=(6\pi^2)^{-1}\int{\rm d}q\,P_{\rm lin}(q)\,[j_0(q\ell_{\rm BAO})-2j_2(q\ell_{\rm BAO})] \ ,
\end{equation}
which measures the correlations of displacements across the BAO scale $\ell_{\rm BAO}$ that should cancel out of the physical BAO damping. 
This difference tends to $\sigma_v^2$ for soft modes since $j_0 - 2 j_2 \to 1$ for $q\ell_{\rm BAO} \ll 1$. 
To estimate the size of this effect, we compute the wiggle part of the IR limits of $B_{222}$ and $B_{321}^{(I)}$, weighting them by $\sigma_v^2-\Sigma^2$ instead of $\sigma_v^2$, effectively restoring the $-k^2\Sigma^2$ responses. 
The net effect is however found to be numerically small ($\Delta \chi^2 \lesssim 0.02$ on the accuracy benchmark), and we therefore neglect this correction.

\subsection{Interpolation over triangle domains} \label{sec:spline} 

\PyBird~operates via internal interpolation grids, offering several advantages. 
First, the core computations remain independent of the specific set of final bispectrum configurations, improving flexibility and portability, in particular for the loop matrices, which can be precomputed on a fixed grid and distributed to the final user. 
Second, the interpolator makes several subsequent operations considerably less expensive. 
This is especially important for the geometrical distortions and binning procedures introduced below, which require repeated evaluations of the bispectrum at many different $(k_1,k_2,k_3)$ configurations. 
As the number of nodes in the interpolation grid dictates the number of evaluations \PyBird~need to process, a careful design of the interpolation scheme can achieve good accuracy at reduced computational cost. 
 
\begin{figure}[ht!]
\centering
\includegraphics[width=\textwidth]{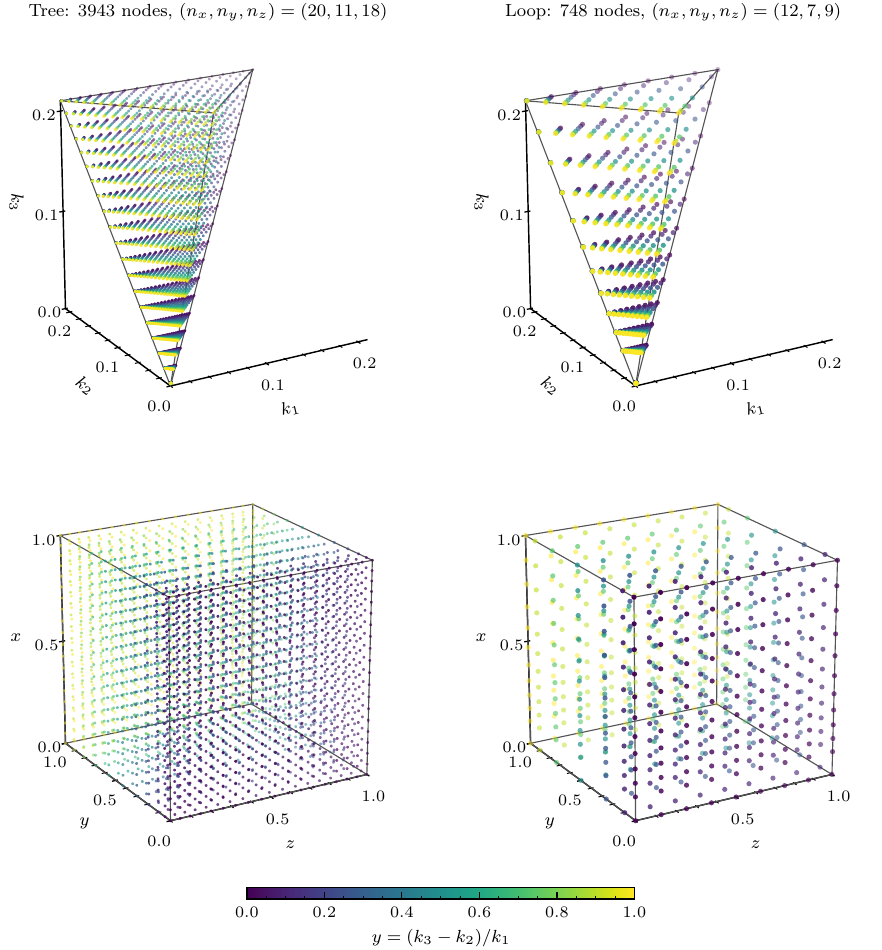}
\caption{\small \textbf{Spline interpolation grids} over the unit cube (\textit{bottom}) mapped to the triangle domain over $0.001 \leq k_1 \leq k_2 \leq k_3 \leq 0.21$ (\textit{top}), with all $k$'s in $\hinvMpc$ unit. 
The sparser grid (\textit{right}) is used only for the evaluation of the loop integrals, in which the BAO wiggles, suppressed by the convolution and the massive propagator basis decomposition, are not resolved. 
All contributions are then evaluated on the thinner grid (\textit{left}), including the interpolated loop integrals multiplied by  external power-spectrum factors in which the BAO wiggles cannot be neglected. 
}
\label{fig:grid_nodes}
\end{figure}

\paragraph{Triangle domain to unit cube}
A Cartesian grid in $(k_1,k_2,k_3)$ is inefficient, as most configurations do not satisfy the triangle inequality.
We instead map ordered triangles onto the unit cube $(x,y,z)\in[0,1]^3$, 
which avoids internal discontinuities in the derivatives that would spoil the convergence of the cubic $N$-dimensional spline interpolation over rectangular domains we use. 
Crucially, the coordinate
\begin{equation}
y=\frac{k_3-k_2}{k_1} \xrightarrow{k_1 \ll k_2} \frac{k_3^2-k_1^2-k_2^2}{2k_1k_2}=\hat k_1\cdot\hat k_2 \ ,
\label{eq:bk_cube_y}
\end{equation}
spans the opening angle of squeezed triangles over the whole range $y \in [0,1]$ mostly independently of scale, preserving interpolation accuracy for these configurations.
For Legendre multipoles, we then impose $k_3\leq k_{\rm max}$ and use generalised Duffy transformations, 
\begin{align}
k_3&=2k_{\rm min}+x\,(k_{\rm max}-2k_{\rm min}) \ , \label{eq:bk_cube_x} \\
k_1&=k_{\rm min}+z\left(\frac{k_3}{1+y}-k_{\rm min}\right) \ , \qquad k_2=k_3-y\,k_1 \ ,
\label{eq:bk_cube_z}
\end{align}
while for the TripoSH multipoles, requiring $k_1, k_2\leq k_{\rm max}$ allows $k_3\leq 2k_{\rm max}$, hence we use
\begin{align}
k_2&=k_{\rm min}+x\,(k_{\rm max}-k_{\rm min}) \ , \nonumber\\
k_1&=k_{\rm min}+z\,(k_2-k_{\rm min}) \ , \qquad k_3=k_2+y\,k_1 \ .
\label{eq:bk_cube_k2axis}
\end{align}
In both parametrisations, $y=0$ and $y=1$ correspond to isosceles and flattened triangles, respectively, while $z=1$ corresponds to $k_1=k_2$. 
An important property of both parametrisations is that the physical boundaries of the ordered triangle domain are mapped onto faces of the unit cube, as illustrated in fig.~\ref{fig:grid_nodes}.  In particular, the two isosceles boundaries $k_2=k_3$ and $k_1=k_2$ correspond to $y=0$ and $z=1$, respectively, while the flattened boundary $k_3=k_1+k_2$ corresponds to $y=1$.  Equilateral configurations thus lie along the edge $y=0$, $z=1$.  This alignment allows us to cover the triangle domain with a smooth coordinate transformation, avoiding internal discontinuities in its derivatives that would otherwise spoil the convergence of the spline interpolation.

\paragraph{Node placement}
The node positions are optimised numerically to achieve the target accuracy with the fewest nodes per axis, as depicted in the upper panel of fig.~\ref{fig:accuracy_master}. 
The optimisation on the design bank lead to the following result, depicted in fig.~\ref{fig:grid_nodes}.  
Along $y$ and $z$, the nodes are slightly concentrated towards the cube faces, corresponding to isosceles, flattened and squeezed configurations.
Along $x$, the tree-level grid is nearly uniform, corresponding roughly to a spacing $\Delta k \simeq 0.01\,h{\rm Mpc}^{-1}$ in $k_3$ ($k_2$ in the tripoSH basis), providing about six nodes per BAO period.
The loop grid is  much coarser because we interpolate only the smooth loop integrals rather than the full one-loop bispectrum.
Indeed we do not spline the one-loop bispectrum itself, but rather we first strip off any external factors of $P_{11} (k_i)$.  These factors contain most of the BAO oscillations, and they are cheap to evaluate as described in \secref{sec:resum}.  The loop integrals after stripping off  these factors, which we refer to collectively as $I_{\not P_{11}^{\rm ext}}$, are then much smoother and easier to spline. 
Thus, we interpolate only loop integrals $I_{\not P_{11}^{\rm ext}}$ obtained by contracting the loop matrices with the linear power-spectrum decomposition coefficients as explained in sec.~\ref{sec:loopeval}, with the external multiplicative power-spectrum factors stripped off at this stage. 
As argued in sec.~\ref{sec:loopeval} and sec.~\ref{sec:resum}, these integrals are smooth, therefore allowing a much sparser sampling. 
The BAO wiggles are instead well resolved in the external power-spectrum factors, but those are however relatively cheap to evaluate. 
They get thus multiplied with the interpolated $I_{\not P_{11}^{\rm ext}}$ on the finer tree-level grid. 
We find that a grid of 748 triangle configurations is enough to describe efficiently the variations in the loop integrals $I_{\not P_{11}^{\rm ext}}$ in $0.01 < k/(\hinvMpc) < 0.2$, reducing the size of the loop matrices to store and their resulting on-the-fly computation in eq.~\eqref{eq:M222}, compared to the tree-level grid of 3943 triangles. 

An additional treatment is needed in the squeezed limit, $k_1\ll k_2,k_3$.
For terms involving a soft momentum through an external factor $P(k_1)$, the loop coefficients $I_{\not P_{11}^{\rm ext}}$ can contain a dipole contribution proportional to $( \hat k_1\cdot\hat k_2) \, k_2/k_1$.
Although these enhanced contributions cancel in the full bispectrum, the individual coefficients become increasingly difficult to interpolate as $k_1\to0$. 
We therefore remove this scaling before interpolation, splining $(k_1/k_2)I_{\not P_{11}^{\rm ext}}$ instead of $I_{\not P_{11}^{\rm ext}}$, and restore the factor $k_2/k_1$ when evaluating $I_{\not P_{11}^{\rm ext}}$ on the tree-level grid.
This regularises the interpolation in the squeezed limit without modifying the result.

\paragraph{Non-ordered triangles}
The cubic spline above is defined on ordered triangles, $k_1\leq k_2\leq k_3$. 
While the bispectrum monopole is invariant under permutations of the triangle sides, the Legendre quadrupoles transform covariantly,
\begin{equation}\label{eq:legendre_permutation_main}
B_{\ell}^{\mu_i}\left(k_{\sigma(1)},k_{\sigma(2)},k_{\sigma(3)}\right) = B_{\ell}^{\mu_{\sigma(i)}}(k_1,k_2,k_3)\ ,
\end{equation}
where $\sigma$ denotes a permutation and $i=1,2,3$ labels the cosine $\mu_i$ entering the Legendre weight.
For arbitrary triangle configurations, as required by the survey mask convolution or binning scheme introduced below, we therefore sort the sides before interpolation and permute the resulting multipoles back to the original leg ordering. 

\subsection{Alcock-Paczy\'nski distortions}\label{sec:bk_ap}

Galaxy positions are converted to distances from observed angles and redshifts assuming a fiducial cosmology.
Differences between the fiducial and probed cosmologies induce Alcock--Paczy\'nski (AP) distortions, characterised by the transverse and radial dilation parameters,
\begin{equation} \label{eq:bk_ap_parameters}
\alpha_{\perp}=\frac{D_A(z)H_0}{D_A^{\rm fid}(z)H_0^{\rm fid}} \ ,
\qquad
\alpha_{\parallel}=\frac{H^{\rm fid}(z)/H_0^{\rm fid}}{H(z)/H_0} \ ,
\end{equation}
assuming that distances are given in $h^{-1}$Mpc units (when using $\mathrm{Mpc}$ units instead, the $H_0/H_0^{\rm fid}$ factors are absent).
The wavenumber and line-of-sight cosine $(k, \mu)$ measured assuming the fiducial cosmology are related to the corresponding quantities $(p, \nu)$ in the probed cosmology as
\begin{equation}\label{eq:ap_distortion}
p =\frac{k}{\alpha_{\perp}} \left[1+\mu^2\left(F^{-2}-1\right)\right]^{1/2} \ ,
\qquad
\nu =\frac{\mu}{F}\left[1+\mu^2\left(F^{-2}-1\right)\right]^{-1/2} \ ,
\qquad
F=\frac{\alpha_{\parallel}}{\alpha_{\perp}}.
\end{equation}
In the fiducial cosmology, we parametrise the triangle orientation relative to the line of sight by
\begin{equation}\label{eq:bk_ap_triangle_angles}
\mu_1=\mu\ , \quad
\mu_2 =\mu_1 \eta_{12} +\sqrt{1-\mu^2}\sqrt{1-\eta_{12}^2}\sin\phi \ , \quad
\mu_3 =-\frac{k_1\mu_1+k_2\mu_2}{k_3} \ ,
\end{equation}
where
\begin{equation}
\eta_{12}=\frac{k_3^2-k_1^2-k_2^2}{2k_1k_2} \ .
\end{equation}
The multipoles are then obtained by projecting onto the fiducial line-of-sight cosine $\mu$, as in the observed data, including the Jacobian from the distortion of the Fourier volume,
\begin{equation} \label{eq:bk_ap_multipoles}
B^{\mu_i}_{\ell}(k_1, k_2, k_3) \Big|_{\rm AP}
= \frac{2\ell+1}{4\pi(\alpha_{\parallel}\alpha_{\perp}^{2})^{2}}
\int_{-1}^{1}{\rm d}\mu\int_{0}^{2\pi}{\rm d}\phi\,
{\cal P}_{\ell}(\mu_i) B(p_1,p_2,p_3;\nu_1,\nu_2,\nu_3) \ ,
\end{equation}
where each momentum $(p_i,\nu_i)$ entering the theoretical redshift-space bispectrum is rescaled according to eq.~\eqref{eq:ap_distortion}.
At tree level, since the full 3D bispectrum is a cheap analytic function of all $(p_i,\nu_i)$, the integral is performed via Gauss--Legendre quadrature on the reduced domain $\mu \in [0,1]$ and $\phi\in[-\pi/2,\pi/2]$ implied by reflection symmetry~\cite{DAmico:2022osl}, with the number of nodes $(n_\nu, n_\phi) = (4, 7)$ chosen to meet the target accuracy, as illustrated on the left of the middle panel of fig.~\ref{fig:accuracy_master}. 

\paragraph{Linearised AP correction}
To limit the number of terms to evaluate, the loop corrections are restricted to multipoles $\ell \leq 2$ (sec.~\ref{sec:multipoles}). 
We therefore adopt a linearised AP scheme for the loop terms, keeping the isotropic dilation $\alpha = (\alpha_\parallel \alpha_\perp^2)^{1/3}$ exact while expanding to first order in the anisotropic dilation $\beta = \ln(\alpha_{\parallel}/\alpha_{\perp})$~\cite{Padmanabhan:2008ag,Sugiyama:2020uil,Khomeriki:2023yuk}, 
\begin{equation}
B_a(k_1,k_2,k_3)\Big|_{\rm AP} = \alpha^{-6} \lb B_a + \beta\,R_a \rb _{k_i \to k_i/\alpha} \ , 
\end{equation}
where $B_a \in \{ B_0, B_2^{\mu_3}, B_2^{\mu_2}, B_2^{\mu_1} \}$. 
The responses are obtained by projecting the expanded bispectrum onto the triangle orientations, 
\begin{align}
R_0 &= -\frac{2}{15}\sum_{i}\big(\partial_i + 2\big)\,B^{\mu_i}_2\,, \\
R_{B_2^{\mu_i}} & = 2B_0 + \frac{2}{7}B_2^{\mu_i} - \frac{2}{3}\sum_{j}\big(\partial_j + 2\big)\,T_{ij}\,,
\end{align}
where $\partial_i\equiv\partial/\partial\ln k_i$ at fixed other triangle sides. 
The cross-quadrupoles $T_{ij}=5\langle\mathcal P_2(\mu_i)\mathcal P_2(\mu_j)B\rangle$ are evaluated with input multipoles truncated at $\ell \leq 2$,
\begin{align}
T_{ii} &= B_0+\frac{2}{7}B_2^{\mu_i}\ ,\\
T_{ij} &= \mathcal P_2(c_{ij})B_0-\frac{2}{7}(B_2^{\mu_i}+B_2^{\mu_j})
+\frac{3c_{ij}}{7}\left[\frac{k_h^2}{k_ik_j}B_2^{\mu_h}-\frac{k_i}{k_j}B_2^{\mu_i}-\frac{k_j}{k_i}B_2^{\mu_j}\right]\ , \quad i\neq j\ ,
\end{align}
with $c_{ij}=\hat k_i\cdot\hat k_j$ and $h$ denoting the remaining leg.
The derivatives act on the whole $T_{ij}$, including their geometric coefficients, with $\partial_j c_{ij} = -k_j/k_i - c_{ij}$. 
Derivatives of the bispectrum multipoles are evaluated from their cubic splines on the triangle grid. 
The accuracy of the linearised AP scheme is shown on the right of the middle panel of fig.~\ref{fig:accuracy_master}.
For realistic anisotropic distortions, $\beta \lesssim 0.02$, the error is dominated by the neglected $\mathcal{O}(\beta)$ contributions from higher multipoles $\ell \geq 4$. 
At larger distortions, the $\mathcal{O}(\beta^2)$ truncation error from the linearisation becomes significant, roughly doubling the total error at $|\beta|\simeq 0.05$. 

To accelerate the linearised AP correction, we exploit the structure of our interpolation grid. 
Indeed, an isotropic dilation of the triangle sides leaves the cube coordinate $y$~\eqref{eq:bk_cube_y} invariant, while $x$~\eqref{eq:bk_cube_x} transforms independently of the other coordinates. 
This allows us to factorise the spline evaluation and its derivatives into cheap one-dimensional matrix operations, avoiding the direct evaluation of the $4^3$-point cubic-spline stencil at each triangle. 
The corresponding matrices are computed once per cosmology and applied simultaneously to all one-loop templates. 
This optimisation is exact and reduces the computational cost of the bispectrum AP correction by a factor of six.

\subsection{Survey mask convolution} \label{sec:window}
In the presence of a survey mask, the bispectrum is convolved with a window kernel represented by a six-dimensional mixing matrix, which maps the input Legendre multipoles $B_i=(B_0, B_2^{\mu_3}, B_2^{\mu_2}, B_2^{\mu_1})$ at triangles $\mathbf p=(p_1,p_2,p_3)$ onto the measured multipoles $B_a$ in bins $\kv$~\cite{Pardede:2022udo,win:toappear},
\begin{equation} \label{eq:bk_window}
B_a(\kv) =\sum_{i,\mathbf p}M_{ai}(\kv,\mathbf p)\,B_i(\mathbf p)\ .
\end{equation}
To avoid evaluating the 3D spline at every input triangle for each cosmology, we compose the window matrix with the cubic-spline interpolation operator at warmup. 
Since interpolation is linear in the grid values, $B_i(\mathbf p)=\sum_g U_{\mathbf p g}B_{c_i(\mathbf p)}(\kv_g)$, the convolution becomes
\begin{equation}\label{eq:bk_window_composed}
B_a(\kv)
=\sum_{c,g}\mathcal W_{ac}(\kv,g)\,B_c(\kv_g)\ ,
\qquad
\mathcal W_{ac}(\kv,g)
=\sum_{i,\mathbf p}M_{ai}(\kv,\mathbf p)\,
\delta_{c,c_i(\mathbf p)}\,U_{\mathbf p g}\ .
\end{equation}
Here $c_i(\mathbf p)$ maps each input leg to its component in the ordered triangle: Since input triangles are not necessarily ordered, their quadrupole labels must be mapped to the corresponding components of the ordered configurations used by the spline, as shown in eq.~\eqref{eq:legendre_permutation_main}. 
Since all bispectrum templates, including the loop corrections, are evaluated on the same interpolation grid, the window convolution reduces to a single precomputed tensor contraction. 
We truncate the input triangles at $p_{\rm max}$, set by default to $k_{\rm max} + 0.1\,h\,{\rm Mpc}^{-1}$. 
Residual errors from the truncation can be absorbed by a small shift in the counterterm and stochastic coefficients~\cite{win:toappear}. 
Accuracy of the window convolution, along the estimation of the window mixing matrix, are presented in ref.~\cite{win:toappear}. 
Here we simply assess the accuracy of the convolution as a function of the discretisation step $\Delta p$ of the $\mathbf p$-integral in the mixing matrix, for fixed output bins $\kv$.
We find that $\Delta p = 0.005\,\hinvMpc$ achieves the target accuracy, as shown in fig.~\ref{fig:accuracy_master}.

\subsection{Binning} \label{sec:binning} 
The measured bispectrum is averaged over Fourier-space bins rather than evaluated at individual triangle configurations.
We apply the same bin average to the theoretical multipoles, using the continuum approximation to the discrete sum over closed triangles~\cite{DAmico:2022osl}. 
For bins centred on $\kv_{\rm cen}=(k_{1,\rm cen},k_{2,\rm cen},k_{3,\rm cen})$ with width $\Delta k$, each side lies in $[k_{i,-},k_{i,+}]$, where $k_{i,\pm}=k_{i,\rm cen}\pm\Delta k/2$.
The Fourier-space phase-space measure for closed triangles is proportional to $k_1k_2k_3\,{\rm d}k_1{\rm d}k_2{\rm d}k_3$~\cite{DAmico:2022osl}.
Using $\eta =\hat k_1\cdot\hat k_2$ as the third integration variable, triangle closure gives
\begin{equation}
k_3=\sqrt{k_1^2+k_2^2+2k_1k_2\eta} \ ,
\qquad
{\rm d}V=k_1^2k_2^2\,{\rm d}k_1{\rm d}k_2{\rm d}\eta \ ,
\end{equation}
up to an overall factor that cancels upon normalisation.
The bin average then reads
\begin{equation}\label{eq:bk_binning}
B_{\ell}^{\mu_i}(\kv_{\rm cen})\Big|_{\rm bin}
=
\frac{1}{V_{\rm bin}}
\int_{k_{1,-}}^{k_{1,+}}{\rm d}k_1\,k_1^2
\int_{k_{2,-}}^{k_{2,+}}{\rm d}k_2\,k_2^2
\int_{\eta_-}^{\eta_+}{\rm d}\eta\,
B_{\ell}^{\mu_i}(k_1,k_2,k_3)\ ,
\end{equation}
where $V_{\rm bin}$ is the same integral without the bispectrum.
The angular limits enforce both triangle closure and the third-side bin boundaries,
\begin{equation}\label{eq:eta_binning}
\eta_\pm=\frac{k_{3,\rm hi/lo}^2-k_1^2-k_2^2}{2k_1k_2}\ ,
\qquad
k_{3,\rm lo}=\max(|k_1-k_2|,k_{3,-})\ ,
\qquad
k_{3,\rm hi}=\min(k_1+k_2,k_{3,+})\ .
\end{equation}
Configurations with $k_{3,\rm lo}\geq k_{3,\rm hi}$ are excluded.

\paragraph{Fast quadrature}
We evaluate eq.~\eqref{eq:bk_binning} using Gauss-Legendre quadrature with $n_k$ nodes along each radial direction and $n_\eta$ nodes mapped onto the allowed angular interval for each $(k_1,k_2)$ pair.
Denoting the resulting nodes and weights by $(k_{1,a},k_{2,b},\mu_{abc})$ and $(w_{1,a},w_{2,b},w_{\mu,abc})$, respectively, the binned prediction reduces to a fast tensor contraction, 
\begin{equation}\label{eq:bk_binning_discrete}
B_{\ell}^{\mu_i}\Big|_{\rm bin}
=\frac{\sum_{abc}W_{abc}B_{\ell}^{\mu_i}(k_{1,a},k_{2,b},k_{3,abc})}
{\sum_{abc}W_{abc}}\ ,
\qquad
W_{abc}=k_{1,a}^2k_{2,b}^2w_{1,a}w_{2,b}w_{\mu,abc}\ .
\end{equation}
Gauss-Legendre quadrature converges rapidly when the integrand and integration limits are smooth.
Two kinds of surfaces break this smoothness. 
The first are the closure boundaries, where the limits $\mu_{12,\pm}$ change form (eq.~\eqref{eq:eta_binning}). 
The second are the isosceles surfaces $k_i=k_j$: the templates are splined on sorted triangles $k_1\leq k_2\leq k_3$, so the integrand is evaluated at the sorted sides. 
The spline does not enforce the vanishing derivative that the permutation symmetry imposes on these faces (eq.~\eqref{eq:legendre_permutation_main}), so the integrand is continuous across them but has a kink whose size is set by the interpolation error. 
We therefore split the 2d radial integration (in $k_1$, $k_2$) along the closure lines
\begin{equation}\label{eq:bk_closure_lines}
k_1+k_2=k_{3,\pm}\ ,\qquad |k_1-k_2|=k_{3,\pm}\ .
\end{equation}
Meanwhile, the isosceles surfaces $k_3=k_2$ and $k_3=k_1$ are handled by splitting the angular integration at $\eta = -k_1/(2k_2)$ and $-k_2/(2k_1)$, respectively, whenever these points lie within the integration range. 
Splits are introduced only where needed, leaving the standard $n_k\times n_k\times n_\eta$ rule for unaffected bins.
Following the results from the bottom panel of fig.~\ref{fig:accuracy_master}, we use $(n_k, n_\eta)=(3,3)$, with all nodes, weights, and normalisations precomputed at runtime for the specified bin geometry.

\paragraph{Discrete mode binning}
For survey measurements, binning is already incorporated into the window matrix, whose output $\kv$ in eq.~\eqref{eq:bk_window} corresponds to the measured bins, requiring no additional binning. 
For periodic boxes, \PyBird~supports either the smooth binning approximation described above or an accurate discrete-mode treatment that averages over Fourier modes within shells $k_{\rm lo}\leq|\qv|<k_{\rm hi}$. 
For the power spectrum, the discrete-mode average reads
\begin{equation}
P_\ell(k_i)\Big|_{\rm bin}
=\frac{2\ell+1}{N_i}\sum_{\qv\in i}\mathcal P_\ell(\mu_{\qv})P(q,\mu_{\qv})
=\sum_{\ell'}\frac{2\ell+1}{N_i}\sum_{\qv\in i}\mathcal P_\ell(\mu_{\qv})\mathcal P_{\ell'}(\mu_{\qv})P_{\ell'}(q)\ ,
\label{eq:pk_modes}
\end{equation}
where $\mu_{\qv}=\hat q \cdot \hat n$ and $N_i$ is the number of modes in shell $i$.
Since the discrete angular average of $\mathcal P_4(\mu)$ does not generally vanish, the hexadecapole mixes into the monopole and quadrupole and is therefore retained in the model.
For the bispectrum, the estimator averages over closed triangles of Fourier modes, with each leg belonging to its respective shell,
\begin{equation}
B^{\mu_i}_\ell(\kv)\Big|_{\rm bin}
=\frac{2\ell+1}{N_T}
\sum_{\qv_1+\qv_2+\qv_3=0}
\mathcal P_\ell(\mu_i)B(\qv_1,\qv_2,\qv_3)\ .
\label{eq:bk_modes}
\end{equation}
To evaluate this sum efficiently, we subdivide the shells into widths of $\sim10^{-3}\,h\,{\rm Mpc}^{-1}$ and approximate the bispectrum shape within each sub-shell triplet by its mean triangle.
The angular sums are then evaluated exactly using FFTs over the box.
Truncating the bispectrum on the right-hand side to its Legendre multipoles $(B_0, B_2^{\mu_3}, B_2^{\mu_2}, B_2^{\mu_1})$, we obtain a window matrix (eq.~\ref{eq:bk_window}) that can be precomputed for each box geometry and binning scheme. 
For real data applications the survey window matrix can be binned accordingly to the FFT box used for the data vector measurements.  

%
%

\section{Backends, surrogates, and performance}\label{sec:performance}

In this section we provide a short overview of \PyBird~features relevant for cosmological analyses based on the power spectrum and bispectrum of galaxies, including built-in surrogates,~\ie~cheap approximations of the cosmological dependence of \PyBird~predictions that can be constructed at initialisation for accelerating the target cosmological inference. 
More details can be found in the code documentation~\href{https://pierrexyz.github.io/pybird/}{\faGithub}.

\subsection{Python and JAX functionalities}

\paragraph{Backends}
\PyBird~is written entirely in \texttt{Python}, allowing for flexible integration into cosmological inference frameworks such as 
\textsc{Cobaya}\footnote{\url{https://github.com/CobayaSampler/cobaya}}~\cite{Torrado:2020dgo} and \textsc{MontePython}\footnote{\url{https://github.com/brinckmann/montepython_public}}~\cite{Audren:2012wb,Brinckmann:2018cvx}, as well as official LSS collaboration inference pipelines such as \textsc{desilike}\footnote{\url{https://github.com/cosmodesi/desilike}}~\cite{DESI:2024jxi} and \textsc{CLOE}\footnote{\url{https://github.com/cloe-org/cloe}}~\cite{Euclid:2026knx}. 
As introduced in ref.~\cite{Reeves:2025bxn}, \PyBird~supports two backends: 
\texttt{NumPy}\footnote{\url{https://numpy.org/}}~\cite{Harris:2020xlr}, which provides efficient operations on $N$-dimensional arrays, and \texttt{JAX}\footnote{\url{https://github.com/jax-ml/jax}}~\cite{jax2018github}, which equips the code with automatic differentiation (AD) and 
just-in-time (JIT) compilation, enabling hardware acceleration on GPUs. 
Both backends, called on with a simple switch at instantiation, share a single core implementation for readability and maintainability, with function wrappers providing a unified interface where functionalities differ between \texttt{NumPy} and \texttt{JAX}.
\texttt{JAX} backend is available in both \texttt{float64} and \texttt{float32} precision, tested to agree at negligible differences on the final outputs ($\Delta \chi^2 < 0.04$ on the Stage-IV benchmark). 
For building the fast surrogates presented below, however, we advise to use default \texttt{float64} precision. 

\paragraph{Differentiable likelihoods}
\PyBird~provides built-in likelihoods for LSS data such as DESI or \textit{Euclid}. 
With \PyBird~employing \texttt{JAX}-compatible Boltzmann solvers, or emulators thereof, such as \textsc{Symbolic-Pk}\footnote{\url{https://github.com/DeaglanBartlett/symbolic_pofk}}~\cite{Bartlett:2023cyr, Sui:2024wob}, \textsc{CosmoPower-JAX}\footnote{\url{https://github.com/dpiras/cosmopower-jax}}~\cite{Piras:2023aub}, or \textsc{CosmologicalEmulators}\footnote{\url{https://github.com/CosmologicalEmulators}}~\cite{Bonici:2023xjk,Bonici:2025ltp}, the whole likelihood pipeline is differentiable and can be processed in vectorised batches. 
\PyBird~provides interfaces with many posterior samplers including nested sampling, ensemble sampling, and gradient-based algorithms (see ref.~\cite{Reeves:2025bxn} for a detailed list). 
In sec.~\ref{sec:applications}, we make use of these boosted inference functionalities to achieve multidimensional posterior estimation at speed on realistic Stage-IV mocks. 

\paragraph{Taylor surrogate} 
A previous release presented a fast surrogate of the galaxy power spectrum based on the Taylor expansion of the observable predictions around a fiducial cosmology via AD at warmup~\cite{Reeves:2025bxn} (see also refs.~\cite{Cataneo:2016suz,Colas:2019ret,Lai:2024bpl}). 
The present release extends this strategy to the bispectrum. 
For a fraction of the sampling cost, the Taylor expansion can be built up to cubic order in the sampled cosmological parameters, yielding important speed gain at good accuracy, provided that the posterior remains relatively peaked around the fiducial. 

Yet, for highly non-Gaussian posterior with~\eg~long tails departing from the fiducial, the accuracy can only be established against a (slower) direct benchmark, limiting its usefulness.  
Moreover, the Taylor expansion relies on the full pipeline being differentiable. 
For non-differentiable Boltzmann solvers such as the two widely-used codes 
\textsc{CLASS}\footnote{\url{https://class-code.net/}}~\cite{Blas:2011rf} 
and \textsc{CAMB}\footnote{\url{https://camb.info/}}~\cite{Lewis:1999bs, Howlett:2012mh}, 
\PyBird~builds the Taylor expansion by switching to finite differences, which for certain cosmologies can be unstable if not tested properly. 
The new surrogate that we introduce below circumvents both shortcomings.

\begin{figure}[t!]
\centering
\includegraphics[width=\textwidth]{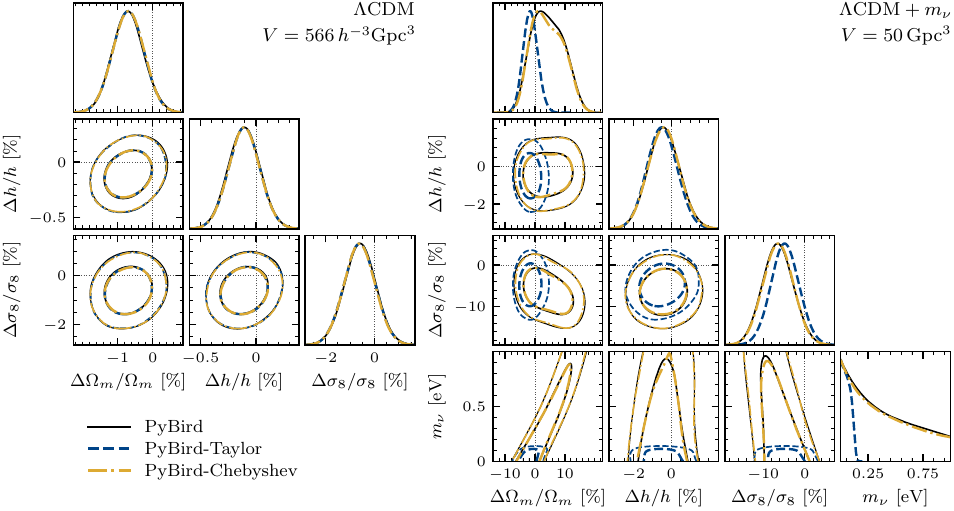}
\caption{\small \textbf{Accuracy of} \PyBird~\textbf{surrogates} --- \emph{Left}: 1D and 2D marginal posteriors of $\Lambda$CDM parameters from fits to the galaxy power spectrum and bispectrum multipoles $P_0 + P_2 + B_0 + B_2$ up to $k_{\rm max} = 0.18 \, \hinvMpc$ from the PT challenge simulations of total volume $V= 566 \, h^{-3}{\rm Gpc}^3$ (see sec.~\ref{sec:simulations}) using the baseline \PyBird~compared to results obtained using two built-in surrogates: a Taylor expansion or a Chebyshev polynomial approximation of the cosmological dependence of the observables. 
\emph{Right}: Same but with covariance rescaled to volume $V=50\,{\rm Gpc}^3$ and free varying neutrino mass. }
\label{fig:surrogate_triangles}
\end{figure}

\subsection{Chebyshev polynomial surrogate}\label{sec:Chebyshev}
Observables in cosmology such as the power spectrum and bispectrum are smooth functions with often approximately analytic dependence of the cosmological parameters over a finite domain. 
In approximation theory, Chebyshev polynomials stand out as a particularly powerful basis for functions of this kind, providing stable, accurate multidimensional interpolation even at relatively sparse polynomial expansions (see~\eg~ref.~\cite{Chiarenza:2024rgk} for existing applications in cosmology). 
Compared to a Taylor expansion whose accuracy is local and can only degrade when departing from the fiducial, Chebyshev polynomials are designed to approximate the function globally over the entire interval. 
The advantages in cosmology are therefore immediate: for predefined intervals on the cosmological parameters of interest, a Chebyshev polynomial expansion of the observables can be built with a few evaluations at relatively sparse nodes distributed along each parameter direction. 
In practice, we interpolate each bias-independent template of the power spectrum and bispectrum multipoles separately.
For a polynomial of order $N$ in each of $D$ cosmological parameters, we evaluate \PyBird~on a grid of $N+1$ Chebyshev--Lobatto nodes per parameter,\footnote{
Explicitly, each template $\mathcal{O}$ is approximated as
\begin{equation}
    \mathcal{O}(\pmb\theta) \simeq \sum_{\pmb n} c_{\pmb n} \, T_{\pmb n}(\pmb x) \, , \qquad
    c_{\pmb n} = \frac{\sum_{\pmb j} w_{\pmb j} \, \mathcal{O}(\pmb\theta_{\pmb j}) \, T_{\pmb n}(\pmb x_{\pmb j})}{\sum_{\pmb j} w_{\pmb j} \, T_{\pmb n}^2(\pmb x_{\pmb j})} \, ,
\end{equation}
where $\pmb x$ denotes the cosmological parameters $\pmb\theta$ linearly rescaled to $[-1,1]^D$, $T_{\pmb n}(\pmb x) \equiv \prod_{d=1}^D T_{n_d}(x_d)$, with $T_n(\cos\varphi)=\cos(n\varphi)$, and all sums run over $\{0,\dots,N\}^D$. The nodes are given by $(\pmb x_{\pmb j})_d = \cos(\pi j_d/N)$, with weights $w_{\pmb j} = \prod_{d=1}^D w_{j_d}$, where $w_0=w_N=1/2$ and $w_j=1$ otherwise.}
requiring $(N+1)^D$ independent evaluations that can readily be parallelised. 
We find that typically polynomials of order $\sim 4$ is enough to achieve accurate convergence, which for a typical analysis involving $5$ free parameters amounts to $\sim 5^5 \sim 3125$ calls to \PyBird, a small fraction of the number of calls during posterior sampling, typically of the order $\sim 10^{6}$. 
Note that this surrogate, itself differentiable via \texttt{JAX}, does not require the evaluator to be differentiable, enabling accurate predictions based on \textsc{CLASS} or \textsc{CAMB}. 
It also performs equally well whether the posterior lies well within the chosen intervals or is skewed towards the edges. 
The accuracy of the Chebyshev polynomial approximation, together with the Taylor expansion, of the cosmological dependence of the galaxy power spectrum and bispectrum multipoles, is demonstrated in fig.~\ref{fig:surrogate_triangles}. 
The recovered cosmological posteriors from the Chebyshev polynomial approximation are virtually indistinguishable from the ones obtained from direct \PyBird~in both tested analysis settings, illustrating the accuracy of the surrogate at high-precision volume in $\Lambda$CDM and at a more realistic data volume for the more difficult case with free neutrino mass, while the Taylor expansion struggles for the latter case. 
We note that a similar strategy is proposed in \textsc{desilike}, where a low-order Chebyshev surrogate approximates the residual difference to a reference cosmological emulator. 

\paragraph{Controlled inference with surrogates}
In practice, we recommend to proceed as follow. 
A first, cheap (low-order) Chebyshev surrogate is built over conservatively large ranges in the scanned cosmological parameters. 
With AD enabled, a fast gradient-based $\chi^2$-minimisation finds a first, approximate best fit. 
A quick Fisher matrix provides
an estimate to restrict the parameter ranges for the best-fit search, on which a second Chebyshev expansion can be built with increased accuracy at fixed order given narrower bounds. 
We find that iterating the procedure three times incrementally restricting the parameter ranges pins down the best fit at high precision. 
For the actual sampling, a higher-order Chebyshev expansion is then constructed over $\pm 4 \sigma$ around the best fit, with $\sigma$ estimated from the Fisher matrix. 
The resulting samples are controlled as follow. 
If a too large fraction falls beyond the Chebyshev intervals, a new sampling is performed using a Chebyshev expansion re-centred accordingly. 
A few thousands representative samples, thinned from the full chain, are then reweighted via importance sampling by the ratio of the exact likelihood, computed without surrogate, to the approximate one, providing the final posterior estimate. 
This last correction step provides a useful control on the inference accuracy. 
Typically, accurate posterior estimates are achieved when the effective sample size fraction lies beyond $\gtrsim 95\%$ and parameter shifts remain below $\lesssim 0.05\sigma$ upon reweighting. 
As discussed below, the whole procedure converges orders of magnitude faster than inference based on direct (non-differentiable) model evaluations, particularly for target posteriors exhibiting strong parameter degeneracies, which can be challenging for gradient-free sampling methods.

\subsection{Code performance}\label{sec:speed}
The design and accuracy settings of the operations processed in \PyBird~to evaluate the galaxy bispectrum that we presented in sec.~\ref{sec:implementation} were conditioned to maximise computational efficiency in order to enable practical and rapid cosmological inference. 
We report nominal timing figures on CPU/GPU hardwares and both \texttt{Python}/\texttt{JAX} backends for one single evaluation of the galaxy power spectrum and bispectrum multipoles in table~\ref{tab:correlator-timing} and for an entire likelihood call based on one \PyBird~evaluation in table~\ref{tab:likelihood-timing}. 

\begin{table}[t!]
\centering
\small
\begin{tabular}{llcccc}
\toprule
 &
& \makecell{Apple M4 Max \\CPU}
& \makecell{AMD EPYC 9554P\\CPU}
& \makecell{NVIDIA A100\\GPU} & \makecell{NVIDIA A100\\GPU batch64} \\
\midrule
$P_\ell$
& \texttt{NumPy} (float64) & $37.9$ & $181.1$ & -- & -- \\
& \texttt{JAX} (float64/32)   & $17.9 / 10.3$ & $239.9 / 125.7$ & $1.62 / 0.97$ & $0.50 / 0.12$ \\
\midrule
$P_\ell+B_\ell$
& \texttt{NumPy} (float64) & $302.1$ & $1116.5$ & -- & -- \\
& \texttt{JAX} (float64/32)   & $97.7 / 55.4$ & $1317.1 / 831.4$ & $31.7 / 28.8$ & $4.89 / 2.35$\\
\bottomrule
\end{tabular}
\caption{\PyBird~\textbf{execution time} (in ms) of the galaxy power spectrum and bispectrum multipoles $P_0 + P_2 + B_0 + B_2$ on a laptop CPU, a cluster CPU, and a cluster GPU, as the median over $100$ warm executions. 
We also show the effective execution time per evaluation on GPU when processing a vectorised batch of 64 cosmologies. 
The evaluations include all operations relevant to fit observational data (see fig.~\ref{fig:timing_pie}). Timings exclude initialisation and JIT compilation.
\texttt{JAX} backend runs at both float64/32 precision with negligible accuracy loss on the final output. }
\label{tab:correlator-timing}
\end{table}

\begin{figure}[t]
\centering
\includegraphics[width=.5\textwidth]{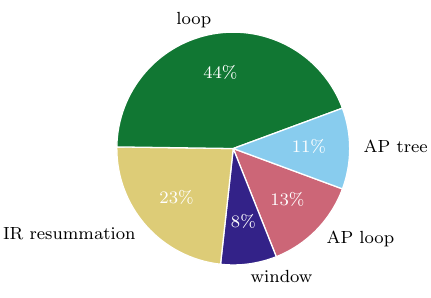}
\caption{\small \PyBird~\textbf{evaluation cost per operation} for the galaxy bispectrum multipoles. 
}
\label{fig:timing_pie}
\end{figure}

These timings are quoted for the output consisting in the galaxy power spectrum and bispectrum multipoles $P_0 + P_2 + B_0 + B_2$, evaluated on bins within $0.01 < k / (\hinvMpc) < 0.20$ of width $\Delta k = 0.01 \, \hinvMpc$, with all $805$ triangles bins depicted in fig.~\ref{fig:benchmark_triangles} for the bispectrum.  
The bispectrum computation includes all operations listed in sec.~\ref{sec:implementation} necessary to make contact with the observational data, as also illustrated in fig.~\ref{fig:timing_pie}. 
Here and elsewhere $B_2 \equiv B_2^{\rm \mu_3}$ denotes the quadrupole with Legendre weight associated with the longest triangle side, $k_3 \geq k_1, k_2$. 
One important observation is that whether only one quadrupole or the monopole alone is required, internally, \PyBird~computes four multipoles including all three quadrupoles $B_2^{\mu_i}$, $i=1,2,3$, as AP distortions and window convolution mix them.  

\paragraph{Execution time}
Upon JIT compilation with \texttt{JAX} backend at \texttt{float32} precision, on warm calls the bispectrum runs in about $0.05$ second on a modern laptop, reducing the evaluation time by a factor $\sim 5$ compared to plain \texttt{Python}, with a third of gain from the reduced arithmetic between \texttt{float64/32}.
The timing is further reduced by a factor $\sim 2$ when porting the computation to a modern GPU, and vectorised batch processing via \texttt{JAX} \texttt{vmap} yields an additional order-of-magnitude gain, yielding an effective execution time of $\mathcal{O}(1)$ millisecond. 
Figure~\ref{fig:timing_pie} provides the cost breakdown per operation within one \PyBird~evaluation traced on a CPU. 
Almost half of the time ($44\%$) is spent on the loop, including the tensor contraction, UV subtraction, and spline from the sparse loop grid to finer master grid. 
The linearised AP transformation of the loop terms makes for another $13\%$ of the total cost. 
In comparison, the angular projection of the tree-level bispectrum is $11\%$. 
The IR resummation takes most of the remaining cost, about a quarter of the total, with $8\%$ of the time left spent by the window convolution. 
As anticipated in sec.~\ref{sec:resum}, the IR resummation cost vanishes when using the relatively good isotropic approximation instead of the default anisotropic scheme, saving about $23\%$ of execution time. 
The power spectrum, in comparison, runs in about $\sim 1/5$ of the evaluation time of the bispectrum. 
Overall, \PyBird~computes the combination of the galaxy power spectrum and bispectrum multipoles in a sufficiently short amount of time for efficient cosmological inference applications. 

\begin{table}[t!]
\centering
\small
\begin{tabular}{lcccc}
\toprule
& \makecell{Apple M4 Max \\ CPU} & \makecell{AMD EPYC 9554P \\ CPU}
  & \makecell{NVIDIA A100 \\ GPU} & \makecell{NVIDIA A100 \\ GPU batch64} \\
\midrule
\PyBird-\texttt{NumPy} & $310.70 / $ -- & $1102.69 / $ -- & -- & -- \\
\PyBird-\texttt{JAX} & $54.55 / 125.23$ & $868.84 / 1648.87$ & $44.71 / 98.76$ & $4.02 / 11.98$ \\
\PyBird-\texttt{Taylor} & $2.35 / 5.22$ & $7.01 / 18.10$ & $4.26 / 6.18$ & $0.33 / 0.36$ \\
\PyBird-\texttt{Chebyshev} & $2.23 / 3.26$ & $10.41 / 20.21$ & $3.11 / 4.86$ & $0.29 / 0.35$ \\
\bottomrule
\end{tabular}
\caption{\textbf{Likelihood/+gradient execution time} (in ms) of the galaxy power spectrum and bispectrum multipoles $P_0 + P_2 + B_0 + B_2$  on a laptop CPU, a cluster CPU, and a cluster GPU, as the median over $100$ warm executions, for various \PyBird~modes. 
We also show the effective execution time per evaluation on GPU when processing a vectorised batch of 64 cosmologies.
Timings exclude initialisation, surrogate build, and JIT compilation.
Except in \texttt{NumPy} that relies on float64, all other modes are quoted for float32. 
}
\label{tab:likelihood-timing}
\end{table}

\paragraph{Likelihood call}
The likelihood execution time for a representative one-sky survey are given in tab.~\ref{tab:likelihood-timing}. 
Compared to tab.~\ref{tab:correlator-timing}, the likelihood evaluation itself adds little compared to the cost spent computing the predictions, especially since the quoted timings mixes also additional cost from the Boltzmann code, taken as relatively fast approximate symbolic expressions from ref.~\cite{Bartlett:2023cyr} in this exercise. 
An additional factor of about $10-100$ depending on the architecture is gained compared to \texttt{JAX} warm execution when switching \PyBird~to either one of its built-in surrogates. 
Initialisation plus first JIT call takes about $\lesssim \mathcal{O}(1)$ minute depending on the architecture and \PyBird~mode. 
The surrogate build timings depend strongly on the number of scanned cosmological parameters and the accuracy of the surrogate (\eg~the Chebyshev polynomial order). 
On a laptop, using a typical neural-network emulator of a Boltzmann solver whose cost is negligible compared to that of \PyBird-\texttt{JAX}, constructing a Chebyshev surrogate in five cosmological parameters takes less than a minute at order $3$ and a few minutes at order $5$. 

Evaluating the likelihood and its gradient via AD cost typically a factor $\sim 1.5 - 3$ more than the likelihood call alone, depending on the hardware architecture and \PyBird~mode. 
For vectorised batch of cosmologies, the extra cost from the gradient evaluation falls quickly when running \PyBird~surrogates, yielding only a $\sim 5-20\%$ increase compared to the effective likelihood call alone for batches of size 64. 
This makes vectorised gradient-based sampling we use and describe in the next section a solution of choice for efficient posterior estimation with \PyBird. 
The Stage-IV inference of sec.~\ref{sec:stageIV}, with seven skies and $5+21$ sampled parameters, takes $\sim 1.2$ hours end-to-end on a single NVIDIA A100 GPU and $\sim 1.5$ hours on an Apple M4 laptop, when pairing \PyBird~with a fast Boltzmann emulator. 
Initialisation, surrogate construction, and NUTS (warm-up and sampling) take $4$, $6$, and $60$ minutes, respectively, on the A100 ($<1$, $8$, and $81$ minutes on the M4).

\paragraph{Code optimisation}
These performances at runtime inherit from the implementation and accuracy settings of \PyBird~designed for maximising computational efficiency. 
For the programming aficionados, we provide a short summary of the code optimisations at work behind the scenes. 

First of all, at the design level, a few features presented in sec.~\ref{sec:implementation} are worth being stated again. 
Loop matrices are reduced by symmetric index combination, yielding for $222$-diagrams 816 coefficient triples instead of 4096 per triangle bin. 
The resulting integrals, which are relatively smooth, are evaluated on a small grid (748 triangles) before getting multiplied by their relatively cheap external power-spectrum factors -- none for $222$, one power for $321,(I)$, and two powers for $411$ -- on the larger spline grid (3943 triangles) that resolves the BAO wiggles. 
The 3D spline itself exploits coordinate mapping from ordered triangles to the unit cube using transformations known as the `Duffy trick' that avoid singularity or kink over the interpolation domain, achieving accuracy with relatively sparse grids.
The linearised AP scheme, shown to be accurate enough for the one-loop terms, applies the anisotropic correction as a simple linear matrix mixing of the bispectrum multipoles and their derivatives, where the latter are represented by small matrix operators from the spline representation. 
Moreover, the isotropic dilation, treated exactly, is separated into one-dimensional matrix multiplications acting axis-by-axis on the spline cube, treating all triangles at once instead of evaluating a dense 3D stencil at each triangle from a naive general cubic spline. 
Finally, at given cosmology providing the growth functions ($f$ in EdS), the number of templates in eq.~\eqref{eq:Bg_sum} is approximately halved by regrouping them under common bias combinations, reducing the cost of all subsequent operations by a factor $\sim 2$. 
The computation is kept bias independent throughout to leverage subsequent fast surrogate builds or analytic marginalisation of linear model parameters at inference. 

Next, most operations in \PyBird~can be represented by matrices: loop tensor contraction, anisotropic IR-resummation multipole mixing, AP quadrature, window convolution, and spline interpolation. 
The corresponding matrix operators, that are independent of the cosmology, are loaded from caches or built at initialisation and remain in memory throughout repeated evaluations. 
Single matrices can be built for nested transformations, avoiding unnecessary intermediate representations. 
Examples include the combination of the window matrix with the spline, or the 3D spline + tripoSH projection + 2D spline + window matrix. 
Intermediate interpolations may even be dropped in these sequential operations to increase accuracy,  in exchange of slightly more expensive one-shot build-ups for the corresponding fused matrices, that can be cached for future uses. 
Moreover, multidimensional matrices can be represented contiguously with elements stored in a single, unbroken block of adjacent memory addresses rather than scattered across separate allocations. 
Examples include loop matrices and survey window kernels. 
Ultimately, all operations leverage optimised matrix
algebra from low-level hardware-specific libraries such as \texttt{BLAS} or \texttt{XLA} called through \texttt{NumPy} or \texttt{JAX}. 

For \texttt{JAX}-specifics, all large matrices are passed to JIT as arguments rather than constants, reducing peak memory at compilation. 
Accuracy in float32 is achieved by keeping all setup precomputes in float64 before degrading, and matrix inversions or least squares are processed via stable QR factorisation.

%
%

\section{Cosmological applications} \label{sec:applications}

We finally present cosmological inferences from the galaxy power spectrum and bispectrum multipoles based on \PyBird. 
In this section, we focus on the combination of the monopole and the quadrupole in both two statistics, $P_0 + P_2 + B_0 + B_2$, where $B_2 \equiv B_2^{\mu_3}$ stands for the bispectrum quadrupole with Legendre weight associated to the longest triangle side, $k_3 \geq k_1, k_2$. 
We model them at one-loop order with IR-resummation and corrections for AP distortions and binning. 
We first validate our pipeline against an independent large-volume $N$-body simulation in sec.~\ref{sec:simulations}, where we determine the accessible range of scales enabled by the EFTofLSS modelling at the one-loop order. 
At the retained scale cut, sec.~\ref{sec:stageIV} then presents forecasts of expected gains on $\Lambda$CDM parameters and beyond from the addition of the galaxy bispectrum on advanced Stage-IV multi-redshift galaxy mocks, roughly reflecting in volume, redshifts, and noise settings representative of the combined statistical power of late galaxy-clustering samples from DESI and \textit{Euclid}. 

\paragraph{Inference setup}
Unless stated otherwise, in all fits, we vary the cold-dark-matter abundance $\omega_{\rm cdm}$, the reduced Hubble constant $h$, and the primordial log-amplitude $\ln(10^{10}A_s)$ within large flat priors, keeping fixed the baryon abundance $\omega_{\rm b}$, the spectral tilt $n_s$, and the neutrino mass $\sum m_\nu$ to the simulation truth. 
Results are instead presented in the quantities $(\Omega_m, h, \sigma_8)$, where $\Omega_m$ is the total matter density today and $\sigma_8$ the clustering amplitude. 
We marginalise over all EFT parameters described in sec.~\ref{sec:eft_parameters} including the NNLO coefficients of the power spectrum, making a total of $45$ nuisance parameters per sky ($16$ in the fits to $P_\ell$ alone). 
We impose the following prior: linear bias $b_1 \sim \mathcal{U}(0.5, 3)$, constant stochastic $e_1, d_1\sim \mathcal{N}(0, 1^2)$,\footnote{This is for shot-noise-subtracted data.  If one were to use data with shot noise, then these priors would be $e_1, d_1\sim \mathcal{N}(1, 1^2)$} power-spectrum $\kr$-enhanced NNLO coefficients $c_{r,4}, c_{r,6}, s_{42}, s_{44} \sim \mathcal N (0, 2^2)$, and $\mathcal{N}(0, 5^2)$ for all the others. 
All EFT parameters except $b_1, b_2, b_5$ enter linearly in the model and thus at most quadratically in the likelihood. 
This allows us to analytically marginalise over them with their Gaussian prior~\cite{DAmico:2019fhj,DAmico:2022osl}, leaving only $3$ parameters to scan over in the numerical sampling. 
The posterior distributions are computed with respect to the Jeffreys prior measure $\sqrt{|\mathcal{F}(\pmb \theta)|} d\pmb \theta$ on the linear parameter block, suppressing volume projection effects in marginalised posteriors of the cosmological parameters upon marginalisation over nuisances from their would-be correlation in flat space~\cite{Reeves:2025bxc}. 
We use the Chebyshev polynomial surrogate as validated against direct \PyBird~at fig.~\ref{fig:surrogate_triangles}. 
Posterior distributions are estimated with the No-U-Turn Sampler (NUTS)~\cite{1111.4246} as implemented in \textsc{BlackJAX} \footnote{\url{https://blackjax-devs.github.io/blackjax/}}~\cite{2402.10797}, running $16$ chains vectorised in a single JIT programme, with window adaptation of the step size and the parameters whitened by the Fisher matrix at the best fit. 
Convergence is monitored via a rank-normalised split $\hat R$~\cite{1903.08008} together with the effective sample sizes estimated in the bulk and tail of the chains. 

\begin{figure}[t!]
\centering
\includegraphics[width=\textwidth]{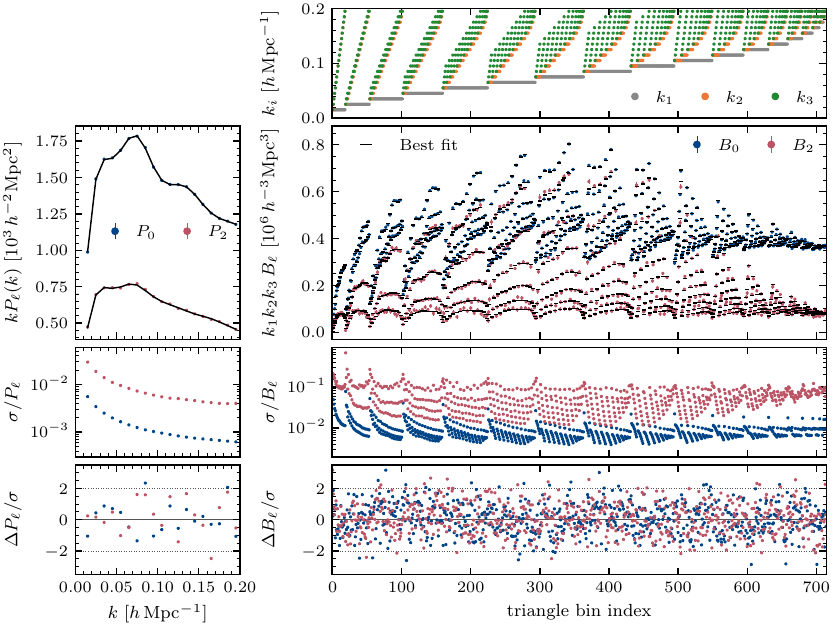}
\caption{\small \textbf{EFTofLSS fit to PT challenge simulations} --- Power spectrum $P_\ell$ and bispectrum $B_\ell$ simulation data against their best-fit one-loop predictions with AP distortions and binning from \PyBird~for scales $0.01 < k / (\hinvMpc) < 0.20$. Goodness of fit is $\chi_{\rm best}^2 / N_{\rm data} = 1446/1468$ using an analytic non-Gaussian covariance at full simulation volume $V= 566 \, h^{-3}{\rm Gpc}^3$. {The distributions of residuals $\Delta P_\ell / \sigma$ and $\Delta B_\ell / \sigma$ appear consistent with statistical noise in the data.}
}
\label{fig:pt_bestfit}
\end{figure}

\subsection{PT challenge simulations}\label{sec:simulations}

We analyse the PT Challenge simulations~\cite{Nishimichi:2020tvu} consisting of 10 independent $N$-body realisations with $3072^3$ particles in periodic boxes of side length $L = 3840 \, h^{-1}{\rm Mpc}$.
The simulations are populated with galaxies through a halo occupation distribution prescription designed to reproduce the clustering properties of Luminous Red Galaxy (LRG) samples. 
For each realisation, we measure the redshift-space power-spectrum multipoles and bispectrum multipoles with \textsc{JaxPower},\footnote{\url{https://github.com/adematti/jax-power}. \texttt{JAX} successor of \textsc{pypower}, \url{https://github.com/cosmodesi/pypower}, used for the DESI 2024 clustering measurements~\cite{DESI:2024aax}, which implements the FFT-based estimator of ref.~\cite{Hand:2017irw} following the routines of \textsc{nbodykit}~\cite{Hand:2017pqn}, with distributed FFTs from \textsc{jaxDecomp}~\cite{Kabalan:2026faj}. 
The implementation of the bispectrum estimator follows refs.~\cite{Scoccimarro:2015bla,Gil-Marin:2016wya}. 
} taking the $z$-axis of the box as the line of sight. 
For both statistics, we measure all bins of width $\Delta k = 0.01 \, \hinvMpc$ between $0.01 < k/(\hinvMpc) < 0.3$.  
For the bispectrum, we select all bin configurations $(k_1, k_2, k_3)$ whose centres are ordered $k_1 \leq k_2 \leq k_3$ and form a triangle $ k_3 \leq k_1 + k_2$ but exclude the triangle bins $k_1 + k_2 - k_3 = 0.005$ containing closed triangles partially. 
Our data vector consists in the mean of those measurements at $z = 0.61$.  We use the analytic covariance including all non-Gaussian contributions presented in ref.~\cite{cov:toappear} at full cumulative volume $V = 566 \, h^{-3}{\rm Gpc}^3$ and number density $\bar n = 4.3 \cdot 10^{-4} \, h^{3}{\rm Mpc}^{-3}$. 
The data vectors with their diagonal error bars are shown against their best fit from \PyBird~in fig.~\ref{fig:pt_bestfit}. 

For the model predictions, we use \textsc{CAMB} 2017 version with the configurations used to generate the simulations' initial conditions.\footnote{\url{https://www2.yukawa.kyoto-u.ac.jp/~takahiro.nishimichi/data/PTchallenge/}} 
The difference with current \textsc{CLASS} version at default accuracy settings leads up to $\sim 0.1\%$ differences in the BAO wiggles of $P_{\rm lin}(k)$ at $k \sim 0.1 \, \hinvMpc$, shifting the recovered $h$ up to $0.7 \sigma$. 

\begin{figure}[t!]
\centering
\includegraphics[width=\textwidth]{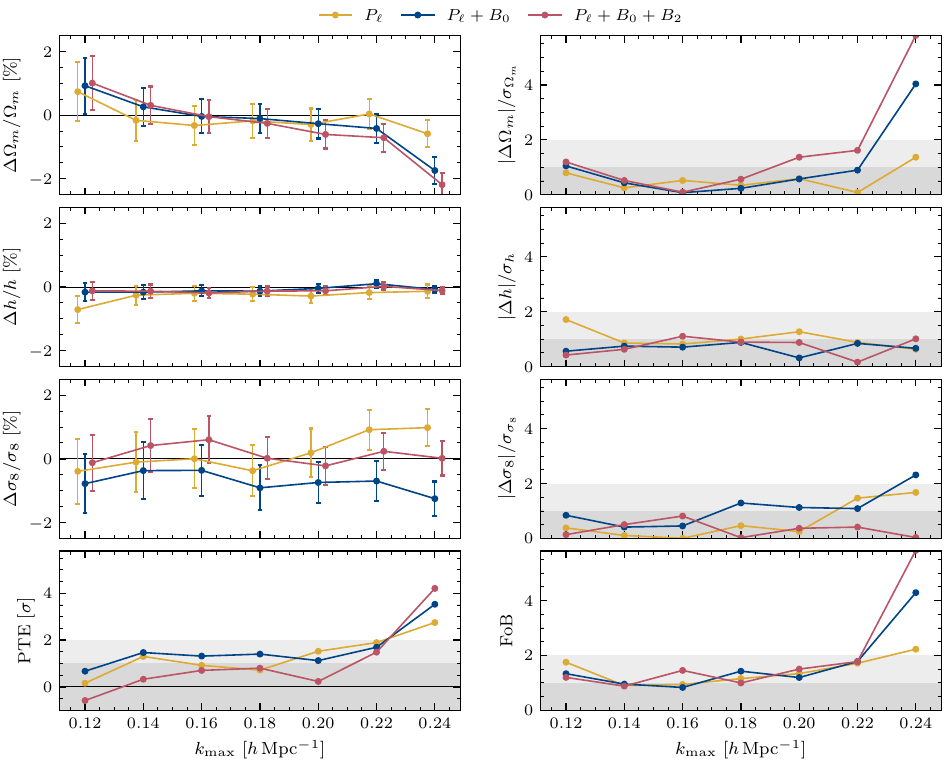}
\caption{\small \textbf{Cosmological results on PT challenge simulations} --- Cosmological parameter relative shifts $\Delta \theta/\theta$ to the simulation input values and their marginalised uncertainties $\sigma_\theta$ as a function of $k_{\rm max}$ for various observable combinations. 
Also shown the Figure of Bias, $\textrm{FoB} = \sqrt{\Delta\pmb \theta \cdot \mathcal{F}(\pmb \theta) \cdot \Delta \pmb \theta}$, associated to the three cosmological parameters, and the goodness of fit reported as the probability to exceed (PTE) the observed $\chi_{\rm best}^2$ under its expected distribution.
Up to $k_{\rm max} \simeq 0.22\,\hinvMpc$, both parameter recovery and goodness of fit remain consistent with expectations at the $2\sigma$ level for all observable combinations.
Note that our FoB criterion is more stringent than $2\sigma$, as $\mathrm{FoB}=2$ in three dimensions corresponds to $1.1\sigma$ in one dimension for a Gaussian posterior. }
\label{fig:pt_shift_kmax}
\end{figure}

\begin{figure}[t!]
\centering
\includegraphics[width=\textwidth]{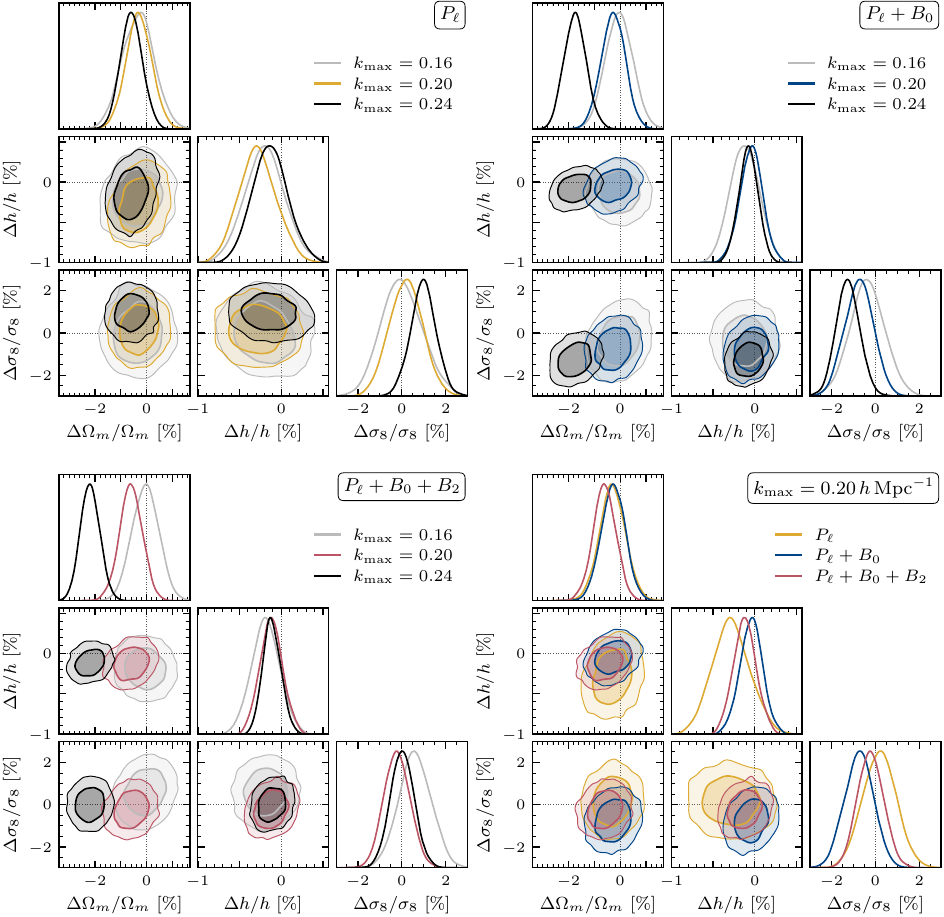}
\caption{\small \textbf{Cosmological results on PT challenge simulations} --- 1D and 2D marginalised posteriors of cosmological parameters relative to their true simulation values at various $k_{\rm max}$ and for various observable combinations. 
At $k_{\rm max}=0.20 \hinvMpc$, all parameters are recovered within $\lesssim 1.5\sigma$. 
}
\label{fig:pt_results}
\end{figure}

\begin{table}
\centering
\small
\begin{tabular}{lccccc}
\hline
 & $\Delta\Omega_m/\Omega_m\ [\%]$ & $\Delta h/h\ [\%]$ & $\Delta\sigma_8/\sigma_8\ [\%]$ & $\chi^2_{\rm best}/(N_{\rm data} - N_{\rm eff})$ & $p(\chi_\nu^2>\chi_{\rm best}^2)$ \\
\hline
$P_\ell$             & $-0.30 \pm 0.50$ & $-0.28 \pm 0.22$ & $+0.19 \pm 0.76$ & $37.0/(38 - 12.6)$     & $0.06$ \\
$P_\ell + B_0$       & $-0.27 \pm 0.47$ & $-0.04 \pm 0.14$ & $-0.74 \pm 0.66$ & $769.4/(753 - 26.6)$   & $0.13$ \\
$P_\ell + B_0 + B_2^{\mu_3}$ & $-0.61 \pm 0.44$ & $-0.12 \pm 0.14$ & $-0.22 \pm 0.59$ & $1445.6/(1468 - 34.2)$ & $0.41$ \\
$P_\ell + B_0 + B_2^{\mu_1}$ & $-0.62 \pm 0.45$ & $-0.11 \pm 0.14$ & $-0.10 \pm 0.64$ & $1500.0/(1468 - 34.8)$ & $0.11$ \\
$P_\ell + B_0 + B_2^{\mu_2}$ & $-0.62 \pm 0.44$ & $-0.12 \pm 0.13$ & $+0.00 \pm 0.60$ & $1498.4/(1468 - 34.7)$ & $0.11$ \\
\hline
\end{tabular}
\caption{\small \textbf{Cosmological results on PT challenge simulations} --
$68\%$-credible intervals (mean and standard deviation) of recovered cosmological parameters relative to their true simulation values at $k_{\rm max} = 0.20\,h\,{\rm Mpc}^{-1}$ for various observable combinations. 
We also quote the minimum data chi-square $\chi_{\rm best}^2$, the number of data points $N_{\rm data}$, the effective number of parameters $N_{\rm eff}$ from \eqn{neffeq}, and goodness of fit as the PTE: the probability $p$ of the expected $\chi_\nu^2$ distribution with $\nu = N_{\rm data} - N_{\rm eff}$ degrees of freedom to exceed the observed $\chi_{\rm best}^2$. 
All cosmological parameters are recovered within $\lesssim 1.5\sigma$ and all goodness of fits are within expectations at the $2\sigma$ level.    }
\label{tab:pt_results}
\end{table}

\paragraph{Scale cut}
The accuracy of \PyBird~pipeline and its underlying one-loop EFTofLSS modelling of the galaxy power spectrum and bispectrum multipoles is assessed through the recovery of the input cosmological parameters as a function of the scale cut $k_{\rm max}$. 
Results are shown in fig.~\ref{fig:pt_shift_kmax} fig.~\ref{fig:pt_results} and tab.~\ref{tab:pt_results}. 
For all observable combinations -- $P_\ell$ alone, $P_\ell+B_0$, and $P_\ell+B_0+B_2$ -- all cosmological parameters are recovered within $\lesssim 1.6\sigma$ up to $k_{\rm max} \simeq 0.22 \, \hinvMpc$, and the associated Figure of Bias (FoB) remaining below $\sim 2\sigma$.  
At $k_{\rm max} = 0.20 \, \hinvMpc$, the largest shift in $\sigma_8$ is $(-0.74 \pm 0.66)\% \ [1.1\sigma]$, obtained from the $P_\ell + B_0$ fit.
$\Omega_m$ shifts up to $(-0.61\pm 0.44)\% \ [1.4\sigma]$ in the $P_\ell + B_0 + B_2$ fit, a difference that reduces below $-0.6\sigma$ at $k_{\rm max} = 0.18 \, \hinvMpc$. 
$h$ is recovered at a precision of $0.13-0.22\%$ within $\sim 1\sigma$ in all three combinations. 
We recall that shifts at the $\sim 1\sigma$ level are expected from statistical fluctuations in the simulations, with the quoted statistical uncertainties setting an intrinsic limit on the sensitivity of these tests to parameter biases.  
In light of these results, we find no compelling evidence against extending the one-loop EFTofLSS analysis of the redshift-space galaxy power spectrum and bispectrum up to $k_{\rm max} \simeq 0.20 \hinvMpc$ (and perhaps even $k_{\rm max} \simeq 0.22 \hinvMpc$), in line with the findings of ref.~\cite{DAmico:2022osl}. 

As shown in tab.~\ref{tab:pt_results}, replacing $B_2 \equiv B_2^{\mu_3}$ with either $B_2^{\mu_1}$ or $B_2^{\mu_2}$ yields consistent results. 
Combining all three quadrupoles provides little additional information due to their strong correlations, as reflected in the negligible increase in the SNR shown in fig.~\ref{fig:snr}. 
Given the marginal information gain and the accuracy required in the covariance modelling to reliably capture these strong correlations, we content ourselves with individual quadrupoles. 

\paragraph{Goodness of fit}
This conclusion is further corroborated by the goodness of fit. 
We compare $\chi^2_{\rm obs}$, the $\chi^2$ of the data at the best fit, to a $\chi^2_\nu$ distribution with $\nu = N_{\rm data} - N_{\rm eff}$ degrees of freedom, by computing the probability to exceed (PTE) the observed $\chi^2_{\rm obs}$ under this distribution, \ie~the probability, assuming the model and covariance are correct, of obtaining a $\chi^2_{\rm best}$ at least as large as  (as bad or worse than) that measured from the data in a repeated experiment. $\mathrm{PTE} \ll 1$ means that the fit is quite bad, while $\mathrm{PTE} \sim 1$ likely means that the error bars are unnaturally big for the data scatter.
Since most EFT parameters carry Gaussian priors, the effective number of fitted parameters is generally smaller than their naive count.
Following ref.~\cite{Raveri:2018wln}, we define the effective number of parameters constrained by the data as
\begin{equation} \label{neffeq}
    N_{\rm eff} = {\rm Tr}\left[\mathcal F \left(\mathcal F + \mathcal F_{\rm \pi}\right)^{-1}\right] \ ,
\end{equation}
where $\mathcal F$ is the Fisher matrix of the data over all cosmological and EFT parameters, and $F_{\rm \pi}$ is the prior precision matrix, which vanishes for flat priors. 
Each parameter eigenmode contributes between 0, when its prior dominates, and 1, when the data constrain it much better than the prior. 
In particular, in the linear Gaussian regime, averaging over both data realisations and prior parameter draws, 
\begin{equation}
\langle \chi^2_{\rm obs} \rangle = N_{\rm data} - N_{\rm eff} \equiv \nu = \langle \chi^2_{\rm \nu} \rangle \ .
\end{equation}As shown in tab.~\ref{tab:pt_results} and fig.~\ref{fig:pt_shift_kmax}, for all combinations of observables, the PTE remains above $2.3\%$ {(which corresponds to below $2 \sigma$)} up to $k_{\rm max} \simeq 0.22\, \hinvMpc$.  
In other words, the observed discrepancies between the data and the best-fit model remain consistent with statistical fluctuations at the $2\sigma$ level.
Together with the recovery of the input cosmological parameters, these results support the conclusion that, at $k_{\rm max} = 0.20\, \hinvMpc$, our one-loop EFTofLSS modelling with the adopted prior prescription provide a statistically consistent description of the redshift-space galaxy power spectrum and bispectrum, including their covariance~\cite{cov:toappear}, as tested on the PT challenge simulations at $z = 0.61$.

\paragraph{Comparison with ref.~\cite{Nishimichi:2020tvu}}
The original PT challenge results presented in ref.~\cite{Nishimichi:2020tvu}, based on the power spectrum alone, differ from those obtained here in several respects that are worth highlighting. 
In particular, ref.~\cite{Nishimichi:2020tvu} found unbiased cosmological parameters only up to $k_{\rm max} \simeq 0.14 \, \hinvMpc$. 
There are three main differences between the two analyses. 
First, the baryon fraction $\Omega_{\rm b}/\Omega_{\rm m}$ was held fixed in ref.~\cite{Nishimichi:2020tvu}, whereas we fix $\omega_{\rm b}$ instead. 
This modifies the degeneracies amongst cosmological parameters, yielding in particular a reduction of the uncertainty of $h$ by a factor $\sim 1.5$. 
Second, we model the covariance beyond the Gaussian approximation by including the non-Gaussian contributions from the trispectrum. 
Finally, we include $k_{\rm R}$-enhanced LOS-dependent NNLO contributions in the power spectrum modelling, as discussed in app.~\ref{app:nnlo_stoch}. 
While the non-Gaussian corrections to the covariance have a negligible impact on the power-spectrum results~\cite{cov:toappear}, the inclusion of the NNLO contributions significantly affects parameter recovery at $k_{\rm max} \gtrsim 0.18 \, \hinvMpc$. 
In particular, the NNLO stochastic terms~\eqref{eq:pk_nnlo_stoch} absorb an otherwise growing bias in $\sigma_8$ reaching $1.8\% \ (2.4\sigma)$ at $k_{\rm max} = 0.20 \, \hinvMpc$ when these terms are omitted, in line with the findings of ref.~\cite{Nishimichi:2020tvu}.

\paragraph{Comparison with ref.~\cite{Bakx:2025pop}}

An analysis of the power spectrum and bispectrum multipoles from the PT challenge simulations based on a one-loop EFTofLSS pipeline using \textsc{cobra} \cite{Bakx:2024zgu} to efficiently evaluate loop integrals, was recently presented in ref.~\cite{Bakx:2025pop}, motivating a direct comparison with our results. 
Their baseline combination includes the power spectrum multipoles $P_\ell \equiv P_0 + P_2 + P_4$ up to $k_{\rm max}=0.16\,\hinvMpc$, in addition to the real-space proxy $Q_0=P_0-\frac12 P_2+\frac38 P_4$ over the range $0.16 < k/(\hinvMpc)<0.20$. 
Ref.~\cite{Bakx:2025pop} identifies $k_{\rm max}=0.15\,\hinvMpc$ for the bispectrum monopole and quadrupole $B_0+B_2$ as the maximal scale cut at which the inferred cosmological parameters are deemed consistent with the input cosmology. 
One qualification is in order: while $\Omega_m$ and $\sigma_8$ are recovered within $2\sigma$, $h$ exhibits a $\sim 3\sigma$ discrepancy, corresponding to a relative shift of $-0.31\%$ from the truth. 
Although the authors suggest that this discrepancy could arise
from a statistical fluctuation, fig.~5 of ref.~\cite{Bakx:2025pop} however shows a systematic increase of the shift in $h$ as smaller scales are included, reaching approximately $-0.6\%$ ($7.5\sigma$) when extending both $P_\ell$ and $B_0$ to $k_{\rm max}=0.20\,\hinvMpc$, while keeping $k_{\rm max}^{B_2}=0.15\,\hinvMpc$. 
For this data combination, we further estimate from their fig.~5 downward shifts of about $1.3\%$ and $2.8\%$ in $\Omega_m$ and $\sigma_8$, respectively, both corresponding to discrepancies of $\sim 7\sigma$.\footnote{The shifts of $2\%$ and $4\%$ quoted in the main text of ref.~\cite{Bakx:2025pop} appear to have been retained from an earlier version of their analysis in which the bispectrum quadrupole was not included in this data combination.}

\begin{table}[t!]
\centering
\small
\begin{tabular}{llccc}
\hline
Dataset & Pipeline / Covariance
& $\Delta\Omega_m/\Omega_m\ [\%]$
& $\Delta h/h\ [\%]$
& $\Delta\sigma_8/\sigma_8\ [\%]$ \\
\hline
 & \cite{Bakx:2025pop} / Gaussian
& $+0.43 \pm 0.28$ & $-0.31 \pm 0.11$ & $+0.29 \pm 0.43$ \\
$P_\ell^{<0.16} + Q_0 + B_0^{<0.15} + B_2^{<0.15}$ & \PyBird~/ Gaussian 
& $+0.62 \pm 0.39$ & $-0.25 \pm 0.14$ & $+0.74 \pm 0.60$ \\
& \PyBird~/ Full
& $+0.17 \pm 0.47$ & $-0.23 \pm 0.15$ & $+0.38 \pm 0.67$ \\
\hline
 & \cite{Bakx:2025pop} / Gaussian
& $-1.3 \pm 0.2$ & $-0.61 \pm 0.08$ & $-2.8 \pm 0.4$ \\
$P_\ell^{<0.20} + B_0^{<0.20} + B_2^{<0.15}$ & \PyBird~/ Gaussian
& $+0.78 \pm 0.31$ & $-0.54 \pm 0.10$ & $+0.09 \pm 0.55$ \\
& \PyBird~/ Full
& $-0.36 \pm 0.42$ & $-0.15 \pm 0.13$ & $-0.55 \pm 0.61$ \\
\hline
\end{tabular}
\caption{\textbf{Comparison of} \cite{Bakx:2025pop} \textbf{and} \PyBird~\textbf{on PT challenge results} -- 
68\% credible intervals of cosmological parameters relative to the simulation true values. 
The Gaussian covariance neglects non-Gaussian contributions and the $PB$ cross-covariance, while the full covariance accounts for both. 
The results of \cite{Bakx:2025pop} are taken from tab.~1 or estimated from fig.~5 of ref.~\cite{Bakx:2025pop}. 
All scale cuts are given in $h\,{\rm Mpc}^{-1}$.}
\label{tab:pt_cobra}
\end{table}

In tab.~\ref{tab:pt_cobra}, we compare results obtained with \PyBird~adopting similar data combinations and scale cuts.\footnote{To closely match the setup of ref.~\cite{Bakx:2025pop}, here we use measurements from simulation boxes whose comoving dimensions are rescaled by the geometrical factors corresponding to $\Omega_m^{\rm fid} = 0.3$, unlike in the other fits of this work, where we adopt the true cosmology as the fiducial one ($\Omega_m^{\rm fid} = \Omega_m^{\rm true}$).} 
When using a Gaussian covariance and neglecting the cross-covariance between the power spectrum and bispectrum as in ref.~\cite{Bakx:2025pop},\footnote{Ref.~\cite{Bakx:2025pop} further corrects the Gaussian bispectrum covariance in squeezed configurations, with corrections of order $20\%$.} the two pipelines yield comparable parameter shifts at $k_{\rm max}^{B_0} = 0.15 \, \hinvMpc$. 
At $k_{\rm max}^{B_0}=0.20\, \hinvMpc$, we find substantially smaller shifts in $\Omega_m$ and $\sigma_8$, while the shift in $h$ remains comparable in absolute terms. 
Interestingly, accounting for the full covariance substantially improves the accuracy of the cosmological inference, in line with the findings of ref.~\cite{cov:toappear}. 
All three cosmological parameters are then recovered within $\lesssim 1.5\sigma$, even at the extended scale cut.  
In particular, the discrepancy in $h$ at $k_{\rm max}^{B_0}=0.20 \, \hinvMpc$ is reduced from $\sim 5\sigma$ to $1.2\sigma$ without much loss in precision. 

A comment on the recovered parameter precision is in order.
The marginalised uncertainties obtained in \cite{Bakx:2025pop} are $\sim 30$--$50\%$ smaller than those obtained with \PyBird, with differences of up to $\sim 35\%$ persisting when adopting the Gaussian covariance.
While a detailed comparison of the modelling choices and nuisance parameter priors, along the lines of ref.~\cite{Simon:2022lde}, is beyond the 
scope of this work,\footnote{In app.~\ref{app:loop_noise}, we provide an independent derivation of the mixed stochastic contributions $\sim P_{\rm 1-loop}/\bar n_g$ considered in ref.~\cite{Bakx:2025pop}, valid to all orders in perturbation theory at leading order in derivatives.
At one-loop order our results agree with the corrected expression of eq.~(78) of the most recent arXiv version of ref.~\cite{Bakx:2025pop}, whose authors report that the correction to their previous implementation affects their baseline parameter constraints by $\lesssim 0.1\sigma$. 
As detailed in app.~\ref{app:loop_noise}, in our \PyBird~analysis to the PT challenge simulations, we find that omitting these contributions altogether shifts the inferred cosmological parameters by at most $0.05\sigma$, owing to their substantial degeneracies with the stochastic contributions already included in our model. } 
we note that it does not seem like we are obtaining better fits simply because we have overestimated the covariance. 
If this were the case, we would expect an unnaturally large PTE (since this would tend to inflate the parameter uncertainties while simultaneously reducing the $\chi^2_{\rm best}$ below its expectation value, leading to a large PTE),  but the \PyBird~fits at $k_{\rm max}^{B_0}=0.15\,\hinvMpc$ yield PTE of $0.05$ and $0.11$ with the Gaussian and full covariance, respectively.  In both cases, however, the relatively low PTEs indicate that the observed $\chi^2_{\rm best}$ lies above its expectation value. We therefore find no indication that an overall overestimation of the covariance is responsible for the larger marginalised uncertainties obtained with \PyBird. 
We leave a further investigation of these differences to future work.

These results demonstrate that the scale at which significant cosmological parameter shifts arise depends not only on the modelling of the expectation values of the observables, but also on their covariance, in line with the findings of ref.~\cite{cov:toappear}. 
This highlights the importance of consistently modelling both when assessing the range of validity of the EFTofLSS for cosmological inference. 

\subsection{Stage-IV forecasts}\label{sec:stageIV}

To assess the potential of Stage-IV spectroscopic galaxy-clustering surveys, we consider idealised  mock  data generated by our pipeline, broadly representative of the combined statistical power of the extended DESI programme and late \textit{Euclid}, and forecast the improved sensitivity on cosmological parameters brought by the one-loop bispectrum. 
The mock consists in a $20\,000\ {\rm deg}^2$ sky divided in $7$ redshift bins over $0.1 < z < 2$ with number density $\bar n(z) = 6 \cdot 10^{-4}\, (0.6/z)\, h^{3}{\rm Mpc}^{-3}$, of total volume $V = 306\ {\rm Gpc}^3$. 
At each redshift bin, we generate a combination of $P_\ell+B_0+B_2$ using \PyBird~with \textit{Planck} $\Lambda$CDM cosmology, and fiducial EFT parameters from the best fit to the PT challenge simulations. 
For all observables, we consider all bin configurations of width $\Delta k = 0.01 \, \hinvMpc$ between $0.01 < k/(\hinvMpc) < 0.20$, consistent with the scale cut determined previously. 
For the bispectrum multipoles, we select all bin configurations $(k_1, k_2, k_3)$ whose centres are ordered $k_1 \leq k_2 \leq k_3$ and form a triangle $ k_3 \leq k_1 + k_2$. 
The associated covariance in each redshift bin is built using the comoving volume and number density given from the survey specifications above. 
We consider one set of free EFT parameters per sky, making a total of $45 \times 7 = 315$ nuisance parameters. 
Besides the cosmological parameters, after analytic marginalisation of linear model parameters we are left with $3 \times 7 = 21$ EFT parameters to scan in the numerical sampling. 
The cosmology (linear matter power spectrum and background cosmology quantities) is provided by neural-network emulators \textsc{jaxmapse}\footnote{\url{https://github.com/CosmologicalEmulators}} of the Boltzmann code \textsc{CAMB}, trained within the \texttt{Julia} framework put forward in ref.~\cite{Bonici:2023xjk}. 
The mock includes one massive neutrino at minimal mass $\Sigma m_\nu = 0.06\,{\rm eV}$, kept fixed in the $\Lambda$CDM fits. 
Alongside the other cosmological parameters,  we also sample $\omega_{\rm b}$ with a BBN prior of $0.00055$~\cite{Schoneberg:2024ifp} and $n_s$ with a $10\times$\textit{Planck} prior of $0.042$~\cite{Planck:2018vyg}, both centred on their fiducial values.

\begin{figure}[t!]
\centering
\includegraphics[width=\textwidth]{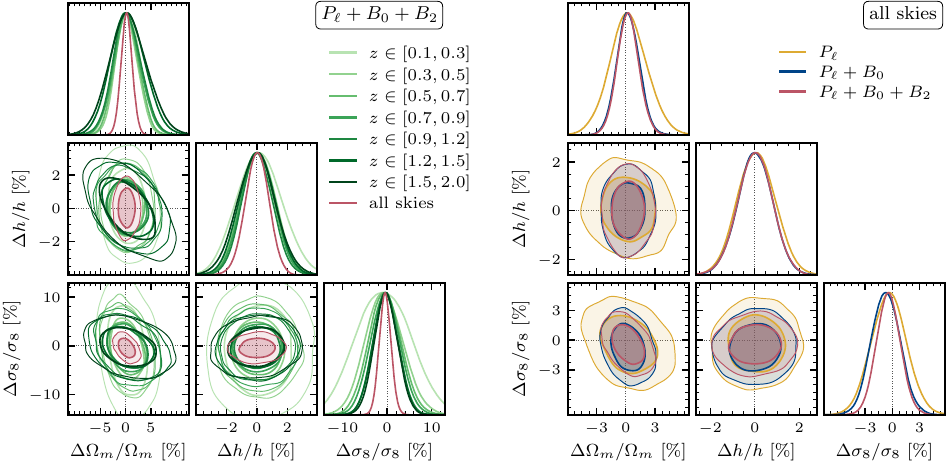}
\caption{\small \textbf{$\Lambda$CDM results on Stage-IV mocks} --- 1D and 2D marginalised posteriors of the cosmological parameters from fits to $P_\ell + B_0 + B_2$ in individual redshift bins and their joint all-sky fit (\textit{left}), and from all-sky fits to various combinations of observables (\textit{right}). 
We use $k_{\rm max} = 0.20 \, \hinvMpc$ throughout. 
}
\label{fig:stage4_lcdm}
\end{figure}

\begin{table}[t!]
\centering
\small
\begin{tabular}{lcccccc}
\hline
 & \multicolumn{3}{c}{$100 \, \sigma(X)/X$} & \multicolumn{3}{c}{$\sigma_P/\sigma_{P+B}$ ($1 - \sigma_{P+B}/\sigma_P$)} \\
\cmidrule(lr){2-4} \cmidrule(lr){5-7}
Data & $\Omega_m$ & $h$ & $\sigma_8$ & $\Omega_m$ & $h$ & $\sigma_8$ \\
\hline
$P_\ell$ & $1.93$ & $0.85$ & $1.92$ & -- & -- & -- \\
$P_\ell + B_0$ & $1.16$ & $0.77$ & $1.58$ & $1.67$ ($40\%$) & $1.10$ ($9\%$) & $1.22$ ($18\%$) \\
$P_\ell + B_0 + B_2$ & $1.11$ & $0.78$ & $1.32$ & $1.74$ ($43\%$) & $1.09$ ($8\%$) & $1.46$ ($31\%$) \\
\hline
\end{tabular}
\caption{\textbf{Stage-IV relative sensitivity on $\Lambda$CDM parameters} --
from multi-sky mock fits at $k_{\rm max} = 0.20\,h\,{\rm Mpc}^{-1}$ for various observable combinations (\textit{left}), and corresponding gains from the addition of the bispectrum compared to the power spectrum alone (\textit{right}).}
\label{tab:stage4_lcdm}
\end{table}

\paragraph{$\Lambda$CDM constraints}
Results from $\Lambda$CDM fits to our Stage-IV mocks are shown in fig.~\ref{fig:stage4_lcdm} and tab.~\ref{tab:stage4_lcdm}. 
Individual tracers per redshift bins provide relatively weak constraints  compared to the joint all-sky fit, as their main parameter degeneracy directions across redshifts get broken when combined. 
Moreover, low-$z$ tracers are more sensitive to $\Omega_m$, while high-$z$ tracers better constrain $\sigma_8$. 
Compared to the power spectrum alone, the addition of the bispectrum in the all-sky fit improves the precision by $\sim {1.1-1.7}$ depending on the parameter. 
Most of the improvement on $\Omega_m$ is brought by the bispectrum monopole ($40\%$), with a modest addition by the quadrupole. 
The uncertainty on $\sigma_8$ is reduced by $18\%$ when including $B_0$ and $31\%$ when further including $B_2$. 
The uncertainty reduction on $h$, of about $10\%$, is limited as $\omega_{\rm b}$ is varied within a BBN prior. 
Fixing $\omega_{\rm b}$, the reduction becomes $\sim 37\%$, in line with the results found on the PT challenge simulations. 
The expected sensitivity on $\Omega_m$, $h$, and $\sigma_8$ from late Stage-IV combined power spectra and bispectra is $1.1\%$, $0.8\%$, and $1.3\%$, respectively. 

As illustrated in fig.~\ref{fig:snr}, the addition of the bispectrum increases the total SNR by $\sim 30\%$, corresponding to an effective increase in
survey volume of $\sim 70\%$. 
It is remarkable that the improvement in cosmological constraining power is even more pronounced. 
The figure of merit (FoM) for $(\Omega_m,h,\sigma_8)$, defined as the inverse square root of the determinant of the posterior covariance of the three cosmological parameters, increases by a factor of $2.2$ upon including $B_0$, and further to $2.9$ upon including $B_2$. 
Assuming that the Fisher information scales with the data volume, this is equivalent to roughly doubling the survey volume.\footnote{
We remind the following scaling with the survey volume $V$, 
\begin{equation}
{\rm SNR} \propto V^{1/2} \ , \quad \mathcal{F} \propto V \ , \quad {\rm FoM}_p = \sqrt{\det \mathcal{F}} \propto V^{p/2} \ , 
\end{equation}
where $p$ is the number of parameters for which the FoM is computed. 
} 

\begin{figure}[t!]
\centering
\includegraphics[width=\textwidth]{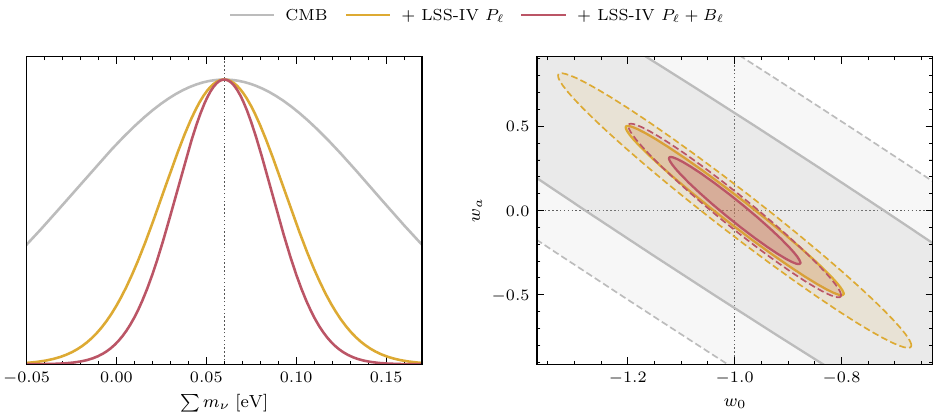}
\caption{\small \textbf{Stage-IV sensitivity to the neutrino mass and dark-energy equation of state} --- Fisher forecasts of the 1D marginalised posterior of $\Sigma m_\nu$ (\textit{left}) and of 2D posterior of $(w_0, w_a)$ (\textit{right}) from CMB (\textit{Planck} + Simons Observatory) alone, and combined with the Stage-IV $P_\ell$ or $P_\ell + B_0 + B_2$ at $k_{\rm max} = 0.20 \, \hinvMpc$.}
\label{fig:stage4_ext}
\end{figure}

\begin{table}[t!]
\centering
\small
\begin{tabular}{lcccccccc}
\hline
 & \multicolumn{4}{c}{$1\sigma$ errors} & \multicolumn{4}{c}{gain from the bispectrum} \\
\cmidrule(lr){2-5} \cmidrule(lr){6-9}
Data & $\sigma(\Sigma m_\nu)\,[{\rm eV}]$ & $\sigma(w_0)$ & $\sigma(w_a)$ & FoM$_{w_0 w_a}$ & $\Sigma m_\nu$ & $w_0$ & $w_a$ & FoM$_{w_0 w_a}$ \\
\hline
CMB & $0.083$ & $0.992$ & $2.06$ & $3$ & -- & -- & -- & -- \\
CMB $+P_\ell$ & $0.034$ & $0.135$ & $0.33$ & $116$ & -- & -- & -- & -- \\
CMB $+P_\ell + B_0 + B_2$ & $0.026$ & $0.081$ & $0.21$ & $259$ & $1.28$ & $1.66$ & $1.58$ & $2.24$ \\
\hline
\end{tabular}
\caption{\textbf{Stage-IV sensitivity to the neutrino mass and dark-energy equation of state} -- Fisher forecasts of the $1\sigma$ errors on $\Sigma m_\nu$ (in $\Lambda$CDM$+\Sigma m_\nu$) and on $(w_0, w_a)$ (in $w_0w_a$CDM), with the figure of merit ${\rm FoM}_{w_0w_a} = \det[C(w_0,w_a)]^{-1/2}$, from CMB alone and combined with Stage-IV $P_\ell$ or $P_\ell + B_0 + B_2$ (\textit{left}), and corresponding gains from the addition of the bispectrum, $\sigma_P/\sigma_{P+B}$ and ${\rm FoM}_{P+B}/{\rm FoM}_P$ (\textit{right}).}
\label{tab:stage4_ext}
\end{table}

\paragraph{Neutrino mass and dynamical dark energy}
Beyond $\Lambda$CDM, we forecast the sensitivity to the total neutrino mass $\sum m_\nu$ and to the dark-energy equation of state $w(a) = w_0 + w_a (1-a)$. 
We combine the Fisher matrix of the Stage-IV LSS likelihood with that of an upcoming CMB experiment, $\mathcal{F} = \mathcal{F}_{\rm CMB} + \mathcal{F}_{\rm LSS}$, at the same fiducial cosmology, varying $\omega_{\rm b}$, $\omega_{\rm cdm}$, $h$, $\ln(10^{10}A_s)$, $n_s$, and either $\Sigma m_\nu$ or $(w_0, w_a)$, plus the optical depth $\tau$ in $\mathcal{F}_{\rm CMB}$. 
$\mathcal{F}_{\rm LSS}$ is the Fisher matrix of the all-sky Stage-IV likelihood of $P_\ell$ or $P_\ell + B_0 + B_2$ described above, marginalised over all EFT parameters, without the BBN and $n_s$ priors, which the CMB supersedes. 
We checked in $\Lambda$CDM that the marginalised uncertainties are comparable to the ones from an actual sampled posterior. 
$\mathcal{F}_{\rm CMB}$ is estimated with the \textsc{DRAFT} forecasting pipeline~\cite{CMB-S4:2026mge},\footnote{\url{https://github.com/sriniraghunathan/DRAFT}} combining \textit{Planck}~\cite{Planck:2018vyg} with five years of the advanced Simons Observatory (SO) baseline survey~\cite{SimonsObservatory:2018koc,SimonsObservatory:2025wwn}.
We assume a Gaussian covariance for the iteratively delensed $TT$, $TE$, and $EE$ spectra~\cite{Green:2016cjr,Hotinli:2021umk} and the lensing-reconstruction spectrum $C_\ell^{dd}$, conservatively restricted to $\ell \leq 1000$ and reconstructed from temperature and polarisation up to $\ell = 3000$ and $5000$, respectively. 
Over $30 \leq \ell \leq 5000$, we combine \textit{Planck} and SO noise, including foreground residuals, over $f_{\rm sky} = 0.62$, supplemented at lower multipoles by \textit{Planck} $TT$ alone over $f_{\rm sky} = 0.8$.
A Gaussian prior $\sigma(\tau) = 0.007$ accounts for large-scale polarisation.

Results are shown in fig.~\ref{fig:stage4_ext} and tab.~\ref{tab:stage4_ext}. 
Adding the Stage-IV power spectrum to the CMB reduces the error on the neutrino mass by a factor of $2.5$, from $0.083$ to $0.034\,{\rm eV}$, with the bispectrum bringing it down to $0.026\,{\rm eV}$, a further gain of $1.28$, in line with ref.~\cite{Racco:2024lbu}. 
On the dark-energy equation of state, the bispectrum reduces the errors on $w_0$ and $w_a$ by factors of $1.7$ and $1.6$, respectively, to $\sigma(w_0) = 0.081$ and $\sigma(w_a) = 0.21$, and increases the FoM of $(w_0, w_a)$ by a factor of $2.2$. 
For comparison, current CMB + DESI DR2 BAO constraints~\cite{DESI:2025zgx,Elbers:2025vlz} yield $\sigma(\Sigma m_\nu) = 0.053\,{\rm eV}$ on the effective neutrino mass, and $\sigma(w_0) = 0.21$, $\sigma(w_a) = 0.58$. 
With the completion of Stage-IV galaxy-clustering surveys and advanced SO by $\sim 2031$, we thus anticipate a factor $\sim 2-3$ improvement in sensitivity to the neutrino mass and the dark-energy equation of state. 
Further gains are expected from the inclusion of post-reconstruction BAO measurements, cross-correlations with CMB lensing, cosmic shear, and other photometric observables, even before accounting for potential additional information that advances in theoretical modelling and data infrastructure could unlock at smaller scales and through new observables in LSS.

\section{Conclusions}\label{sec:conclusions}
{It appears to us that the Large-Scale Structure of the Universe will continue to provide leading cosmological information through the next generation of planned surveys (and beyond), with advances in both observations and theoretical modelling continuously being made. }   Flagship observational programmes such as DESI and \textit{Euclid} are mapping galaxies over increasingly large portions of the sky. 
At the same time, the EFTofLSS now provides a mature framework for systematically improving predictions for galaxy clustering in redshift space. 
And yet, so far, the three-dimensional distribution of dozens of millions of galaxies has been exploited essentially through a highly compressed representation consisting of a few dozen bins of the power spectrum. 
Despite such data abundance, we appear \emph{cautious} in moving beyond the power spectrum, perhaps reflecting the delicate balance we strike between precision, accuracy, and practicality. 
This work takes a step in this direction by making end-to-end modelling of the galaxy bispectrum at one-loop precision computationally accessible for cosmological inference, without sacrificing accuracy. 
The end product, implemented as an extension to the \PyBird~code, is made publicly available~\href{https://github.com/pierrexyz/pybird}{\faGithub}.
On this, we conclude with a summary of the main features around the bispectrum of \PyBird. \\

\textit{Practicality }
One prediction for the bispectrum multipoles over all $805$ triangles in the range $0.01 < k / (\hinvMpc) < 0.20$ accessible at one loop including all necessary modelling ingredients to meet the observational data (sec.~\ref{sec:implementation}) takes $\sim 0.05$ second on a modern laptop at warm calls under \texttt{JAX}~\href{https://github.com/pierrexyz/pybird/blob/master/demo/timing.ipynb}{\faGithub}.
With surrogates approximating the cosmological dependence of the predictions that can be constructed at low cost during instantiation of the target inference, one likelihood and its gradient takes $\sim \mathcal{O}(1)$ ms, scaling effortlessly with batches of vectorised input cosmologies on GPU (sec.~\ref{sec:performance}). 
With Fisher-preconditioned vectorised gradient-based sampling via the NUTS algorithm, a realistic Stage-IV survey setup with $5+21$ (cosmological + nuisance) parameters is achieved end-to-end in about $1.5$ hours on a modern laptop, including the surrogate build, JIT compilation, and sampler warm up~\href{https://github.com/pierrexyz/pybird/blob/master/inference/stage4.ipynb}{\faGithub}.  \\

\textit{Accuracy}
The implementation of the operations on the bispectrum, including loop integral evaluation, IR-resummation, Alcock-Paczy\'nski distortions, and survey mask convolution, are designed and tuned to meet Stage-IV accuracy, as summarised in fig.~\ref{fig:accuracy_master}. 
One important lesson is that, even though we focus on predicting the monopole and the quadrupoles that enclose most of the SNR of the full bispectrum, the entire line-of-sight angular dependence needs to be accounted for at tree level, while the $\ell \leq 2$ truncation is enough to evaluate the loop corrections to a relatively good precision. 
Indeed, many operations (\eg~IR-resummation, AP effects, and window convolution) act naturally in angular space, mixing information between multipoles. 
As such, even when only the monopole is analysed, \PyBird~computes internally the  three quadrupoles for an accurate account of these effects. 

Against the PT challenge simulations of total volume $V = 566 \, h^{-3}{\rm Gpc}^3$, we find that we can fit the combination of the power spectrum and bispectrum multipoles up to $k_{\rm max} \simeq 0.20\, \hinvMpc$ with parameter recovery and goodness of fit remaining consistent with expectations at the $2\sigma$ level (sec.~\ref{sec:simulations}). 
We would like to stress that an important aspect of the modelling concerns the covariance for this joint analysis, for which we use the non-Gaussian analytical covariance matrices put forward in ref.~\cite{cov:toappear}. 
As found here and discussed in length in ref.~\cite{cov:toappear}, using a Gaussian approximation for the one-loop bispectrum and its joint fit with the power spectrum leads to significant bias in the parameter recovery, at more than $5\sigma$ on the PT challenge simulations. 
This highlights the importance of consistently modelling both the expectation value and the covariance of the observables when assessing the perturbative reach of the EFTofLSS. \\

\textit{Precision}
Last but not least, the bispectrum improves constraints on cosmological parameters substantially. 
At face value, a late Stage-IV galaxy-clustering survey of $20\,000\,{\deg}^2$ sky with $P_\ell+B_\ell$ delivers approximately the same constraining power on $\Lambda$CDM parameters as a full-sky survey with $P_\ell$ alone given otherwise identical specifications (sec.~\ref{sec:stageIV}). 
In combination with CMB data from \textit{Planck} and future Simons Observatory, we forecast gains from the addition of the bispectrum to the Stage-IV power spectrum of about $1.3$ on the neutrino mass and $2.2$ on the FoM of the dark-energy equation of state $(w_0, w_a)$. 
By $\sim 2031$, we anticipate, \emph{with current modelling techniques}, sensitivities of $\sigma(\sum m_\nu) = 0.026\,{\rm eV}$, and $\sigma(w_0) = 0.08$, $\sigma(w_a) = 0.21$ from our baseline combination of CMB and galaxy-clustering data. 
Considerable room for improvement remains by exploiting complementary probes such as cosmic shear, CMB lensing cross-correlations, and other photometric observables, while extending the reach of LSS analyses to smaller scales and new observables. \\

We hope that, by making accurate end-to-end modelling of the galaxy bispectrum computationally accessible, \PyBird~will bring us one step closer to fully exploiting the cosmological information encoded in the large-scale distribution of galaxies. 
The gains from including the bispectrum found in this work suggest that substantial cosmological information remains untapped beyond the power spectrum. 
Beyond $\Lambda$CDM, the range of models implemented in \PyBird~opens up promising opportunities to exploit the sensitivity of the bispectrum to both primordial correlations and nonlinear gravitational evolution to probe the physics of inflation, dark matter, neutrinos, dark energy and gravity on cosmological scales~\cite{DAmico:2022gki,Bottaro:2023wkd,Clini:2026kdj,Racco:2024lbu,Lu:2025gki,Biselli:2026yte}.
This motivates both extending EFTofLSS computations to higher loop orders and higher-order $N$-point functions, and developing the corresponding galaxy-survey analysis infrastructure, from efficient higher-order estimators to the control of observational systematics. 
An immediate question is how much of the information captured by the bispectrum is already recovered by the post-reconstruction power spectrum, which a joint analysis accounting for their cross-covariance would help quantify. 
Further validation against simulations would also help establish the range of validity of our predictions across redshifts and tracer populations. 
Finally, investigating to what extent the EFT parameters can be constrained by perturbative arguments~\cite{DAmico:2022gki,Braganca:2023pcp,DAmico:2025zui} or informed by UV physics~\cite{Zhang:2024thl,Ivanov:2024hgq,DESI:2025wzd} could yield further improvements in cosmological precision.

\section*{Acknowledgements}
We thank Marco Bonici, Arnaud de Mattia, Julien Lesgourgues, Kevin Pardede, Alexander Reeves, and Pauline Zarrouk for useful discussions. We are grateful to Takahiro Nishimichi for providing the PT challenge simulations and for clarifying discussions.
Many thanks to Jiaxi Yu for the integration of \textsc{PyBird} with the bispectrum in the \textsc{desilike} pipeline. 
We also thank Alejandro Aviles, Florian Beutler, Jiamin Hou, and Marcos Pellejero about useful conversations on the tripoSH basis. 
ZL acknowledges support from the European Research Council under the Horizon Europe ERC Consolidator Grant “Gravitational Physics from the Universe Large scales Evolution” (Grant No. 101126217 -- GraviPULSE).
PZ acknowledges support from Fondazione Cariplo under the grant No 2023-1205. 
This work made use of ChatGPT and Claude codes.

%
%

\appendix

\section{Bispectrum multipole bases}
\label{app:multipole_bases}

In this appendix we relate the Legendre multipoles used by \PyBird\ to the spherical-harmonic basis of ref.~\cite{Scoccimarro:1999ed} and to the TripoSH basis of ref.~\cite{Sugiyama:2018yzo}.  We work in the global plane-parallel approximation, with line of sight $\hat z$.  The parity-even redshift-space bispectrum is a function of three wave vectors $\kvec_i$ that form a closed triangle, and an even polynomial in the line of sight $\hat z$,~\ie
\be
B(\kvec_1,\kvec_2,\kvec_3;\hat z) \ , \quad \text{with} \quad \kvec_1+\kvec_2+\kvec_3=0 \ . 
\ee
It is often convenient to define the bispectrum as a function of the three triangle sides $k_i$ and two angles with respect to $\hat z$ by
\be \label{eq:genbispform} 
B(k_1,k_2,k_3, \hat k_1 \cdot \hat z, \hat k_2 \cdot \hat z) \equiv B(\kvec_1,\kvec_2, - \kvec_1 - \kvec_2 ; \hat z) \Big|_{\hat k_1 \cdot \hat k_2 \rightarrow (k_3^2 - k_1^2 - k_2^2)/(2 k_1 k_2)}  \ .
\ee
The parity-even bispectrum is invariant under $\kvec_i \rightarrow - \kvec_i$, which implies that it is also invariant under $\hat z \rightarrow - \hat z$.  There is another symmetry implied by the form of \eqn{eq:genbispform}, which is reflection of $\hat z$ across the plane made out of $\hat k_1$ and $\hat k_2$,~\ie~if we write
\be \label{reflectionsym}
\hat z  = \alpha \hat k_1 + \beta \hat k_2 + \gamma \hat k_1 \times \hat k_2 \ , 
\ee
the symmetry is $ \gamma \rightarrow - \gamma$.  This is obvious since $\gamma$ drops out of $ \hat k_1 \cdot \hat  z $ and $  \hat k_2 \cdot \hat z$ . 

The auto-bispectrum (\ie~of all of the same tracer) is also invariant under permutations of $\{ \kvec_1, \kvec_2 , \kvec_3 \}$.  We can express this invariance for the bispectrum written as $B(k_1,k_2,k_3, \hat k_1 \cdot \hat z, \hat k_2 \cdot \hat z)$ in the following way.
For a permutation $\sigma \in S_3$, we obviously have $B(\kvec_1,\kvec_2,\kvec_3;\hat z) = B(\kvec_{\sigma(1)},\kvec_{\sigma(2)},\kvec_{\sigma(3)};\hat z)$.
Then plugging in $\kvec_3 = - \kvec_1 - \kvec_2$ on the left-hand side and $\kvec_{\sigma(3)} = - \kvec_{\sigma(1)} - \kvec_{\sigma(2)}$ on the right-hand side, we have
\be
B(k_1,k_2,k_3, \hat k_1 \cdot \hat z, \hat k_2 \cdot \hat z) = B(k_{\sigma(1)},k_{\sigma(2)},k_{\sigma(3)}, \hat k_{\sigma(1)} \cdot \hat z, \hat k_{\sigma(2)} \cdot \hat z) \ ,
\ee
when the two sides are expressed in terms of the same variables using $\kvec_1 + \kvec_2 + \kvec_3 = 0$.  Doing this for all six permutations gives the following relationships when permuting the side lengths
\begin{align}
\begin{split} \label{inversepermsbisp}
B (k_2 , k_1 , k_3 , \mu_1 , \mu_2) & =  B (k_1 , k_2 , k_3 , \mu_2 , \mu_1) \ ,  \\
B (k_3 , k_2 , k_1 , \mu_1 , \mu_2) & = B \left( k_1 , k_2 , k_3 , \frac{-(k_3 \mu_1 + k_2 \mu_2)}{k_1} , \mu_2 \right) \ ,  \\
B (k_1 , k_3 , k_2 , \mu_1 , \mu_2) & = B \left( k_1 , k_2 , k_3 , \mu_1 , \frac{-(k_1 \mu_1 + k_3 \mu_2)}{k_2} \right) \ , \\
B (k_2 , k_3 , k_1 , \mu_1 , \mu_2) & = B \left( k_1 , k_2 , k_3 ,  \frac{-(k_3 \mu_2 + k_2 \mu_1)}{k_1} , \mu_1 \right) \ , \\
B (k_3 , k_1 , k_2 , \mu_1 , \mu_2) & = B \left( k_1 , k_2 , k_3 , \mu_2 ,  \frac{-(k_1 \mu_2 + k_3 \mu_1)}{k_2} \right)  \ . 
\end{split}
\end{align}

%
%

\subsection{Legendre multipoles}

These are the multipoles primarily used in this work, eq.~\ref{eq:bk_leg}.  We can write them in a more covariant form as
\be \label{eq:app_legendre_def}
B_\ell^{\mu_n} ( k_1 , k_2 , k_3 ) = \frac{2 \ell + 1}{4 \pi} \int d^2 \hat z \, \mathcal{P}_{\ell} ( \hat k_n \cdot \hat z ) B ( \kvec_1 , \kvec_2 , \kvec_3 ; \hat z )  \Big|_{\kvec_1 + \kvec_2 + \kvec_3 = 0} \ ,
\ee
for $n = 1,2,3$.   As we will see in \secref{app:sh_basis} below, these contain all of the information in the parity-even multipoles for $\ell = 0,2$.  This estimator is especially simple because its angular weight refers to only one triangle leg.  For the multipoles evaluated on permuted sides, we can use \eqn{eq:app_legendre_def} to obtain
\be \label{eq:app_legendre_perm}
B_\ell^{\mu_{\sigma(n)}} ( k_1 , k_2 , k_3 ) = B_\ell^{\mu_n} ( k_{\sigma(1)} , k_{\sigma(2)} , k_{\sigma(3)} )  \ ,
\ee
for any $\sigma \in S_3$.  Specifically, this says that the monopole is symmetric in the arguments, whereas the three quadrupoles form a permutation-covariant triplet.  In particular, equal sides imply equality of the corresponding leg multipoles.  Using angular coordinates, the $\ell = 2 $ multipoles are specifically
\begin{align}
\begin{split} \label{bispmultipolesused}
& B_2^{\mu_1}  ( k_1 , k_2 , k_3 ) \equiv  \frac{5}{4 \pi } \int_{-1}^1 d \mu_1 \int_{0}^{2 \pi} d \phi   \,  \mathcal{P}_2 ( \mu_1 ) B ( k_1 , k_2 , k_3, \mu_1 , \mu_2 (x_{12}, \mu_1 , \phi)   )   \ , \\
& B_2^{\mu_2}  ( k_1 , k_2 , k_3 ) \equiv  \frac{5}{4 \pi } \int_{-1}^1 d \mu_1 \int_{0}^{2 \pi} d \phi   \,  \mathcal{P}_2 ( \mu_2 (x_{12}, \mu_1 , \phi)  ) B ( k_1 , k_2 , k_3, \mu_1 , \mu_2 (x_{12},  \mu_1 , \phi)   )   \ , \\
& B_2^{\mu_3} ( k_1 , k_2 , k_3 ) \equiv  \frac{5}{4 \pi } \int_{-1}^1 d \mu_1 \int_{0}^{2 \pi} d \phi   \,  \mathcal{P}_2 ( \mu_3 ( x_{12}, \mu_1 , \phi)  ) B ( k_1 , k_2 , k_3, \mu_1 , \mu_2  ( x_{12}, \mu_1 , \phi)  )   \ ,
\end{split}
\end{align}
where
\begin{align}
\begin{split} \label{musdef}
\mu_2 (x, \mu_1,  \phi ) & = x \mu_1  + \sqrt{1 -\mu_1^2} \sqrt{1-x^2} \sin \phi  \ , \quad x_{12} \equiv \frac{k_3^2 - k_1^2 - k_2^2}{2 k_1 k_2} \ ,   \\
\mu_3 (x,  \mu_1 , \phi ) & = - k_3^{-1} ( k_1 \mu_1 + k_2 \mu_2 ( x, \mu_1 , \phi) ) \ . 
\end{split}
\end{align}
{We note that if only considering the bispectrum monopole,  $c_2^{(222)}$  and  $c_5^{(222)}$ become degenerate, so we redefine $c_2^{(222)} \rightarrow c_2^{(222)}  - c_5^{(222)} /6$.  {When considering} in addition the bispectrum quadrupole at one loop, this degeneracy breaks. }

\subsection{Relation to the spherical-harmonic basis}\label{app:sh_basis}
One way to write the vector $\hat k_1$, $\hat k_2$, and $\hat z$ such that $\hat k_1 \cdot \hat z = \mu_1$, $\hat k_2 \cdot \hat z = \mu_2$ and $\hat k_1 \cdot \hat k_2 = x_{12}$ as in \eqn{musdef} is
\begin{align}
\begin{split} \label{primecoords}
\hat k_1  = ( 0 , 0 , 1) \ ,  \quad  \hat k_2 = ( \sin \theta_{12} , 0 , \cos \theta_{12} ) \andd \hat z  = ( \sin \theta \sin \phi , \sin \theta \cos \phi , \cos \theta )  \ ,
\end{split}
\end{align}
where $\cos \theta_{12} \equiv x_{12}$, and $\cos \theta \equiv \mu_1$.  For simplicity, we will sometimes write
\begin{align}
\begin{split} \label{primecoords2}
\hat k_1  = ( 0 , 0 , 1) \ ,  \quad  \hat k_2 = ( s , 0 , x_{12} ) \andd \hat k_3  = ( -b , 0 , -a ) \ ,
\end{split}
\end{align}
where
\begin{equation}
s\equiv\sqrt{1-x_{12}^2} \ , \qquad
a\equiv\frac{k_1+k_2x_{12}}{k_3},
\qquad
b\equiv\frac{k_2s}{k_3},
\qquad a^2+b^2=1 \ . 
\label{eq:app_ab}
\end{equation}

In these coordinates, we can expand in spherical harmonics \cite{Scoccimarro:1999ed}
\be \label{bisphsphhar}
 B ( k_1 , k_2 , k_3 , \mu_1 ( \theta ) , \mu_2 (x_{12}, \theta,  \phi) ) =  \sum_{\ell}\sqrt{\frac{4 \pi }{2 \ell + 1}} \sum_{m = - \ell}^\ell B_{(\ell , m )} ( k_1  , k_2 , k_3 ) Y_{\ell}^m ( \theta , \phi )   \ . 
\ee
where we use the spherical harmonics defined by 
\be \label{sphericalharmdef}
Y_{\ell}^m ( \theta , \phi ) \equiv \sqrt{\frac{2 \ell + 1}{4 \pi} \frac{(\ell - m)!}{(\ell + m)!} } P^m_\ell ( \cos \theta ) e^{i m \phi} 
\ee
where $P_\ell^m$ are the associated Legendre polynomials, and $P_\ell^0 = \mathcal{P}_\ell$ are the Legendre polynomials. The multipole components are then given by
\be \label{blmcomps}
B_{(\ell , m)} ( k_1 , k_2 , k_3) = \sqrt{\frac{2 \ell + 1}{4 \pi}} \int^1_{-1} d ( \cos \theta) \int_0^{2 \pi} d \phi Y_{\ell }^m ( \theta , \phi)^*  B ( k_1 , k_2 , k_3 , \mu_1 ( \theta ) , \mu_2 (x_{12}, \theta,  \phi) )  \ . 
\ee
We can now see what the symmetries of the bispectrum mean in the spherical-harmonic basis.  In our coordinates, the reflection transformation mentioned at \eqn{reflectionsym} is given by $\phi \rightarrow \pi  - \phi$, which implies
\be \label{reflid}
 B_{(\ell , m )} ( k_1  , k_2 , k_3 ) =  B_{(\ell , -m )} ( k_1  , k_2 , k_3 ) \ . 
\ee
Then, imposing the parity symmetry in the form $\hat z \rightarrow - \hat z$, or $ \theta \rightarrow \pi - \theta$ and $\phi \rightarrow \phi + \pi$, we also have
 \be
  B_{(\ell , m )} ( k_1  , k_2 , k_3 ) = (-1)^\ell  B_{(\ell , m )} ( k_1  , k_2 , k_3 )
 \ee
 which is trivial if $\ell$ is even, but which can only be solved by $B_{(\ell , m )} = 0$ for $\ell$ odd.  Thus we see that we only have even $\ell$.  Since the parity-even bispectrum is real, we also have
 \be
B_{(\ell , - m )} ( k_1  , k_2 , k_3 ) = (-1)^{-m}  B_{(\ell ,  m )} ( k_1  , k_2 , k_3 )^* \ . 
\ee
Using the relations above, this means that
\be
\re B_{(\ell , m)} = \frac{1}{2} \left( B_{(\ell , m)} + B^{*}_{(\ell , m)}  \right) = \frac{1+(-1)^m}{2} B_{(\ell , m)} \ , 
\ee
and
\be
\im B_{(\ell , m)} = \frac{1}{2 i} \left( B_{(\ell , m)} - B^{*}_{(\ell , m)} \right) = \frac{1- (-1)^m}{2 i} B_{(\ell , m)}  \ ,
\ee
which implies that $B_{(\ell , m)} $ is purely real for $m$ even, and is purely imaginary for $m$ odd.  Notice that this gives us $\ell +1$ real degrees of freedom given our symmetries.  

Another convenient way that one could write \eqn{bisphsphhar} is in the vector notation
 \be \label{eq:app_sph_expansion}
 B ( k_1 , k_2 , k_3  , \hat k_1 \cdot \hat z , \hat k_2 \cdot \hat z ) =  \sum_{\ell}\sqrt{\frac{4 \pi }{2 \ell + 1}} \sum_{m = - \ell}^\ell \widetilde B_{(\ell , m )} ( k_1  , k_2 , k_3 ) Y_{\ell}^m ( \hat z )   \ . 
\ee
Typically, we have (this is what \cite{Sugiyama:2018yzo} explicitly uses, which we will compare to soon), 
\be
Y_\ell^m ( \hat n ) \equiv Y_\ell^m ( \theta , \phi ) \quad \text{for} \quad \hat n = (\sin \theta \cos \phi ,  \sin \theta \sin \phi , \cos \theta ) \ ,
\ee
but since from \eqn{primecoords} our $\hat z = \hat n |_{\phi \rightarrow \pi/2 - \phi}$, we have
\be
Y_\ell^m (\hat z ) = Y_\ell^m ( \theta , \pi/ 2 - \phi ) \ , 
\ee
which ultimately means that
\be
\tilde B_{(\ell , m)} = B_{(\ell , - m)} e^{i m \pi / 2} = B_{(\ell ,  m)} e^{i m \pi / 2}   \ .
\ee
Explicitly, we have
\be \label{blmcompstilde}
\tilde B_{(\ell , m)} ( k_1 , k_2 , k_3) = \sqrt{\frac{2 \ell + 1}{4 \pi}} \int^1_{-1} d ( \cos \theta) \int_0^{2 \pi} d \phi Y_{\ell }^m ( \theta , \pi/2 - \phi)^*  B ( k_1 , k_2 , k_3 , \mu_1 ( \theta ) , \mu_2 (x_{12}, \theta,  \phi) )  \ .
\ee
For the $\tilde B_{(\ell , m)}$ coefficients, the symmetry relations derived above for the $B_{(\ell , m)} $  imply
\begin{align}
\begin{split} \label{eq:app_tilde_symmetries}
\widetilde B_{(\ell , - m)}  = (-1)^{-m} \tilde B_{(\ell , m)} \ , \quad 
\widetilde B_{(\ell , m ) }  = (-1)^\ell  \tilde B_{(\ell , m)} \andd
\widetilde B_{(\ell , m ) }^*  = \tilde B_{(\ell , m ) }  \ , 
\end{split}
\end{align}
so that the $\widetilde B_{(\ell , m ) }$ are real and only have even $\ell$.

Now we can relate the spherical-harmonic functions $\tilde B_{(\ell , m ) }$ to the Legendre functions $B^{\mu_n}_\ell$.  Using the addition theorem
\be \label{legadd}
\mathcal{P}_\ell ( \hat k_n \cdot \hat z ) = \frac{4\pi}{2 \ell  + 1} \sum_{m=-\ell}^\ell Y_\ell^m ( \hat k_n ) Y_\ell^m ( \hat z )^*
\ee
in \eqn{eq:app_legendre_def} and matching to \eqn{eq:app_sph_expansion}, we find
\be
B_\ell^{\mu_n} = \sum_{m = -\ell}^\ell \sqrt{\frac{4\pi}{2 \ell+1}} Y_\ell^m ( \hat k_n) \widetilde B_{(\ell , m)} \ . 
\ee
In the coordinate system \eqn{primecoords2}, we have
\be
Y_\ell^m(\hat k_1) = Y_\ell^m(0,0) \ , \quad
Y_\ell^m(\hat k_2) = Y_\ell^m(\arccos x_{12},0) \andd
Y_\ell^m(\hat k_3) = (-1)^\ell Y_\ell^m(\arccos a,0) \ ,
\ee
where in the last equality we used the parity property of the
spherical harmonics.  Thus, defining $u_1 = 1$, $u_2 = x_{12}$,
and $u_3 = a$, and using \eqn{eq:app_tilde_symmetries}, we have
for even $\ell$
\be
B_\ell^{\mu_n} =
\mathcal{P}_\ell(u_n) \widetilde B_{(\ell,0)}
+ 2 \sum_{m=1}^\ell
\sqrt{\frac{(\ell-m)!}{(\ell+m)!}}
P_\ell^m(u_n) \widetilde B_{(\ell,m)} \ .
\ee
which ultimately gives
\begin{equation}
\begin{pmatrix}
B^{\mu_1}_{2}\\
B^{\mu_2}_{2}\\
B^{\mu_3}_{2}
\end{pmatrix}
=
\underbrace{\begin{pmatrix}
1 & 0 & 0\\
{\cal P}_2(x_{12}) & -\sqrt{6}\,x_{12} s & \sqrt{\frac32}\,s^2\\
{\cal P}_2(a) & -\sqrt{6}\,ab & \sqrt{\frac32}\,b^2
\end{pmatrix}}_{\displaystyle S(k_1,k_2,k_3)}
\begin{pmatrix}
\widetilde B_{(2,0)}\\
\widetilde B_{(2,1)}\\
\widetilde B_{(2,2)}
\end{pmatrix} \ . 
\label{eq:app_legendre_sph_matrix}
\end{equation}
This form makes all phase conventions explicit and keeps every quantity real.  To give the inverse compactly, let
\begin{equation}
d_2\equiv B^{\mu_2}_{2}-{\cal P}_2(x_{12})B^{\mu_1}_{2},
\qquad
d_3\equiv B^{\mu_3}_{2}-{\cal P}_2(a)B^{\mu_1}_{2},
\qquad
\Delta\equiv3sb(sa-x_{12}b)=\frac{3k_1k_2s^3}{k_3^2} \ . 
\label{eq:app_inverse_aux}
\end{equation}
Then
\begin{align}
\widetilde B_{(2,0)}=B^{\mu_1}_{2} \ , \quad 
\widetilde B_{(2,1)}=\sqrt{\frac32}\,
\frac{b^2d_2-s^2d_3}{\Delta} \ , \quad 
\widetilde B_{(2,2)}=\sqrt{6}\,
\frac{ab\,d_2-x_{12} s\,d_3}{\Delta} \ . 
\label{eq:app_sph_legendre_inverse}
\end{align}
The apparent singularity at $s=0$ is geometrical: a collinear triangle has no azimuthal orientation about $\hat k_1$.  In that limit the three leg projections coincide and the $m>0$ coefficients vanish, so these coefficients should be obtained by their continuous limit rather than by directly inverting the matrix.  The determinant is non-zero for every non-degenerate triangle. 
Notice also that the three leg projections in \eqn{eq:app_legendre_def} suffice to recover the $\ell=2$ sector, but not a general sector with $\ell>2$, which contains $\ell+1>3$ independent real coefficients for $\ell$ even.

This now allows us to find how the spherical harmonic multipoles change under permuting $\{k_1 , k_2 , k_3\}$.  Using \eqn{eq:app_legendre_sph_matrix}, and writing the inverse $\sum_n S^{-1}_{m,n} S_{n,m'} = \delta_{m,m'}$, we can write
\begin{align}
\begin{split}
\tilde B_{(2,m)} ( k_1 , k_2 , k_3 ) & = \sum_{n=1}^3 S^{-1}_{m,n} ( k_1 , k_2 , k_3) B^{\mu_n}_2 ( k_1 , k_2 , k_3 ) 
\end{split}
\end{align}
and thus 
\begin{align} \label{eq:app_sph_perm}
\tilde B_{(2,m)} ( k_{\sigma(1)} , k_{\sigma(2)} , k_{\sigma(3)} ) & = \sum_{n=1}^3 S^{-1}_{m,n} ( k_{\sigma(1) } , k_{\sigma(2)} , k_{\sigma(3)}) B^{\mu_n}_2 ( k_{\sigma(1) } , k_{\sigma(2)} , k_{\sigma(3)})  \\
& = \sum_{n=1}^3 S^{-1}_{m,n} ( k_{\sigma(1) } , k_{\sigma(2)} , k_{\sigma(3)}) B^{\mu_{\sigma(n)}}_2 (k_1 , k_2 , k_3) \nonumber \\
& = \sum_{n=1}^3 \sum_{m'=0}^2 S^{-1}_{m,n} ( k_{\sigma(1) } , k_{\sigma(2)} , k_{\sigma(3)})   S_{\sigma(n) , m'} ( k_1 , k_2 , k_3) \widetilde B_{(2,m')} ( k_1 , k_2 , k_3)\nonumber
\end{align}
Thus permutations that are trivial relabelings in the Legendre basis become shape-dependent mixtures of the spherical-harmonic coefficients.

%
%
\subsection{Relation to the TripoSH basis} \label{triposhapp}

The TripoSH basis couples the angular momenta carried by the two independent triangle legs and the line of sight into a rotational scalar.  With the normalisation of ref.~\cite{Sugiyama:2018yzo}, the full redshift-space bispectrum is
\begin{equation}
B(\kvec_1 , \kvec_2 , \hat z) 
=\sum_{\ell_1\ell_2L}B_{\ell_1\ell_2L}(k_1,k_2)
{\cal S}_{\ell_1\ell_2L}(\hat k_1,\hat k_2,\hat z) \ , 
\label{eq:app_triposh_expansion}
\end{equation}
where
\begin{align}
{\cal S}_{\ell_1\ell_2L}
&\equiv
\frac{1}{H_{\ell_1\ell_2L}}
\sqrt{\frac{(4\pi)^3}{N_{\ell_1\ell_2L}}}
\sum_{m_1m_2M}
\begin{pmatrix}
\ell_1&\ell_2&L\\
m_1&m_2&M
\end{pmatrix}
Y_{\ell_1}^{m_1}(\hat k_1)
Y_{\ell_2}^{m_2}(\hat k_2)
Y_L^M(\hat z),\nonumber\\
H_{\ell_1\ell_2L}
&\equiv
\begin{pmatrix}
\ell_1&\ell_2&L\\
0&0&0
\end{pmatrix},
\qquad
N_{\ell_1\ell_2 L}
\equiv(2\ell_1+1)(2\ell_2+1) (2L+1) \ . 
\label{eq:app_triposh_basis}
\end{align}
The Wigner symbol enforces $|\ell_1-\ell_2|\leq L\leq\ell_1+\ell_2$, while parity requires $\ell_1+\ell_2+L$ to be even.  A useful property of this basis is that ${\cal S}_{\ell_1\ell_2L}(\hat k_1,\hat k_2,\hat z) = {\cal S}_{\ell_1\ell_2L}(R \hat k_1,R \hat k_2, R\hat z) $ is explicitly rotation invariant, which can be seen directly from the identity
\be
{\cal S}_{\ell_1\ell_2L}(\hat k_1,\hat k_2,\hat z) = \frac{1}{H_{\ell_1 \ell_2 L}^2}\int \frac{d^2 \hat n}{4 \pi} \mathcal{P}_{\ell_1} ( \hat k_1 \cdot \hat n) \mathcal{P}_{\ell_2} ( \hat k_2 \cdot \hat n) \mathcal{P}_{L} ( \hat z \cdot \hat n) \ , 
\ee
which can be explicitly verified using the addition formula \eqn{legadd} and the definition of the Gaunt integral.  The coefficients are coordinate independent and obey the exchange symmetry
\begin{equation}
B_{\ell_1\ell_2L}(k_1,k_2)
=B_{\ell_2\ell_1L}(k_2,k_1) \ . 
\label{eq:app_triposh_exchange}
\end{equation}

To make contact with the Scoccimarro decomposition, start by writing it in arbitrary coordinates
 \be \label{eq:app_sph_expansion2}
 B ( \kvec_1 , \kvec_2 , \hat z ) \equiv B(\kvec_1 , \kvec_2 , -\kvec_1 -\kvec_2 , \hat z )  =  \sum_{\ell}\sqrt{\frac{4 \pi }{2 \ell + 1}} \sum_{m = - \ell}^\ell \widetilde B_{(\ell , m )} ( \kvec_1 , \kvec_2 ) Y_{\ell}^m ( \hat z )   \ ,
\ee
such that the explicit coefficients in \eqn{eq:app_sph_expansion} are given by 
\be
\widetilde B_{(\ell , m)} ( k_1 , k_2 , k_3) \equiv  \widetilde B_{(\ell , m )} ( \kvec_1 , \kvec_2 ) |_{\kvec_1 = k_1 (0,0,1) , \kvec_2 = k_2(s , 0, x_{12} )}
\ee
where we used the coordinate system \eqn{primecoords2} on the right-hand side.  Then, equating coefficients of $Y_L^M(\hat z)$ in eqs.~\eqref{eq:app_sph_expansion2} and \eqref{eq:app_triposh_expansion}, we find immediately the spherical-harmonic multipoles in terms of the Sugiyama multipoles
\begin{align}
\begin{split} \label{sugtoblm}
\tilde B_{(L,M)} (\kvec_1 , \kvec_2)  & = \sum_{\ell_1 , \ell_2} B_{\ell_1 \ell_2 L} ( k_1 , k_2)  \frac{1}{H_{\ell_1 \ell_2 L} } \sqrt{\frac{(4 \pi)^2}{(2 \ell_1 + 1)(2 \ell_2 + 1) }} \\
& \qquad \times \sum_{m_1 , m_2}  \begin{pmatrix} \ell_1 & \ell_2 & L \\ m_1 & m_2 & M  \end{pmatrix} Y_{\ell_1}^{m_1} ( \hat k_1) Y_{\ell_2}^{m_2} ( \hat k_2 )   \ , 
\end{split}
\end{align}
and using orthogonality of the spherical harmonics, we find the inverse relationship
\begin{align}
\begin{split} \label{blmtosugi}
B_{\ell_1 \ell_2 L} (k_1 , k_2 ) & = H_{\ell_1 \ell_2 L} \sqrt{\frac{N_{\ell_1 \ell_2 }}{(4 \pi)^2}} \sum_{m_1 , m_2 , M} \begin{pmatrix} \ell_1 & \ell_2 & L \\ m_1 & m_2 & M  \end{pmatrix}  \\
& \hspace{.5in} \times \int d^2 \hat k_1\, d^2 \hat k_2  \, Y_{\ell_1}^{m_1} ( \hat k_1 )^* \, Y_{\ell_2}^{m_2} ( \hat k_2 )^*  \, \widetilde B_{(L,M)} ( \kvec_1 , \kvec_2 ) \\
& =  \frac{H_{\ell_1 \ell_2 L}^2 N_{\ell_1 \ell_2 L}}{(4\pi)^3}
\int d^2\hat k_1 \, d^2\hat k_2 \, d^2\hat z \,
{\cal S}_{\ell_1 \ell_2 L}(\hat k_1,\hat k_2,\hat z)^*
B(\kvec_1,\kvec_2,\hat z)  \ . 
\end{split}
\end{align}

Evaluating these in our coordinates \eqn{primecoords2} gives
\be \label{eq:app_triposh_to_sph}
\tilde B_{(L,M)} (k_1 , k_2, k_3 ) =  \sum_{\ell_1, \ell_2} \frac{B_{\ell_1 \ell_2 L} (k_1 , k_2 )}{H_{\ell_1  \ell_2  L}}  \sqrt{\frac{4\pi}{2 \ell_2 +1}}  \begin{pmatrix} \ell_1 & \ell_2 & L \\ 0 & -M & M  \end{pmatrix}   Y_{\ell_2}^{-M} (\arccos x_{12}, 0 ) \ ,
\ee
and, using rotational invariance of the integrand in the last line of \eqn{blmtosugi} to perform the integral over the overall orientation of the triangle, we have
\begin{align}
B_{\ell_1\ell_2L}(k_1,k_2)
={}&H_{\ell_1\ell_2L}(2\ell_1+1)
\sqrt{4\pi(2\ell_2+1)}
\sum_{M=0}^{L}(2-\delta_{M0})
\begin{pmatrix}
\ell_1&\ell_2&L\\
0&-M&M
\end{pmatrix}
\nonumber\\
&\times\frac12\int_{-1}^{1}dx\,
Y_{\ell_2}^{-M}(\arccos x,0)^{*}\,
\widetilde B_{(L,M)}\!\left(k_1,k_2,k_3(x)\right) \ ,
\label{eq:app_sph_to_triposh}
\end{align}
with
\begin{equation}
k_3(x) \equiv \sqrt{k_1^2+k_2^2+2k_1k_2x} \ . 
\label{eq:app_k3_of_x}
\end{equation}
To write the above equation as a sum over $M\geq 0$, we used that the summand in \eqn{blmtosugi} is symmetric when exchanging $M \rightarrow -M$ (using eq.~\eqref{eq:app_tilde_symmetries} and the even-parity selection rule).    For the quadrupole, substituting eq.~\eqref{eq:app_sph_legendre_inverse} into eq.~\eqref{eq:app_sph_to_triposh} is the direct transformation from the three Legendre multipoles $B_2^{\mu_n}$ to the TripoSH multipoles $B_{\ell_1\ell_2 2}$.  All geometric coefficients in the transformation \eqn{eq:app_sph_legendre_inverse}, including $a$, $b$, and $\Delta$, depend on the integration variable $x$ and must therefore remain inside the integral.  In contrast to the local $3\times3$ conversion between the quadrupole bases in eq.~\eqref{eq:app_legendre_sph_matrix}, the TripoSH transformation is non-local in triangle shape: it trades the dependence on $k_3$, or equivalently $x$, for the discrete indices $(\ell_1,\ell_2)$.  An exact reconstruction of a generic fixed-$x$ spherical-harmonic or Legendre multipole therefore requires the full allowed tower of TripoSH coefficients, as can be seen by the infinite sum over $\ell_1$ and $\ell_2$ in \eqn{eq:app_triposh_to_sph}.

As a normalisation check, the $L=0$ part of eq.~\eqref{eq:app_sph_to_triposh} reduces to
\begin{equation}
B_{\ell\ell0}(k_1,k_2)
=\frac{2\ell+1}{2}\int_{-1}^{1}dx\,
{\cal P}_\ell(x) \widetilde B_{(0,0)}(k_1,k_2,k_3(x)),
\label{eq:app_monopole_triposh}
\end{equation}
with $B_{\ell_1\ell_2 0}=0$ for $\ell_1\neq\ell_2$.  Thus the familiar monopole as a function of triangle shape is simply Legendre transformed in $x$ in the TripoSH representation.  Operationally, the three bases have complementary strengths: the Legendre basis gives simple FFT estimators and permutation-aware interpolation, the spherical-harmonic basis isolates the line-of-sight angular momentum $(L,M)$ and provides a compact real representation for $L=0,2$, while the rotationally invariant TripoSH basis is naturally adapted to angular-momentum selection rules and survey-window convolution.

\paragraph{Implementation details}\label{app:triposh_implementation}
In \PyBird, the TripoSH multipoles are projected from the Legendre templates $B_0$, $B_2^{\mu_n}$ computed on the internal triangle grid of eq.~\eqref{eq:bk_cube_k2axis}.  For each pair $(k_1,k_2)$, the integral over $x$ in eq.~\eqref{eq:app_sph_to_triposh} is evaluated with $128$ Gauss--Legendre nodes. 
At each node, the Legendre multipoles are read from the 3D spline of sec.~\ref{sec:spline} at the sorted triangles $(k_1,k_2,k_3(x))$, relabelled to unsorted triangles using eq.~\eqref{inversepermsbisp}, and rotated to $\widetilde B_{(L,M)}$ by eq.~\eqref{eq:app_sph_legendre_inverse}.
In this rotation, the denominator is regulated as $\Delta/2\to\Delta/2+\epsilon\,{\rm sgn}(\Delta)$ with $\epsilon=10^{-11}$, which keeps it away from zero close to flattened triangles, while at $|x_{12}|=1$ exactly such as at boundaries of the interpolation grid, the exact values $\widetilde B_{(2,1)}=\widetilde B_{(2,2)}=0$ are set instead.
These projections are carried out on the pairs $k_1\leq k_2$ of a grid of the square $[k_{\rm min},k_{\rm max}]^2$ with $45$ nodes per axis for $k_{\rm max} = 0.21 \, \hinvMpc$, mildly clustered towards low $k$, and the other half following from the exchange symmetry~\eqref{eq:app_triposh_exchange}. 
For $\ell_1\neq\ell_2$, this symmetry relates two different multipoles,~\eg~$B_{022}(k_1,k_2)=B_{202}(k_2,k_1)$: filling $B_{022}$ at $k_1>k_2$ thus requires $B_{202}$ at $k_1\leq k_2$, which is therefore projected as well, even when not requested.
A 2D cubic spline over the square then gives the multipoles at the requested pairs: bin quadrature nodes, window inputs or effective pairs (secs.~\ref{sec:window} and~\ref{sec:binning}).  Every step of this chain (3D spline, relabelling, rotation, $x$ quadrature, 2D spline, binning or window) is linear and independent of cosmology and bias, so it is fused at initialisation into a single cached matrix per internal grid (sec.~\ref{sec:speed}), and each template is contracted only once at evaluation.
Tests against simulations of the galaxy bispectrum tripoSH multipoles will be presented elsewhere~\cite{Pellejero:toappear}.

%
%
\section{Detailed EFT expressions}
\label{app:eft_details}

After gathering in app.~\ref{gaussianedssec} the relevant expressions entering the galaxy bispectrum in redshift space first derived in ref.~\cite{DAmico:2022ukl}, we give the leading exact time dependence in the power spectrum and bispectrum in app.~\ref{sec:exact_time} and provide details in app.~\ref{app:hd} on optional higher-derivative corrections implemented in \PyBird. 

We focus on the overdensity of galaxies (or halos or any other tracer) in redshift space, $\delta_{r,g}$, which is defined by 
\be
n_{r,g} ( \xvec , \hat z , a ) = \bar n_g ( a ) \left( 1 + \delta_{r,g} ( \xvec , \hat z , a ) \right) \ , 
\ee
where $n_{r,g}$ is the number density of galaxies, $\bar n_g$ is the average number density of galaxies, $\hat z$ is the line-of-sight, and $a$ is the scale factor. The building blocks of $\delta_{r,g}$, for the bias expansion and redshift-space map, are the dark-matter solutions for $\delta$ and $\pi^i$ (or equivalently $v^i$).  Thus, our starting point is the solution of the dark-matter equations of motion in the presence of the effective stress tensor $\tau^{ij}$.  We decompose the resulting overdensity and momentum-density fields as
\be
\delta_{\rm EFT} \equiv \delta_{0} + \delta_\tau \andd \pi^i_{\rm EFT} \equiv \pi^i_{0} + \pi^i_\tau \ ,
\ee
where the subscript $0$ denotes the solution obtained by setting $\tau^{ij} = 0$,\footnote{This is often referred to as the Standard Perturbation Theory (SPT) solution.} while the subscript $\tau$ collects all contributions involving at least one insertion of the dark-matter stress tensor.  In practice, it is often more convenient to trade the momentum density $\pi^i$ for the velocity $v^i \equiv \pi^i / \rho$ in the equations of motion.  The corresponding EFT solution for the velocity can then be written as
\be \label{vieft}
v^i_{\rm EFT} \equiv \frac{\pi^i_{\rm EFT}}{\bar \rho ( 1 + \delta_{\rm EFT} )} = v^i_{0} + v^i_\tau \ , \quad \text{where} \quad v^i_{0} \equiv \frac{\pi^i_{0}}{\bar \rho ( 1 + \delta_{0}) } \ .
\ee
Throughout, we denote by $[X]_R$ the \emph{renormalised} field $X$, including all relevant counterterms.  For the overdensity and momentum density, all necessary counterterms are generated by the effective stress tensor $\tau^{ij}$ \cite{Carrasco:2012cv}, so that $[\delta]_R = \delta_{\rm EFT}$ and $[\pi^i]_R = \pi^i_{\rm EFT}$.  The velocity, on the other hand, is a contact operator constructed from $\pi^i$ and $\rho$, and thus requires additional counterterms, such that $[v^i]_R = v^i_{\rm EFT} + \mathcal{O}_{v}^i$ \cite{Carrasco:2013mua}.

The renormalised galaxy overdensity $[\delta_g]_R$ is itself a non-local-in-time expansion of local-in-space contractions of $\partial_i \partial_j \Phi$ and $\partial_i v^j$, including higher-derivative terms, stochastic terms, and tadpole subtractions (to ensure $\langle [\delta_g ( \xvec ) ]_R \rangle = 0$).  The map to the renormalised redshift-space overdensity $[\delta_{r,g}]_R$ is given by
\be \label{rsssbiasren}
[\delta_{r,g}]_R = [\delta_g]_R + \frac{1}{\bar \rho_g} \sum_{n=1}^\infty \frac{(-1)^n}{n! (aH)^n} \left( \hat z \cdot \partial \right)^n \hat z^{i_1} \cdots \hat z^{i_n} \left[ \pi_g^{i_1} v^{i_2} \cdots v^{i_n} \right]_R \ .
\ee
where the quantities $[\pi^i_g v^j \cdots]_R$ are the renormalised product operators.  Then, in terms of 
\be
[\rho_g]_R \equiv \bar \rho_g ( 1 + [\delta_g]_R ) \ ,
\ee
we can write the renormalised products in terms of $[\rho_g]_R$, $v^i_{\rm EFT}$ and counterterms $\mathcal{O}$ as, up to fourth order,
\begin{align}
\begin{split} \label{exprenprods}
[\pi^i_g]_R & = [\rho_g]_R v^i_{\rm EFT} + \mathcal{O}^i_{\pi_g} \ , \quad [\pi^i_g v^j]_R = [\rho_g]_R v^i_{\rm EFT} v^j_{\rm EFT} + \left( \mathcal{O}^i_{\pi_g} v^j_{\rm EFT} + \text{1 perm.} \right) + \mathcal{O}^{ij}_{\pi_g v} \ , \\
{}[\pi^i_g v^j v^k]_R & = [\rho_g]_R v^i_{\rm EFT} v^j_{\rm EFT} v^k_{\rm EFT} + \left( \mathcal{O}^i_{\pi_g} v^j_{\rm EFT} v^k_{\rm EFT} + \text{2 perms.} \right) \\
& \quad \quad + \left( \mathcal{O}^{ij}_{\pi_g v} v^k_{\rm EFT} + \text{2 perms.} \right) + \mathcal{O}^{ijk}_{\pi_g v^2} \ , \\
{}[\pi^i_g v^j v^k v^l]_R & = [\rho_g]_R v^i_{\rm EFT} v^j_{\rm EFT} v^k_{\rm EFT} v^l_{\rm EFT} + \left( \mathcal{O}^i_{\pi_g} v^j_{\rm EFT} v^k_{\rm EFT} v^l_{\rm EFT} + \text{3 perms.} \right) \\
& \quad \quad + \left( \mathcal{O}^{ij}_{\pi_g v} v^k_{\rm EFT} v^l_{\rm EFT} + \text{5 perms.} \right) + \left( \mathcal{O}^{ijk}_{\pi_g v^2} v^l_{\rm EFT} + \text{3 perms.} \right) + \mathcal{O}^{ijkl}_{\pi_g v^3} \ .
\end{split}
\end{align}
and so on for higher renormalisations.  This form explicitly preserves Galilean invariance, and is simply a different way to write the expressions given in \cite{Lewandowski:2015ziq, DAmico:2022ukl}.  In this form, the non-locally-contributing counterterms \cite{DAmico:2022ukl} appear only through $v^i_{\rm EFT}$ above, or from plugging $v^i_{\rm EFT}$ into the counterterms $\mathcal{O}$ \cite{Edison:2025bmj}.  Writing this in Fourier space, at all orders, gives \eqn{rssexpform}.  

The solution can be written as 
\be \label{genrsstermsdelta}
[\delta_{r,g}]_R  = \delta_{r,g,0D} + \delta_{r,g,HD} + \delta_{r,g,\langle \delta_g \rangle } + \delta_{r,g,\epsilon}  \ , 
\ee
where $0D$ and $HD$  indicate the zero-derivative and higher-derivative terms respectively, $\langle \delta_g\rangle$ indicates the tadpole subtraction, and $\epsilon$ indicates stochastic and semi-stochastic terms.

In these appendices, we use the following notation 
\be
\int_{\kvec_1 , \dots , \kvec_n} \equiv \int \frac{d^3 k_1 }{(2 \pi)^3} \cdots \frac{d^3 k_n}{(2 \pi)^3 } \ ,  \quad \int_{\kvec_1 , \dots , \kvec_n}^{\kvec} \equiv \int_{\kvec_1 , \dots , \kvec_n} ( 2 \pi)^3 \delta_D ( \kvec - \sum_{i = 1}^n \kvec_i )  \ , 
\ee
where $\delta_D$ is the Dirac delta function, and our Fourier conventions are
\be
f ( \xvec , t ) = \int_{\kvec} f (\kvec ,  t ) \,  e^{i \kvec \cdot \xvec}  \ . 
\ee
For a three-dimensional vector $\kvec$, we write $k \equiv | \kvec |$ for the magnitude, and $\hat k \equiv \kvec / k$ for the unit vector parallel to $\kvec$.  We use Latin letters like $i,j,k,l$ to denote spatial indices, in general we do not distinguish between upper and lower spatial indices, and repeated indices imply summation.  We also use the prime on correlation functions, $\langle \cdot \rangle' $ to denote the correlation function with the factor of $(2\pi)^3$ and Dirac delta function of {translation invariance} stripped off.

%
\subsection{Field expansions, one-loop observables, and bias renormalisation}\label{gaussianedssec}

 We expand the redshift-space overdensity \eqn{genrsstermsdelta} in perturbations (up to fourth order for the one-loop bispectrum), including the relevant counterterms, as 
\begin{align}
\begin{split} \label{initialdeltaexpand}
\delta_{r,g} ( \kvec , \hat z , a  ) & =  \delta^{(1)}_{r,g,0D} ( \kvec , \hat z , a )  + \delta^{(2)}_{r,g,0D} ( \kvec , \hat z , a )  + \delta^{(3)}_{r,g,0D} ( \kvec , \hat z , a )  + \delta^{(4)}_{r,g,0D} ( \kvec , \hat z , a )  \\
& \hspace{.2in} + \delta^{(1)}_{r,g, \langle \delta_g \rangle} ( \kvec , \hat z , a ) + \delta^{(2)}_{r,g, \langle \delta_g \rangle} ( \kvec , \hat z , a )  \\
 & \hspace{.2in} + \delta^{(1)}_{r,g,2D} ( \kvec , \hat z , a ) + \delta^{(2)}_{r,g,2D} ( \kvec , \hat z , a ) + \delta_{r,g,\epsilon}^{(1)} ( \kvec,  \hat z , a ) + \delta_{r,g,\epsilon}^{(2 )} ( \kvec,  \hat z , a ) + \dots \ . 
\end{split}
\end{align}
For renormalising the one-loop bispectrum, we only need the higher-derivative terms up to two derivatives, which we denote by the subscript $2D$.  We will now go into detail about the various terms in this expression.

First, the terms $\delta^{(n)}_{r,g,0D}$ are the standard bias expressions in redshift space.  They come from plugging Eq. (5.19) into Eq. (5.2) of \cite{DAmico:2022ukl}.  We write these in terms of the redshift space kernels $K_n^{r,g}$ as\footnote{In this appendix, we use the subscripts and superscripts $g$ to stress that we are computing for galaxies.  Ref.~\cite{DAmico:2022ukl} used the symbol $h$ for halos, but since the bias expansion is the same for any tracer, the symbols $g$ and $h$ are interchangeable.} 
\begin{align}
\begin{split} \label{biasedkernelsdef}
\delta_{r,g,0D}^{(1)} ( \kvec, \hat z  , a ) & = D(a)  K_1^{r,g} ( \kvec ; \hat z ) \tilde  \delta^{(1)}_{ \kvec }  \ ,  \\
\delta_{r,g,0D}^{(n)} ( \kvec  , \hat z , a  ) & = D(a)^n \int_{\kvec_1 , \dots , \kvec_n}^{\kvec } K_n^{r,g} ( \kvec_1 , \dots , \kvec_n  ;  \hat z ) \tilde \delta^{(1)}_{ \kvec_1 } \cdots \tilde  \delta^{(1)}_{\kvec_n} \ , 
\end{split}
\end{align}
for $n \geq 2$.  Here, $D(a)$ is the growth factor, normalised such that $D(a_{\rm in}) = 1$ at the initial time $a_{\rm in}$, $\tilde \delta^{(1)}_{ \kvec }$ is the dark-matter field at $a_{\rm in}$, such that
\be
\langle \tilde \delta^{(1)}_{ \kvec } \tilde \delta^{(1)}_{ \kvec '} \rangle = (2 \pi)^3 \delta_D ( \kvec + \kvec') P_{11} ( k ) \ ,
\ee
and the time-dependent linear dark matter field is given by 
\be
\delta^{(1)}( \kvec , a ) = D(a) \tilde \delta^{(1)}_{ \kvec } \ .
\ee  
The fact that the time dependence in \eqn{biasedkernelsdef} is a simple scaling with the growth factor, \ie~$\delta_{r,g}^{(n)}  \propto D(a)^n$, is a consequence of the EdS approximation 
\be \label{edscondition}
\om ( a ) \approx \left( \frac{a D'(a)}{D(a)} \right)^2 \ , 
\ee
which is approximately true in our universe \cite{Takahashi:2008yk, Donath:2020abv, Zhang:2021uyp}.  

The biases $b_i$ that appear in Eq. (5.19) of \cite{DAmico:2022ukl} are called the \emph{bare} bias parameters.  They are given this name, in analogy to free parameters in the Lagrangian in QFT, because they are in general renormalised by higher-order loop contributions when computing observables.  In order to be explicit about this procedure in this section, we will denote the bare bias parameters with a bar, $\bar b_i$, and the \emph{renormalised} bias parameters (we give more details on these below) with no bar, $b_i$.  The kernels $K_n^{r,g}$ are functions of the bare biases, so they are derived from Eq. (5.19) of \cite{DAmico:2022ukl} by replacing $b_i \rightarrow \bar b_i$.  The dependence of the kernels on the bare bias parameters $\bar b_i$ is 
\begin{align}
\begin{split} \label{kernelbiasdep}
& K_{1}^{r,g} [ \bar b_1 ] \ , \quad  K_{2}^{r,g} [ \bar b_1 , \bar b_2 , \bar b_5 ] \ , \quad  K_{3}^{r,g} [ \bar b_1 ,\bar  b_2 , \bar b_3, \bar b_5 , \bar b_6, \bar b_8, \bar b_{10}  ]  \andd  K_4^{r,g} [ \bar b_1, \dots ,\bar b_{15}]  \  . 
\end{split}
\end{align}

Next are the terms $\delta^{(1)}_{r,g, \langle \delta_g \rangle}$ and $\delta^{(2)}_{r,g, \langle \delta_g \rangle}$.  These come from the fact that we must have that the galaxy overdensity in position space (\ie~not in redshift space), averages to zero.  The initial bias expansion in Eq. (5.19) of \cite{DAmico:2022ukl} used to define the kernels \eqn{biasedkernelsdef} does not satisfy this, so we add these terms to correct for that.\footnote{Notice that for computing galaxy-density correlation functions in real space one does not need to include these types of terms because they are proportional to a Dirac delta function at zero wavenumber.  However, since the transformation to redshift space is nonlinear, these terms multiply other fields (see \eqn{average2} and \eqn{average3}, for example) and so contribute. \label{footnote1}}  Of course, we could have included this in the definitions of the kernels in \eqn{biasedkernelsdef} (which is how it was done in \cite{DAmico:2022ukl}), but for clarity, we include them separately here.  We can derive these terms as follows.  Take $\delta_g ( \xvec , a )$ to be defined in Eq. (5.19) of \cite{DAmico:2022ukl}.  To the order that we work, we have
\be \label{average1}
\langle \delta_g  ( \xvec , a ) \rangle  \approx  \langle \delta^{(2)}_g ( \xvec , a ) \rangle =   D(a)^2 \int_{\qvec} K_2^{g} ( \qvec , - \qvec ) P_{11} ( q ) =   \frac{ - \bar b_1 + \bar b_2 + \bar b_5 }{2 \pi^2} D(a)^2 \int d q \, q^2 P_{11} ( q ) \ . 
\ee
Thus, in Eq. (5.27) of \cite{DAmico:2022ukl}, we should replace $\delta_g ( \xvec , a ) \rightarrow \delta_g ( \xvec , a ) - \langle \delta_g (\xvec , a ) \rangle  $, and then plug that into Eq. (5.2).  Doing that, and taking the terms up to second order in perturbations proportional to $\langle \delta_g (\xvec , a ) \rangle $, we find in redshift space
\be \label{average2}
\delta^{(1)}_{r,g, \langle \delta_g \rangle} ( \xvec , \hat z , a )  = \langle \delta_g^{(2)} (\xvec , a)\rangle  \frac{\hat z^i \hat z^j \partial_i v_{(1)}^j (\xvec , a )}{aH} \ , 
\ee
and 
\be \label{average3}
\delta^{(2)}_{r,g, \langle \delta_g \rangle} ( \xvec , \hat z , a )  = \langle \delta_g^{(2)} (\xvec , a) \rangle  \frac{\hat z^i \hat z^j \partial_i v_{(2)}^j (\xvec , a )}{aH} - \frac{\langle \delta_g^{(2)} (\xvec , a) \rangle }{2} \frac{\hat z^i \hat z^j \hat z^k \hat z^l \partial_i \partial_j ( v_{(1)}^k ( \xvec , a)  v_{(1)}^l ( \xvec , a)  ) }{(a H)^2} \ . 
\ee
Then, $\delta^{(1)}_{r,g, \langle \delta_g \rangle} ( \kvec , \hat z , a ) $ and $\delta^{(2)}_{r,g, \langle \delta_g \rangle}( \kvec , \hat z , a )$ are given by the Fourier transforms of the above, and can be written as
\begin{align}
\begin{split} \label{averagesubtract}
\delta^{(1)}_{r,g,\langle \delta_g \rangle} ( \kvec , \hat z , a ) & = D(a)^3  K_1^{r,g,\langle \delta_g \rangle} ( \kvec ; \hat z) \deltaone_{\kvec} \ , \\
\delta^{(2)}_{r,g,\langle \delta_g \rangle} ( \kvec , \hat z , a ) & = D(a)^4 \int_{\kvec_1 , \kvec_2}^{\kvec} K_2^{r,g,\langle \delta_g \rangle} ( \kvec_1 , \kvec_2 ; \hat z  ) \deltaone_{\kvec_1} \deltaone_{\kvec_2 }   \ . 
\end{split}
\end{align}
  This will be important for renormalising the bias parameters, which we will discuss soon below.  

Next are the higher-derivative counterterms $\delta^{(1)}_{r,g,2D} $ and $ \delta^{(2)}_{r,g,2D} $ (which are sometimes called response counterterms because they are proportional to the long-wavelength fields), and the stochastic $\delta_{r,g,\epsilon}^{(1)}$ and semi-stochastic terms $\delta_{r,g,\epsilon}^{(2)}$.  These terms arise from renormalising the tracer overdensity and velocity products that appear in the redshift-space expression \eqn{rsssbiasren}.  This amounts to forming the renormalised quantities $[\delta_g]_R$, $[\pi^i_g]_R$, $[\pi^i_g v^j]_R$, etc. in \eqn{exprenprods}, and plugging those quantities into \eqn{rsssbiasren}.  This procedure ensures that all fields retain the correct Galilean transformation properties \cite{Lewandowski:2015ziq}, and the specific construction used for this paper can be found in Sec.~5.3 of \cite{DAmico:2022ukl}.  These terms can be written as
\be
\delta^{(1)}_{r,g,2D} ( \kvec , \hat z , a )= D(a)^3  K_1^{r,g,2D} ( \kvec ; \hat z) \deltaone_{\kvec } \ ,
\ee
and 
\be
\delta^{(2)}_{r,g,2D} ( \kvec , \hat z , a )= D(a)^4 \int_{\kvec_1 , \kvec_2}^{\kvec} K_2^{r,g,2D} ( \qvec_1 , \qvec_2 ; \hat z  ) \deltaone_{\kvec_1} \deltaone_{\kvec_2 }   \ . 
\ee
The dependence of these kernels on the EFT parameters is
\be
K_1^{r,g,2D} [c_1^g, c_1^\pi , c_1^{\pi v} , c_3^{\pi v} ] \ , 
\ee
and
\be
K_2^{r,g,2D}  [   c_1^{g} , c_2^{g} ,c_3^{g} ,c_4^{g} ,c_5^{g} , c_1^{\pi} , c_5^{\pi} , c_1^{\pi v } , c_2^{\pi v } , c_3^{\pi v } , c_4^{\pi v } , c_5^{\pi v } , c_6^{\pi v } , c_7^{\pi v }] \ . 
\ee
For illustration, we have
\be \label{k1rhctexpression}
K_1^{r,g,2D} ( \kvec ; \hat z)  = k^2 \left(  - \frac{c^g_{1}}{\km^2} + \frac{1}{\kr^2} \left( c^{\pi}_{1} -\half c_3^{\pi v} f \right) f (\hat k \cdot \hat z)^2  - \half \frac{c_1^{\pi v }}{\kr^2}  f^2 (\hat k \cdot \hat z)^4  \right) \ ,
\ee
where $k_{\rm M}$ is the non-linear scale associated with dark-matter clustering and halo formation, and $k_{\rm R}$ is the non-linear scale associated with redshift space.  The expression for $K_2^{r,g,2D}$ is given in \cite{DAmico:2022ukl}.\footnote{In that reference, we had assumed one nonlinear scale $\knl$ for simplicity.  What is actually more physically correct and used in practice in \cite{DAmico:2022osl,DAmico:2022gki} and the current code release, is
\be
e^{K_2}_i \rightarrow \frac{\knl^2}{\km^2}  e^{K_2}_i  \quad \text{for} \quad i = 1,\dots,5 \andd e^{K_2}_i \rightarrow \frac{\knl^2}{\kr^2}  e^{K_2}_i  \quad \text{for} \quad i = 6,\dots,14 \ .  
\ee}  Finally, for the stochastic terms $\delta_{r,g,\epsilon}^{(1)}$ and semi-stochastic terms $\delta_{r,g,\epsilon}^{(2)}$, as discussed in \cite{DAmico:2022ukl}, these are most easily discussed when computing the loops, and the contributions are given explicitly below in  \eqn{p22stoch}, \eqn{b321barexpand}, and \eqn{b222hstoch} .  

We now compute our observables with the solutions presented above.  In this work, we are interested in the power spectrum $P^{r,g}$ and bispectrum $B^{r,g}$, which are defined in terms of the renormalised overdensity \eqn{rsssbiasren} by
\begin{align} 
 \langle [\delta_{r,g}]_R ( \kvec_1 ,  \hat z , a  )  [\delta_{r,g} ]_R ( \kvec_2 ,  \hat z , a  ) \rangle' & = P^{r,g} ( k_1 , \hat k_1 \cdot  \hat z , a ) \ , \\
 \langle [ \delta_{r,g}]_R ( \kvec_1 ,  \hat z , a  ) [\delta_{r,g}]_R ( \kvec_2  ,  \hat z , a ) [\delta_{r,g} ]_R( \kvec_3  ,  \hat z , a ) \rangle' & = B^{r,g} ( k_1 , k_2 , k_3, \hat k_1 \cdot \hat z , \hat k_2 \cdot \hat z , a)  \ . \nonumber
\end{align}
Explicitly, the total one-loop power spectrum is given by 
\begin{align}
\begin{split} \label{p1looptotallterms}
P^{r,g}_{1\text{-loop tot.}} ( k, \hat k \cdot \hat z , a )  & =  D(a)^2 P^{r,g}_{11} ( k ,  \hat k \cdot \hat z )  + D(a)^4 ( P^{r,g}_{22} ( k , \hat k \cdot \hat z)  + P^{r,g}_{13} ( k , \hat k \cdot \hat z ) ) \\
& \hspace{.2in} + D(a)^4 ( P_{22}^{r,g,\epsilon} ( k , \hat k \cdot \hat z  )   + P_{13}^{r, g, 2D} ( k , \hat k \cdot \hat z  )  + P_{\langle \delta_g \rangle}^{r, g} ( k , \hat k \cdot \hat z  ) )  \ , 
\end{split}
\end{align}
where 
\be
P_{11}^{r,g} ( k , \hat k \cdot \hat z ) = K_1^{r,g} ( \kvec ; \hat z ) K_1^{r,g} ( - \kvec ; \hat z ) P_{11} ( k ) \ , 
\ee
\begin{align}
\begin{split} \label{loopexpressionsrssbias}
&P_{22}^{r,g} ( k, \hat k \cdot \hat z  )  = 2 \int_{\qvec} K_2^{r,g} ( \qvec , \kvec - \qvec ; \hat z )^2 P_{11} ( q ) P_{11}( | \kvec - \qvec|) \ , \\
& P_{13}^{r,g}  (k, \hat k \cdot \hat z)  = 6 P_{11} ( k )K_1^{r,g} ( \kvec , \hat z )  \int_{\qvec} K_3^{r,g} ( \qvec , - \qvec , \kvec ;  \hat z ) P_{11}(q) \ ,
\end{split}
\end{align}
\begin{align}
\begin{split} \label{pctandavgterms}
& P_{13}^{r, g, 2D} ( k , \hat k \cdot \hat z  )  =   2 K_1^{r,g} ( \kvec ; \hat z)  K_1^{r,g, 2D} ( -  \kvec ; \hat z ) P_{11} ( k )  \ , \\
& P_{\langle \delta_g \rangle}^{r, g} ( k , \hat k \cdot \hat z  )  =   2 K_1^{r,g} ( \kvec ; \hat z)  K_1^{r,g, \langle \delta_g \rangle } ( -  \kvec ; \hat z ) P_{11} ( k ) \ , 
\end{split}
\end{align}
and 
\be \label{p22stoch}
P_{22}^{r,g,\epsilon} ( k , \hat k \cdot \hat z  ) = \frac{1}{\bar n} \left( c_1^{\rm St}  +c^{\rm St}_2  \frac{k^2}{\km^2}  + c^{\rm St}_3 \frac{k^2}{\kr^2} f (\hat k \cdot \hat z)^2    \right)  \ .
\ee

The total one-loop bispectrum is given by 
\begin{align}
\begin{split} \label{b1loopallterms}
B^{r,g}_{1\text{-loop tot.}}  & = D(a)^4 B^{r,g}_{211}  + D(a)^6 \left(  B^{r,g}_{222}  + B_{321}^{r,g,(I)} + B_{321}^{r,g,(II)} + B^{r,g}_{411}   \right)   \\
& \hspace{.5in} + D(a)^6 \left(  B_{222}^{r,g,\epsilon} + B_{321}^{r,g, (I), \epsilon}  + B_{321}^{r ,g,  (II),2D} + B_{411}^{r , g, 2D} + B^{r,g}_{\langle \delta_g \rangle} \right)  \ , 
\end{split}
\end{align}
where here and below we suppress the argument $(k_1, k_2, k_3, \hat k_1 \cdot \hat z , \hat k_2 \cdot \hat z )$ of the bispectra terms to remove clutter.   The tree-level bispectrum is 
\be
B^{r,g}_{211}  = 2  K_1^{r,g}( \kvec_1 ; \hat z) K_1^{r,g} ( \kvec_2 ; \hat z)  K^{r,g}_2 ( \kvec_1 , \kvec_2; \hat z ) P_{11}(k_1 ) P_{11} ( k_2 ) + \text{ 2 perms.} \ ,
\ee
and the one-loop contributions are 
\begin{align} \label{bispexpressionsrssbias}
& B^{r,g}_{222}  = 8 \int_{\qvec} P_{11}(q) P_{11}(| \kvec_2 - \qvec| ) P_{11} ( |\kvec_1 + \qvec|) \nonumber \\
& \hspace{1.5in} \times K_2^{r,g} ( - \qvec , \kvec_1 + \qvec ; \hat z) K^{r,g}_2 ( \kvec_1 + \qvec , \kvec_2 - \qvec ; \hat z ) K^{r,g}_2 ( \kvec_2 - \qvec , \qvec ; \hat z) \nonumber  \ ,  \\
& B_{321}^{r,g,(I)}  = 6 P_{11}(k_1) K_1^{r,g} ( \kvec_1 ; \hat z)  \int_{\qvec} P_{11}(q) P_{11}(| \kvec_2 - \qvec|)  \\
& \hspace{1.5in} \times K_3^{r,g} ( - \qvec , - \kvec_2 + \qvec , - \kvec_1 ; \hat z ) K^{r,g}_2 ( \qvec , \kvec_2 - \qvec  ; \hat z )  + \text{ 5 perms.} \nonumber \ ,  \\
& B_{321}^{r,g,(II)}  = 6 P_{11}(k_1 ) P_{11}(k_2) K_1^{r,g} ( \kvec_1 ; \hat z) K_2^{r,g} ( \kvec_1 , \kvec_2 ; \hat z ) \int_{\qvec} P_{11}(q) K_3^{r,g} ( \kvec_2 , \qvec , - \qvec ;  \hat z ) + \text{ 5 perms.}  \nonumber \ , \\ 
& B_{411}^{r,g}  = 12 P_{11} ( k_1 ) P_{11}(k_2) K_1^{r,g} ( \kvec_1 ;  \hat z) K_1^{r,g} ( \kvec_2 ; \hat z)  \int_{\qvec} P_{11}(q) K_4^{r,g} ( \qvec , - \qvec , - \kvec_1 , - \kvec_2 ;  \hat z ) + \text{ 2 perms.}  \ . \nonumber
\end{align}

The counterterm contributions are given by 

\begin{align}
\begin{split}
& B_{411}^{r,g, 2D}  \equiv 2 P_{11} ( k_1 ) P_{11} ( k_2 ) K_1^{r,g} ( \kvec_1 ; \hat z)  K_1^{r,g} ( \kvec_2 ;\hat  z)  K_2^{r,g, 2D} ( - \kvec_1 , - \kvec_2 ; \hat z) + \text{ 2 perms.} \ , \\
& B_{321}^{r, g, (II),2D}  \equiv  2 P_{11} ( k_1 ) P_{11} ( k_2 ) K_{1}^{r,g, 2D} ( \kvec_1 ; \hat z )  K_1^{r,g} ( \kvec_2 ; \hat z ) K^{r,g}_2 ( - \kvec_1 , - \kvec_2 ; \hat z )  + \text{ 5 perms.} \ ,
\end{split}
\end{align}

\be \label{b321epdef1}
B_{321}^{r,g, (I), \epsilon}  = \bar B_{321}^{r,g, (I), \epsilon} ( \vec k_1 , \vec k_2 , \vec k_3 ; \hat z) +\bar B_{321}^{r,g, (I), \epsilon} ( \vec k_3 , \vec k_1 , \vec k_2 ; \hat z )  + \bar B_{321}^{r,g, (I), \epsilon} ( \vec k_2 , \vec k_3 , \vec k_1 ; \hat z)   \ ,
\ee

\be \label{b321barexpand}
\bar B_{321}^{r,g, (I), \epsilon} ( \vec k_1 ,  \vec k_2 ,  \vec k_3 ;  \hat z ) = \frac{ \bar b_1 + f (\hat k_1 \cdot \hat z)^2}{\bar n} P_{11}(k_1) \sum_{i=1}^{13}   c^{\rm St}_i  e_i^{\rm St} (\vec k_1 ,   \vec k_2 , \vec  k_3 ; \hat z)  \ , 
\ee
with $e_3^{\rm St} = 0$,  
\be \label{b222hstoch}
B_{222}^{r,g,\epsilon}  =\frac{1}{\bar n^2}  \left( c_1^{(222)} +  \frac{c^{(222)}_2}{\km^2} (k_1^2 + k_2^2 + k_3^2 )   + \frac{c_5^{(222)}}{\kr^2} \hat z^i \hat z^j \left(k_1^i k_2^j + k_1^i k_3^j + k_2^i k_3^j  \right) \right)  \ ,
\ee
and 
\begin{align}
\begin{split}
B_{\langle \delta_g \rangle }^{r,g}  & = 2  K_1^{r,g,\langle \delta_g \rangle}( \kvec_1 ; \hat z) K_1^{r,g} ( \kvec_2 ; \hat z)  K^{r,g}_2 ( \kvec_1 , \kvec_2; \hat z ) P_{11}(k_1 ) P_{11} ( k_2 ) \\
& + 2  K_1^{r,g}( \kvec_1 ; \hat z) K_1^{r,g, \langle \delta_g \rangle} ( \kvec_2 ; \hat z)  K^{r,g}_2 ( \kvec_1 , \kvec_2; \hat z ) P_{11}(k_1 ) P_{11} ( k_2 ) \\
& + 2  K_1^{r,g}( \kvec_1 ; \hat z) K_1^{r,g} ( \kvec_2 ; \hat z)  K^{r,g, \langle \delta_g \rangle}_2 ( \kvec_1 , \kvec_2; \hat z ) P_{11}(k_1 ) P_{11} ( k_2 )  +  \text{ 2 perms.}  \ .
\end{split}
\end{align}
Explicit expressions for the $e_i^{\rm St}$ functions are given in \cite{DAmico:2022ukl},\footnote{In that reference, we assumed a single non-linear scale $\knl$ for simplicity.  To recover the convention adopted in the current work, we make the replacements
\be
e^{\rm St}_i \rightarrow \frac{\knl^2}{\km^2} e^{\rm St}_i \quad \text{for} \quad i=2,7,8,9 \andd e^{\rm St}_i \rightarrow \frac{\knl^2}{\kr^2} e^{\rm St}_i \quad \text{for} \quad i=4,5,10,11,12,13 \ .
\ee} {and \PyBird{} explicitly uses the parameters $d_1$, $d_2$, $d_3$, 
\be
d_1 = c_{1}^{(222)} \ , \quad \frac{d_2}{\km^2} = \frac{c_2^{(222)}}{\km^2} - \frac{c_5^{(222)}}{6 \kr^2} \andd \frac{d_3}{\kr^2} = - \frac{c_5^{(222)}}{\kr^2} \ , 
\ee
and we use the suppression $\km^2$ for $d_2$ since $6 \kr^2 \approx \km^2$.  }

At this point, we have the following dependencies on the bare bias parameters (which simply comes from the dependencies of the kernels \eqn{kernelbiasdep} and the expressions above) and EFT parameters, 
\begin{align}
\begin{split} \label{obsbarbias}
& P_{11}^{r,g} [ \bar b_1] \ , \quad B_{211}^{r,g} [  \bar b_1 , \bar b_2 ,  \bar b_5 ] \ , \quad  P_{13}^{r,g}   [ \bar b_1 , \bar b_2, \bar b_3, \bar b_5, \bar b_6, \bar b_8, \bar b_{10}  ]  \ , \quad P_{22}^{r,g} [  \bar b_1 ,\bar b_2 , \bar b_5  ] \ , \\
&  B^{r,g}_{222}  [ \bar b_1, \bar b_2 , \bar b_5  ] \ , \quad B_{411}^{r,g} [ \bar b_1 , \dots , \bar b_{15} ] \ , \quad B_{321}^{r,g,(I)} [ \bar b_1 , \bar b_2 , \bar b_3, \bar b_5 , \bar b_6, \bar b_8, \bar b_{10}  ]  \ , \\
&   B_{321}^{r,g,(II)}  [  \bar b_1 ,\bar b_2 ,\bar b_3, \bar b_5 , \bar b_6, \bar b_8 , \bar b_{10} ]      \ , 
\end{split}
\end{align}
and
\begin{align}
\begin{split} \label{countertermsdep}
& P_{13}^{r,g,2D} [ \bar b_1 , c_1^{g} , c_1^{\pi} , c_1^{\pi v} , c_3^{\pi v } ] \ ,   \quad P_{22}^{r,g,\epsilon} [ c^{\rm St}_1 , c^{\rm St}_2 , c^{\rm St}_3]  \ , \\
& B_{321}^{r,g,(II),2D}  [\bar b_1 , \bar b_2 ,\bar b_5 , c_1^{g} , c_1^{\pi } , c_1^{\pi v } , c_3^{\pi v } ]  \ , \quad B_{321}^{r,g,{(I), \epsilon}} [\bar b_1  , c^{\rm St}_1, c^{\rm St}_2 , \{ c^{\rm St}_i \}_{i = 4 , \dots , 13} ]   \ ,  \\
& B_{411}^{r,g,2D} [\bar b_1 , \{c_i^{g} \}_{i=1,\dots,5}  , c_1^{\pi  } , c_5^{\pi } , \{ c_j^{\pi v } \}_{j = 1, \dots , 7}   ]  \ , \quad  B_{222}^{r,g,\epsilon}[ c^{(222)}_1, c^{(222)}_2 , c^{(222)}_5 ] \ . 
\end{split}
\end{align}
However, because number {and momentum} are not conserved for tracers, the loops $P_{13}^{r,g}$, $B_{411}^{r,g}$, and $B_{321}^{r,g,(II)}$ start at $k^0$ (as opposed to $k^2$ for dark matter) as $k \rightarrow 0$.  As described in \cite{McDonald:2006mx, McDonald:2009dh, DAmico:2022ukl}, this is best understood as the renormalisation of lower-order bias parameters.  Thus, similar to what is done in QFT, for all bare bias parameters $\bar b_i$, we write them as the renormalised parameters $b_i$ plus a shift $\delta b_i$ (that depends on the UV cutoff) that cancels the $k^0$ UV of the loops, 
\be
\bar b_i = b_i + \delta b_i \ ,
\ee
where $\delta b_i$ is higher order in the perturbative expansion than $b_i$ because it is related to the loops.
Importantly including the tadpole terms in \eqn{averagesubtract}, we find that the shifts
\be \label{b1shift}
\delta b_1 = \frac{13 b_1 + 34 b_2 - 47 b_3 + 42 b_5 - 110 b_6 - 82 b_8 - 63 b_{10}}{42 \pi ^2} D(a)^2 \int dq \, q^2 P_{11} ( q )  \ , 
\ee
\begin{align}
\begin{split} \label{b2shift}
& \delta b_2 =  - \frac{1}{1260 \pi ^2} \big(-469 b_1-96 b_2-1099 b_3+1664 b_4-1260 b_6+3554 b_7-2520 b_8 \\ 
& \hspace{.9in}  +5150 b_9+6489 b_{11}+1890 b_{12}+5691 b_{13}+2205 b_{15} \big) D(a)^2  \int dq \, q^2 P_{11} ( q )  \ , 
\end{split}
\end{align}
and
\begin{align}
\begin{split} \label{b5shift}
& \delta  b_5  =  \frac{1}{8820 \pi ^2} \big( -1001 b_1+3876 b_2+1729 b_3-4604 b_4+5460 b_5+14280 b_6  \\
& \hspace{.9in} -34214 b_7  -7140 b_8-7250 b_9+13230 b_{10}+17451 b_{11}-56070 b_{12}  \\
& \hspace{.9in} -1911 b_{13}-26460   b_{14}+6615 b_{15} \big) D(a)^2  \int dq \, q^2 P_{11} ( q )  \ ,
\end{split}
\end{align}
along with $\delta b_i = 0$ for the other biases, cancel the $k^0$ UV limits of these loops, to the order that we work.  {After these shifts, $b_{12}$, $b_{14}$, and $b_{15}$ are eliminated from our observables.  {Additionally, once the $k^0$ pieces are removed from the terms proportional to $b_7$ and $b_{13}$ in particular, these two operators become degenerate, and so $b_{13}$ can also be set to zero.}}  Notice that the bias shifts only need to be done in the tree level expressions because shifts in loops and counterterms will be higher order. 

Let us comment briefly on the explicit role of the terms $\delta^{(1)}_{r,g, \langle \delta_g \rangle}$ and $\delta^{(2)}_{r,g, \langle \delta_g \rangle}$, which come from the fact that we must have $\langle \delta_g ( \xvec , a ) \rangle = 0$.  In QFT language, ensuring that $\langle \delta_g ( \xvec , a ) \rangle = 0$ means that we are making sure that we are expanding around the correct background, which further means that all tadpole diagrams will cancel.  More explicitly, consider the renormalisation of the one-loop power spectrum.  As has been well known in real space \cite{McDonald:2006mx, McDonald:2009dh}, the bias shift of $b_1$ \eqn{b1shift} is enough to cancel the $k^0$ UV part of the $P^g_{13}$ diagram.  However, in redshift space, this shift is not enough to simultaneously cancel the $k^0$ UV parts of all of the multipoles in the $P^{r,g}_{13}$ diagram.  This is reasonable, since at this order, there is only one bias to shift, $b_1$, but there are three multipoles contributing to the UV limit.  However, including $P_{\langle \delta_g \rangle}^{r, g}$ from \eqn{pctandavgterms}, one can cancel all of the $k^0$ UV parts of $P^{r,g}_{13}$ by shifting $b_1$.  This also comports with our understanding that these terms are only needed in redshift space (see Footnote \ref{footnote1}).  Similarly, the combination of $B^{r,g}_{\langle \delta_g \rangle}$ in \eqn{b1loopallterms} and the shifts of $b_2$ and $b_5$ in \eqn{b2shift} and \eqn{b5shift}, respectively, cancels the $k^0$ UV parts of $B^{r,g,(II)}_{321}$ and $B^{r,g}_{411}$.  

  This leads us to our final expressions in terms of the renormalised bias parameters.  Following the discussion above, for all of the terms in \eqn{p1looptotallterms} and \eqn{b1loopallterms}, we take $\bar b_i \rightarrow b_i$, $b_{12} = 0$, $b_{13} = 0$, $b_{14} = 0$, and $b_{15} = 0$, and we also need to remove the $k^0$ UV parts of $P_{13}^{r,g}$, $B_{411}^{r,g}$, and $B_{321}^{r,g,(II)}$, an operation we denote by $[ \cdot ]_{\not{k^0}}$
This procedure  is exactly equivalent to doing the bias shifts \eqns{b1shift}{b5shift} and including the tadpole.  Then, we also remove the $k^0$ UV parts of the stochastic terms $P_{22}^{r,g}$, $B_{222}^{r,g}$ and $B_{321}^{r,g,(I)}$, which are degenerate with the stochastic counterterms that we have added.  Explicit details on our implementation are given in \secref{sec:loopeval}  and \appref{app:renormalisation}.  
Then, our final expressions are
\begin{align}
\begin{split}
P^{r,g}_{1\text{-loop tot.}} ( k, \hat k \cdot \hat z , a )  & =  D(a)^2 P^{r,g}_{11} ( k ,  \hat k \cdot \hat z )  + D(a)^4 \left[  P^{r,g}_{22} ( k , \hat k \cdot \hat z)  + P^{r,g}_{13} ( k , \hat k \cdot \hat z ) \right]_{\not{k^0}} \\
& \hspace{.2in} + D(a)^4 ( P_{22}^{r,g,\epsilon} ( k , \hat k \cdot \hat z  )   + P_{13}^{r, g, 2D} ( k , \hat k \cdot \hat z  ) )  \ , 
\end{split}
\end{align}
and
\begin{align}
\begin{split}
B^{r,g}_{1\text{-loop tot.}}  & = D(a)^4 B^{r,g}_{211}  + D(a)^6 \left[  B^{r,g}_{222}  + B_{321}^{r,g,(I)} + B_{321}^{r,g,(II)} + B^{r,g}_{411}  \right]_{\not{k^0}}    \\
& \hspace{.5in} + D(a)^6 \left(  B_{222}^{r,g,\epsilon} + B_{321}^{r,g, (I), \epsilon}  + B_{321}^{r ,g,  (II),2D} + B_{411}^{r , g, 2D} \right) 
\end{split}
\end{align}
and we have the following dependencies on the renormalised bias parameters 
\begin{align}
& P_{11}^{r,g} [ b_1] \ , \quad  [P_{13}^{r,g}]_{\not{k^0}}   [ b_1 , b_3 , b_8  ]  \ , \quad [P_{22}^{r,g}]_{\not{k^0}}  [  b_1 , b_2 , b_5  ]   \ , \quad [B_{321}^{r,g,(I)} ]_{\not{k^0}} [ b_1 , b_2 , b_3, b_5 , b_6, b_8, b_{10}  ]  \ , \\
& B_{211}^{r,g}  [  b_1 , b_2 , b_5 ] \ , \quad [B_{321}^{r,g,(II)}]_{\not{k^0}}  [  b_1 , b_2 , b_3, b_5 , b_8  ]  \ , \quad [B_{411}^{r,g}]_{\not{k^0}} [ b_1 , \dots , b_5, b_7,  \dots b_9, b_{11} ] \ , \quad   [B^{r,g}_{222} ]_{\not{k^0}}  [ b_1, b_2 , b_5  ] \ , \nonumber
\end{align}
where the dependence on $b_6$ and $b_{10}$ in $B_{411}^{r,g}$ drops out after the bias shifts.
The final expressions for the counterterms are unchanged, and are given in \eqn{countertermsdep} with $\bar b_i \rightarrow b_i$.
Thus, overall, to the order that we work in this paper, we have 11 independent bias parameters, 14 independent response counterterms, and 16 independent stochastic counterterms for the baseline $\Lambda$CDM analysis.

\subsection{Exact time dependence}\label{sec:exact_time}

In the above formulas, we have approximated the time dependence with the so-called EdS approximation, which is expected to be accurate at the per cent level (see for example {\cite{Takahashi:2008yk} and \cite{Bernardeau:1993qu, Scoccimarro:1997st, Carrasco:2012cv}}).  In this section, we will consider the lowest order effect of the exact time dependence (\ie~deviation from the EdS approximation).  As shown in \cite{Donath:2020abv}, the leading effect on the galaxy overdensity in real space starts at third perturbative order.\footnote{More specifically, the form of the bias expansion is the same at first and second orders, although the values of the bias parameters can be different.}  However, in redshift space, there is an effect at second order coming from the evolution of the velocity \cite{Donath:2020abv}.  Since we are interested in capturing the leading effect of exact time dependence here, we will focus on this second-order term.  Furthermore, since the time-dependence of linear fields is the same in the EdS approximation and with exact time dependence, we must consider fields that start at second order.  Thus, looking at the redshift space transformation Eq. (5.2) of \cite{DAmico:2022ukl}, we take the piece of the second term on the right-hand side that is proportional to $v^i_{(2)}$ to get the following contribution to the redshift space galaxy overdensity
\be
  - \frac{\hat{z}^i \hat{z}^j}{aH } \partial_i  v^j_{(2)}  ( \xvec , a)  = + f(a) \,\hat z^i \hat z^j  \frac{\partial_i \partial_j}{\partial^2} \theta^{(2)} ( \xvec , a)  \ ,
\ee
where we define $\theta=-\partial_i v^i/(aHf)$.  The time evolution of $\theta^{(2)}$ in Fourier space is given by (see for example  \cite{Lewandowski:2016yce, Lewandowski:2017kes, Cusin:2017wjg, Crisostomi:2019vhj, Lewandowski:2019txi} for details about how to compute the exact time dependence)
\be
\theta^{(2)} ( \kvec , a)  = D(a)^2 \int_{\kvec_1 , \kvec_2}^{\kvec} \left( \frac{\kvec_1 \cdot \kvec_2}{k_1^2} + \frac{(\kvec_1 \cdot \kvec_2)^2}{k_1^2 k_2^2} + \mathcal{G}_{1}^{\theta} ( a)  \left( 1 - \frac{( \kvec_1 \cdot \kvec_2)^2}{k_1^2 k_2^2} \right)  \right) \tilde \delta^{(1)}_{\kvec_1} \tilde \delta^{(1)}_{\kvec_2} \ ,
\ee
where
\be
\mathcal{G}_{1}^{\theta} ( a) = \frac{D(a)}{a D'(a)} \int_0^a d \tilde a \frac{a \left(D_-'(\tilde a) D'(a) - D'(\tilde a) D_-' ( a) \right) }{\tilde a W(\tilde a) }  \frac{\tilde a D'( \tilde a)}{D( \tilde a)} \frac{D(\tilde a)^2}{D(a)^2} \ ,
\ee
$D_-(a)$ is the decaying mode solution of the linear equations of motion ($D(a) \propto a$ and $D_-(a) \propto a^{-3/2}$ during matter domination), and $W$ is the Wronskian of these solutions
\be
W( a ) = D_-'(a) D(a) - D'(a) D_-(a) \ . 
\ee
In the EdS approximation, we have 
\be
\mathcal{G}_{1}^{\theta} ( a) |_{\text{EdS}} = \frac{3}{7} \ , 
\ee
so defining $\Delta \mathcal{G}_{1}^{\theta} ( a)  \equiv \mathcal{G}_{1}^{\theta} ( a) |_{\text{EdS}}  - \mathcal{G}_{1}^{\theta} ( a)$, we have the deviation from the EdS approximation in the second-order galaxy kernel in redshift space 
\be
\Delta K_2^{r,g} ( \kvec_1 , \kvec_2 , \hat z , a ) = - f(a)\, \Delta \mathcal{G}_{1}^{\theta} ( a) \frac{( ( \kvec_1 + \kvec_2 ) \cdot \hat z)^2}{|\kvec_1 + \kvec_2|^2} \left( 1 - \frac{(\kvec_1 \cdot \kvec_2)^2}{k_1^2 k_2^2} \right) \  .
\ee
This change in the second-order kernel modifies the tree-level bispectrum and the one-loop power spectrum.  Because this correction is already small, we only consider its leading effect, which is in the tree-level bispectrum.

The current version of \PyBird~employs two techniques to compute the exact time-dependence functions, namely $\mathcal{G}_1^\theta(a)$ above together with the other generalised growth functions entering the one-loop power spectrum~\cite{Donath:2020abv, Zhang:2021uyp}, which reduce to rational numbers in the EdS approximation.
The first one, used in previous \PyBird~analyses~\cite{DAmico:2020tty, Zhang:2021uyp}, evaluates the nested Green's-function integrals as written above, from the growing and decaying modes $D$ and $D_-$ and their Wronskian $W$~\cite{Lewandowski:2016yce, Cusin:2017mzw, Cusin:2017wjg, Donath:2020abv}.
The second one recasts these integrals into an equivalent system of ordinary differential equations, integrated forward in $a$ jointly with the linear growth $D$ and growth rate $f$ from deep in matter domination, where the solution sits on its EdS attractor, following the direct ODE method of ref.~\cite{Verhoeve:2026gtt}.
Solving for the deviations from the EdS values, with a fixed-step Runge-Kutta scheme, makes this second technique fast ($\sim 40\,\mu$s per evaluation) and differentiable with respect to the cosmological parameters. 
The ODE method is the default in \PyBird, while the Green's-function integrals serve as a reference, with which it agrees to $\lesssim 10^{-5}$.
Both cover $w_0w_a$CDM backgrounds, with spatial curvature, modified gravity, or clustering quintessence, as detailed in sec.~\ref{sec:extended_models}. 
While in $\Lambda$CDM the exact-time dependence is mostly re-absorbed by a shift in the EFT parameters, yielding negligible differences in the cosmological parameters, appreciable differences are found~\eg~in the presence of modified gravity~\cite{DAmico:2020tty,Lu:2025gki}.

\subsection{Additional higher-derivative terms}\label{app:hd}
Here we collect additional higher-derivative terms supplied by \PyBird~that, by power counting arguments, can be comparatively sizeable to the one-loop corrections we include, although formally entering at higher order than one loop in the EFT. 

\subsubsection{LOS-dependent NNLO counterterms}\label{app:nnlo}

We now give a general derivation for constructing the renormalisation of operators in redshift space such that Galilean invariance is automatically preserved at all orders, analogous to \eqn{rssexpform}.
We will then obtain the counterterms that are enhanced by the scale $\kr$, which give an estimate for the NNLO terms as discussed in sec.~\ref{sec:theory}.
Let us start from the expression for the redshift-space density of tracers, for $\kvec \neq \vec{0}$:
\begin{equation}
    \delta_{r,g}(\kv) = \int d^3x \, e^{-i\kv\cdot\xv} \, \lp 1 + \delta_g(\xv) \rp \, e^{-ik_z u(\xv)}
    =\sum_{n=0}^\infty \frac{\lambda^n}{n!} \int d^3x \, e^{-i\kv\cdot\xv} \, (1+\delta_g) \,u^n \, ,
\end{equation}
where $\lambda \equiv - i k_z = - i k \mu$, and we have defined the quantity with dimensions of length $u \equiv \hz \cdot \vvec/(a H)$ such that the redshift space transformation is $\xv_r = \xv + u(\xv) \hz$.
The products $(1 + \delta_g) u^n$ are contact operators that need to be renormalised.
Using the notation $\lb O \rb_R(\xv)$ for the renormalised operator $O$, we can write down the renormalised redshift-space density in terms of a generating function in position space:
\begin{gather}
    \lb \delta_{r,g}\rb_R(\kv) = \int d^3x \, e^{-i\kv\cdot\xv} \, Z_R(\xv; -i k \mu) \, , \\
    Z_R(\xv;\lambda) \equiv \sum_{n = 0}^\infty \frac{\lambda^n}{n!} \, \lb (1+\delta_g) \, u^n \rb_R(\xv) \, . \label{eq:ZRdef}
\end{gather}
The renormalised products transform as the bare ones under a Galilean boost, given by $\vvec \to \vvec + \vec{\chi}$ with $\vec{\chi}$ constant \cite{Lewandowski:2015ziq, DAmico:2022ukl}.
Using $u \to u + \chi_u$ with $\chi_u \equiv \hz \cdot \vec{\chi}/(aH)$, from eq.~\eqref{eq:ZRdef} it follows the simple transformation
\begin{equation}
    Z_R(\xv; \lambda) \to e^{\lambda \chi_u} Z_R(\xv, \lambda) \, .
\end{equation}
In particular, the combination $G \equiv e^{-\lambda \lb u \rb_R} Z_R$ is invariant under boosts, order by order in $\lambda$.
Conversely, we can then express the generating functional of the renormalised redshift operators as:
\begin{equation}
    Z_R(\xv; \lambda) = e^{\lambda \lb u\rb_R(\xv)} \lb 1 + \sum_{m=0}^\infty \frac{\lambda^m}{m!} S_m(\xv) \rb \, ,
    \label{eq:ZRexp}
\end{equation}
where each $S_m$ is a Galilean scalar carrying $m$ $\hz$-indices, that is a rank-$m$ tensor contracted with $\hz \dots \hz$, with $S_0$ encoding the renormalisation of real-space $\delta_g$.
Explicitly, eq.~\eqref{eq:ZRexp} gives, for the first few orders,
\begin{align}
\begin{split}
[\delta_g]_R & = S_0 \ , \\
{}[(1+\delta_g)u]_R & = (1+S_0)[u]_R + S_1 \ , \\
{}[(1+\delta_g)u^2]_R & = (1+S_0)[u]_R^2 + 2S_1[u]_R + S_2 \ , \\
{}[(1+\delta_g)u^3]_R & = (1+S_0)[u]_R^3 + 3S_1[u]_R^2 + 3S_2[u]_R + S_3 \ .
\end{split}
\end{align}
and so on, reproducing the derivation of~\cite{DAmico:2022ukl}.
We note that the choice of basis is not unique, and this definition of $Z_R$ uses $[u]_R$ on the right hand side.
Another valid and convenient choice is $Z_R = e^{\lambda u} G'$ which puts things in the form of (4.17) of~\cite{DAmico:2022ukl}.
Different basis choices will not change the NNLO power counting, which we now discuss.
First we note that the counterterms of $[ u ]_R$ are higher-derivative, and depend only on the $\knl$ scale.
So, the enhancement terms are all in the Galilean-invariant operators $S_m$, which are the counterterms that renormalise the moments of $m$ velocities projected along the line of sight.
A response term of $S_m$ carrying $p$ derivatives and $r$ fields is of order $\lp \mu k / \kr\rp^m \lp k/\knl\rp^p \delta^r$, under the following assumption.
The $p=0$ terms define the lowest order renormalisation of the product of $m$ velocities.
By dimensional analysis, there should be a factor $(\text{Length})^m$.
For $m=2$, this defines the length scale $\kr^{-1}$ which enters the fit of the 1-loop power spectrum.
Empirically, with $\kr \simeq \km / \sqrt{8}$ the redshift-space counterterms are found to be $O(1)$~\cite{DAmico:2019fhj}.
Assuming naturalness for higher moments, we get a scaling $\kr^{-m}$.
Terms containing derivatives are suppressed by the $\knl$ scale, as for biases and the matter stress-tensor (using that $\knl \simeq \km$).
This scale comes from the range of motion of matter (the $c_s^2 k^2$) and from the physics of galaxy formation (higher-derivative biases).
We are making the reasonable assumption that the scaling of higher-derivative response counterterms of velocity moments are set by this scale as well.
Given this, it follows that odd-$m$ terms cannot be maximally enhanced, as they have to contain at least one derivative because of isotropy.
Maximally enhanced even-$m$ terms will be of the form:
\begin{equation}
    S_m = \frac{1}{\kr^m} \lb C_m + A_m \delta + T_m \frac{\de_z^2}{\de^2} \delta + \mathcal{O}(\delta^2) \rb + \mathrm{stochastic} \, .
\end{equation}
To show how this enters the power spectrum, we compute the maximally enhanced linear density field up to $\lambda^4$:
\begin{equation}
    \delta_{r,g}^{(1)}(\kv) = K_1^{r,g}(\mu) \delta(\kv) - \frac{1}{2} \frac{k^2}{\kr^2} \mu^2 \lp A_2 + B_2 \mu^2 \rp \delta(\kv)
    + \frac{1}{4!} \frac{k^4}{\kr^4} \mu^4 \lp A_4 + B_4 \mu^2 \rp \delta(\kv)
    = M_1(\kv) \delta(\kv)\, ,
\end{equation}
where $B_m = f C_m + T_m$, which comes from Galilean covariance.
We can finally obtain the expression for the power spectrum NNLO.
This is of order $k^4$, and gets contributions from the $\lambda^4$ term (that renormalises $P_{51}$) and from a square of the $\lambda^2$ term (that renormalises $P_{33}$):\footnote{{These enhanced terms were first considered for dark matter in redshift space in \cite{Lewandowski:2015ziq}.}}
\begin{equation}
    P^{\rm NNLO}_{\rm ct}(k, \mu) = \frac{k^4}{\kr^4} \frac{\mu^4}{12} \lb K_1(\mu) (A_4 + B_4 \mu^2) + 3 (A_2 + B_2 \mu^2)^2 \rb P_{11}(k) \, .
\end{equation}
The \PyBird~NNLO counterterms~\eqref{eq:pk_nnlo} is identified following
\begin{align}
    c_{r,4} &= \frac{A_4}{3b_1} + \frac{A_2^2}{b_1^2} \, , \\
    c_{r,6} &= \frac{f A_4}{3b_1} + \frac{B_4}{3}
    + \frac{2 A_2 B_2}{b_1} \, ,
\end{align}
neglecting $\mu^8$ contributions that are exactly degenerate with the two above when restricting the analysis to the monopole and the quadrupole.

For the bispectrum, we need $Z_R$ to second order in the fields.
Keeping the maximally enhanced terms, the expansion of $Z_R$ up to this order is given by
\begin{equation}
    Z_R^{(2)} \supset \sum_{m=2,4} \frac{\lambda^m}{m! \, \kr^m} \lb C_m \lp \lambda u^{(2)} + \frac{1}{2} \lambda^2 u^2 \rp + (1 +  \lambda u) \lp A_m \delta + T_m^\Phi \de_z^2 \Phi + T_m^v \frac{\de_z v_z}{f a H} \rp + \sum_j \gamma_{m,j} O_{m,j} \rb \, ,
\end{equation}
where the second term needs to be expanded at second order, and the $O_{m,j}$ are given by: 
\begin{align}
 O_{2,1} &= O_{4,1} = \delta^2 \, ,\\
 O_{2,2}&= O_{4,2} = \left(\partial_i \partial_j \Phi \right)^2 \, ,\\ 
 O_{2,3}&= O_{4,3} = \delta \partial_z^2 \Phi \, , \\
 O_{2,4}&= O_{4,4} = \left(\partial_z \partial_j \Phi \right)^2  \, , \\ 
 O_{4,5} &= \left( \partial_z^2 \Phi \right)^2 \, .
\end{align}
From this expression, we build the contribution to $\delta_{r,g}$:
\begin{equation}
    \delta_{r,g}(\kv)=M_1(\kv)\,\delta(\kv)
+\int_{\qv_1,\qv_2}(2\pi)^3\delta_D(\kv-\qv_1-\qv_2)\,
M_2(\qv_1,\qv_2)\,\delta(\qv_1)\,\delta(\qv_2) \, ,
\end{equation}
having defined the second-order kernel
\begin{equation}
M_2= K_2^{r,g} +M_2^{[2]}+M_2^{[4]} \, .
\end{equation}
The $M_2^{[2]}$ and $M_2^{[4]}$ are given by
\begin{equation}
\label{eq:T2m}
M_2^{[m]}=\frac{\lambda^m}{m!}\lb A_m\,e_A+T^v_m\,e_v+T^\Phi_m\,e_\Phi+\sum_{j}\gamma_{m,j}\,e_j\rb \, ,
\end{equation}
where
\begin{align}
e_A&=F_2+\frac{fk\mu}{2}\Big(\frac{\mu_1}{q_1}+\frac{\mu_2}{q_2}\Big),\\
e_v&=\mu^2G_2+\frac{fk\mu}{2}\Big(\frac{\mu_1\mu_2^2}{q_1}+\frac{\mu_2\mu_1^2}{q_2}\Big),\\
e_\Phi&=\mu^2F_2+\frac{fk\mu}{2}\Big(\frac{\mu_1\mu_2^2}{q_1}+\frac{\mu_2\mu_1^2}{q_2}\Big),\\
e_1&=1,\quad e_2=(\hat q_1\!\cdot\!\hat q_2)^2,\quad e_3=\tfrac12(\mu_1^2+\mu_2^2),\quad e_4=\mu_1\mu_2\,\hat q_1\!\cdot\!\hat q_2,\quad e_5=\mu_1^2\mu_2^2 \, .
\end{align}
Finally, the bispectrum NNLO is given by
\begin{equation}
\label{eq:bnnlo}
\begin{aligned}
B^{\rm NNLO}_{\rm ct}(\kv_1, \kv_2) = \Big\{& \lb M_1^{[4]}(\kv_1)K_1(\kv_2)+K_1(\kv_1)M_1^{[4]}(\kv_2)+M_1^{[2]}(\kv_1)M_1^{[2]}(\kv_2) \rb K_2^{r,g}(\kv_1,\kv_2)\\
&+ \lb M_1^{[2]}(\kv_1)K_1(\kv_2)+K_1(\kv_1)M_1^{[2]}(\kv_2) \rb M_2^{[2]}(\kv_1,\kv_2)\\
&+K_1(\kv_1)K_1(\kv_2)\,M_2^{[4]}(\kv_1,\kv_2)\Big\} 2 P_{11}(k_1)P_{11}(k_2) +\text{2 perms.} \, .
\end{aligned}
\end{equation}
Here $M_1$ is fixed by the one-loop power spectrum, the new coefficients in $M_2^{[2]}$ are measured through the one-loop bispectrum counterterms, while $M_2^{[4]}$ depends on 6 new coefficients. 
In the current \PyBird~release, we include the NNLO $k_{\rm R}$-enhanced counterterms of the power spectrum but do not include the ones of the bispectrum, as they are found to be irrelevant on the simulations presented in sec.~\ref{sec:simulations}.  {However, the procedure presented here (\eqn{eq:bnnlo} for the bispectrum) gives the general way to include these enhanced terms in a Galilean invariant way.}

\subsubsection{LOS-dependent NNLO stochasticity}
\label{app:nnlo_stoch}

We now apply the same power counting to the stochastic parts $\epsilon_m$ of the operators $S_m$ in eq.~\eqref{eq:ZRexp}.
At zeroth order in the long-wavelength fields, the stochastic contribution to the redshift-space galaxy density reads
\begin{equation}
    \epsilon_{r,g}(\kv)
    = \sum_{m=0}^{\infty} \frac{\lambda^m}{m!}\,\epsilon_m(\kv) \, ,
    \qquad \lambda = -ik\mu \, .
\end{equation}
As above, we associate a factor $\kr^{-1}$ with each short-scale velocity displacement and assume that $\km > \kr$ controls the spatial derivative expansion of the stochastic correlators~\cite{DAmico:2021ymi}.
Consider first the stochastic contribution to the first velocity moment, $\epsilon_1 = \hat z_i \epsilon_v^i$.
Locality and rotational invariance imply
\begin{equation}
    \left\langle \epsilon_v^i(\kv)\epsilon_v^j(-\kv) \right\rangle'
    = \frac{1}{\bar n\,\kr^2}
    \left[
        c_1 \delta^{ij}
        + c_2 \delta^{ij}\frac{k^2}{\km^2}
        + c_3 \frac{k^i k^j}{\km^2}
        + \ldots
    \right] \, .
\end{equation}
Contracting with $\hat z_i\hat z_j$ and using $\hat z_i k^i=k\mu$, we obtain
\begin{equation}
\label{eq:stoch_first_moment}
    |\lambda|^2 \left\langle \epsilon_1(\kv)\epsilon_1(-\kv) \right\rangle'
    = \frac{1}{\bar n}
    \left[
        c_1 \frac{(k\mu)^2}{\kr^2}
        + c_2 \frac{k^2}{\km^2}\frac{(k\mu)^2}{\kr^2}
        + c_3 \frac{(k\mu)^4}{\km^2\kr^2}
        + \ldots
    \right] \, .
\end{equation}
At order $k^4$, the $c_2$ and $c_3$ terms thus carry the same suppression by $\km^2\kr^2$, with two additional powers of $\mu$ in the $c_3$ term brought by the longitudinal tensor $k^i k^j$. 
The $k^4\mu^4$ term further receives $k_{\rm R}$-enhanced contributions from four velocity insertions, since all four powers of $k\mu$ arise from the redshift-space mapping itself. 
For instance, writing the zero-momentum limit of $\langle\epsilon_2(\kv)\epsilon_2(-\kv)\rangle'$ as $c_4/(\bar n\,\kr^4)$, we find
\begin{equation}
\label{eq:stoch_second_moment}
    \frac{|\lambda|^4}{(2!)^2}
    \left\langle \epsilon_2(\kv)\epsilon_2(-\kv) \right\rangle'
    = \frac{1}{\bar n}\frac{c_4}{4}\frac{(k\mu)^4}{\kr^4}
    + \mathcal{O}(k^6) \, .
\end{equation}
Finally, the isotropic $k^4$ term arises from the fourth-order derivative expansion of $\langle\epsilon_0(\kv)\epsilon_0(-\kv)\rangle'$ and hence scales as $k^4/(\bar n\,\km^4)$.
Collecting all contributions at order $k^4$ and factoring out the leading scaling of each angular structure, we obtain
\begin{equation}
\label{eq:stoch_nnlo_powercounting}
    P_{\rm stoch}^{\rm NNLO}(k,\mu)
    = \frac{1}{\bar n}
    \left[
        s_{40}\left(\frac{k}{\km}\right)^4
        + s_{42}\left(\frac{k}{\km}\right)^2
                \left(\frac{k\mu}{\kr}\right)^2
        + s_{44}\left(\frac{k\mu}{\kr}\right)^4
    \right] \, .
\end{equation}
The two indices of $s_{pq}$ denote the powers of $k$ and $\mu$, respectively.
Each coefficient collects all stochastic correlators contributing to the same $k^p\mu^q$ dependence.
In particular, eqs.~\eqref{eq:stoch_first_moment} and~\eqref{eq:stoch_second_moment} give
\begin{equation}
    s_{42} = c_2 + \ldots \, , \qquad
    s_{44} = \frac{c_4}{4} + \left(\frac{\kr}{\km}\right)^2 c_3 + \ldots \, ,
\end{equation}
where the ellipses denote contributions from the remaining correlators, including cross-correlations between different velocity moments.
In our numerical implementation, we retain the two velocity-enhanced terms,
\begin{equation}
    \left.P_{\rm stoch}^{\rm NNLO}(k,\mu)\right|_{\rm LOS}
    = \frac{k^4}{\bar n}
    \left[
        \frac{s_{42}\mu^2}{\km^2\kr^2}
        + \frac{s_{44}\mu^4}{\kr^4}
    \right] \, ,
\end{equation}
for which the above power counting suggests order-unity coefficients. 
A similar argument provides the analogous LOS-dependent $k_{\rm R}$-enhanced noise contribution to the bispectrum, that, since they are found irrelevant on the simulations presented in sec.~\ref{sec:simulations}, we do not include in the current release of \PyBird. 

Here we have assumed that the enhancement associated with short-scale velocity displacements extends to the stochastic sector, since both the expectation values of the velocity moments and their fluctuations are sensitive to large virial velocities within halos. 
We therefore associate a factor $\kr^{-1}$ with each short-scale velocity insertion, while retaining $\km^{-1}$ as the scale controlling the spatial derivative expansion of the stochastic correlators. 
This power counting estimates the natural size of the individual correlators of noise fields. 
However, the coefficients of the stochastic counterterms for power spectrum and bispectrum are sums of covariances of different noise fields.
Cancellations between them can suppress their combined contribution to the power spectrum, as it occurs exactly for the velocity corrections to Poisson shot noise.\footnote{Each galaxy contributes a phase $e^{-ik\mu u_\parallel}$ to the redshift-space density field. For self-pairs, the two phases entering the power spectrum cancel identically. The contributions of the different velocity moments to Poisson shot noise therefore cancel order by order in the redshift-space expansion~\cite{Seljak:2011tx,Chen:2026wwd}.} 
For distinct galaxies within the same halo, the relative velocity instead probes the virial motion of satellites. 
The amplitude of this one-halo contribution depends on the abundance of central--satellite and satellite--satellite pairs~\cite{Okumura:2015fga}, which can be small in samples dominated by central galaxies, for which the $\kr$ enhancement is not warranted. 

Yet, the inclusion of the LOS-dependent NNLO stochastic contributions~\eqref{eq:pk_nnlo_stoch} is motivated by our analysis of the PT Challenge simulations in sec.~\ref{sec:simulations}. 
Including these terms improves the fit to $P_0 + P_2$ by $\Delta\chi^2 \simeq 21$ at $k_{\rm max}=0.20\,\hinvMpc$. 
In particular, alongside the NLO $\kr$-enhanced noise, their contribution to the quadrupole,
\begin{equation}
\bar n P_{2, {\rm stoch}}^{\kr}(k) = e_2^P \left( \frac{k}{\kr} \right)^2 +  A_2 \left( \frac{k}{\kr} \right)^4 \ , \qquad A_2 = \frac{2}{3}\frac{\kr^2}{\km^2} s_{42} + \frac{4}{7}s_{44} \ ,
\end{equation}
are detected at high significance. 
We measure $e_2^P = -1.16 \pm 0.19$ at $6.1\sigma$ and 
$A_2 \simeq 0.81 \pm 0.18$ at $4.5\sigma$ (with correlation of $\rho(e_2^P,A_2) = -0.18$), with opposite signs as expected from the expansion of a velocity damping factor, \eg~of the form of 
\begin{equation}
\mathcal{D}_v(k\mu) \approx \frac{A_{\rm eff}}{\bar n} \left[ e^{-(k\mu\sigma_{\rm eff})^2}-1 \right] \ . 
\end{equation}
Matching the NLO and NNLO $\kr$-enhanced stochastic contributions to the quadrupole of $\mathcal{D}_v$, we obtain, at $k_{\rm max}=0.20\,\hinvMpc$,
\begin{align}
    \sigma_{\rm eff} &= \frac{1}{\kr}\sqrt{-\frac{7A_2}{3{e_2^P}}}
    = (5.1 \pm 0.6)\,h^{-1}{\rm Mpc} \, , \\
    A_{\rm eff} &= -\frac{3{e_2^P}}{2(\kr\sigma_{\rm eff})^2}
    = 1.1 \pm 0.4 \, .
\end{align}
The inferred scale is comparable to the characteristic LOS displacement of satellite galaxies, $\sigma_{\rm sat} \simeq 6\,h^{-1}{\rm Mpc}$, estimated independently from the HOD of the PT Challenge simulations at $z=0.61$. 
The inferred amplitude, however, exceeds at roughly $2\sigma$ the estimated abundance of distinct one-halo pairs, $\bar n P_{\rm 1h}(0)\simeq 0.12$, for a satellite fraction of approximately $5\%$.\footnote{We use the host halo mass function and mean galaxy occupation from fig.~1 of ref.~\cite{Nishimichi:2020tvu}. Subtracting the central occupation $p_c(M)$ given by eq.~(1) of ref.~\cite{Nishimichi:2020tvu} from the total occupation yields the mean satellite occupation $\lambda_s(M)$. Writing $dn_h=(dn_h/dM)\,dM$, we estimate $f_{\rm sat}=\int dn_h\,\lambda_s/\bar n$ and $\sigma_{\rm sat}^2=\int dn_h\,\lambda_s\sigma_v^2(M)/ [(aH)^2\int dn_h\,\lambda_s]$, where $\sigma_v(M)$ is the one-dimensional virial velocity dispersion of ref.~\cite{Evrard:2007py}. We convert virial masses to $M_{200c}$ assuming an NFW profile with $c_{\rm vir}=5$. Assuming independent central and Poisson satellite occupations at fixed host mass gives $\bar n P_{\rm 1h}(0)=\bar n^{-1}\int dn_h\, [2p_c\lambda_s+\lambda_s^2]$.} 
The comparison is indicative, since the fitted coefficients weight velocity moments differently from the satellite average.

The agreement in the displacement scale thus provides support to the velocity-enhanced power counting, while the larger measured amplitude suggests that satellite pairs within individual halos may account for only part of the fitted signal. 
In particular, short-distance correlations between distinct halos can generate LOS-dependent stochastic contributions even in the absence of satellites~\cite{Baldauf:2013hka,Chen:2026wwd}. 
We therefore adopt order-unity priors on the velocity-enhanced stochastic coefficients without imposing an additional suppression by the satellite fraction.
Strictly speaking, the scale suppressing the stochastic contribution to the renormalisation of velocity moments can be yet another length scale, different than $\km^{-1}$ and $\kr^{-1}$.
Also, naturalness arguments may not work for higher moments because of possible cancelations from UV contributions to the coefficients.
We therefore employ a semi-empirical approach to the size of the prior, and leave more detailed considerations to future work.

\subsubsection{Loop stochastic contributions} \label{app:loop_noise}

The base \PyBird~implementation is to include all terms that are needed for the full UV renormalisation of the one-loop power spectrum and one-loop bispectrum (plus some NNLO redshift-space terms discussed above).  However, for regimes that are shot-noise dominated,~\ie~have a small $\bar n_g$, higher-order stochastic terms may be more important than the corresponding loops that they would be renormalising.  Here, we consider one such possibility, which was considered in \cite{Bakx:2025pop}, which are terms in the bispectrum schematically of the form $P_{1\text{-loop}} / \bar n_g$, which naively would renormalise a two-loop bispectrum term.  In this appendix, we focus on the lowest order in derivatives contribution of the form $P_{1\text{-loop}} / \bar n_g$, and we comment on terms of the form $k^2 P_{11} / \bar n_g$ at the end of this section.  Ultimately, our results here match the most recent arXiv version of \cite{Bakx:2025pop}, but are valid at all orders in the power spectrum at leading order in derivatives. 
As discussed below, we find that at one-loop order these additional contributions are largely degenerate with the stochastic terms already included in our model and have a negligible impact on cosmological inference from the PT challenge simulations.

\paragraph{Derivation} Let us decompose all fields into response terms (containing no stochastic fields, using the label `res.'), and stochastic terms (containing a stochastic field and zero or more long-wavelength fields, using the label `$\epsilon$').  Then, the redshift-space bispectrum can be expanded as
\begin{align}
\begin{split} \label{stochbispdecomp} 
\langle [ \delta_{r,g} ]_R [ \delta_{r,g} ]_R [ \delta_{r,g} ]_R \rangle ' & = \langle [ \delta_{r,g,\text{res.}} ]_R [ \delta_{r,g,\text{res.}} ]_R [ \delta_{r,g,\text{res.}} ]_R \rangle ' \\
& \quad + \left( \langle [ \delta_{r,g,\text{res.}} ]_R [ \delta_{r,g,\text{res.}} ]_R [ \delta_{r,g,\epsilon} ]_R \rangle ' + \text{2 perms.} \right) \\
& \quad + \left( \langle [ \delta_{r,g,\text{res.}} ]_R [ \delta_{r,g,\epsilon} ]_R [ \delta_{r,g,\epsilon} ]_R \rangle ' + \text{2 perms.} \right) \\
& \quad + \langle [ \delta_{r,g,\epsilon} ]_R [ \delta_{r,g,\epsilon} ]_R [ \delta_{r,g,\epsilon} ]_R \rangle ' \ .
\end{split}
\end{align}
The first line is the normal response bispectrum, and the second line is zero because $\langle [ \delta_{r,g,\epsilon} ]_R  \rangle_\epsilon = 0$ because we assume that the stochastic fields have a vanishing one-point function.  The third line is the one that contains the term like $P_{1\text{-loop}} / \bar n_g$.   The last line gives a term proportional to $1/\bar n_g^2$, which is not of the form that we are interested in for this appendix, but we keep it for completion below.  

Looking at the redshift-space map \eqn{rssexpform} and taking the zeroth order in derivatives contributions, we have
\be
[ \delta_{r,g,\epsilon} ]_R ( \kvec , \hat z , a ) \Big|_{0D} = \int d^3 x \, e^{ - i \kvec \cdot \xvec } \exp \left( - \frac{ i \, ( \kvec \cdot \hat z ) \, \hat z^i v^i_0 ( \xvec , a ) }{ a H } \right) [ \delta_{g,\epsilon} ]_R ( \xvec , a ) \Big|_{0D} \ .
\ee
Focusing on the contribution with two stochastic fields, we can write
\begin{align}
\begin{split}
& \left\langle [ \delta_{r,g,\text{res.}} ]_R ( \kvec_1 , \hat z , a ) [ \delta_{r,g,\epsilon} ]_R ( \kvec_2 , \hat z , a ) [ \delta_{r,g,\epsilon} ]_R ( \kvec_3 , \hat z , a ) \right\rangle ' \\
& = \left\langle [ \delta_{r,g,\text{res.}} ]_R ( \kvec_1 , \hat z , a ) \left\langle [ \delta_{r,g,\epsilon} ]_R ( \kvec_2 , \hat z , a ) [ \delta_{r,g,\epsilon} ]_R ( \kvec_3 , \hat z , a ) \right\rangle_\epsilon \right\rangle_L ' \ ,
\end{split}
\end{align}
where $\langle \dots \rangle_\epsilon$ denotes the average over the stochastic fields at fixed long-wavelength fields, and $\langle \dots \rangle_L$ denotes the subsequent average over the long-wavelength fields.  So we see that we must first compute $ \left\langle [ \delta_{r,g,\epsilon} ]_R ( \kvec_2 , \hat z , a ) [ \delta_{r,g,\epsilon} ]_R ( \kvec_3 , \hat z , a ) \right\rangle_\epsilon $.\footnote{Notice that, since we have not yet averaged over the long-wavelength fields, this two-point function is not in general proportional to $\delta_D^{(3)}(\kvec_2 + \kvec_3)$.}

Since $v_0^i$ contains no stochastic fields, we can take the stochastic average of the product of two such fields to obtain
\begin{align}
\begin{split}
& \left\langle [ \delta_{r,g,\epsilon} ]_R ( \kvec_2 , \hat z , a ) [ \delta_{r,g,\epsilon} ]_R ( \kvec_3 , \hat z , a ) \right\rangle_\epsilon \Big|_{0D} \\
& = \int d^3 x \, d^3 y \, e^{-i \kvec_2 \cdot \xvec - i \kvec_3 \cdot \yvec} \exp \left( - \frac{i \, \hat z^i}{aH} \left[ ( \kvec_2 \cdot \hat z ) v_0^i ( \xvec , a ) + ( \kvec_3 \cdot \hat z ) v_0^i ( \yvec , a ) \right] \right) \\
& \hspace{1in} \times \left\langle [ \delta_{g,\epsilon} ]_R ( \xvec , a ) [ \delta_{g,\epsilon} ]_R ( \yvec , a ) \right\rangle_\epsilon \Big|_{0D} \ ,
\end{split}
\end{align}
and we see that we must now compute $\left\langle [ \delta_{g,\epsilon} ]_R ( \xvec , a ) [ \delta_{g,\epsilon} ]_R ( \yvec , a ) \right\rangle_\epsilon$ to zero order in derivatives.  

To compute the remaining stochastic average, we start with the general non-local-in-time bias expansion of the stochastic part of the galaxy overdensity, which at leading order in derivatives is given by
\begin{align}
\begin{split} \label{stochbiasexp}
[ \delta_{g,\epsilon} ]_R ( \xvec , t ) \Big|_{0D} & = \sum_{m=0}^\infty \sum_{X_1,\dots,X_m \in \{ r,p \}} \int_{\tin}^t dt_1 \cdots \int_{\tin}^t dt_m \\
& \quad \times \epsilon_{m+1,X_1 \cdots X_m}^{i_1 j_1 \cdots i_m j_m} ( t , t_1 , \dots , t_m ; \xfl ( \xvec , t , \tin ) , \tin ) \prod_{a=1}^m X_a^{i_a j_a} ( \xfl ( \xvec , t , t_a ) , t_a ) \ ,
\end{split}
\end{align}
where the $m=0$ term is simply $\epsilon_1 ( t ; \xfl ( \xvec , t , \tin ) , \tin )$.  Here, we have defined
\be
r^{ij} \equiv \frac{\partial_i \partial_j}{\partial^2} \delta \andd p^{ij} \equiv - \frac{\partial_i v^j}{a H f} \ ,
\ee
and the fluid element is given by
\be
\xfl ( \xvec , t , t' ) = \xvec - \int_{t'}^t dt'' \, \frac{\vec v ( \xfl ( \xvec , t , t'' ) , t'' )}{a(t'')} \ .
\ee
The stochastic fields in \eqn{stochbiasexp} transform as Galilean scalars in their arguments $( \xfl ( \xvec , t , \tin ) , \tin )$.  We assume that they have completely local correlations at the initial time $\tin$, when the long-wavelength displacements are negligible, and that their dependence on the long-wavelength fields arises solely through transport along the fluid trajectory.  Thus, defining $\xvec_{\rm in} \equiv \xfl ( \xvec , t , \tin )$ and $\yvec_{\rm in} \equiv \xfl ( \yvec , t , \tin )$, we have, at leading order in derivatives,
\begin{align}
\begin{split} \label{stochcorrinitial}
& \left\langle \epsilon_{m+1,X_1 \cdots X_m}^{i_1 j_1 \cdots i_m j_m} ( t , t_1 , \dots , t_m ; \xvec_{\rm in} , \tin ) \epsilon_{n+1,Y_1 \cdots Y_n}^{k_1 l_1 \cdots k_n l_n} ( t , t'_1 , \dots , t'_n ; \yvec_{\rm in} , \tin ) \right\rangle_\epsilon \\
& \quad = C_{m+1,n+1;X_1 \cdots X_m,Y_1 \cdots Y_n}^{i_1 j_1 \cdots i_m j_m k_1 l_1 \cdots k_n l_n} ( t , t_1 , \dots , t_m , t'_1 , \dots , t'_n ) \delta_D^{(3)} ( \xvec_{\rm in} - \yvec_{\rm in} ) \ ,
\end{split}
\end{align}
where the $C$'s are arbitrary time-dependent isotropic tensors constructed from products of Kronecker deltas.

Using \eqn{stochcorrinitial} in \eqn{stochbiasexp}, we thus obtain
\begin{align}
\begin{split} \label{stochcorrinitial2}
& \left\langle [ \delta_{g,\epsilon} ]_R ( \xvec , t ) [ \delta_{g,\epsilon} ]_R ( \yvec , t ) \right\rangle_\epsilon \Big|_{0D} \\
& = \delta_D^{(3)} ( \xvec_{\rm in} - \yvec_{\rm in} ) \sum_{m,n=0}^\infty \sum_{\substack{X_1,\dots,X_m \in \{r,p\} \\ Y_1,\dots,Y_n \in \{r,p\}}} \int_{\tin}^t dt_1 \cdots \int_{\tin}^t dt_m \int_{\tin}^t dt'_1 \cdots \int_{\tin}^t dt'_n \\
& \quad \times C_{m+1,n+1;X_1 \cdots X_m,Y_1 \cdots Y_n}^{i_1 j_1 \cdots i_m j_m k_1 l_1 \cdots k_n l_n} ( t , t_1 , \dots , t_m , t'_1 , \dots , t'_n ) \\
& \quad \times \prod_{a=1}^m X_a^{i_a j_a} ( \xfl ( \xvec , t , t_a ) , t_a ) \prod_{b=1}^n Y_b^{k_b l_b} ( \xfl ( \yvec , t , t'_b ) , t'_b ) \ .
\end{split}
\end{align}
Next, we would like to express the Dirac delta function in \eqn{stochcorrinitial2} in terms of the final positions of the fluid elements.  To do so, defining $\vec X(t') \equiv \xfl ( \xvec , t , t' )$ and $\vec Y(t') \equiv \xfl ( \yvec , t , t' )$, we have
\be
\frac{d X^i(t')}{dt'} = \frac{v^i ( \vec X(t') , t' )}{a(t')} \andd \frac{d Y^i(t')}{dt'} = \frac{v^i ( \vec Y(t') , t' )}{a(t')} \ ,
\ee
so that
\begin{align}
\begin{split}
\frac{d}{dt'} \delta_D^{(3)} ( \vec X(t') - \vec Y(t') ) & = \frac{1}{a(t')} \left( v^i ( \vec X(t') , t' ) - v^i ( \vec Y(t') , t' ) \right) \frac{\partial}{\partial X^i} \delta_D^{(3)} ( \vec X(t') - \vec Y(t') ) \\
& = - \frac{\partial_i v^i ( \vec X(t') , t' )}{a(t')} \delta_D^{(3)} ( \vec X(t') - \vec Y(t') ) \ ,
\end{split}
\end{align}
where in the second line we have used that
\be
\frac{\partial}{\partial X^i} \left[ \left( v^i ( \vec X , t' ) - v^i ( \vec Y , t' ) \right) \delta_D^{(3)} ( \vec X - \vec Y ) \right] = 0 \ .
\ee
Integrating from $\tin$ to $t$, and using that $\vec X(t) = \xvec$ and $\vec Y(t) = \yvec$, we obtain
\be \label{stochdeltatransform}
\delta_D^{(3)} ( \xvec_{\rm in} - \yvec_{\rm in} ) = \delta_D^{(3)} ( \xvec - \yvec ) \exp \left[ \int_{\tin}^t dt' \, \frac{\partial_i v^i ( \xfl ( \xvec , t , t' ) , t' )}{a(t')} \right] \ .
\ee
Finally, using the dark-matter continuity equation
\be
\frac{d}{dt'} \log \left[ 1 + \delta ( \xfl ( \xvec , t , t' ) , t' ) \right] = - \frac{\partial_i v^i ( \xfl ( \xvec , t , t' ) , t' )}{a(t')} \ ,
\ee
we can write \eqn{stochdeltatransform} as
\be \label{stochdeltafinal}
\delta_D^{(3)} ( \xvec_{\rm in} - \yvec_{\rm in} ) = \frac{1 + \delta ( \xvec_{\rm in} , \tin )}{1 + \delta ( \xvec , t )} \delta_D^{(3)} ( \xvec - \yvec ) \quad \longrightarrow \quad \frac{1}{1 + \delta ( \xvec , t )} \delta_D^{(3)} ( \xvec - \yvec ) \ ,
\ee
where in the last step we have taken $\tin$ sufficiently early that the initial long-wavelength perturbations are negligible.

Plugging \eqn{stochdeltafinal} back into \eqn{stochcorrinitial2}, we obtain
\begin{align}
\begin{split} \label{stochcorrfinal}
& \left\langle [ \delta_{g,\epsilon} ]_R ( \xvec , t ) [ \delta_{g,\epsilon} ]_R ( \yvec , t ) \right\rangle_\epsilon \Big|_{0D} \\
& = \frac{\delta_D^{(3)} ( \xvec - \yvec )}{1 + \delta ( \xvec , t )} \sum_{m,n=0}^\infty \sum_{\substack{X_1,\dots,X_m \in \{r,p\} \\ Y_1,\dots,Y_n \in \{r,p\}}} \int_{\tin}^t dt_1 \cdots \int_{\tin}^t dt_m \int_{\tin}^t dt'_1 \cdots \int_{\tin}^t dt'_n \\
& \quad \times C_{m+1,n+1;X_1 \cdots X_m,Y_1 \cdots Y_n}^{i_1 j_1 \cdots i_m j_m k_1 l_1 \cdots k_n l_n} ( t , t_1 , \dots , t_m , t'_1 , \dots , t'_n ) \\
& \quad \times \prod_{a=1}^m X_a^{i_a j_a} ( \xfl ( \xvec , t , t_a ) , t_a ) \prod_{b=1}^n Y_b^{k_b l_b} ( \xfl ( \xvec , t , t'_b ) , t'_b ) \ ,
\end{split}
\end{align}
where we have used the Dirac delta function to replace $\yvec$ by $\xvec$ in the arguments of the $Y_b$'s.  Now, since the $C$'s are isotropic tensors constructed from products of Kronecker deltas, the sums in \eqn{stochcorrfinal} simply generate all possible scalar contractions of products of $r^{ij}$ and $p^{ij}$ evaluated at arbitrary times along the same fluid trajectory.  Thus, we recognise precisely the same non-local-in-time bias expansion that appears in the response contribution to the galaxy overdensity $[ \delta_{g,\text{res.}} ]_R$ at leading order in derivatives.  We can therefore write
\be \label{stochcorreff}
\left\langle [ \delta_{g,\epsilon} ]_R ( \xvec , t ) [ \delta_{g,\epsilon} ]_R ( \yvec , t ) \right\rangle_\epsilon \Big|_{0D} = D(a)^4 \frac{c_1^{\rm St}}{\bar n_g} \delta_D^{(3)} ( \xvec - \yvec ) \left[ 1 + \mathcal{O}_{\delta_\epsilon}^{\text{res.}, 0D} ( \xvec , t ) \right] \ ,
\ee
where $\mathcal{O}^{\text{res.}, 0D}_{\delta_\epsilon} $ is simply a new, purely response, Galilean scalar bias expansion at zero derivatives, in particular the same as $[ \delta_{g,\text{res.}} ]_R$ at leading order in derivatives, with an independent set of bias coefficients $b_i^\epsilon$.
Note that we have absorbed the mean of the coefficient of the Dirac delta function into $D(a)^4 c_1^{\rm St}/\bar n_g$, so that $\langle \mathcal{O}^{\text{res.}, 0D}_{\delta_\epsilon} ( \xvec , t ) \rangle_L = 0$.  Thus, $c_1^{\rm St}$ is precisely the same renormalised parameter that appears in the constant stochastic contribution to the power spectrum in \eqn{p22stoch}. 

Plugging \eqn{stochcorreff} back into the redshift-space expression, we obtain
\begin{align}
\begin{split} \label{stochcorreffrs}
& \left\langle [ \delta_{r,g,\epsilon} ]_R ( \kvec_2 , \hat z , a ) [ \delta_{r,g,\epsilon} ]_R ( \kvec_3 , \hat z , a ) \right\rangle_\epsilon \Big|_{0D} \\
& = D(a)^4 \frac{c_1^{\rm St}}{\bar n_g} \int d^3 x \, d^3 y \, e^{-i \kvec_2 \cdot \xvec - i \kvec_3 \cdot \yvec} \exp \left( - \frac{i \, \hat z^i}{aH} \left[ ( \kvec_2 \cdot \hat z ) v_0^i ( \xvec , a ) + ( \kvec_3 \cdot \hat z ) v_0^i ( \yvec , a ) \right] \right) \\
& \hspace{1in} \times \delta_D^{(3)} ( \xvec - \yvec ) \left[ 1 + \mathcal{O}^{\text{res.}, 0D}_{\delta_\epsilon} ( \xvec , a ) \right] \\
& = D(a)^4 \frac{c_1^{\rm St}}{\bar n_g} \int d^3 x \, e^{-i ( \kvec_2 + \kvec_3 ) \cdot \xvec} \exp \left( - \frac{i \, ( ( \kvec_2 + \kvec_3 ) \cdot \hat z ) \, \hat z^i v_0^i ( \xvec , a )}{aH} \right) \left[ 1 + \mathcal{O}^{\text{res.}, 0D}_{\delta_\epsilon} ( \xvec , a ) \right] \ .
\end{split}
\end{align}
Now, comparing with \eqn{rssexpform}, we recognise precisely the redshift-space map of a biased tracer with real-space, purely response, overdensity $\mathcal{O}^{\text{res.}, 0D}_{\delta_\epsilon}$ at leading order in derivatives.  Thus, for $\kvec_2 + \kvec_3 \neq 0$, we can write
\be \label{stochcorreffrs2}
\left\langle [ \delta_{r,g,\epsilon} ]_R ( \kvec_2 , \hat z , a ) [ \delta_{r,g,\epsilon} ]_R ( \kvec_3 , \hat z , a ) \right\rangle_\epsilon \Big|_{0D} = D(a)^4 \frac{c_1^{\rm St}}{\bar n_g} \mathcal{O}^{\text{res.}, 0D}_{\delta_{r,\epsilon}} ( \kvec_2 + \kvec_3 , \hat z , a )  \ ,
\ee
where $\mathcal{O}^{\text{res.}, 0D}_{\delta_{r,\epsilon}}$ has exactly the same perturbative expansion as $[ \delta_{r,g,\text{res.}} ]_R$ at leading order in derivatives, with the replacement $b_i \rightarrow b_i^\epsilon$.  In particular, the redshift-space kernels are given by
\be
K_n^{r,\epsilon} ( \qvec_1 , \dots , \qvec_n ; \hat z ) \equiv K_n^{r,g} ( \qvec_1 , \dots , \qvec_n ; \hat z ) \Big|_{b_i \rightarrow b_i^\epsilon} \ .
\ee
Finally, taking the remaining average over the long-wavelength fields, we obtain
\begin{align}
\begin{split} \label{stochcrossbisp}
& \left\langle [ \delta_{r,g,\text{res.}} ]_R ( \kvec_1 , \hat z , a ) [ \delta_{r,g,\epsilon} ]_R ( \kvec_2 , \hat z , a ) [ \delta_{r,g,\epsilon} ]_R ( \kvec_3 , \hat z , a ) \right\rangle ' \Big|_{0D} \\
& = D(a)^4 \frac{c_1^{\rm St}}{\bar n_g} \left\langle [ \delta_{r,g,\text{res.}} ]_R ( \kvec_1 , \hat z , a ) \mathcal{O}^{\text{res.}, 0D}_{\delta_{r,\epsilon}} ( - \kvec_1 , \hat z , a ) \right\rangle_L ' \Big|_{0D} \\
& \equiv D(a)^4 \frac{c_1^{\rm St}}{\bar n_g} P^{r,g \times \epsilon} ( k_1 , \hat k_1 \cdot \hat z , a ) \Big|_{0D} \ ,
\end{split}
\end{align}
where $P^{r,g \times \epsilon}$ is simply the cross-power spectrum of two biased tracers with bias coefficients $b_i$ and $b_i^\epsilon$, respectively.  Notice that this result holds to all orders in perturbations at leading order in derivatives.  Thus, the final expression for the zero-derivative bispectrum, at all orders in the power-spectrum loops, is 
\be \label{stochbispallorders}
B^{r,g, \epsilon} ( \kvec_1 , \kvec_2 , \kvec_3 , \hat z , a ) \Big|_{0D} =  D(a)^4 \frac{c_1^{\rm St}}{\bar n_g} \left( P^{r,g \times \epsilon} ( k_1 , \hat k_1 \cdot \hat z , a ) \Big|_{0D} + \text{2 perms.} \right) + D(a)^6 \frac{c_1^{(222)}}{\bar n_g^2} \ ,
\ee
where the last term comes from contracting three stochastic fields, which, by the same arguments as above, simply gives a constant at leading order in derivatives.

Expanding \eqn{stochcrossbisp} up to one loop, we have
\begin{align}
\begin{split} \label{stochcrosspower}
P^{r,g \times \epsilon} ( k , \hat k \cdot \hat z , a ) \Big|_{0D} & = D(a)^2 P_{11}^{r,g \times \epsilon} ( k , \hat k \cdot \hat z ) \\
& \quad + D(a)^4 \left( P_{22}^{r,g \times \epsilon} ( k , \hat k \cdot \hat z ) + P_{13}^{r,g \times \epsilon} ( k , \hat k \cdot \hat z ) \right) + \dots \ ,
\end{split}
\end{align}
where
\begin{align}
\begin{split} \label{stochcrosspowerterms}
P_{11}^{r,g \times \epsilon} ( k , \hat k \cdot \hat z ) & = K_1^{r,g} ( \kvec ; \hat z ) K_1^{r,\epsilon} ( \kvec ; \hat z ) P_{11} ( k ) \\
& = \left( b_1 + f ( \hat k \cdot \hat z )^2 \right) \left( b_1^\epsilon + f ( \hat k \cdot \hat z )^2 \right) P_{11} ( k ) \ , \\
P_{22}^{r,g \times \epsilon} ( k , \hat k \cdot \hat z ) & = 2 \int_{\qvec} K_2^{r,g} ( \qvec , \kvec - \qvec ; \hat z ) K_2^{r,\epsilon} ( \qvec , \kvec - \qvec ; \hat z ) P_{11} ( q ) P_{11} ( | \kvec - \qvec | ) \ , \\
P_{13}^{r,g \times \epsilon} ( k , \hat k \cdot \hat z ) & = 3 P_{11} ( k ) \int_{\qvec} P_{11} ( q ) \Big( K_1^{r,g} ( \kvec ; \hat z ) K_3^{r,\epsilon} ( \kvec , \qvec , - \qvec ; \hat z ) \\
& \hspace{1.65in} + K_1^{r,\epsilon} ( \kvec ; \hat z ) K_3^{r,g} ( \kvec , \qvec , - \qvec ; \hat z ) \Big) \ .
\end{split}
\end{align}
In particular, matching with the tree-level \eqn{b321barexpand}, this gives
\be \label{b1epsilonmatch}
b_1^\epsilon = \frac{2 c_6^{\rm St}}{c_1^{\rm St}} - 1 \ .
\ee
The other stochastic bias parameters, namely $b_2^\epsilon$, $b_5^\epsilon$, and $b_3^\epsilon + 15 b_8^\epsilon$, are new free parameters, which matches \cite{Bakx:2025pop}.

\paragraph{UV limits} One may wonder whether including these one-loop contributions requires additional counterterms.
After renormalisation of the leading-order biases, their UV limits take the form
\begin{align}
    P_{13}^{r,g\times\epsilon}(k,\mu)\big|_{\rm UV} &= k^2 P_{11}(k)\sum_{m=0}^{3} a_{2m}\mu^{2m} + \mathcal O(k^4 P_{11}) \, , \nonumber\\
    P_{22}^{r,g\times\epsilon}(k,\mu)\big|_{\rm UV} &= a'_0 + k^2(a'_2+a'_4\mu^2) + \mathcal O(k^4) \, .
\end{align}
Upon summing over permutations, the latter contributions are readily absorbed by the pure stochastic terms of \eqn{b222hstoch}, since momentum conservation implies $2\sum_{i<j}k_{iz}k_{jz}=-\sum_i k_i^2\mu_i^2$.
For the former, notice that the kernels of eq.~(D.11) of ref.~\cite{DAmico:2022ukl} satisfy
\begin{align}
    e_9^{\rm St} &= -\frac{k_1^2}{\km^2} \, , \nonumber\\
    e_{11}^{\rm St}-2e_{10}^{\rm St}+e_{12}^{\rm St} &= f\frac{k_1^2}{\kr^2}\mu_1^2 \, , \nonumber\\
    e_4^{\rm St}+e_5^{\rm St} &= \frac{f^2}{2}\frac{k_1^2}{\kr^2}\mu_1^2(1-f\mu_1^2) \, .
\end{align}
Hence, the stochastic basis of \eqn{b321barexpand} contains the three structures $k_1^2P_{11}(k_1)(b_1+f\mu_1^2)\mathcal L_\ell(\mu_1)$, with $\ell=0,2,4$.
Since $b_1+f\mu_1^2$ is strictly positive, these three structures remain linearly independent upon projection onto the same multipoles. 
They therefore suffice to absorb the UV contributions of $P_{13}^{r,g\times\epsilon}$ to all multipoles up to $\ell=4$.
Consequently, no additional counterterms are required at this order for the multipoles considered here.

\paragraph{Two-derivative counterterms} We finally consider the counterterm contributions of order $k^2P_{11}/\bar n_g$.
From \eqn{stochbispdecomp}, the $k^2$ contributions we are interested in come from
\begin{align}
\begin{split} \label{stochbispdecomp2d} 
 \left\langle [ \delta_{r,g,\text{res.}} ]_R [ \delta_{r,g,\epsilon} ]_R [ \delta_{r,g,\epsilon} ]_R \right\rangle ' \Big|_{2D} & =   \left\langle [ \delta_{r,g,\text{res.}} ]_R \langle [ \delta_{r,g,\epsilon} ]_R [ \delta_{r,g,\epsilon} ]_R \rangle_\epsilon \right\rangle_L '  \Big|_{2D}  \\
 & =  \left\langle [ \delta_{r,g,\text{res.}} ]_R \Big|_{0D} \langle [ \delta_{r,g,\epsilon} ]_R [ \delta_{r,g,\epsilon} ]_R \rangle_\epsilon \Big|_{2D}  \right\rangle_L '    \\
 & \qquad +  \left\langle [ \delta_{r,g,\text{res.}} ]_R \Big|_{2D}  \langle [ \delta_{r,g,\epsilon} ]_R [ \delta_{r,g,\epsilon} ]_R \rangle_\epsilon \Big|_{0D}   \right\rangle_L '  \ .
\end{split}
\end{align}
Thus, there are two ways to generate such terms.  The first is to include two-derivative corrections to the stochastic correlator, keeping the external response field at leading order in derivatives.  These contributions are already included in \eqn{b321barexpand}, through the functions $e_i^{\rm St}$ with $i = 2,4,5,7,\dots,13$.

The second is to include the two-derivative correction to the response field, keeping the stochastic correlator at leading order in derivatives.  This contribution is particularly simple to obtain from \eqn{stochcrossbisp}, since we need only replace the linear response field by $\delta_{r,g,2D}^{(1)}$.  Thus, using \eqn{stochcrosspowerterms} and \eqn{b1epsilonmatch}, we obtain the additional contribution
\begin{align}
\begin{split} \label{stochmixed2D}
B^{r,g,\epsilon} & \supset D(a)^8 \frac{c_1^{\rm St}}{\bar n_g} K_1^{r,g,2D} ( \kvec_1 ; \hat z ) K_1^{r,\epsilon} ( \kvec_1 ; \hat z ) P_{11} ( k_1 ) + \text{2 perms.} \\
& = \frac{D(a)^8}{\bar n_g} K_1^{r,g,2D} ( \kvec_1 ; \hat z ) \left( 2 c_6^{\rm St} + c_1^{\rm St} \left( f ( \hat k_1 \cdot \hat z )^2 - 1 \right) \right) P_{11} ( k_1 ) + \text{2 perms.} \ ,
\end{split}
\end{align}
where $K_1^{r,g,2D}$ is given in \eqn{k1rhctexpression}.  Equivalently, this contribution can be obtained directly from \eqn{b321barexpand} by keeping only the $i=1,6$ terms and replacing $K_1^{r,g}$ by $D(a)^2 K_1^{r,g,2D}$.  This agrees with the $\mathcal{O}(k^2)$ part of eq.~(83) of \cite{Bakx:2025pop} and introduces no new free parameters.  These are again terms that would be needed for a consistent two-loop renormalisation. 
{Although this contribution need not be degenerate with the stochastic basis of \eqn{b321barexpand} at the level of the full angular-dependent bispectrum (see footnote~6 of ref.~\cite{Bakx:2025pop}), it has precisely the angular and scale dependence required to renormalise the leading $k^2$ UV contribution from the contraction proportional to $K_1^{r,\epsilon} K_3^{r,g}$ in \eqn{stochcrosspowerterms}.  The other contraction, proportional to $K_1^{r,g} K_3^{r,\epsilon}$, can already be renormalised by the stochastic terms in \eqn{b321barexpand}, even before projection onto multipoles.}
It is therefore degenerate with the stochastic terms of \eqn{b321barexpand} upon projection onto $\ell = 0,2,4$, and simply shifts the corresponding coefficients $c_i^{\rm St}$.
We therefore do not include this contribution explicitly in our standard analyses.

\paragraph{Implementation}
The one-loop contribution to \eqn{stochbispallorders}, $\bar n_g^{-1}\sum_{i=1}^3 P_{22+13}^{r,g\times\epsilon}(k_i,\hat k_i\cdot\hat z)$, is optionally included in \PyBird.
Defining $g_3\equiv b_3+15b_8$ and $g_3^\epsilon\equiv b_3^\epsilon+15b_8^\epsilon$, this contribution is linear in $c_1^{\rm St}$, $c_6^{\rm St}$ and the three additional combinations $c_1^{\rm St}b_2^\epsilon$, $c_1^{\rm St}b_5^\epsilon$ and $c_1^{\rm St}(g_3^\epsilon+g_3)$, up to a single product of analytically marginalised parameters, $g_3\,c_1^{\rm St}(b_1^\epsilon-b_1)$.
To preserve the linear dependence on the marginalised parameters, we promote this product to an independent amplitude, whose physical value vanishes in the Poisson limit, $b_i^\epsilon=b_i$.
We analytically marginalise over the four additional amplitudes with zero-centred Gaussian priors of widths $5$, $5$, $5$ and $25$, respectively.

\begin{figure}[ht!]
\centering
\includegraphics[width=\textwidth]{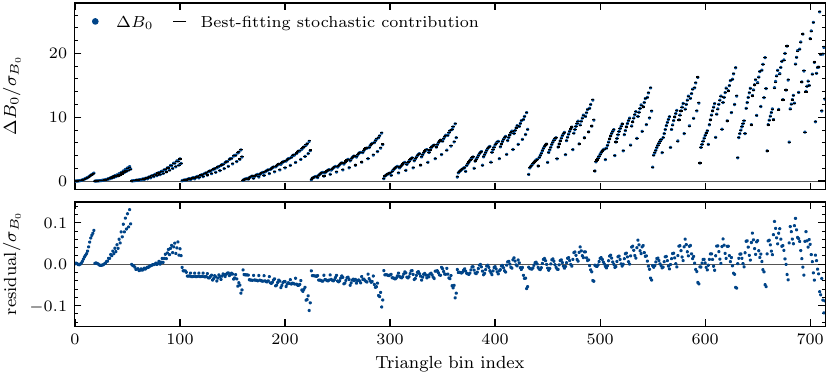}
\caption{\small \textbf{Degeneracy of the mixed stochastic one-loop contribution with the leading stochastic terms} --
Additional one-loop contributions $\Delta B_0$ to the bispectrum monopole at the best fit to the PT challenge simulations compared to their projection onto the stochastic terms already included in our model (\textit{top}), and their relative differences (\textit{bottom}).  
The projection onto our already included stochastic terms (called best-fitting stochastic contribution in the plot) is performed jointly over $P_0+P_2+B_0+B_2$ up to $k_{\rm max}=0.20\,\hinvMpc$, accounting for the full covariance and the priors on the stochastic parameters, with all other parameters held fixed. }
\label{fig:stoch_loop_degeneracy}
\end{figure}

\paragraph{Impact on cosmological inference} While the above degeneracies are exact for the UV contributions, they can extend approximately to the finite parts of the loop integrals over the range of scales probed by the data.
This is illustrated in fig.~\ref{fig:stoch_loop_degeneracy} for the PT challenge simulations of sec.~\ref{sec:simulations}, considering the combination $P_0+P_2+B_0+B_2$ at $k_{\rm max}=0.20\,\hinvMpc$. 
At the best fit, the additional one-loop contribution $\Delta B$ reaches $27\sigma$ per triangle in the monopole.
Holding its amplitudes fixed at their best-fit values, we quantify how much of $\Delta B$ can be absorbed by varying the remaining EFT parameters.
Remarkably, refitting only the stochastic parameters already present in our model reduces the residual to $\lesssim 0.13\sigma$ per triangle, shifting their best-fit values by at most $0.4$ times their prior widths (and the constant noise $d_1$ by $1.4$), with the corresponding $\chi^2$ decreasing from $\sim 8.5\times 10^4$ to $3.3$, and further to $2.2$ upon refitting all analytically marginalised parameters.\footnote{The extent of the degeneracy depends on the stochastic amplitudes. In the Poisson limit, $e_1=1$ and $b_i^\epsilon=b_i$, the corresponding $\chi^2$ values are $\sim 2.4\times 10^5$, $25$ and $13$, respectively.}

Accordingly, including these contributions in the fit lowers the minimum $\chi^2$ by only $2.2$ at fixed cosmology and $1.9$ when varying the cosmology, at the cost of four additional parameters.
The posterior means of $\omega_{\rm cdm}$, $h$ and $\ln(10^{10}A_s)$ shift by at most $0.05\sigma$, while their marginalised uncertainties change by at most $4\%$.
We therefore neglect these contributions in our baseline analysis.

%
%

\section{Details on EFT parameters}

\subsection{Regularisation scheme and naturalness}
\label{app:renormalisation}

For typical input linear power spectra relevant in cosmology (close to the preferred $\Lambda$CDM spectrum), at one-loop order the loop-integral contributions in the power spectrum and bispectrum are numerically convergent in the UV. 
One could be tempted, whether or not the loop integrals happen to be numerically convergent for a given input linear propagator, to systematically remove the UV-sensitive part of the integral, as it is standard practice in QFT, such that the theory remains well defined irrespective of the `in-state'. 
At one-loop order, the UV-sensitivity can be removed at the integrand level \emph{à la} BPH renormalisation, 
\begin{equation}\label{eq:BPH}
P_{\rm 1loop}\big|_{\rm R} = \int d^3q \left[ \mathcal{K}(\pmb{k}, \pmb{q}) - \lim_{ \frac{k}{q} \rightarrow 0} \mathcal{K}(\pmb{k}, \pmb{q}) \right] \, , 
\end{equation}
or equivalently, at the integral level with UV subtraction when adopting a finite cutoff $\Lambda$, since, for $\Lambda$ sufficiently large, 
\begin{equation}\label{eq:UVsub}
P_{\rm 1loop}\big|_{\rm R}  = \int^\Lambda dq \, q^2 \int d^2 \hat q \, \mathcal{K}(\pmb{k}, \pmb{q})  - \int^\Lambda dq \, q^2 \lim_{ \frac{k}{q} \rightarrow 0} \int d^2 \hat q \,  \mathcal{K}(\pmb{k}, \pmb{q}) \ .
\end{equation}
While this is an elegant choice from a theory perspective, in practice, it may lead to undesirable aspects in the fit to data. 
The reason is that, sometimes, due to the peculiar shape of the linear propagator $P_{11}(q)$ peaking at $q < k_{\rm NL}$,
\begin{equation}\label{eq:MOTN}
\int_0^{\Lambda_*} dq \, q^2 \lim_{ \frac{k}{q} \rightarrow 0} \int d^2 \hat q \, \mathcal{K}(\pmb{k}, \pmb{q}) > \int^\Lambda_{\Lambda_*} dq \, q^2 \lim_{ \frac{k}{q} \rightarrow 0} \int d^2 \hat q \, \mathcal{K}(\pmb{k}, \pmb{q}) \ , \quad \text{ for } \Lambda_* \sim k_{\rm NL} \ .
\end{equation}
Therefore, naively removing UV-sensitive pieces as in eq.~\eqref{eq:UVsub} removes also the loop-integral contributions from $0$ to $\sim k_{\rm NL}$, which are indeed calculable within the EFT. 
If this piece happens to be numerically large ($> \mathcal{O}(1)$),  we may end up removing a piece that is larger than the UV-sensitive part (from $\sim k_{\rm NL}$ to $\infty$) that we want to get rid off! 
All this, of course, is not in contradiction with the fact that we work in an EFT, quite the contrary.   Any choice of regularisation of the UV can be made consistent as long as everything is defined properly.  However, different regularisation schemes can give vastly different natural values of the EFT parameters.  

This distinction is inconsequential if the EFT parameters are marginalised with an unrestricted prior, since the change of scheme amounts to a redefinition of the parameter basis.  It becomes important, however, when we choose priors on the parameters in a Bayesian analysis, since the prior width should reflect the natural size of that parameter.\footnote{Ideally, one would like to put priors on the physical observables themselves, rather than individual scheme-dependent parameters.  This is the idea of the so-called perturbativity prior  \cite{Braganca:2023pcp,DAmico:2022gki}, where one demands that the EFT parameters are such that the loop expansion is perturbative.  This method is scheme-independent since is based on comparing different contributions to the full observables.}  In particular, it is very convenient to work in a regularisation scheme where the dimensionless EFT coefficients are $\sim \mathcal{O}(1)$.

In the following simplified example, we can explicitly show how our regularisation scheme works for the $k^0$ and $k^2$ deterministic terms.  Letting $\Lambda \gg \knl$ be the UV cutoff of our theory, we assume that the deterministic one-loop power spectrum depends on the bare bias parameter $\bar b_1 ( \Lambda)$, and the bare higher-derivative EFT parameter $\bar c ( \Lambda)$,~\ie 
\be \label{1loopprg}
P^{r,g}  = P_{11}^{r,g} [\bar b_1 ( \Lambda) ] + \epsilon P_{13}^{r,g} [ \bar b_1 ( \Lambda) , \Lambda] + \epsilon P_{13}^{r,g,2D} [\bar b_1 ( \Lambda )  , \bar c ( \Lambda) ] + \epsilon P^{r,g}_{\langle \delta_g \rangle} [ \bar b_1 ( \Lambda ) ,0, \Lambda ]  \ ,
\ee
where we have also introduced $\epsilon$ to count perturbative orders.  The tadpole contribution, which enforces $\langle \delta_g \rangle = 0$, is explicitly an integral from $0$ to $\Lambda$ of the linear power spectrum.  For general lower limit $\Lambda_1$ and upper limit $\Lambda$, we write $P^{r,g}_{\langle \delta_g \rangle} [ \bar b_1 ( \Lambda ) ,\Lambda_1, \Lambda ] $.
Since the loop integral $P_{13}^{r,g}$ depends explicitly on $\Lambda$, we need to regulate the UV with some scheme.  Here, we choose to regulate the $k^0$ and $k^2$ parts of the UV by removing the region of the integral above some regularisation scales $M_{0D}$ and $M_{2D}$ respectively (see \cite{Anastasiou:2025jsy}).  Writing the loop as
\be
P_{13}^{r,g} [ \bar b_1 ( \Lambda) , \Lambda ] (k ) = P_{11} ( k ) \int_{\qvec}^\Lambda p_{13}^{r,g} [ \bar b_1 ( \Lambda ) ] ( \kvec , \qvec )  P_{11} ( q ) 
\ee
and expanding the integrand for small $k$ and doing the angular integral 
\be
\int \frac{d^2 \hat q}{4 \pi }p_{13}^{r,g} [ \bar b_1 ( \Lambda ) ] ( \lambda \kvec , \qvec )  = \lambda^0 p_{13}^{r,g, k^0} [ \bar b_1 ( \Lambda ) ]  + \lambda^2 \frac{k^2}{q^2}  p_{13}^{r,g, k^2} [ \bar b_1 ( \Lambda ) ]  + \mathcal{O}(\lambda^4)  \ ,
\ee
we can define the UV regulated integral
\begin{align}
\begin{split} \label{pregints}
P_{13}^{r,g, \text{UV-reg}} [ \bar b_1 ( \Lambda ) , M_{0D}, M_{2D}] (k) & = P_{13}^{r,g} [ \bar b_1 ( \Lambda) , \Lambda](k)  \\
& -  P_{11}(k)\int_{\qvec}^\Lambda p_{13}^{r,g, k^0} [ \bar b_1 ( \Lambda ) ]  P_{11}( q )  \Theta_H ( q^2 - M_{0D}^2 )  \\
& - P_{11}(k) \int_{\qvec}^\Lambda  \frac{k^2}{q^2} p_{13}^{r,g, k^2} [ \bar b_1 ( \Lambda ) ] P_{11}(q) \Theta_H ( q^2 - M_{2D}^2 ) \ , 
\end{split}
\end{align}
where we have introduced the $\Theta_H$ functions to screen potentially large contributions from $q < M$.  One has wide freedom to define the UV regulated loop integrals, and this choice is essentially the choice of the regularisation scheme; ours depends on the two parameters $M_{0D}$ and $M_{2D}$.  

Next we define the regulated bias parameter $b_1 ( M_{0D})$ and EFT parameter $c ( M_{2D})$ in terms of the bare parameters
\be
\bar b_1 ( \Lambda ) = b_1 ( M_{0D}) +  \epsilon \,  \delta b_1 ( M_{0D}, \Lambda ) \andd  \bar c ( \Lambda ) = c ( M_{2D}) + \delta c ( M_{2D}, \Lambda )  \ .
\ee
Plugging this into \eqn{1loopprg} and expanding to $\mathcal{O}(\epsilon)$, we have
\begin{align}
\begin{split}
P^{r,g} (k) & \approx  P_{11}^{r,g} [ b_1 ( M_{0D} ) ] (k)+ \epsilon \, \delta b_{1}( M_{0D} , \Lambda)  \frac{\partial P_{11}^{r,g} [ b_1 ( M_{0D} ) ] (k)}{ \partial b_1}  + \epsilon P^{r,g}_{\langle \delta_g \rangle} [  b_1 ( M_{0D} ) , 0, \Lambda ] (k) \\
& + \epsilon P_{13}^{r,g, \text{UV-reg}} [  b_1 ( M_{0D} ) , M_{0D}, M_{2D}] (k)  \\
& \qquad + \epsilon P_{11}(k)\int_{\qvec}^\Lambda p_{13}^{r,g, k^0} [ b_1 ( M_{0D} ) ] P_{11}( q )  \Theta_H ( q^2 - M_{0D}^2 )  \\
& \qquad + \epsilon P_{11}(k) \int_{\qvec}^\Lambda  \frac{k^2}{q^2} p_{13}^{r,g, k^2} [ b_1 ( M_{0D} )  ] P_{11}(q) \Theta_H ( q^2 - M_{2D}^2 ) \\
& + \epsilon P_{13}^{r,g,2D} [ b_1 ( M_{0D} )  , c(M_{2D}) + \delta c ( M_{2D} , \Lambda )  ] (k) \ .
\end{split}
\end{align}
The $k^0$ piece must be independent of $\Lambda$, so we must have
\begin{align}
\begin{split} \label{k0match}
0 & =  \frac{\partial}{\partial \Lambda} \Bigg( \delta b_{1}( M_{0D} , \Lambda)  \frac{\partial A_1 [ b_1 ( M_{0D} )] }{ \partial b_1} +  A_2 [  b_1 ( M_{0D} ) ,0 ,  \Lambda ] \\
& \qquad + \int_{\qvec}^\Lambda p_{13}^{r,g, k^0} [ b_1 ( M_{0D} )  ] P_{11}( q )  \Theta_H ( q^2 - M_{0D}^2 ) \Bigg) 
\end{split}
\end{align}
where we defined the coefficients $A_1$ and $A_2$ from 
\be
P_{11}^{r,g} [ b_1 ] (k) = A_1 [ b_1 ] P_{11}(k) \andd P^{r,g}_{\langle \delta_g \rangle} [  b_1, 0 ,  \Lambda ] (k) = A_2[ b_1 ,0 ,  \Lambda ] P_{11} ( k )  \ .
\ee
Now, as a function of $\Lambda$, in order to find a $\delta b_1$ to satisfy \eqn{k0match} for all multipoles in redshift space, it is crucial to include the tadpole contribution $A_2$; without it, the matching would not be possible.  However, since the integral in $A_2$ goes from $0$ to $\Lambda$, and the integral on the second line goes from $M_{0D}$ to $\Lambda$, we are left with an integral from $0$ to $M_{0D}$, which indeed is independent of $\Lambda$ as we desired.  
This leaves us with (also taking $\delta b_1(M_{0D},M_{0D}) = 0$)
\begin{align}
\begin{split} \label{k0match2}
A_2 [  b_1 ( M_{0D} ) ,0 ,  M_{0D} ]  & =   \delta b_{1}( M_{0D} , \Lambda)  \frac{\partial A_1 [ b_1 ( M_{0D} )] }{ \partial b_1} +  A_2 [  b_1 ( M_{0D} ) ,0 ,  \Lambda ] \\
& \qquad + \int_{\qvec}^\Lambda p_{13}^{r,g, k^0} [ b_1 ( M_{0D} )  ] P_{11}( q )  \Theta_H ( q^2 - M_{0D}^2 )  \ ,
\end{split}
\end{align}
and we can see from \eqn{k0match} that the form of $\delta b_1$ is
\be \label{deltab1int}
\delta b_1 ( M_{0D} , \Lambda ) \propto \int_{\qvec}^\Lambda P_{11} ( q ) \Theta_H ( q^2 - M_{0D}^2 ) \ . 
\ee

Next, defining the $A_3$ coefficient as
\be
P_{13}^{r,g,2D} [ b_1   , c   ] (k) = A_3 [ b_1, c] \frac{k^2}{\knl^2} P_{11} ( k ) 
\ee
and similarly demanding cutoff independence of the $k^2$ terms and imposing the boundary condition $\delta c(M_{2D},M_{2D}) = 0$, we find
\begin{align}
\begin{split} \label{k2match}
0 =  \frac{\delta c ( M_{2D} , \Lambda )}{\knl^2}  \frac{\partial A_3 [ b_1 ( M_{0D} )  , c(M_{2D})   ]}{ \partial c} +  \int_{\qvec}^\Lambda  \frac{1}{q^2} p_{13}^{r,g, k^2} [ b_1 ( M_{0D} ) ] P_{11}(q) \Theta_H ( q^2 - M_{2D}^2 ) \ ,
\end{split}
\end{align}
such that 
\be \label{deltacint}
\delta c ( M_{2D} , \Lambda )  \propto \int_{\qvec}^\Lambda  \frac{\knl^2}{q^2}  P_{11}(q) \Theta_H ( q^2 - M_{2D}^2 )  \ . 
\ee
Using the solutions for $\delta b_1 $ and $\delta c$ from \eqn{k0match} and \eqn{k2match}, the UV regulated power spectrum is now
\begin{align}
\begin{split} \label{regprg}
P^{r,g} & \approx P_{11}^{r,g} [ b_1 ( M_{0D} ) ]  + P^{r,g}_{\langle \delta_g \rangle} [  b_1 ( M_{0D} )  ,0, M_{0D} ] \\
& + P_{13}^{r,g, \text{UV-reg}} [  b_1 ( M_{0D} ) , M_{0D}, M_{2D}]  +P_{13}^{r,g,2D} [ b_1 ( M_{0D} )  , c(M_{2D})   ]  \ . 
\end{split}
\end{align}
Thus, we have arrived at an expression for the power spectrum which is independent of the UV cutoff $\Lambda$, but now depends on our regularisation prescription.  The coefficients $b_1 ( M_{0D})$ and $c ( M_{2D})$ are now finite, but they still depend on the regularisation prescription.  An important point is that we have not yet imposed any kind of renormalisation condition, which would be a specific way to determine $b_1 ( M_{0D})$ and $c ( M_{2D})$ in terms of two physical parameters that describe the data.  Since we generally fit our parameters to the data over a range of $k$, the renormalisation condition is implicit in this procedure; as long as all of our parameters are defined in terms of the same finite parameters $b_1 ( M_{0D})$ and $c ( M_{2D})$, the theory model is internally consistent.  

Asking what are natural values for $b_1 ( M_{0D})$ and $c ( M_{2D})$ is a different question, though, and it obviously depends on the choices of $M_{0D}$ and $M_{2D}$, since for different values $M_{0D}'$ and $M_{2D}'$, we have
\be
 b_1 ( M_{0D}' )  - b_1 ( M_{0D} )  = \delta b_1 ( M_{0D} , M_{0D}' ) \andd  c ( M_{2D}' )  - c ( M_{2D} ) = \delta c ( M_{2D} , M_{2D}' )  \ . 
\ee
Looking at \eqn{deltab1int} and \eqn{deltacint}, we see that the above differences are sensitive to different integrals of the linear power spectrum.  The extra $1/q^2$ in the integrand of $\delta c ( M_{2D} , M_{2D}' ) $ makes this difference more sensitive to smaller $q$, while the integral for $\delta b_1$ is UV divergent.  Thus, for example
\be
| b_1 ( \knl )  - b_1 ( 0 ) | \sim 1 \andd  | c ( \knl )  - c ( 0 )  | \sim 20 \ , 
\ee
while 
\be
| b_1 ( \infty )  - b_1 ( \knl ) |  \sim \infty   \andd |  c ( \infty )  - c ( \knl )|  \sim  1  \ .
\ee

In our regularisation prescription, we adopt $M_{0D} = 0$ and $M_{2D} = \infty$.  The choice of $M_{0D} = 0$ removes the extra tadpole term in \eqn{regprg} and also removes the full integral from $0 $ to $\Lambda$ of the $k^0$ piece in $P_{13}^{r,g}$ in \eqn{pregints},\footnote{This prescription corresponds to defining the linear bias parameter through the response of the mean galaxy number density to an infinitely long-wavelength matter overdensity, as in the separate-universe approach.}  while the choice $M_{2D} = \infty$ means that we do not explicitly remove any $k^2$ pieces from $P_{13}^{r,g}$  in \eqn{pregints}. This is also convenient since our integration methods for FFTlog and the massive propagator basis have $\Lambda \rightarrow \infty$.  Notice that our choices also satisfy $b_1 ( 0 ) \approx b_1 ( \knl)$ and $c(\infty ) \approx c(\knl)$, which means that the perhaps more physically motivated choice of $M_{0D} = \knl $ and $M_{2D} = \knl$ would also make sense.  One justification for taking $M_{2D} = \infty$ or $M_{2D} = \knl$ is that we should not subtract too much of the contribution in $P_{13}^{r,g, \text{UV-reg}} $ from small $q$, since the integrand is large there, and this piece can be reliably computed in perturbation theory.\footnote{For example, assuming a naturalness prior $c(\infty) \sim \mathcal{N}(0,\sigma_c^2)$, the corresponding prior in the fully UV-subtracted scheme is $c(0) \sim \mathcal{N}(-\delta c(0,\infty),\sigma_c^2)$, for fixed cosmological and bias parameters.  Thus, imposing the same zero-centred Gaussian prior in both regularisation schemes can lead to significantly different constraints on the cosmological parameters.}

A very similar analysis to the above can be carried out for the stochastic terms, for which we adopt the same regularisation prescription.  Let us finally summarise the implementation in \PyBird{}, which can be characterised by a global choice of $M_{0D}=0$ and $M_{2D}=\infty$.

We start with the deterministic terms.  In the power spectrum, the $k^0$ contribution to $P_{13}$ is automatically set to zero by dimensional regularisation in the FFTLog approach, while in the bispectrum, the $k^0$ contributions to $B_{321}^{(II)}$ and $B_{411}$ are explicitly subtracted in the construction of the massive-propagator matrices.  Both procedures correspond to the $M_{0D}=0$ prescription.  The $k^2$ contributions to $P_{13}$, $B_{321}^{(II)}$ and $B_{411}$ are retained, corresponding to the $M_{2D}=\infty$ prescription.

Turning to the stochastic terms, the $k^0$ contribution to $P_{22}$ is not automatically set to zero by dimensional regularisation, and is therefore subtracted numerically after evaluating the loop integral.  Similarly, in the bispectrum, the $k^0$ contributions to $B_{222}$ and $B_{321}^{(I)}$ are explicitly subtracted after evaluating the loop integrals in the massive-propagator basis.  Both procedures again correspond to the $M_{0D}=0$ prescription.  The $k^2$ contributions to $P_{22}$, $B_{222}$ and $B_{321}^{(I)}$ are retained, corresponding to the $M_{2D}=\infty$ prescription.

Finally, an arbitrary choice of $M_{2D}$ for both the deterministic and stochastic contributions to the power spectrum and bispectrum is available in \PyBird{} through the \texttt{renorm\_cutoff} option.
For the power spectrum, this simply adds trivially-computed one-dimensional integrals.  The distributed bispectrum matrices correspond to the choice $M_{2D}=\infty$, and the corresponding subtraction for finite $M_{2D}$ is implemented by the \texttt{UVmatch\_k2} routine.  

\subsection{Co-evolution+peak-background split bias values}
\label{app:coevolution}

The bias parameters are left free in the fits, but reference values are useful to centre their priors and to draw realistic bias ensembles, as in the accuracy benchmark of sec.~\ref{sec:implementation}.
We give here the values that the \texttt{eth} biases of sec.~\ref{sec:eft_parameters} take for co-evolving tracers~\cite{Chan:2012jj, Baldauf:2012hs, Saito:2014qha, Mirbabayi:2014zca, Desjacques:2016bnm}, to the fourth order needed by the one-loop bispectrum.
Co-evolution combines three assumptions. 
First, tracers form at early times with a number density that is a local function of the linear matter density at their Lagrangian position $\vec q$, with no Lagrangian tidal bias. 
Second, tracers are then conserved, implying nor formation nor merging history. 
Finally, tracers move with the dark matter, implying no velocity bias. 
The galaxy overdensity is then
\begin{equation}
1+\delta_g(\vec x) = \big[1+\delta(\vec x)\big]\Big[1+\sum_{n=1}^{4}\frac{b^{\rm L}_n}{n!}\,\big[\delta^{(1)}(\vec q(\vec x))\big]^n\Big] \, , 
\label{eq:coevol_lagrangian}
\end{equation}
where $\delta$ is the dark-matter overdensity, $\delta^{(1)}$ the linear density extrapolated to the time of observation, $\vec q(\vec x)$ the inverse of the Lagrangian map, and $b^{\rm L}_n$ the Lagrangian biases.
Expanding eq.~\eqref{eq:coevol_lagrangian} to fourth order in $\delta^{(1)}$ and matching the kernels order by order to those of the bias expansion of ref.~\cite{DAmico:2022ukl}, the galaxy biases entering the one-loop power spectrum and bispectrum are
\begin{align}
\begin{split}
& b_1 = 1+b^{\rm L}_1 \, , \quad b_2 = b_3 = b_4 = 1 \, , \quad b_5 = b^{\rm L}_1 + \tfrac12 b^{\rm L}_2 \, , \quad b_6 = b_7 = \tfrac12 b^{\rm L}_1 \, , \\
& b_8 = b_9 = b_{11} = 0 \, , \quad b_{10} = \tfrac12 b^{\rm L}_2 + \tfrac16 b^{\rm L}_3 \, .
\end{split}
\label{eq:coevol_values}
\end{align}
Here $b_7$ is the coefficient of the observables, into which the degenerate $b_{13}$ is absorbed (app.~\ref{app:eft_details}): in terms of the coefficients of the fourth-order kernel, $b_7 \to b_7 + \tfrac{15}{2} b_{13}$, with $b_7 = -\tfrac{7}{16} b^{\rm L}_1$ and $b_{13} = \tfrac18 b^{\rm L}_1$ there.
The other kernel coefficients, $b_{12} = \tfrac56 b^{\rm L}_1 + \tfrac16 b^{\rm L}_2$, $b_{14} = -\tfrac{35}{48} b^{\rm L}_1 + \tfrac16 b^{\rm L}_3 + \tfrac1{24} b^{\rm L}_4$ and $b_{15} = \tfrac16 b^{\rm L}_1$, are eliminated by the renormalisation, so that $b^{\rm L}_4$ does not enter the one-loop observables.
For $b^{\rm L}_n = 0$, eq.~\eqref{eq:coevol_values} gives the matter values, $b_1 = \dots = b_4 = 1$ and all other biases zero, which \PyBird~uses for the matter outputs.
Co-evolution therefore fixes all the biases but two in terms of $b_1$: $b_5$ sets $b^{\rm L}_2$, and then $b_{10}$ sets $b^{\rm L}_3$.
In particular, the combination entering the one-loop power spectrum is $b_3 + 15 b_8 = 1$, and the ensemble of sec.~\ref{sec:implementation} is centred on eq.~\eqref{eq:coevol_values} with $b^{\rm L}_2 = 0$.

These values agree with the familiar Eulerian ones.
At second order, the Lagrangian bias gives $b_{\mathcal G_2} = -\tfrac27 b^{\rm L}_1$ and $b_2^{\rm E} = b^{\rm L}_2$ in the basis $\{\tfrac12 b_2^{\rm E}\delta^2, b_{\mathcal G_2}\mathcal G_2\}$; the conversion to the \texttt{eth} basis, $b_2 = b_1 + \tfrac72 b_{\mathcal G_2}$ and $b_5 = \tfrac12 b_2^{\rm E} - \tfrac72 b_{\mathcal G_2}$, gives back $b_2 = 1$ and $b_5 = b^{\rm L}_1 + \tfrac12 b^{\rm L}_2$.
The often quoted $b_2^{\rm E} = b^{\rm L}_2 + \tfrac{8}{21} b^{\rm L}_1$ belongs to the basis $\{\delta^2, s^2\}$, with $s^2 = \mathcal G_2 + \tfrac23 \delta^2$, and must not be inserted in the conversion above.
At third order, $b_3 + 15 b_8 = b_1 + 15 b_{\mathcal G_2} + 6 b_{\Gamma_3}$ with the standard $b_{\Gamma_3} = \tfrac{23}{42} b^{\rm L}_1$ also gives 1.

To set $b^{\rm L}_2$ and $b^{\rm L}_3$ from $b_1$, a common choice is the peak-background split~\cite{Mo:1995cs,Sheth:1999mn}, $b^{\rm L}_n = (-\nu/\delta_c)^n F^{(n)}(\nu)/F(\nu)$, where $F(\nu)$ is the halo multiplicity per $d\ln\nu$, $\delta_c = 1.686$, and the peak height $\nu$ is set by $b^{\rm L}_1 = b_1 - 1$.
Tab.~\ref{tab:coevol} gives the resulting values for the Sheth-Tormen ($a = 0.707$, $p = 0.3$) and Press-Schechter multiplicities~\cite{Sheth:1999mn,Press:1973iz}.
All of them are of order one, and $b_5$ and $b_{10}$ depend on the mass function by about $0.1$ and $0.2$--$0.3$ respectively.

\begin{table}[t!]
\centering
\small
\begin{tabular}{llcccccc}
\hline
$b_1$ & $F(\nu)$ & $\nu$ & $b^{\rm L}_2$ & $b^{\rm L}_3$ & $b_5$ & $b_6 = b_7$ & $b_{10}$ \\
\hline
1.5 & ST & 1.487 & $-0.52$ & $-1.28$ & 0.239 & 0.250 & $-0.474$ \\
    & PS & 1.358 & $-0.75$ & $-1.79$ & 0.125 & 0.250 & $-0.674$ \\
2.0 & ST & 1.852 & $-0.08$ & $-2.50$ & 0.959 & 0.500 & $-0.458$ \\
    & PS & 1.639 & $-0.30$ & $-3.31$ & 0.852 & 0.500 & $-0.700$ \\
2.5 & ST & 2.155 & 0.86 & $-3.13$ & 1.931 & 0.750 & $-0.091$ \\
    & PS & 1.879 & 0.66 & $-4.21$ & 1.828 & 0.750 & $-0.374$ \\
\hline
\end{tabular}
\caption{Co-evolution values of the \texttt{eth} biases, eq.~\eqref{eq:coevol_values}, with the Lagrangian biases from the peak-background split for the Sheth-Tormen (ST) and Press-Schechter (PS) multiplicities. The remaining biases take $b_2 = b_3 = b_4 = 1$ and $b_8 = b_9 = b_{11} = 0$.}
\label{tab:coevol}
\end{table}

These relations hold between renormalised biases: the renormalisation of the Eulerian biases maps onto that of the Lagrangian ones, $b^{\rm L}_n$ being the renormalised Lagrangian biases that the peak-background split provides.
They are a reference point rather than a prediction for real galaxies: halos have a small but measurable Lagrangian tidal bias, and assembly bias, merging, satellites and selection effects break the other assumptions~\cite{Modi:2016dah, Lazeyras:2017hxw, Abidi:2018eyd}.
On the PT challenge simulations of sec.~\ref{sec:simulations}, centring the Gaussian priors of the biases on eq.~\eqref{eq:coevol_values} instead of zero changes the best-fit $\chi^2$ by at most $0.5$.

%
%

%
%

 \bibliographystyle{JHEP}
 \small
\bibliography{references}

@article{DAmico:2021rdb,
	archiveprefix = {arXiv},
	author = {D'Amico, Guido and Marinucci, Marco and Pietroni, Massimo and Vernizzi, Filippo},
	doi = {10.1088/1475-7516/2021/10/069},
	eprint = {2109.09573},
	journal = {JCAP},
	pages = {069},
	primaryclass = {astro-ph.CO},
	title = {{The large scale structure bootstrap: perturbation theory and bias expansion from symmetries}},
	volume = {10},
	year = {2021}}

@article{Braganca:2023pcp,
	archiveprefix = {arXiv},
	author = {Braganca, Diogo and Donath, Yaniv and Senatore, Leonardo and Zheng, Henry},
	doi = {10.1088/1475-7516/2025/11/025},
	eprint = {2307.04992},
	journal = {JCAP},
	pages = {025},
	primaryclass = {astro-ph.CO},
	title = {{Peeking into the next decade in large-scale structure cosmology with its Effective Field Theory}},
	volume = {11},
	year = {2025}}

@article{Carrasco:2013mua,
	archiveprefix = {arXiv},
	author = {Carrasco, John Joseph M. and Foreman, Simon and Green, Daniel and Senatore, Leonardo},
	doi = {10.1088/1475-7516/2014/07/057},
	eprint = {1310.0464},
	journal = {JCAP},
	pages = {057},
	primaryclass = {astro-ph.CO},
	title = {{The Effective Field Theory of Large Scale Structures at Two Loops}},
	volume = {07},
	year = {2014}}

@article{Lewandowski:2017kes,
	archiveprefix = {arXiv},
	author = {Lewandowski, Matthew and Senatore, Leonardo},
	doi = {10.1088/1475-7516/2017/08/037},
	eprint = {1701.07012},
	journal = {JCAP},
	pages = {037},
	primaryclass = {astro-ph.CO},
	title = {{IR-safe and UV-safe integrands in the EFTofLSS with exact time dependence}},
	volume = {08},
	year = {2017}}

@article{Baumann:2010tm,
	archiveprefix = {arXiv},
	author = {Baumann, Daniel and Nicolis, Alberto and Senatore, Leonardo and Zaldarriaga, Matias},
	doi = {10.1088/1475-7516/2012/07/051},
	eprint = {1004.2488},
	journal = {JCAP},
	pages = {051},
	primaryclass = {astro-ph.CO},
	title = {{Cosmological Non-Linearities as an Effective Fluid}},
	volume = {07},
	year = {2012}}

@article{Carrasco:2012cv,
	archiveprefix = {arXiv},
	author = {Carrasco, John Joseph M. and Hertzberg, Mark P. and Senatore, Leonardo},
	doi = {10.1007/JHEP09(2012)082},
	eprint = {1206.2926},
	journal = {JHEP},
	pages = {082},
	primaryclass = {astro-ph.CO},
	title = {{The Effective Field Theory of Cosmological Large Scale Structures}},
	volume = {09},
	year = {2012}}

@article{DESI:2024hhd,
	archiveprefix = {arXiv},
	author = {Adame, A. G. and others},
	collaboration = {DESI},
	doi = {10.1088/1475-7516/2025/07/028},
	eprint = {2411.12022},
	journal = {JCAP},
	pages = {028},
	primaryclass = {astro-ph.CO},
	reportnumber = {FERMILAB-PUB-24-0854-PPD},
	title = {{DESI 2024 VII: cosmological constraints from the full-shape modeling of clustering measurements}},
	volume = {07},
	year = {2025}}

@article{Euclid:2024yrr,
	archiveprefix = {arXiv},
	author = {Mellier, Y. and others},
	collaboration = {Euclid},
	doi = {10.1051/0004-6361/202450810},
	eprint = {2405.13491},
	journal = {Astron. Astrophys.},
	pages = {A1},
	primaryclass = {astro-ph.CO},
	title = {{Euclid - I. Overview of the Euclid mission}},
	volume = {697},
	year = {2025}}

@article{Scoccimarro:2000sp,
	archiveprefix = {arXiv},
	author = {Scoccimarro, Roman and Feldman, Hume A. and Fry, James N. and Frieman, Joshua A.},
	doi = {10.1086/318284},
	eprint = {astro-ph/0004087},
	journal = {Astrophys. J.},
	pages = {652},
	reportnumber = {FERMILAB-PUB-00-365-A},
	title = {{The Bispectrum of IRAS redshift catalogs}},
	volume = {546},
	year = {2001}}

@article{Verde:2001sf,
	archiveprefix = {arXiv},
	author = {Verde, Licia and others},
	doi = {10.1046/j.1365-8711.2002.05620.x},
	eprint = {astro-ph/0112161},
	journal = {Mon. Not. Roy. Astron. Soc.},
	pages = {432},
	title = {{The 2dF Galaxy Redshift Survey: The Bias of galaxies and the density of the Universe}},
	volume = {335},
	year = {2002}}

@article{Sefusatti:2006pa,
	archiveprefix = {arXiv},
	author = {Sefusatti, Emiliano and Crocce, Martin and Pueblas, Sebastian and Scoccimarro, Roman},
	doi = {10.1103/PhysRevD.74.023522},
	eprint = {astro-ph/0604505},
	journal = {Phys. Rev. D},
	pages = {023522},
	reportnumber = {FERMILAB-PUB-06-083-A},
	title = {{Cosmology and the Bispectrum}},
	volume = {74},
	year = {2006}}

@article{WiggleZ:2013kor,
	archiveprefix = {arXiv},
	author = {Marin, Felipe A. and others},
	collaboration = {WiggleZ},
	doi = {10.1093/mnras/stt520},
	eprint = {1303.6644},
	journal = {Mon. Not. Roy. Astron. Soc.},
	pages = {2654},
	primaryclass = {astro-ph.CO},
	title = {{The WiggleZ Dark Energy Survey: constraining galaxy bias and cosmic growth with 3-point correlation functions}},
	volume = {432},
	year = {2013}}

@article{Gil-Marin:2014sta,
	archiveprefix = {arXiv},
	author = {Gil-Mar{\'\i}n, H{\'e}ctor and Nore{\~n}a, Jorge and Verde, Licia and Percival, Will J. and Wagner, Christian and Manera, Marc and Schneider, Donald P.},
	doi = {10.1093/mnras/stv961},
	eprint = {1407.5668},
	journal = {Mon. Not. Roy. Astron. Soc.},
	number = {1},
	pages = {539--580},
	primaryclass = {astro-ph.CO},
	title = {{The power spectrum and bispectrum of SDSS DR11 BOSS galaxies {\textendash} I. Bias and gravity}},
	volume = {451},
	year = {2015}}

@article{Gil-Marin:2016wya,
	archiveprefix = {arXiv},
	author = {Gil-Mar{\'\i}n, H{\'e}ctor and Percival, Will J. and Verde, Licia and Brownstein, Joel R. and Chuang, Chia-Hsun and Kitaura, Francisco-Shu and Rodr{\'\i}guez-Torres, Sergio A. and Olmstead, Matthew D.},
	doi = {10.1093/mnras/stw2679},
	eprint = {1606.00439},
	journal = {Mon. Not. Roy. Astron. Soc.},
	number = {2},
	pages = {1757--1788},
	primaryclass = {astro-ph.CO},
	title = {{The clustering of galaxies in the SDSS-III Baryon Oscillation Spectroscopic Survey: RSD measurement from the power spectrum and bispectrum of the DR12 BOSS galaxies}},
	volume = {465},
	year = {2017}}

@article{DAmico:2019fhj,
	archiveprefix = {arXiv},
	author = {D'Amico, Guido and Gleyzes, J{\'e}r{\^o}me and Kokron, Nickolas and Markovic, Katarina and Senatore, Leonardo and Zhang, Pierre and Beutler, Florian and Gil-Mar{\'\i}n, H{\'e}ctor},
	doi = {10.1088/1475-7516/2020/05/005},
	eprint = {1909.05271},
	journal = {JCAP},
	pages = {005},
	primaryclass = {astro-ph.CO},
	title = {{The Cosmological Analysis of the SDSS/BOSS data from the Effective Field Theory of Large-Scale Structure}},
	volume = {05},
	year = {2020}}

@article{Philcox:2021kcw,
	archiveprefix = {arXiv},
	author = {Philcox, Oliver H. E. and Ivanov, Mikhail M.},
	doi = {10.1103/PhysRevD.105.043517},
	eprint = {2112.04515},
	journal = {Phys. Rev. D},
	number = {4},
	pages = {043517},
	primaryclass = {astro-ph.CO},
	title = {{BOSS DR12 full-shape cosmology: {\ensuremath{\Lambda}}CDM constraints from the large-scale galaxy power spectrum and bispectrum monopole}},
	volume = {105},
	year = {2022}}

@article{DAmico:2022osl,
	archiveprefix = {arXiv},
	author = {D'Amico, Guido and Donath, Yaniv and Lewandowski, Matthew and Senatore, Leonardo and Zhang, Pierre},
	doi = {10.1088/1475-7516/2024/05/059},
	eprint = {2206.08327},
	journal = {JCAP},
	pages = {059},
	primaryclass = {astro-ph.CO},
	reportnumber = {NUHEP-TH/22-05},
	title = {{The BOSS bispectrum analysis at one loop from the Effective Field Theory of Large-Scale Structure}},
	volume = {05},
	year = {2024}}

@article{Ivanov:2023qzb,
	archiveprefix = {arXiv},
	author = {Ivanov, Mikhail M. and Philcox, Oliver H. E. and Cabass, Giovanni and Nishimichi, Takahiro and Simonovi{\'c}, Marko and Zaldarriaga, Matias},
	doi = {10.1103/PhysRevD.107.083515},
	eprint = {2302.04414},
	journal = {Phys. Rev. D},
	number = {8},
	pages = {083515},
	primaryclass = {astro-ph.CO},
	reportnumber = {YITP-23-13, CERN-TH-2023-022},
	title = {{Cosmology with the galaxy bispectrum multipoles: Optimal estimation and application to BOSS data}},
	volume = {107},
	year = {2023}}

@article{NovellMasot:2025fju,
	archiveprefix = {arXiv},
	author = {Novell Masot, S. and others},
	doi = {10.1088/1475-7516/2025/06/005},
	eprint = {2503.09714},
	journal = {JCAP},
	pages = {005},
	primaryclass = {astro-ph.CO},
	reportnumber = {FERMILAB-PUB-25-0173-PPD},
	title = {{Full-Shape analysis of the power spectrum and bispectrum of DESI DR1 LRG and QSO samples}},
	volume = {06},
	year = {2025}}

@article{Novell-Masot:2026sgg,
	archiveprefix = {arXiv},
	author = {Novell-Masot, S. and others},
	doi = {10.1088/1475-7516/2026/09/145},
	eprint = {2603.19356},
	journal = {JCAP},
	pages = {145},
	primaryclass = {astro-ph.CO},
	reportnumber = {FERMILAB-PUB-26-0197-PPD},
	title = {{Cosmological constraints from the DESI DR1 joint power spectrum and bispectrum analysis}},
	volume = {09},
	year = {2026}}

@article{Guandalin:2026yom,
	archiveprefix = {arXiv},
	author = {Guandalin, Caroline and others},
	eprint = {2610.01836},
	month = {10},
	primaryclass = {astro-ph.CO},
	title = {{Cosmological inference from a joint DESI DR1 full-shape power spectrum and bispectrum analysis}},
	year = {2026}}

@article{Chudaykin:2025aux,
	archiveprefix = {arXiv},
	author = {Chudaykin, Anton and Ivanov, Mikhail M. and Philcox, Oliver H. E.},
	doi = {10.1103/qsnt-dppc},
	eprint = {2507.13433},
	journal = {Phys. Rev. D},
	number = {6},
	pages = {063502},
	primaryclass = {astro-ph.CO},
	reportnumber = {MIT-CPT/5890},
	title = {{Reanalyzing DESI DR1. I. {\ensuremath{\Lambda}}CDM constraints from the power spectrum and bispectrum}},
	volume = {113},
	year = {2026}}

@article{Chudaykin:2025lww,
	archiveprefix = {arXiv},
	author = {Chudaykin, Anton and Ivanov, Mikhail M. and Philcox, Oliver H. E.},
	doi = {10.1103/42f4-grkj},
	eprint = {2511.20757},
	journal = {Phys. Rev. D},
	number = {12},
	pages = {123506},
	primaryclass = {astro-ph.CO},
	reportnumber = {MIT-CTP/5960},
	title = {{Reanalyzing DESI DR1. II. Constraints on dark energy, spatial curvature, and neutrino masses}},
	volume = {113},
	year = {2026}}

@article{Ivanov:2026dvl,
	archiveprefix = {arXiv},
	author = {Ivanov, Mikhail M. and Sullivan, James M. and de Belsunce, Roger and Chen, Shi-Fan and Chudaykin, Anton and Maus, Mark and Philcox, Oliver H. E.},
	doi = {10.1103/sjff-yj2t},
	eprint = {2601.16165},
	journal = {Phys. Rev. D},
	number = {6},
	pages = {063526},
	primaryclass = {astro-ph.CO},
	reportnumber = {MIT-CTP/5993},
	title = {{Reanalyzing DESI DR1: IV. Percent-level cosmological constraints from combined probes and robust evidence for the normal neutrino mass hierarchy}},
	volume = {114},
	year = {2026}}

@article{Euclid:2026glh,
	archiveprefix = {arXiv},
	author = {Pardede, K. and others},
	collaboration = {Euclid},
	eprint = {2603.27966},
	month = {3},
	primaryclass = {astro-ph.CO},
	title = {{Euclid preparation. Galaxy power spectrum and bispectrum modelling}},
	year = {2026}}

@article{DAmico:2022gki,
	archiveprefix = {arXiv},
	author = {D'Amico, Guido and Lewandowski, Matthew and Senatore, Leonardo and Zhang, Pierre},
	doi = {10.1103/PhysRevD.111.063514},
	eprint = {2201.11518},
	journal = {Phys. Rev. D},
	number = {6},
	pages = {063514},
	primaryclass = {astro-ph.CO},
	title = {{Limits on primordial non-Gaussianities from BOSS galaxy-clustering data}},
	volume = {111},
	year = {2025}}

@article{Cabass:2022wjy,
	archiveprefix = {arXiv},
	author = {Cabass, Giovanni and Ivanov, Mikhail M. and Philcox, Oliver H. E. and Simonovi{\'c}, Marko and Zaldarriaga, Matias},
	doi = {10.1103/PhysRevLett.129.021301},
	eprint = {2201.07238},
	journal = {Phys. Rev. Lett.},
	number = {2},
	pages = {021301},
	primaryclass = {astro-ph.CO},
	reportnumber = {CERN-TH-2022-005},
	title = {{Constraints on Single-Field Inflation from the BOSS Galaxy Survey}},
	volume = {129},
	year = {2022}}

@article{Cabass:2022ymb,
	archiveprefix = {arXiv},
	author = {Cabass, Giovanni and Ivanov, Mikhail M. and Philcox, Oliver H. E. and Simonovi{\'c}, Marko and Zaldarriaga, Matias},
	doi = {10.1103/PhysRevD.106.043506},
	eprint = {2204.01781},
	journal = {Phys. Rev. D},
	number = {4},
	pages = {043506},
	primaryclass = {astro-ph.CO},
	reportnumber = {CERN-TH-2022-055},
	title = {{Constraints on multifield inflation from the BOSS galaxy survey}},
	volume = {106},
	year = {2022}}

@article{Cabass:2024wob,
	archiveprefix = {arXiv},
	author = {Cabass, Giovanni and Philcox, Oliver H. E. and Ivanov, Mikhail M. and Akitsu, Kazuyuki and Chen, Shi-Fan and Simonovi{\'c}, Marko and Zaldarriaga, Matias},
	doi = {10.1103/PhysRevD.111.063510},
	eprint = {2404.01894},
	journal = {Phys. Rev. D},
	number = {6},
	pages = {063510},
	primaryclass = {astro-ph.CO},
	reportnumber = {RBI-ThPhys-2024-21, MIT-CTP/5698},
	title = {{BOSS constraints on massive particles during inflation: The cosmological collider in action}},
	volume = {111},
	year = {2025}}

@article{Cagliari:2025rqe,
	archiveprefix = {arXiv},
	author = {Cagliari, Marina S. and Barberi-Squarotti, Matilde and Pardede, Kevin and Castorina, Emanuele and D'Amico, Guido},
	doi = {10.1088/1475-7516/2025/07/043},
	eprint = {2502.14758},
	journal = {JCAP},
	pages = {043},
	primaryclass = {astro-ph.CO},
	title = {{Bispectrum constraints on Primordial Non-Gaussianities with the eBOSS DR16 quasars}},
	volume = {07},
	year = {2025}}

@article{Chudaykin:2025vdh,
	archiveprefix = {arXiv},
	author = {Chudaykin, Anton and Ivanov, Mikhail M. and Philcox, Oliver H. E.},
	doi = {10.1103/fhj3-6q4x},
	eprint = {2512.04266},
	journal = {Phys. Rev. D},
	number = {6},
	pages = {063552},
	primaryclass = {astro-ph.CO},
	reportnumber = {MIT-CTP/5971},
	title = {{Reanalyzing DESI DR1. III. Constraints on inflation from galaxy power spectra and bispectra}},
	volume = {113},
	year = {2026}}

@article{Euclid:2026tee,
	archiveprefix = {arXiv},
	author = {Linde, D. and others},
	collaboration = {Euclid},
	eprint = {2605.21436},
	month = {5},
	primaryclass = {astro-ph.CO},
	title = {{Euclid preparation: Testing multi-field inflation with galaxy power spectrum and bispectrum}},
	year = {2026}}

@article{Ivanov:2019pdj,
	archiveprefix = {arXiv},
	author = {Ivanov, Mikhail M. and Simonovi{\'c}, Marko and Zaldarriaga, Matias},
	doi = {10.1088/1475-7516/2020/05/042},
	eprint = {1909.05277},
	journal = {JCAP},
	pages = {042},
	primaryclass = {astro-ph.CO},
	reportnumber = {INR-TH-2019-016, CERN-TH-2019-132},
	title = {{Cosmological Parameters from the BOSS Galaxy Power Spectrum}},
	volume = {05},
	year = {2020}}

@article{Colas:2019ret,
	archiveprefix = {arXiv},
	author = {Colas, Thomas and D'amico, Guido and Senatore, Leonardo and Zhang, Pierre and Beutler, Florian},
	doi = {10.1088/1475-7516/2020/06/001},
	eprint = {1909.07951},
	journal = {JCAP},
	pages = {001},
	primaryclass = {astro-ph.CO},
	title = {{Efficient Cosmological Analysis of the SDSS/BOSS data from the Effective Field Theory of Large-Scale Structure}},
	volume = {06},
	year = {2020}}

@article{Chen:2021wdi,
	archiveprefix = {arXiv},
	author = {Chen, Shi-Fan and Vlah, Zvonimir and White, Martin},
	doi = {10.1088/1475-7516/2022/02/008},
	eprint = {2110.05530},
	journal = {JCAP},
	number = {02},
	pages = {008},
	primaryclass = {astro-ph.CO},
	title = {{A new analysis of galaxy 2-point functions in the BOSS survey, including full-shape information and post-reconstruction BAO}},
	volume = {02},
	year = {2022}}

@article{Simon:2022csv,
	archiveprefix = {arXiv},
	author = {Simon, Th{\'e}o and Zhang, Pierre and Poulin, Vivian},
	doi = {10.1088/1475-7516/2023/07/041},
	eprint = {2210.14931},
	journal = {JCAP},
	pages = {041},
	primaryclass = {astro-ph.CO},
	title = {{Cosmological inference from the EFTofLSS: the eBOSS QSO full-shape analysis}},
	volume = {07},
	year = {2023}}

@article{DESI:2024jxi,
	archiveprefix = {arXiv},
	author = {Adame, A. G. and others},
	collaboration = {DESI},
	doi = {10.1088/1475-7516/2025/09/008},
	eprint = {2411.12021},
	journal = {JCAP},
	note = {[Erratum: JCAP 02, E02 (2026)]},
	pages = {008},
	primaryclass = {astro-ph.CO},
	reportnumber = {FERMILAB-PUB-24-0847-PPD},
	title = {{DESI 2024 V: Full-Shape galaxy clustering from galaxies and quasars}},
	volume = {09},
	year = {2025}}

@article{Sugiyama:2018yzo,
	archiveprefix = {arXiv},
	author = {Sugiyama, Naonori S. and Saito, Shun and Beutler, Florian and Seo, Hee-Jong},
	doi = {10.1093/mnras/sty3249},
	eprint = {1803.02132},
	journal = {Mon. Not. Roy. Astron. Soc.},
	number = {1},
	pages = {364--384},
	primaryclass = {astro-ph.CO},
	title = {{A complete FFT-based decomposition formalism for the redshift-space bispectrum}},
	volume = {484},
	year = {2019}}

@article{Pardede:2022udo,
	archiveprefix = {arXiv},
	author = {Pardede, Kevin and Rizzo, Federico and Biagetti, Matteo and Castorina, Emanuele and Sefusatti, Emiliano and Monaco, Pierluigi},
	doi = {10.1088/1475-7516/2022/10/066},
	eprint = {2203.04174},
	journal = {JCAP},
	pages = {066},
	primaryclass = {astro-ph.CO},
	title = {{Bispectrum-window convolution via Hankel transform}},
	volume = {10},
	year = {2022}}

@article{Philcox:2021ukg,
	archiveprefix = {arXiv},
	author = {Philcox, Oliver H. E.},
	doi = {10.1103/PhysRevD.104.123529},
	eprint = {2107.06287},
	journal = {Phys. Rev. D},
	number = {12},
	pages = {123529},
	primaryclass = {astro-ph.CO},
	title = {{Cosmology without window functions. II. Cubic estimators for the galaxy bispectrum}},
	volume = {104},
	year = {2021}}

@article{Sugiyama:2019ike,
	archiveprefix = {arXiv},
	author = {Sugiyama, Naonori S. and Saito, Shun and Beutler, Florian and Seo, Hee-Jong},
	doi = {10.1093/mnras/staa1940},
	eprint = {1908.06234},
	journal = {Mon. Not. Roy. Astron. Soc.},
	number = {2},
	pages = {1684--1711},
	primaryclass = {astro-ph.CO},
	title = {{Perturbation theory approach to predict the covariance matrices of the galaxy power spectrum and bispectrum in redshift space}},
	volume = {497},
	year = {2020}}

@article{Giri:2026ydu,
	archiveprefix = {arXiv},
	author = {Giri, Utkarsh and Gebhardt, Henry S. Grasshorn and Dore, Olivier},
	eprint = {2609.05607},
	month = {9},
	primaryclass = {astro-ph.CO},
	title = {{Analytic bispectrum covariance for galaxy survey cosmology}},
	year = {2026}}

@article{DAmico:2022ukl,
	archiveprefix = {arXiv},
	author = {D'Amico, Guido and Donath, Yaniv and Lewandowski, Matthew and Senatore, Leonardo and Zhang, Pierre},
	doi = {10.1088/1475-7516/2024/07/041},
	eprint = {2211.17130},
	journal = {JCAP},
	pages = {041},
	primaryclass = {astro-ph.CO},
	title = {{The one-loop bispectrum of galaxies in redshift space from the Effective Field Theory of Large-Scale Structure}},
	volume = {07},
	year = {2024}}

@article{Eggemeier:2018qae,
	archiveprefix = {arXiv},
	author = {Eggemeier, Alexander and Scoccimarro, Roman and Smith, Robert E.},
	doi = {10.1103/PhysRevD.99.123514},
	eprint = {1812.03208},
	journal = {Phys. Rev. D},
	number = {12},
	pages = {123514},
	primaryclass = {astro-ph.CO},
	title = {{Bias Loop Corrections to the Galaxy Bispectrum}},
	volume = {99},
	year = {2019}}

@article{Philcox:2022frc,
	archiveprefix = {arXiv},
	author = {Philcox, Oliver H. E. and Ivanov, Mikhail M. and Cabass, Giovanni and Simonovi{\'c}, Marko and Zaldarriaga, Matias and Nishimichi, Takahiro},
	doi = {10.1103/PhysRevD.106.043530},
	eprint = {2206.02800},
	journal = {Phys. Rev. D},
	number = {4},
	pages = {043530},
	primaryclass = {astro-ph.CO},
	reportnumber = {CERN-TH-2022-092, YITP-22-60},
	title = {{Cosmology with the redshift-space galaxy bispectrum monopole at one-loop order}},
	volume = {106},
	year = {2022}}

@article{Anastasiou:2025jsy,
	archiveprefix = {arXiv},
	author = {Anastasiou, Charalampos and Favorito, Andrea and Lewandowski, Matthew and Senatore, Leonardo and Zheng, Henry},
	eprint = {2509.05187},
	month = {9},
	primaryclass = {astro-ph.CO},
	reportnumber = {CERN-TH-2025-171},
	title = {{Efficient evaluation of the dark-matter two-loop power spectrum in the EFT of LSS}},
	year = {2025}}

@article{Bakx:2025pop,
	archiveprefix = {arXiv},
	author = {Bakx, Thomas and Ivanov, Mikhail M. and Philcox, Oliver H. E. and Vlah, Zvonimir},
	doi = {10.1103/zhcf-7cgh},
	eprint = {2507.22110},
	journal = {Phys. Rev. D},
	number = {6},
	pages = {063532},
	primaryclass = {astro-ph.CO},
	reportnumber = {MIT-CTP/5891, RBI-ThPhys-2025-23},
	title = {{One-loop galaxy bispectrum: Consistent theory, efficient analysis with COBRA, and implications for cosmological parameters}},
	volume = {114},
	year = {2026}}

@article{DAmico:2020kxu,
	archiveprefix = {arXiv},
	author = {D'Amico, Guido and Senatore, Leonardo and Zhang, Pierre},
	doi = {10.1088/1475-7516/2021/01/006},
	eprint = {2003.07956},
	journal = {JCAP},
	pages = {006},
	primaryclass = {astro-ph.CO},
	title = {{Limits on $w$CDM from the EFTofLSS with the PyBird code}},
	volume = {01},
	year = {2021}}

@article{Reeves:2025bxn,
	archiveprefix = {arXiv},
	author = {Reeves, Alexander and Zhang, Pierre and Zheng, Henry},
	doi = {10.1088/1475-7516/2026/02/016},
	eprint = {2507.20990},
	journal = {JCAP},
	pages = {016},
	primaryclass = {astro-ph.CO},
	title = {{PyBird-JAX: Accelerated inference in large-scale structure with model-independent emulation of one-loop galaxy power spectra}},
	volume = {02},
	year = {2026}}

@article{Scoccimarro:1999ed,
	archiveprefix = {arXiv},
	author = {Scoccimarro, Roman and Couchman, H. M. P. and Frieman, Joshua A.},
	doi = {10.1086/307220},
	eprint = {astro-ph/9808305},
	journal = {Astrophys. J.},
	pages = {531--540},
	reportnumber = {FERMILAB-PUB-98-254-A, CITA-98-16},
	title = {{The Bispectrum as a Signature of Gravitational Instability in Redshift-Space}},
	volume = {517},
	year = {1999}}

@article{Racco:2024lbu,
	archiveprefix = {arXiv},
	author = {Racco, Davide and Zhang, Pierre and Zheng, Henry},
	doi = {10.1016/j.dark.2024.101803},
	eprint = {2412.04959},
	journal = {Phys. Dark Univ.},
	pages = {101803},
	primaryclass = {astro-ph.CO},
	title = {{Neutrino masses from large-scale structures: Future sensitivity and theory dependence}},
	volume = {47},
	year = {2025}}

@article{Garny:2020ilv,
	archiveprefix = {arXiv},
	author = {Garny, Mathias and Taule, Petter},
	doi = {10.1088/1475-7516/2021/01/020},
	eprint = {2008.00013},
	journal = {JCAP},
	pages = {020},
	primaryclass = {astro-ph.CO},
	reportnumber = {TUM-HEP-1273/20},
	title = {{Loop corrections to the power spectrum for massive neutrino cosmologies with full time- and scale-dependence}},
	volume = {01},
	year = {2021}}

@article{Verdiani:2025jcf,
	archiveprefix = {arXiv},
	author = {Verdiani, Francesco and Castorina, Emanuele and Salvioni, Ennio and Sefusatti, Emiliano},
	doi = {10.1088/1475-7516/2026/01/047},
	eprint = {2507.08792},
	journal = {JCAP},
	pages = {047},
	primaryclass = {astro-ph.CO},
	title = {{The Effective Field Theory of Large Scale Structure for mixed dark matter scenarios}},
	volume = {01},
	year = {2026}}

@article{Simonovic:2017mhp,
	archiveprefix = {arXiv},
	author = {Simonovi{\'c}, Marko and Baldauf, Tobias and Zaldarriaga, Matias and Carrasco, John Joseph and Kollmeier, Juna A.},
	doi = {10.1088/1475-7516/2018/04/030},
	eprint = {1708.08130},
	journal = {JCAP},
	pages = {030},
	primaryclass = {astro-ph.CO},
	title = {{Cosmological perturbation theory using the FFTLog: formalism and connection to QFT loop integrals}},
	volume = {04},
	year = {2018}}

@article{Anastasiou:2022udy,
	archiveprefix = {arXiv},
	author = {Anastasiou, Charalampos and Bragan{\c{c}}a, Diogo P. L. and Senatore, Leonardo and Zheng, Henry},
	doi = {10.1007/JHEP01(2024)002},
	eprint = {2212.07421},
	journal = {JHEP},
	pages = {002},
	primaryclass = {astro-ph.CO},
	title = {{Efficiently evaluating loop integrals in the EFTofLSS using QFT integrals with massive propagators}},
	volume = {01},
	year = {2024}}

@article{Senatore:2014eva,
	archiveprefix = {arXiv},
	author = {Senatore, Leonardo},
	doi = {10.1088/1475-7516/2015/11/007},
	eprint = {1406.7843},
	journal = {JCAP},
	pages = {007},
	primaryclass = {astro-ph.CO},
	title = {{Bias in the Effective Field Theory of Large Scale Structures}},
	volume = {11},
	year = {2015}}

@article{Angulo:2015eqa,
	archiveprefix = {arXiv},
	author = {Angulo, Raul and Fasiello, Matteo and Senatore, Leonardo and Vlah, Zvonimir},
	doi = {10.1088/1475-7516/2015/9/029},
	eprint = {1503.08826},
	journal = {JCAP},
	pages = {029},
	primaryclass = {astro-ph.CO},
	title = {{On the Statistics of Biased Tracers in the Effective Field Theory of Large Scale Structures}},
	volume = {09},
	year = {2015}}

@article{Perko:2016puo,
	archiveprefix = {arXiv},
	author = {Perko, Ashley and Senatore, Leonardo and Jennings, Elise and Wechsler, Risa H.},
	eprint = {1610.09321},
	month = {10},
	primaryclass = {astro-ph.CO},
	reportnumber = {FERMILAB-PUB-16-420-A},
	title = {{Biased Tracers in Redshift Space in the EFT of Large-Scale Structure}},
	year = {2016}}

@article{Edison:2025bmj,
	archiveprefix = {arXiv},
	author = {Edison, Alex and Lewandowski, Matthew and Senatore, Leonardo},
	eprint = {2512.19578},
	month = {12},
	primaryclass = {astro-ph.CO},
	title = {{Non-local-in-time structure formation and sixth-order galaxy bias}},
	year = {2025}}

@article{Schmidt:2020ovm,
	archiveprefix = {arXiv},
	author = {Schmidt, Fabian},
	doi = {10.1088/1475-7516/2021/04/033},
	eprint = {2012.09837},
	journal = {JCAP},
	pages = {033},
	primaryclass = {astro-ph.CO},
	title = {{An $n$-th order Lagrangian Forward Model for Large-Scale Structure}},
	volume = {04},
	year = {2021}}

@article{DAmico:2021ymi,
	archiveprefix = {arXiv},
	author = {D'Amico, Guido and Senatore, Leonardo and Zhang, Pierre and Nishimichi, Takahiro},
	doi = {10.1088/1475-7516/2024/01/037},
	eprint = {2110.00016},
	journal = {JCAP},
	pages = {037},
	primaryclass = {astro-ph.CO},
	title = {{Taming redshift-space distortion effects in the EFTofLSS and its application to data}},
	volume = {01},
	year = {2024}}

@article{Lewandowski:2015ziq,
	archiveprefix = {arXiv},
	author = {Lewandowski, Matthew and Senatore, Leonardo and Prada, Francisco and Zhao, Cheng and Chuang, Chia-Hsun},
	doi = {10.1103/PhysRevD.97.063526},
	eprint = {1512.06831},
	journal = {Phys. Rev. D},
	number = {6},
	pages = {063526},
	primaryclass = {astro-ph.CO},
	title = {{EFT of large scale structures in redshift space}},
	volume = {97},
	year = {2018}}

@article{Hamilton:1999uv,
	archiveprefix = {arXiv},
	author = {Hamilton, A. J. S.},
	doi = {10.1046/j.1365-8711.2000.03071.x},
	eprint = {astro-ph/9905191},
	journal = {Mon. Not. Roy. Astron. Soc.},
	pages = {257--284},
	title = {{Uncorrelated modes of the nonlinear power spectrum}},
	volume = {312},
	year = {2000}}

@article{Senatore:2014via,
	archiveprefix = {arXiv},
	author = {Senatore, Leonardo and Zaldarriaga, Matias},
	doi = {10.1088/1475-7516/2015/02/013},
	eprint = {1404.5954},
	journal = {JCAP},
	pages = {013},
	primaryclass = {astro-ph.CO},
	title = {{The IR-resummed Effective Field Theory of Large Scale Structures}},
	volume = {02},
	year = {2015}}

@article{Baldauf:2015xfa,
	archiveprefix = {arXiv},
	author = {Baldauf, Tobias and Mirbabayi, Mehrdad and Simonovi{\'c}, Marko and Zaldarriaga, Matias},
	doi = {10.1103/PhysRevD.92.043514},
	eprint = {1504.04366},
	journal = {Phys. Rev. D},
	number = {4},
	pages = {043514},
	primaryclass = {astro-ph.CO},
	title = {{Equivalence Principle and the Baryon Acoustic Peak}},
	volume = {92},
	year = {2015}}

@article{Blas:2016sfa,
	archiveprefix = {arXiv},
	author = {Blas, Diego and Garny, Mathias and Ivanov, Mikhail M. and Sibiryakov, Sergey},
	doi = {10.1088/1475-7516/2016/07/028},
	eprint = {1605.02149},
	journal = {JCAP},
	pages = {028},
	primaryclass = {astro-ph.CO},
	reportnumber = {CERN-TH-2016-059, INR-TH-2016-009},
	title = {{Time-Sliced Perturbation Theory II: Baryon Acoustic Oscillations and Infrared Resummation}},
	volume = {07},
	year = {2016}}

@article{Ivanov:2018gjr,
	archiveprefix = {arXiv},
	author = {Ivanov, Mikhail M. and Sibiryakov, Sergey},
	doi = {10.1088/1475-7516/2018/07/053},
	eprint = {1804.05080},
	journal = {JCAP},
	pages = {053},
	primaryclass = {astro-ph.CO},
	reportnumber = {CERN-TH-2018-076, INR-TH-2018-006},
	title = {{Infrared Resummation for Biased Tracers in Redshift Space}},
	volume = {07},
	year = {2018}}

@article{Lewandowski:2018ywf,
	archiveprefix = {arXiv},
	author = {Lewandowski, Matthew and Senatore, Leonardo},
	doi = {10.1088/1475-7516/2020/03/018},
	eprint = {1810.11855},
	journal = {JCAP},
	pages = {018},
	primaryclass = {astro-ph.CO},
	title = {{An analytic implementation of the IR-resummation for the BAO peak}},
	volume = {03},
	year = {2020}}

@article{Vlah:2015zda,
	archiveprefix = {arXiv},
	author = {Vlah, Zvonimir and Seljak, Uro{\v{s}} and Chu, Man Yat and Feng, Yu},
	doi = {10.1088/1475-7516/2016/03/057},
	eprint = {1509.02120},
	journal = {JCAP},
	pages = {057},
	primaryclass = {astro-ph.CO},
	title = {{Perturbation theory, effective field theory, and oscillations in the power spectrum}},
	volume = {03},
	year = {2016}}

@article{Bakx:2024zgu,
	archiveprefix = {arXiv},
	author = {Bakx, Thomas and Chisari, Nora Elisa and Vlah, Zvonimir},
	doi = {10.1103/PhysRevLett.134.191002},
	eprint = {2407.04660},
	journal = {Phys. Rev. Lett.},
	number = {19},
	pages = {191002},
	primaryclass = {astro-ph.CO},
	title = {{COBRA: Optimal Factorization of Cosmological Observables}},
	volume = {134},
	year = {2025}}

@article{Ghaemi:2025lgu,
	archiveprefix = {arXiv},
	author = {Ghaemi, Katayoon and Sch{\"o}neberg, Nils and Verde, Licia},
	doi = {10.1088/1475-7516/2025/11/029},
	eprint = {2504.10578},
	journal = {JCAP},
	pages = {029},
	primaryclass = {astro-ph.CO},
	title = {{Smooth sailing or ragged climb? {\textemdash} robustness of power spectrum de-wiggling for ShapeFit parameter compression}},
	volume = {11},
	year = {2025}}

@article{Hamann:2010pw,
	archiveprefix = {arXiv},
	author = {Hamann, Jan and Hannestad, Steen and Lesgourgues, Julien and Rampf, Cornelius and Wong, Yvonne Y. Y.},
	doi = {10.1088/1475-7516/2010/07/022},
	eprint = {1003.3999},
	journal = {JCAP},
	pages = {022},
	primaryclass = {astro-ph.CO},
	reportnumber = {CERN-PH-TH-2010-064, LAPTH-016-10, TTK-10-27},
	title = {{Cosmological parameters from large scale structure - geometric versus shape information}},
	volume = {07},
	year = {2010}}

@article{Padmanabhan:2008ag,
	archiveprefix = {arXiv},
	author = {Padmanabhan, Nikhil and White, Martin J.},
	doi = {10.1103/PhysRevD.77.123540},
	eprint = {0804.0799},
	journal = {Phys. Rev. D},
	pages = {123540},
	primaryclass = {astro-ph},
	title = {{Constraining Anisotropic Baryon Oscillations}},
	volume = {77},
	year = {2008}}

@article{Sugiyama:2020uil,
	archiveprefix = {arXiv},
	author = {Sugiyama, Naonori S. and Saito, Shun and Beutler, Florian and Seo, Hee-Jong},
	doi = {10.1093/mnras/staa3725},
	eprint = {2010.06179},
	journal = {Mon. Not. Roy. Astron. Soc.},
	number = {2},
	pages = {2862--2896},
	primaryclass = {astro-ph.CO},
	title = {{Towards a self-consistent analysis of the anisotropic galaxy two- and three-point correlation functions on large scales: application to mock galaxy catalogues}},
	volume = {501},
	year = {2021}}

@article{Khomeriki:2023yuk,
	archiveprefix = {arXiv},
	author = {Khomeriki, Giorgi and Samushia, Lado},
	doi = {10.1093/mnras/stad3335},
	eprint = {2307.16498},
	journal = {Mon. Not. Roy. Astron. Soc.},
	number = {3},
	pages = {5886--5894},
	primaryclass = {astro-ph.CO},
	title = {{Mixing bispectrum multipoles under geometric distortions}},
	volume = {527},
	year = {2023}}

@article{Torrado:2020dgo,
	archiveprefix = {arXiv},
	author = {Torrado, Jesus and Lewis, Antony},
	doi = {10.1088/1475-7516/2021/05/057},
	eprint = {2005.05290},
	journal = {JCAP},
	pages = {057},
	primaryclass = {astro-ph.IM},
	reportnumber = {TTK-20-15},
	title = {{Cobaya: Code for Bayesian Analysis of hierarchical physical models}},
	volume = {05},
	year = {2021}}

@article{Audren:2012wb,
	archiveprefix = {arXiv},
	author = {Audren, Benjamin and Lesgourgues, Julien and Benabed, Karim and Prunet, Simon},
	doi = {10.1088/1475-7516/2013/02/001},
	eprint = {1210.7183},
	journal = {JCAP},
	pages = {001},
	primaryclass = {astro-ph.CO},
	reportnumber = {CERN-PH-TH-2012-290, LAPTH-048-12},
	title = {{Conservative Constraints on Early Cosmology: an illustration of the Monte Python cosmological parameter inference code}},
	volume = {02},
	year = {2013}}

@article{Brinckmann:2018cvx,
	archiveprefix = {arXiv},
	author = {Brinckmann, Thejs and Lesgourgues, Julien},
	doi = {10.1016/j.dark.2018.100260},
	eprint = {1804.07261},
	journal = {Phys. Dark Univ.},
	pages = {100260},
	primaryclass = {astro-ph.CO},
	reportnumber = {TTK-18-15},
	title = {{MontePython 3: boosted MCMC sampler and other features}},
	volume = {24},
	year = {2019}}

@article{Euclid:2026knx,
	archiveprefix = {arXiv},
	author = {Joudaki, S. and others},
	collaboration = {Euclid},
	doi = {10.1051/0004-6361/202557197},
	eprint = {2603.22475},
	journal = {Astron. Astrophys.},
	pages = {A187},
	primaryclass = {astro-ph.CO},
	title = {{Euclid preparation. Cosmology Likelihood for Observables in Euclid (CLOE). 2. Code implementation}},
	volume = {713},
	year = {2026}}

@article{Lai:2024bpl,
	archiveprefix = {arXiv},
	author = {Lai, Y. and others},
	doi = {10.1088/1475-7516/2025/01/139},
	eprint = {2404.07283},
	journal = {JCAP},
	pages = {139},
	primaryclass = {astro-ph.CO},
	title = {{A comparison between ShapeFit compression and Full-Modelling method with PyBird for DESI 2024 and beyond}},
	volume = {01},
	year = {2025}}

@article{Blas:2011rf,
	archiveprefix = {arXiv},
	author = {Blas, Diego and Lesgourgues, Julien and Tram, Thomas},
	doi = {10.1088/1475-7516/2011/07/034},
	eprint = {1104.2933},
	journal = {JCAP},
	pages = {034},
	primaryclass = {astro-ph.CO},
	reportnumber = {CERN-PH-TH-2011-082, LAPTH-010-11},
	title = {{The Cosmic Linear Anisotropy Solving System (CLASS) II: Approximation schemes}},
	volume = {07},
	year = {2011}}

@article{Lewis:1999bs,
	archiveprefix = {arXiv},
	author = {Lewis, Antony and Challinor, Anthony and Lasenby, Anthony},
	doi = {10.1086/309179},
	eprint = {astro-ph/9911177},
	journal = {Astrophys. J.},
	pages = {473--476},
	title = {{Efficient computation of CMB anisotropies in closed FRW models}},
	volume = {538},
	year = {2000}}

@article{Howlett:2012mh,
	archiveprefix = {arXiv},
	author = {Howlett, Cullan and Lewis, Antony and Hall, Alex and Challinor, Anthony},
	doi = {10.1088/1475-7516/2012/04/027},
	eprint = {1201.3654},
	journal = {JCAP},
	pages = {027},
	primaryclass = {astro-ph.CO},
	title = {{CMB power spectrum parameter degeneracies in the era of precision cosmology}},
	volume = {04},
	year = {2012}}

@article{Chiarenza:2024rgk,
	archiveprefix = {arXiv},
	author = {Chiarenza, Sofia and Bonici, Marco and Percival, Will J. and White, Martin},
	doi = {10.33232/001c.127038},
	eprint = {2410.03632},
	month = {10},
	primaryclass = {astro-ph.CO},
	title = {{BLAST: Beyond Limber Angular power Spectra Toolkit. A fast and efficient algorithm for 3x2 pt analysis}},
	year = {2024}}

@article{Reeves:2025bxc,
	archiveprefix = {arXiv},
	author = {Reeves, Alexander and Zhang, Pierre and Zheng, Henry},
	eprint = {2507.20991},
	month = {7},
	primaryclass = {astro-ph.CO},
	title = {{Debiasing inference in large-scale structure with non-flat volume measures}},
	year = {2025}}

@article{Nishimichi:2020tvu,
	archiveprefix = {arXiv},
	author = {Nishimichi, Takahiro and D'Amico, Guido and Ivanov, Mikhail M. and Senatore, Leonardo and Simonovi{\'c}, Marko and Takada, Masahiro and Zaldarriaga, Matias and Zhang, Pierre},
	doi = {10.1103/PhysRevD.102.123541},
	eprint = {2003.08277},
	journal = {Phys. Rev. D},
	number = {12},
	pages = {123541},
	primaryclass = {astro-ph.CO},
	reportnumber = {YITP-20-25, INR-TH-2020-009, CERN-TH-2020-040, IPMU20-0025},
	title = {{Blinded challenge for precision cosmology with large-scale structure: results from effective field theory for the redshift-space galaxy power spectrum}},
	volume = {102},
	year = {2020}}

@article{Raveri:2018wln,
	archiveprefix = {arXiv},
	author = {Raveri, Marco and Hu, Wayne},
	doi = {10.1103/PhysRevD.99.043506},
	eprint = {1806.04649},
	journal = {Phys. Rev. D},
	number = {4},
	pages = {043506},
	primaryclass = {astro-ph.CO},
	title = {{Concordance and Discordance in Cosmology}},
	volume = {99},
	year = {2019}}

@article{Takahashi:2008yk,
	archiveprefix = {arXiv},
	author = {Takahashi, Ryuichi},
	doi = {10.1143/PTP.120.549},
	eprint = {0806.1437},
	journal = {Prog. Theor. Phys.},
	pages = {549--559},
	primaryclass = {astro-ph},
	title = {{Third Order Density Perturbation and One-loop Power Spectrum in a Dark Energy Dominated Universe}},
	volume = {120},
	year = {2008}}

@article{Donath:2020abv,
	archiveprefix = {arXiv},
	author = {Donath, Yaniv and Senatore, Leonardo},
	doi = {10.1088/1475-7516/2020/10/039},
	eprint = {2005.04805},
	journal = {JCAP},
	pages = {039},
	primaryclass = {astro-ph.CO},
	title = {{Biased Tracers in Redshift Space in the EFTofLSS with exact time dependence}},
	volume = {10},
	year = {2020}}

@article{Zhang:2021uyp,
	archiveprefix = {arXiv},
	author = {Zhang, Pierre and Cai, Yifu},
	doi = {10.1088/1475-7516/2022/01/031},
	eprint = {2111.05739},
	journal = {JCAP},
	number = {01},
	pages = {031},
	primaryclass = {astro-ph.CO},
	title = {{BOSS full-shape analysis from the EFTofLSS with exact time dependence}},
	volume = {01},
	year = {2022}}

@article{McDonald:2006mx,
	archiveprefix = {arXiv},
	author = {McDonald, Patrick},
	doi = {10.1103/PhysRevD.74.129901},
	eprint = {astro-ph/0609413},
	journal = {Phys. Rev. D},
	note = {[Erratum: Phys.Rev.D 74, 129901 (2006)]},
	pages = {103512},
	title = {{Clustering of dark matter tracers: Renormalizing the bias parameters}},
	volume = {74},
	year = {2006}}

@article{McDonald:2009dh,
	archiveprefix = {arXiv},
	author = {McDonald, Patrick and Roy, Arabindo},
	doi = {10.1088/1475-7516/2009/08/020},
	eprint = {0902.0991},
	journal = {JCAP},
	pages = {020},
	primaryclass = {astro-ph.CO},
	title = {{Clustering of dark matter tracers: generalizing bias for the coming era of precision LSS}},
	volume = {08},
	year = {2009}}

@article{Dalal:2007cu,
	archiveprefix = {arXiv},
	author = {Dalal, Neal and Dore, Olivier and Huterer, Dragan and Shirokov, Alexander},
	doi = {10.1103/PhysRevD.77.123514},
	eprint = {0710.4560},
	journal = {Phys. Rev. D},
	pages = {123514},
	primaryclass = {astro-ph},
	title = {{The imprints of primordial non-gaussianities on large-scale structure: scale dependent bias and abundance of virialized objects}},
	volume = {77},
	year = {2008}}

@article{Slosar:2008hx,
	archiveprefix = {arXiv},
	author = {Slosar, Anze and Hirata, Christopher and Seljak, Uros and Ho, Shirley and Padmanabhan, Nikhil},
	doi = {10.1088/1475-7516/2008/08/031},
	eprint = {0805.3580},
	journal = {JCAP},
	pages = {031},
	primaryclass = {astro-ph},
	title = {{Constraints on local primordial non-Gaussianity from large scale structure}},
	volume = {08},
	year = {2008}}

@article{Schmidt:2010gw,
	archiveprefix = {arXiv},
	author = {Schmidt, Fabian and Kamionkowski, Marc},
	doi = {10.1103/PhysRevD.82.103002},
	eprint = {1008.0638},
	journal = {Phys. Rev. D},
	pages = {103002},
	primaryclass = {astro-ph.CO},
	title = {{Halo Clustering with Non-Local Non-Gaussianity}},
	volume = {82},
	year = {2010}}

@article{Assassi:2015jqa,
	archiveprefix = {arXiv},
	author = {Assassi, Valentin and Baumann, Daniel and Pajer, Enrico and Welling, Yvette and van der Woude, Drian},
	doi = {10.1088/1475-7516/2015/11/024},
	eprint = {1505.06668},
	journal = {JCAP},
	pages = {024},
	primaryclass = {astro-ph.CO},
	title = {{Effective theory of large-scale structure with primordial non-Gaussianity}},
	volume = {11},
	year = {2015}}

@article{Assassi:2015fma,
	archiveprefix = {arXiv},
	author = {Assassi, Valentin and Baumann, Daniel and Schmidt, Fabian},
	doi = {10.1088/1475-7516/2015/12/043},
	eprint = {1510.03723},
	journal = {JCAP},
	pages = {043},
	primaryclass = {astro-ph.CO},
	title = {{Galaxy Bias and Primordial Non-Gaussianity}},
	volume = {12},
	year = {2015}}

@article{Baldauf:2010vn,
	archiveprefix = {arXiv},
	author = {Baldauf, Tobias and Seljak, Uros and Senatore, Leonardo},
	doi = {10.1088/1475-7516/2011/04/006},
	eprint = {1011.1513},
	journal = {JCAP},
	pages = {006},
	primaryclass = {astro-ph.CO},
	title = {{Primordial non-Gaussianity in the Bispectrum of the Halo Density Field}},
	volume = {04},
	year = {2011}}

@article{Bernardeau:1993qu,
	archiveprefix = {arXiv},
	author = {Bernardeau, Francis},
	doi = {10.1086/174620},
	eprint = {astro-ph/9312026},
	journal = {Astrophys. J.},
	pages = {1},
	reportnumber = {CITA-93-44},
	title = {{Skewness and Kurtosis in large scale cosmic fields}},
	volume = {433},
	year = {1994}}

@article{Scoccimarro:1997st,
	archiveprefix = {arXiv},
	author = {Scoccimarro, Roman and Colombi, Stephane and Fry, James N. and Frieman, Joshua A. and Hivon, Eric and Melott, Adrian},
	doi = {10.1086/305399},
	eprint = {astro-ph/9704075},
	journal = {Astrophys. J.},
	pages = {586},
	reportnumber = {CITA-97-10, FERMILAB-PUB-97-055-A},
	title = {{Nonlinear evolution of the bispectrum of cosmological perturbations}},
	volume = {496},
	year = {1998}}

@article{Lewandowski:2016yce,
	archiveprefix = {arXiv},
	author = {Lewandowski, Matthew and Maleknejad, Azadeh and Senatore, Leonardo},
	doi = {10.1088/1475-7516/2017/05/038},
	eprint = {1611.07966},
	journal = {JCAP},
	pages = {038},
	primaryclass = {astro-ph.CO},
	title = {{An effective description of dark matter and dark energy in the mildly non-linear regime}},
	volume = {05},
	year = {2017}}

@article{Cusin:2017wjg,
	archiveprefix = {arXiv},
	author = {Cusin, Giulia and Lewandowski, Matthew and Vernizzi, Filippo},
	doi = {10.1088/1475-7516/2018/04/005},
	eprint = {1712.02783},
	journal = {JCAP},
	pages = {005},
	primaryclass = {astro-ph.CO},
	title = {{Dark Energy and Modified Gravity in the Effective Field Theory of Large-Scale Structure}},
	volume = {04},
	year = {2018}}

@article{Crisostomi:2019vhj,
	archiveprefix = {arXiv},
	author = {Crisostomi, Marco and Lewandowski, Matthew and Vernizzi, Filippo},
	doi = {10.1103/PhysRevD.101.123501},
	eprint = {1909.07366},
	journal = {Phys. Rev. D},
	number = {12},
	pages = {123501},
	primaryclass = {astro-ph.CO},
	title = {{Consistency relations for large-scale structure in modified gravity and the matter bispectrum}},
	volume = {101},
	year = {2020}}

@article{Lewandowski:2019txi,
	archiveprefix = {arXiv},
	author = {Lewandowski, Matthew},
	doi = {10.1088/1475-7516/2020/08/044},
	eprint = {1912.12292},
	journal = {JCAP},
	pages = {044},
	primaryclass = {astro-ph.CO},
	title = {{Violation of the consistency relations for large-scale structure with dark energy}},
	volume = {08},
	year = {2020}}

@article{Sugiyama:2023tes,
	archiveprefix = {arXiv},
	author = {Sugiyama, Naonori S. and Yamauchi, Daisuke and Kobayashi, Tsutomu and Fujita, Tomohiro and Arai, Shun and Hirano, Shin'ichi and Saito, Shun and Beutler, Florian and Seo, Hee-Jong},
	doi = {10.1093/mnras/stad1505},
	eprint = {2302.06808},
	journal = {Mon. Not. Roy. Astron. Soc.},
	number = {2},
	pages = {3133--3191},
	primaryclass = {astro-ph.CO},
	title = {{New constraints on cosmological modified gravity theories from anisotropic three-point correlation functions of BOSS DR12 galaxies}},
	volume = {523},
	year = {2023}}

@article{Spaar:2023his,
	archiveprefix = {arXiv},
	author = {Spaar, Simon and Zhang, Pierre},
	doi = {10.1103/PhysRevD.111.023529},
	eprint = {2312.15164},
	journal = {Phys. Rev. D},
	number = {2},
	pages = {023529},
	primaryclass = {astro-ph.CO},
	title = {{Cosmological constraints from combined probes with the three-point statistics of galaxies at one-loop precision}},
	volume = {111},
	year = {2025}}

@article{Lu:2025gki,
	archiveprefix = {arXiv},
	author = {Lu, Zhiyu and Simon, Th{\'e}o and Zhang, Pierre},
	doi = {10.1088/1475-7516/2026/10/052},
	eprint = {2503.04602},
	journal = {JCAP},
	pages = {052},
	primaryclass = {astro-ph.CO},
	title = {{Preference for evolving dark energy in light of the galaxy bispectrum}},
	volume = {10},
	year = {2026}}

@article{Scoccimarro:2015bla,
	archiveprefix = {arXiv},
	author = {Scoccimarro, Roman},
	doi = {10.1103/PhysRevD.92.083532},
	eprint = {1506.02729},
	journal = {Phys. Rev. D},
	number = {8},
	pages = {083532},
	primaryclass = {astro-ph.CO},
	title = {{Fast Estimators for Redshift-Space Clustering}},
	volume = {92},
	year = {2015}}

@article{Fidler:2026wqg,
	archiveprefix = {arXiv},
	author = {Fidler, Christian and Lesgourgues, Julien and Mattes, Antonia and Moradinezhad Dizgah, Azadeh and Neuland, Simon},
	doi = {10.1088/1475-7516/2026/09/109},
	eprint = {2605.05114},
	journal = {JCAP},
	pages = {109},
	primaryclass = {astro-ph.CO},
	reportnumber = {TTK-25-12, LAPTH-022/26},
	title = {{Effective Field Theory of Large Scale Structure and Newtonian motion gauges}},
	volume = {09},
	year = {2026}}

@article{Green:2016cjr,
	archiveprefix = {arXiv},
	author = {Green, Daniel and Meyers, Joel and van Engelen, Alexander},
	doi = {10.1088/1475-7516/2017/12/005},
	eprint = {1609.08143},
	journal = {JCAP},
	pages = {005},
	primaryclass = {astro-ph.CO},
	title = {{CMB Delensing Beyond the B Modes}},
	volume = {12},
	year = {2017}}

@article{Planck:2018vyg,
	archiveprefix = {arXiv},
	author = {Aghanim, N. and others},
	collaboration = {Planck},
	doi = {10.1051/0004-6361/201833910},
	eprint = {1807.06209},
	journal = {Astron. Astrophys.},
	note = {[Erratum: Astron.Astrophys. 652, C4 (2021)]},
	pages = {A6},
	primaryclass = {astro-ph.CO},
	title = {{Planck 2018 results. VI. Cosmological parameters}},
	volume = {641},
	year = {2020}}

@article{SimonsObservatory:2018koc,
	archiveprefix = {arXiv},
	author = {Ade, Peter and others},
	collaboration = {Simons Observatory},
	doi = {10.1088/1475-7516/2019/02/056},
	eprint = {1808.07445},
	journal = {JCAP},
	pages = {056},
	primaryclass = {astro-ph.CO},
	title = {{The Simons Observatory: Science goals and forecasts}},
	volume = {02},
	year = {2019}}

@article{Hotinli:2021umk,
	archiveprefix = {arXiv},
	author = {Hotinli, Selim C. and Meyers, Joel and Trendafilova, Cynthia and Green, Daniel and van Engelen, Alexander},
	doi = {10.1088/1475-7516/2022/04/020},
	eprint = {2111.15036},
	journal = {JCAP},
	number = {04},
	pages = {020},
	primaryclass = {astro-ph.CO},
	title = {{The benefits of CMB delensing}},
	volume = {04},
	year = {2022}}

@article{Schoneberg:2024ifp,
	archiveprefix = {arXiv},
	author = {Sch{\"o}neberg, Nils},
	doi = {10.1088/1475-7516/2024/06/006},
	eprint = {2401.15054},
	journal = {JCAP},
	pages = {006},
	primaryclass = {astro-ph.CO},
	title = {{The 2024 BBN baryon abundance update}},
	volume = {06},
	year = {2024}}

@article{SimonsObservatory:2025wwn,
	archiveprefix = {arXiv},
	author = {Abitbol, M. and others},
	collaboration = {Simons Observatory},
	doi = {10.1088/1475-7516/2025/08/034},
	eprint = {2503.00636},
	journal = {JCAP},
	pages = {034},
	primaryclass = {astro-ph.IM},
	reportnumber = {FERMILAB-PUB-25-0188-PPD},
	title = {{The Simons Observatory: science goals and forecasts for the enhanced Large Aperture Telescope}},
	volume = {08},
	year = {2025}}

@article{DESI:2025zgx,
	archiveprefix = {arXiv},
	author = {Abdul Karim, M. and others},
	collaboration = {DESI},
	doi = {10.1103/tr6y-kpc6},
	eprint = {2503.14738},
	journal = {Phys. Rev. D},
	number = {8},
	pages = {083515},
	primaryclass = {astro-ph.CO},
	reportnumber = {FERMILAB-PUB-25-0169-PPD},
	title = {{DESI DR2 results. II. Measurements of baryon acoustic oscillations and cosmological constraints}},
	volume = {112},
	year = {2025}}

@article{Elbers:2025vlz,
	archiveprefix = {arXiv},
	author = {Elbers, W. and others},
	doi = {10.1103/w9pk-xsk7},
	eprint = {2503.14744},
	journal = {Phys. Rev. D},
	number = {8},
	pages = {083513},
	primaryclass = {astro-ph.CO},
	reportnumber = {FERMILAB-PUB-25-0168-PPD},
	title = {{Constraints on neutrino physics from DESI DR2 BAO and DR1 full shape}},
	volume = {112},
	year = {2025}}

@article{Abidi:2018eyd,
	archiveprefix = {arXiv},
	author = {Abidi, Muntazir Mehdi and Baldauf, Tobias},
	doi = {10.1088/1475-7516/2018/07/029},
	eprint = {1802.07622},
	journal = {JCAP},
	pages = {029},
	primaryclass = {astro-ph.CO},
	title = {{Cubic Halo Bias in Eulerian and Lagrangian Space}},
	volume = {07},
	year = {2018}}

@article{Baldauf:2012hs,
	archiveprefix = {arXiv},
	author = {Baldauf, Tobias and Seljak, Uros and Desjacques, Vincent and McDonald, Patrick},
	doi = {10.1103/PhysRevD.86.083540},
	eprint = {1201.4827},
	journal = {Phys. Rev. D},
	pages = {083540},
	primaryclass = {astro-ph.CO},
	title = {{Evidence for Quadratic Tidal Tensor Bias from the Halo Bispectrum}},
	volume = {86},
	year = {2012}}

@article{Baldauf:2013hka,
	archiveprefix = {arXiv},
	author = {Baldauf, Tobias and Seljak, Uro{\v{s}} and Smith, Robert E. and Hamaus, Nico and Desjacques, Vincent},
	doi = {10.1103/PhysRevD.88.083507},
	eprint = {1305.2917},
	journal = {Phys. Rev. D},
	number = {8},
	pages = {083507},
	primaryclass = {astro-ph.CO},
	title = {{Halo stochasticity from exclusion and nonlinear clustering}},
	volume = {88},
	year = {2013}}

@article{Bartlett:2023cyr,
	archiveprefix = {arXiv},
	author = {Bartlett, Deaglan J. and Kammerer, Lukas and Kronberger, Gabriel and Desmond, Harry and Ferreira, Pedro G. and Wandelt, Benjamin D. and Burlacu, Bogdan and Alonso, David and Zennaro, Matteo},
	doi = {10.1051/0004-6361/202348811},
	eprint = {2311.15865},
	journal = {Astron. Astrophys.},
	pages = {A209},
	primaryclass = {astro-ph.CO},
	title = {{A precise symbolic emulator of the linear matter power spectrum}},
	volume = {686},
	year = {2024}}

@article{Bonici:2023xjk,
	archiveprefix = {arXiv},
	author = {Bonici, Marco and Bianchini, Federico and Ruiz-Zapatero, Jaime},
	doi = {10.21105/astro.2307.14339},
	eprint = {2307.14339},
	month = {7},
	primaryclass = {astro-ph.CO},
	title = {{Capse.jl: efficient and auto-differentiable CMB power spectra emulation}},
	year = {2023}}

@article{Bonici:2025ltp,
	archiveprefix = {arXiv},
	author = {Bonici, Marco and D'Amico, Guido and Bel, Julien and Carbone, Carmelita},
	doi = {10.1088/1475-7516/2025/09/044},
	eprint = {2501.04639},
	journal = {JCAP},
	number = {09},
	pages = {044},
	primaryclass = {astro-ph.CO},
	title = {{Effort.jl: a fast and differentiable emulator for the Effective Field Theory of the Large Scale Structure of the Universe}},
	volume = {2025},
	year = {2025}}

@article{Chan:2012jj,
	archiveprefix = {arXiv},
	author = {Chan, Kwan Chuen and Scoccimarro, Roman and Sheth, Ravi K.},
	doi = {10.1103/PhysRevD.85.083509},
	eprint = {1201.3614},
	journal = {Phys. Rev. D},
	pages = {083509},
	primaryclass = {astro-ph.CO},
	title = {{Gravity and Large-Scale Non-local Bias}},
	volume = {85},
	year = {2012}}

@article{Chen:2026wwd,
	archiveprefix = {arXiv},
	author = {Chen, Shi-Fan and Aviles, Alejandro},
	eprint = {2609.35757},
	month = {9},
	primaryclass = {astro-ph.CO},
	title = {{Can Fingers of God be Resummed?}},
	year = {2026}}

@article{Desjacques:2016bnm,
	archiveprefix = {arXiv},
	author = {Desjacques, Vincent and Jeong, Donghui and Schmidt, Fabian},
	doi = {10.1016/j.physrep.2017.12.002},
	eprint = {1611.09787},
	journal = {Phys. Rept.},
	pages = {1--193},
	primaryclass = {astro-ph.CO},
	title = {{Large-Scale Galaxy Bias}},
	volume = {733},
	year = {2018}}

@article{Evrard:2007py,
	archiveprefix = {arXiv},
	author = {Evrard, August E. and others},
	doi = {10.1086/521616},
	eprint = {astro-ph/0702241},
	journal = {Astrophys. J.},
	pages = {122--137},
	reportnumber = {LA-UR-07-0055},
	title = {{Virial Scaling of Massive Dark Matter Halos: Why Clusters Prefer a High Normalization Cosmology}},
	volume = {672},
	year = {2008}}

@article{Lazeyras:2017hxw,
	archiveprefix = {arXiv},
	author = {Lazeyras, Titouan and Schmidt, Fabian},
	doi = {10.1088/1475-7516/2018/09/008},
	eprint = {1712.07531},
	journal = {JCAP},
	pages = {008},
	primaryclass = {astro-ph.CO},
	title = {{Beyond LIMD bias: a measurement of the complete set of third-order halo bias parameters}},
	volume = {09},
	year = {2018}}

@article{Mirbabayi:2014zca,
	archiveprefix = {arXiv},
	author = {Mirbabayi, Mehrdad and Schmidt, Fabian and Zaldarriaga, Matias},
	doi = {10.1088/1475-7516/2015/07/030},
	eprint = {1412.5169},
	journal = {JCAP},
	pages = {030},
	primaryclass = {astro-ph.CO},
	title = {{Biased Tracers and Time Evolution}},
	volume = {07},
	year = {2015}}

@article{Mo:1995cs,
	archiveprefix = {arXiv},
	author = {Mo, H. J. and White, Simon D. M.},
	doi = {10.1093/mnras/282.2.347},
	eprint = {astro-ph/9512127},
	journal = {Mon. Not. Roy. Astron. Soc.},
	pages = {347},
	title = {{An Analytic model for the spatial clustering of dark matter halos}},
	volume = {282},
	year = {1996}}

@article{Modi:2016dah,
	archiveprefix = {arXiv},
	author = {Modi, Chirag and Castorina, Emanuele and Seljak, Uros},
	doi = {10.1093/mnras/stx2148},
	eprint = {1612.01621},
	journal = {Mon. Not. Roy. Astron. Soc.},
	number = {4},
	pages = {3959--3970},
	primaryclass = {astro-ph.CO},
	title = {{Halo bias in Lagrangian Space: Estimators and theoretical predictions}},
	volume = {472},
	year = {2017}}

@article{Okumura:2015fga,
	archiveprefix = {arXiv},
	author = {Okumura, Teppei and Hand, Nick and Seljak, Uros and Vlah, Zvonimir and Desjacques, Vincent},
	doi = {10.1103/PhysRevD.92.103516},
	eprint = {1506.05814},
	journal = {Phys. Rev. D},
	number = {10},
	pages = {103516},
	primaryclass = {astro-ph.CO},
	title = {{Galaxy power spectrum in redshift space: combining perturbation theory with the halo model}},
	volume = {92},
	year = {2015}}

@article{Press:1973iz,
	author = {Press, William H. and Schechter, Paul},
	doi = {10.1086/152650},
	journal = {Astrophys. J.},
	pages = {425--438},
	title = {{Formation of galaxies and clusters of galaxies by selfsimilar gravitational condensation}},
	volume = {187},
	year = {1974}}

@article{Saito:2014qha,
	archiveprefix = {arXiv},
	author = {Saito, Shun and Baldauf, Tobias and Vlah, Zvonimir and Seljak, Uro{\v{s}} and Okumura, Teppei and McDonald, Patrick},
	doi = {10.1103/PhysRevD.90.123522},
	eprint = {1405.1447},
	journal = {Phys. Rev. D},
	number = {12},
	pages = {123522},
	primaryclass = {astro-ph.CO},
	reportnumber = {IPMU14-0105},
	title = {{Understanding higher-order nonlocal halo bias at large scales by combining the power spectrum with the bispectrum}},
	volume = {90},
	year = {2014}}

@article{Seljak:2011tx,
	archiveprefix = {arXiv},
	author = {Seljak, Uros and McDonald, Patrick},
	doi = {10.1088/1475-7516/2011/11/039},
	eprint = {1109.1888},
	journal = {JCAP},
	pages = {039},
	primaryclass = {astro-ph.CO},
	title = {{Distribution function approach to redshift space distortions}},
	volume = {11},
	year = {2011}}

@article{Sheth:1999mn,
	archiveprefix = {arXiv},
	author = {Sheth, Ravi K. and Tormen, Giuseppe},
	doi = {10.1046/j.1365-8711.1999.02692.x},
	eprint = {astro-ph/9901122},
	journal = {Mon. Not. Roy. Astron. Soc.},
	pages = {119},
	title = {{Large scale bias and the peak background split}},
	volume = {308},
	year = {1999}}

@article{Simon:2022lde,
	archiveprefix = {arXiv},
	author = {Simon, Th{\'e}o and Zhang, Pierre and Poulin, Vivian and Smith, Tristan L.},
	doi = {10.1103/PhysRevD.107.123530},
	eprint = {2208.05929},
	journal = {Phys. Rev. D},
	number = {12},
	pages = {123530},
	primaryclass = {astro-ph.CO},
	title = {{Consistency of effective field theory analyses of the BOSS power spectrum}},
	volume = {107},
	year = {2023}}

@article{1111.4246,
	archiveprefix = {arXiv},
	author = {Hoffman, Matthew D. and Gelman, Andrew},
	eprint = {1111.4246},
	month = {11},
	primaryclass = {stat.CO},
	title = {{The No-U-Turn Sampler: Adaptively Setting Path Lengths in Hamiltonian Monte Carlo}},
	year = {2011}}

@misc{1903.08008,
	archiveprefix = {arXiv},
	author = {Aki Vehtari and Andrew Gelman and Daniel Simpson and Bob Carpenter and Paul-Christian B{\"u}rkner},
	doi = {10.1214/20-BA1221},
	eprint = {1903.08008},
	primaryclass = {stat.CO},
	title = {Rank-normalization, folding, and localization: An improved $\widehat{R}$ for assessing convergence of MCMC},
	url = {https://arxiv.org/abs/1903.08008},
	year = {2021}}

@misc{2402.10797,
	archiveprefix = {arXiv},
	author = {Alberto Cabezas and Adrien Corenflos and Junpeng Lao and R{\'e}mi Louf and Antoine Carnec and Kaustubh Chaudhari and Reuben Cohn-Gordon and Jeremie Coullon and Wei Deng and Sam Duffield and Gerardo Dur{\'a}n-Mart{\'\i}n and Marcin Elantkowski and Dan Foreman-Mackey and Michele Gregori and Carlos Iguaran and Ravin Kumar and Martin Lysy and Kevin Murphy and Juan Camilo Orduz and Karm Patel and Xi Wang and Rob Zinkov},
	eprint = {2402.10797},
	primaryclass = {cs.MS},
	title = {BlackJAX: Composable Bayesian inference in JAX},
	url = {https://arxiv.org/abs/2402.10797},
	year = {2024}}

@article{CMB-S4:2026mge,
	archiveprefix = {arXiv},
	author = {Trendafilova, Cynthia and others},
	collaboration = {CMB-S4},
	eprint = {2608.07453},
	month = {8},
	primaryclass = {astro-ph.CO},
	reportnumber = {NORDITA 2026-107; UT-WI-23-2026, UT-WI-23-2026, FERMILAB-PUB-26-0443-PPD},
	title = {{Sensitivity of Next-Generation CMB Surveys to Neutrinos and Other Light Relics}},
	year = {2026}}

@article{Verhoeve:2026gtt,
	archiveprefix = {arXiv},
	author = {Verhoeve, Stan and de Boe, Dani and Ye, Gen and Silvestri, Alessandra},
	eprint = {2607.26945},
	month = {7},
	primaryclass = {astro-ph.CO},
	title = {{An efficient one-loop EFTofLSS framework for Vainshtein-screened Horndeski gravity}},
	year = {2026}}

@article{DAmico:2020tty,
	archiveprefix = {arXiv},
	author = {D'Amico, Guido and Donath, Yaniv and Senatore, Leonardo and Zhang, Pierre},
	doi = {10.1088/1475-7516/2024/03/032},
	eprint = {2012.07554},
	journal = {JCAP},
	pages = {032},
	primaryclass = {astro-ph.CO},
	title = {{Limits on clustering and smooth quintessence from the EFTofLSS}},
	volume = {03},
	year = {2024}}

@article{Cusin:2017mzw,
	archiveprefix = {arXiv},
	author = {Cusin, Giulia and Lewandowski, Matthew and Vernizzi, Filippo},
	doi = {10.1088/1475-7516/2018/04/061},
	eprint = {1712.02782},
	journal = {JCAP},
	pages = {061},
	primaryclass = {astro-ph.CO},
	title = {{Nonlinear Effective Theory of Dark Energy}},
	volume = {04},
	year = {2018}}

@article{Sui:2024wob,
	archiveprefix = {arXiv},
	author = {Sui, Ce and Bartlett, Deaglan J. and Pandey, Shivam and Desmond, Harry and Ferreira, Pedro G. and Wandelt, Benjamin D.},
	doi = {10.1051/0004-6361/202452854},
	eprint = {2410.14623},
	journal = {Astron. Astrophys.},
	pages = {A1},
	primaryclass = {astro-ph.CO},
	title = {{SYREN-NEW: Precise formulae for the linear and nonlinear matter power spectra with massive neutrinos and dynamical dark energy}},
	volume = {698},
	year = {2025}}

@article{Piras:2023aub,
	archiveprefix = {arXiv},
	author = {Piras, D. and Spurio Mancini, A.},
	doi = {10.21105/astro.2305.06347},
	eprint = {2305.06347},
	month = {5},
	primaryclass = {astro-ph.CO},
	title = {{CosmoPower-JAX: high-dimensional Bayesian inference with differentiable cosmological emulators}},
	year = {2023}}

@article{Cataneo:2016suz,
	archiveprefix = {arXiv},
	author = {Cataneo, Matteo and Foreman, Simon and Senatore, Leonardo},
	doi = {10.1088/1475-7516/2017/04/026},
	eprint = {1606.03633},
	journal = {JCAP},
	pages = {026},
	primaryclass = {astro-ph.CO},
	title = {{Efficient exploration of cosmology dependence in the EFT of LSS}},
	volume = {04},
	year = {2017}}

@article{Harris:2020xlr,
	archiveprefix = {arXiv},
	author = {Harris, Charles R. and others},
	doi = {10.1038/s41586-020-2649-2},
	eprint = {2006.10256},
	journal = {Nature},
	number = {7825},
	pages = {357--362},
	primaryclass = {cs.MS},
	title = {{Array programming with NumPy}},
	volume = {585},
	year = {2020}}

@article{Hand:2017pqn,
	archiveprefix = {arXiv},
	author = {Hand, Nick and Feng, Yu and Beutler, Florian and Li, Yin and Modi, Chirag and Seljak, Uros and Slepian, Zachary},
	doi = {10.3847/1538-3881/aadae0},
	eprint = {1712.05834},
	journal = {Astron. J.},
	number = {4},
	pages = {160},
	primaryclass = {astro-ph.IM},
	title = {{nbodykit: an open-source, massively parallel toolkit for large-scale structure}},
	volume = {156},
	year = {2018}}

@article{Hand:2017irw,
	archiveprefix = {arXiv},
	author = {Hand, Nick and Li, Yin and Slepian, Zachary and Seljak, Uros},
	doi = {10.1088/1475-7516/2017/07/002},
	eprint = {1704.02357},
	journal = {JCAP},
	pages = {002},
	primaryclass = {astro-ph.CO},
	title = {{An optimal FFT-based anisotropic power spectrum estimator}},
	volume = {07},
	year = {2017}}

@article{DESI:2024aax,
	archiveprefix = {arXiv},
	author = {Adame, A. G. and others},
	collaboration = {DESI},
	doi = {10.1088/1475-7516/2025/07/017},
	eprint = {2411.12020},
	journal = {JCAP},
	pages = {017},
	primaryclass = {astro-ph.CO},
	reportnumber = {FERMILAB-PUB-24-0850-PPD},
	title = {{DESI 2024 II: sample definitions, characteristics, and two-point clustering statistics}},
	volume = {07},
	year = {2025}}

@article{Kabalan:2026faj,
	author = {Kabalan, Wassim and Lanusse, Fran{\c{c}}ois and Boucaud, Alexandre and Aubourg, Eric},
	doi = {10.21105/joss.08852},
	journal = {J. Open Source Softw.},
	number = {121},
	pages = {8852},
	title = {{jaxDecomp: JAX Library for 3D Domain Decomposition and Parallel FFTs}},
	volume = {11},
	year = {2026}}

@misc{jax2018github,
	author = {Bradbury, James and Frostig, Roy and Hawkins, Peter and Johnson, Matthew James and Katariya, Yash and Leary, Chris and Maclaurin, Dougal and Necula, George and Paszke, Adam and Vander{P}las, Jake and Wanderman-{M}ilne, Skye and Zhang, Qiao},
	howpublished = {\url{http://github.com/jax-ml/jax}},
	title = {{JAX}: composable transformations of {P}ython+{N}um{P}y programs},
	year = {2018}}

@article{DAmico:2025zui,
	archiveprefix = {arXiv},
	author = {D'Amico, Guido and Refregier, Alexandre and Senatore, Leonardo and Zhang, Pierre},
	doi = {10.1088/1475-7516/2026/03/062},
	eprint = {2510.24878},
	journal = {JCAP},
	pages = {062},
	primaryclass = {astro-ph.CO},
	title = {{The cosmological analysis of DES 3{\texttimes}2pt data from the Effective Field Theory of Large-Scale Structure}},
	volume = {03},
	year = {2026}}

@article{Zhang:2024thl,
	archiveprefix = {arXiv},
	author = {Zhang, Hanyu and Bonici, Marco and D'Amico, Guido and Paradiso, Simone and Percival, Will J.},
	doi = {10.1088/1475-7516/2025/04/041},
	eprint = {2409.12937},
	journal = {JCAP},
	pages = {041},
	primaryclass = {astro-ph.CO},
	title = {{HOD-informed prior for EFT-based full-shape analyses of LSS}},
	volume = {04},
	year = {2025}}

@article{Ivanov:2024hgq,
	archiveprefix = {arXiv},
	author = {Ivanov, Mikhail M. and Cuesta-Lazaro, Carolina and Mishra-Sharma, Siddharth and Obuljen, Andrej and Toomey, Michael W.},
	doi = {10.1103/PhysRevD.110.063538},
	eprint = {2402.13310},
	journal = {Phys. Rev. D},
	number = {6},
	pages = {063538},
	primaryclass = {astro-ph.CO},
	reportnumber = {MIT-CTP/5684},
	title = {{Full-shape analysis with simulation-based priors: Constraints on single field inflation from BOSS}},
	volume = {110},
	year = {2024}}

@article{DESI:2025wzd,
	archiveprefix = {arXiv},
	author = {Zhang, Hanyu and others},
	collaboration = {DESI},
	doi = {10.1088/1475-7516/2025/11/049},
	eprint = {2504.10407},
	journal = {JCAP},
	pages = {049},
	primaryclass = {astro-ph.CO},
	reportnumber = {FERMILAB-PUB-25-0297-PPD},
	title = {{Enhancing DESI DR1 full-shape analyses using HOD-informed priors}},
	volume = {11},
	year = {2025}}

@misc{win:toappear,
	author = {{K. Pardede and P. Zhang}},
	note = {\textit{to appear}}}

@misc{cov:toappear,
	author = {{G. D'Amico, E. Grilli, M. Lewandowski, Z. Lu and P. Zhang}},
	note = {\textit{to appear}}}

@misc{Pellejero:toappear,
	author = {{M. Pellejero \textit{et al.}}},
	note = {\textit{to appear}}}

@article{Philcox:2020zyp,
    author = "Philcox, Oliver H. E. and Ivanov, Mikhail M. and Zaldarriaga, Matias and Simonovic, Marko and Schmittfull, Marcel",
    title = "{Fewer Mocks and Less Noise: Reducing the Dimensionality of Cosmological Observables with Subspace Projections}",
    eprint = "2009.03311",
    archivePrefix = "arXiv",
    primaryClass = "astro-ph.CO",
    reportNumber = "CERN-TH-2020-146, INR-TH-2020-037",
    doi = "10.1103/PhysRevD.103.043508",
    journal = "Phys. Rev. D",
    volume = "103",
    number = "4",
    pages = "043508",
    year = "2021"}

@article{Bottaro:2023wkd,
    author = "Bottaro, Salvatore and Castorina, Emanuele and Costa, Marco and Redigolo, Diego and Salvioni, Ennio",
    title = "{Unveiling Dark Forces with Measurements of the Large Scale Structure of the Universe}",
    eprint = "2309.11496",
    archivePrefix = "arXiv",
    primaryClass = "astro-ph.CO",
    doi = "10.1103/PhysRevLett.132.201002",
    journal = "Phys. Rev. Lett.",
    volume = "132",
    number = "20",
    pages = "201002",
    year = "2024"
}

@article{Clini:2026kdj,
    author = "Clini, Andrea and Zhang, Pierre and Castorina, Emanuele and Archidiacono, Maria",
    title = "{The Equivalence Principle in the Dark Sector in light of DESI}",
    eprint = "2609.17423",
    archivePrefix = "arXiv",
    primaryClass = "astro-ph.CO",
    month = "9",
    year = "2026"
}

@article{Taule:2024bot,
    author = "Taule, Petter and Marinucci, Marco and Biselli, Giorgia and Pietroni, Massimo and Vernizzi, Filippo",
    title = "{Constraints on dark energy and modified gravity from the BOSS Full-Shape and DESI BAO data}",
    eprint = "2409.08971",
    archivePrefix = "arXiv",
    primaryClass = "astro-ph.CO",
    doi = "10.1088/1475-7516/2025/03/036",
    journal = "JCAP",
    volume = "03",
    pages = "036",
    year = "2025"
}

@article{Piga:2022mge,
    author = "Piga, Lorenzo and Marinucci, Marco and D'Amico, Guido and Pietroni, Massimo and Vernizzi, Filippo and Wright, Bill S.",
    title = "{Constraints on modified gravity from the BOSS galaxy survey}",
    eprint = "2211.12523",
    archivePrefix = "arXiv",
    primaryClass = "astro-ph.CO",
    doi = "10.1088/1475-7516/2023/04/038",
    journal = "JCAP",
    volume = "04",
    pages = "038",
    year = "2023"
}

@article{Zumalacarregui:2016pph,
    author = "Zumalac{\'a}rregui, Miguel and Bellini, Emilio and Sawicki, Ignacy and Lesgourgues, Julien and Ferreira, Pedro G.",
    title = "{hi{\_}class: Horndeski in the Cosmic Linear Anisotropy Solving System}",
    eprint = "1605.06102",
    archivePrefix = "arXiv",
    primaryClass = "astro-ph.CO",
    reportNumber = "NORDITA-2016-41",
    doi = "10.1088/1475-7516/2017/08/019",
    journal = "JCAP",
    volume = "08",
    pages = "019",
    year = "2017"
}

@article{Bellini:2019syt,
    author = "Bellini, Emilio and Sawicki, Ignacy and Zumalac{\'a}rregui, Miguel",
    title = "{hi{\_}class: Background Evolution, Initial Conditions and Approximation Schemes}",
    eprint = "1909.01828",
    archivePrefix = "arXiv",
    primaryClass = "astro-ph.CO",
    doi = "10.1088/1475-7516/2020/02/008",
    journal = "JCAP",
    volume = "02",
    pages = "008",
    year = "2020"
}

@article{Creminelli:2008wc,
    author = "Creminelli, Paolo and D'Amico, Guido and Norena, Jorge and Vernizzi, Filippo",
    title = "{The Effective Theory of Quintessence: the w{\ensuremath{<}}-1 Side Unveiled}",
    eprint = "0811.0827",
    archivePrefix = "arXiv",
    primaryClass = "astro-ph",
    doi = "10.1088/1475-7516/2009/02/018",
    journal = "JCAP",
    volume = "02",
    pages = "018",
    year = "2009"
}

@article{Creminelli:2009mu,
    author = "Creminelli, Paolo and D'Amico, Guido and Norena, Jorge and Senatore, Leonardo and Vernizzi, Filippo",
    title = "{Spherical collapse in quintessence models with zero speed of sound}",
    eprint = "0911.2701",
    archivePrefix = "arXiv",
    primaryClass = "astro-ph.CO",
    doi = "10.1088/1475-7516/2010/03/027",
    journal = "JCAP",
    volume = "03",
    pages = "027",
    year = "2010"
}

@article{Sefusatti:2011cm,
    author = "Sefusatti, Emiliano and Vernizzi, Filippo",
    title = "{Cosmological structure formation with clustering quintessence}",
    eprint = "1101.1026",
    archivePrefix = "arXiv",
    primaryClass = "astro-ph.CO",
    reportNumber = "T11-007",
    doi = "10.1088/1475-7516/2011/03/047",
    journal = "JCAP",
    volume = "03",
    pages = "047",
    year = "2011"
}

@article{Biselli:2026yte,
    author = "Biselli, Giorgia and Marinucci, Marco and D'Amico, Guido and Pietroni, Massimo",
    title = "{Probing nonlinear structure formation beyond {\ensuremath{\Lambda}}CDM with the LSS bootstrap: A joint power spectrum and bispectrum analysis}",
    eprint = "2605.13298",
    archivePrefix = "arXiv",
    primaryClass = "astro-ph.CO",
    doi = "10.1103/mfrz-qcxx",
    journal = "Phys. Rev. D",
    volume = "114",
    number = "12",
    pages = "123521",
    year = "2026"
}

 \end{document}